\documentclass[12pt]{article}
\pdfoutput=1

\usepackage{final-draft}
\usepackage{hyperref}
\usepackage{graphicx,color,subfig}
\usepackage{cite}
\usepackage{slashed}
\usepackage{mathrsfs}
\usepackage{amsthm}
\usepackage{physics}
\usepackage[section]{placeins}
\usepackage{tabularx}
\usepackage{booktabs}
\usepackage{enumitem}
\usepackage{longtable}
\usepackage{textcomp}
\usepackage{tikz}
\usepackage{comment}
\usepackage{shuffle}
\usepackage{listings}
\usepackage{bm}
\usetikzlibrary{arrows.meta,positioning,calc}

\definecolor{scpurple}{RGB}{110, 90, 173}
\newcommand{\StringCode}{\textbf{string-}{\color{scpurple}\textbf{\texttt{code}}}}
\def\be#1\ee{\begin{align}#1\end{align}}
\newcommand\nn{\nonumber}

\newcommand{\al}{\alpha'}

\newcommand{\tS}{\mathsf{S}}
\newcommand{\wS}{\widehat{S}}
\newcommand{\bP}{\mathbb{P}}
\newcommand{\cT}{\mathcal{T}}
\newcommand{\cX}{\mathcal{X}}

\newcommand{\cR}{\mathcal{R}}
\newcommand{\cB}{\mathcal{B}}
\newcommand{\cG}{\mathcal{G}}
\newcommand{\cE}{\mathcal{E}}
\newcommand{\cI}{\mathcal{I}}
\newcommand{\cJ}{\mathcal{J}}
\newcommand{\cO}{\mathcal{O}}
\newcommand{\wL}{\widehat{\mathcal{L}}}

\newcommand{\KN}{\mathrm{KN}}
\renewcommand{\dd}{\mathrm{d}}
\newcommand{\vol}{\mathrm{vol}}

\begin{document}

\unitlength = .8mm

\begin{titlepage}
\begin{center}
\hfill \\
\hfill \\
\vskip 1cm

\title{AdS Boundary Correlators from String Field Theory}

\author{Minjae Cho${}^a$, Jo\~{a}o Gomide${}^b$, Rodrigo S.\ Pitombo${}^b$, Jaroslav Scheinpflug${}^c$}

\address{
${}^a$Leinweber Institute for Theoretical Physics, University of Chicago,\\Chicago, Illinois 60637, USA
\\
${}^b$ICTP South American Institute for Fundamental Research\\
Instituto de F\'isica Te\'orica, UNESP - Univ. Estadual Paulista\\
Rua Dr. Bento Teobaldo Ferraz 271, 01140-070, S\~ao Paulo, SP, Brazil\\
${}^c$Jefferson Physical Laboratory, Harvard University,
Cambridge, MA 02138, USA \\
}

\email{cho7@uchicago.edu, jpr.gomide@unesp.br,rs.pitombo@unesp.br,jscheinpflug@g.harvard.edu}
\end{center}

\abstract{We demonstrate how closed superstring field theory determines AdS boundary correlators from first principles following the standard holographic dictionary, order by order in the small curvature expansion. As a concrete example, we determine the leading nontrivial curvature correction to the boundary four-point correlator of half-BPS operators in the $AdS_5 \times S^5$ background of Type IIB superstring theory.}

\end{titlepage}

\eject

\begingroup
\hypersetup{linkcolor=black}
\tableofcontents
\endgroup

\section{Introduction}\label{sec:intro}

Anti-de Sitter (AdS) backgrounds play a prominent role in string theory, notably in the study of flux compactifications \cite{Giddings:2001yu,Kachru:2003aw,Demirtas:2019sip,Demirtas:2021nlu,Demirtas:2021ote,McAllister:2024lnt,Grana:2005jc,Douglas:2006es,Blumenhagen:2006ci,McAllister:2023vgy} and the AdS/CFT correspondence \cite{Maldacena:1997re,Gubser:1998bc,Witten:1998qj,Itzhaki:1998dd,Aharony:1999ti}. Despite their prominence, defining string theory even in perturbation theory on these backgrounds has been notoriously obstructed as they are generically supported by Ramond--Ramond (RR) fluxes. The presence of RR flux makes it unclear if a worldsheet string theory based on the Ramond--Neveu--Schwarz (RNS) worldsheet supergravity could admit a local gauged superconformal (SCFT) description with standard GSO projection. This presents an outstanding challenge in the context of the AdS/CFT correspondence, obscuring its aspect as a duality between two independently defined theories.

Remarkably, such difficulties arising from the presence of RR flux have recently been overcome by RNS closed superstring field theory (SFT) \cite{Zwiebach:1992ie,Sen:2014dqa,Sen:2015hha,Sen:2015hia,Sen:2015uaa,deLacroix:2017lif,Sen:2024nfd}, in a perturbative expansion in dilute RR flux (which still carries finitely many flux quanta). SFT provides a complete definition of superstring perturbation theory around a background with an SCFT description \cite{Sen:2014dqa,Sen:2015hha,Sen:2015hia,Sen:2015uaa,deLacroix:2017lif,Sen:2024nfd}. More general superstring backgrounds can be constructed perturbatively in the string fields as solutions of the SFT equations of motion (EOM), including RR flux backgrounds. Based on this idea, previous work \cite{Cho:2018nfn,Cho:2025coy,Alday:2026jkn,Cho:2026kue} explicitly constructed $AdS_3 \times S^3 \times M_4$ (both with and without NSNS flux), $AdS_5 \times S^5$ and $AdS_4 \times \mathbb{CP}^3$ backgrounds to the first few orders in a dilute RR flux (equivalently small curvature) expansion at string tree level, and determined families of their non-BPS string spectrum by studying the linearized EOM around them. Systematic determination of AdS background solutions and their observables in the SFT framework, in the double expansion in string coupling $g_s$ and small curvature ${\sqrt{\alpha'}\over R}$, with $R$ being the AdS radius, where string fields are first expanded in $g_s$ and then expanded in ${\sqrt{\alpha'}\over R}$, can be taken as the definition of perturbative AdS superstring theory.

In this work, we demonstrate how SFT provides ingredients to compute AdS boundary correlators from first principles, following the standard holographic dictionary \cite{Gubser:1998bc,Witten:1998qj}. A brief summary of the main idea is as follows. When expanded around the AdS background solution, the SFT action becomes the \textit{bulk} AdS action. The dictionary then dictates that we use its propagator (which is the \textit{bulk-bulk} propagator) and string vertices (which are \textit{bulk} vertices), together with \textit{bulk-boundary} propagators that solve the bulk linearized EOM with prescribed boundary behavior, to draw Witten diagrams that compute AdS boundary correlators. Importantly, the role of SFT is to provide stringy ingredients, which are not available from supergravity, to perform standard holographic computations, as opposed to devising new rules. The obtained results encode stringy physics of the AdS background that translates to the strongly coupled regime of the dual gauge theory.

As a concrete example, we apply this idea to compute the boundary four-point correlator of half-BPS operators in the $AdS_5 \times S^5$ background to the second order in the inverse AdS radius $R^{-1}$ at string tree-level.\footnote{We take the $\alpha'=1$ convention throughout this work.} For the half-BPS operators, we take RR axions dual to the theta-term density operator of the ${\cal N}=4$ SYM. The calculation is performed in section~\ref{sec:bdry} by evaluating the connected four-point Green's function of the classical massless effective SFT (obtained by integrating out massive string fields) for the $AdS_5\times S^5$ background obtained as a solution to the EOM of SFT for the $\mathbb R^{10}$ background with worldsheet SCFT description, with bulk-boundary propagators as external axion string fields (equivalently, the on-shell massless effective SFT action in the presence of delta-function boundary sources for the axion \cite{Gubser:1998bc,Witten:1998qj}).

Our SFT solution for $AdS_5 \times S^5$ is constructed in a local normal coordinate frame similarly to what one would do in a nonlinear sigma model (NLSM) approach, but with the difference that the SFT based on $\mathbb R^{10}$ worldsheet SCFT treats the zero-mode as that of $\mathbb R^{10}$ rather than $AdS_5 \times S^5$. By recognizing the ${\sqrt{\alpha'}\over R}$ corrections expressed in terms of the $\mathbb{R}^{10}$ zero-mode as the small curvature expansion of covariant expressions in AdS, we can lift the integration over the $\mathbb R^{10}$ zero-mode to the integration over the $AdS_5 \times S^5$ zero-mode, as in general relativity, while attaching bulk-boundary wavefunctions that carry the zero-mode dependence dictated by isometry.

The result is
\ie\label{eqn:introResult}
\big\langle\cO(P_1)\cdots\cO(P_4)\big\rangle={}&\frac{2g_s^2}{9\pi R^{11}}\int_{AdS_5}\!\dd\vol(Y)\prod_{i=1}^4\int_0^\infty\!\dd t_i\,t_i^3e^{2t_iP_i\cdot Y/R}\!\int\frac{\dd^2z}{|z|^2}|z|^{-2\widehat{S}_{12}}|1-z|^{-2\widehat{S}_{23}}
\\
&\biggl(\cK+\frac1{R^2}\Big[\cK\big(\widehat{S}_{12}^2\cL_{000}+\widehat{S}_{12}(\widehat{S}_{13}+\widehat{S}_{23})\cL_{001}+\widehat{S}_{12}\widehat{S}_{13}\cL_{010}
\\
&\quad+\widehat{S}_{23}(\widehat{S}_{12}+\widehat{S}_{13})\cL_{011}+\widehat{S}_{13}\widehat{S}_{23}\cL_{101}+\widehat{S}_{23}^2\cL_{111}
\\
&\quad+(\widehat{S}_{12}^2+(\widehat{S}_{13}+\widehat{S}_{23})^2)\,\zeta(3)\big)+\sum_{|\sigma|\leq2}c_\sigma\cL_\sigma\Big]+\cO(R^{-4})\biggr),
\fe
with
\ie\label{eqn:introDefs}
\widehat{S}_{ij}&=\frac{2t_it_j}{R^2}\Big(P_i\cdot P_j+\frac{(P_i\cdot Y)(P_j\cdot Y)}{R^2}\Big),
\\
\cK&=\frac1{\widehat{S}_{23}^2}\Big[\widehat{S}_{12}\widehat{S}_{34}\big(\widehat{S}_{12}^2+3\widehat{S}_{12}\widehat{S}_{23}+3\widehat{S}_{23}^2\big)+\widehat{S}_{14}\widehat{S}_{23}\big(\widehat{S}_{23}^2+3\widehat{S}_{12}\widehat{S}_{23}+3\widehat{S}_{12}^2\big)
\\
&\qquad+\widehat{S}_{13}\widehat{S}_{24}\big(\widehat{S}_{12}^2-\widehat{S}_{12}\widehat{S}_{23}+\widehat{S}_{23}^2\big)\Big],
\fe
where $P_i \in \mathbb{R}^{1,5}$ with $P_i \cdot P_i = 0$ are boundary points in embedding space, $Y \in \mathbb{R}^{1,5}$ with $Y \cdot Y = -R^2$ is a bulk point with $\dd\vol(Y)$ the volume form of $AdS_5$, $t_i$ are Schwinger parameters of the bulk-boundary propagators from $Y$ to $P_i$, and the axion operator $\mathcal{O}$ is normalized as $\langle\cO(P_1)\cO(P_2)\rangle=(-2P_1\cdot P_2)^{-4}$.
The symbol $\sigma$ denotes a word in the letters $0,1$, and the $\mathcal{L}_\sigma$ are the single-valued multiple polylogarithms (svMPLs) \cite{Brown:2004ugm}, defined in appendix~\ref{app:masters}. The coefficients $c_\sigma$ are rational functions of the $\widehat{S}_{ij}$ and are given in table~\ref{tab:csigma} together with their associated lower transcendentality svMPLs. After performing a combined Mellin and Borel transform (Penedones transform \cite{Penedones:2010ue}) in appendix~\ref{app:mellinBorel}, our boundary four-point correlator matches the so-called ``AdS Virasoro--Shapiro amplitude''\footnote{It is defined as the Penedones transform of the four-point correlator at any order in the $\alpha'$ expansion.} in the context of the worldsheet bootstrap \cite{Alday:2022uxp,Alday:2022xwz,Alday:2023jdk,Alday:2023mvu,Alday:2026ukh}.

\eqref{eqn:introResult} is a formal expression where the integrand is expanded in ${1\over R}$ at fixed kinematic variables $\wS_{ij}$. It encodes conformal data of the dual $\cN=4$ SYM that can be extracted systematically, as shown in section~\ref{sec:blocks}. However, if interpreted as an integral at fixed $R$, it is not convergent due to the presence of poles at nonnegative-integer values of $\wS_{ij}$, a result of expanding the bulk-bulk propagator in ${1\over R}$ and due to its behavior at large $t_i$, where the size of the string worldsheet grows beyond the AdS scale. The former divergence is naturally resolved in SFT by replacing its naive Feynman propagators by their covariant counterparts. The latter divergence coming from semiclassical string worldsheets is explicitly regularized and observed not to affect contributions of short string operators to the four-point function to the order in ${1\over R}$ of interest. Together this leads to a convergent expression \eqref{eqn:HsAdSliftExpressionNumeric} that agrees with \eqref{eqn:introResult} once expanded in ${1\over R}$. Using such a convergent result, we numerically plot the boundary correlator (see Figure~\ref{fig:HR36}). Note that the issues discussed above would also be encountered in attempting to perform the inverse Penedones transform of the AdS Virasoro-Shapiro amplitude.

Before proceeding to the main text, we briefly describe our understanding of the current status of other approaches to quantizing bulk string theory in $AdS_5 \times S^5$.
\begin{enumerate}
  \item For the \textbf{RNS worldsheet} description in the presence of RR flux, it is unclear what replaces the standard gauged worldsheet SCFT with GSO projection since the RR deformation in general mixes matter and ghost sectors. Relatedly, it is not clear whether the RR deformation can be understood as a local deformation of a worldsheet QFT. It may be plausible that at least at string tree level, these issues can be resolved with an appropriate quantization procedure \cite{Berenstein:1999jq,Berenstein:1999ip,Cho:2018nfn}.
  \item The \textbf{pure spinor worldsheet} sigma model in the presence of RR flux \cite{Berkovits:2000fe,Berkovits:2004xu} is based on a bosonic gauged local worldsheet CFT with mixed matter and ghosts. The sigma model can be quantized perturbatively in an expansion in dilute flux, similarly to the SFT approach. It is not yet known how to fully define superstring perturbation theory in this formalism, even in the absence of RR flux (for progress on this front, see \cite{Berkovits:2024ono}). It appears promising at least at string tree level, at which the computations of the string spectrum reduce to a worldsheet BRST cohomology problem, and encouragingly a prescription for tree-level boundary correlators in AdS was given recently \cite{Alday:2026xfe}. Vertex operators for half-BPS operators were constructed \cite{Fleury:2021ieo,Fleury:2026xpg,Alday:2026xfe}, their three-point functions computed \cite{Alday:2026xfe}, and maximal transcendentality pieces of their four-point correlators were studied in \cite{Alday:2026pij}. For advances in the relation between the pure spinor formalism and the other formalisms in RR backgrounds, see \cite{Chandia:2023eel}.
  \item The \textbf{Green--Schwarz worldsheet} theory \cite{Green:1983wt,Metsaev:1998it} is an effective field theory of a long string with nonlinearly realized background superisometries, and has been used in many semiclassical string theory calculations in its regime of applicability \cite{Frolov:2002av,Kruczenski:2007cy,Roiban:2007dq,Giombi:2010fa,Giombi:2010zi,Giombi:2017cqn,Giombi:2020mhz}. Remarkably, an integrable quantization is believed to exist for certain special AdS backgrounds \cite{Bena:2003wd,Arutyunov:2008if,Stefanski:2008ik,Babichenko:2009dk,Beisert:2010jr} and leads to a conjectural solution for the tree-level string spectrum on these backgrounds \cite{Minahan:2002ve,Arutyunov:2004vx,Beisert:2005fw,Beisert:2005tm,Janik:2006dc,Beisert:2006ez,Bajnok:2008bm,Arutyunov:2009zu,Arutyunov:2009ur,Arutyunov:2009ga,Bombardelli:2009ns,Gromov:2009tv,Gromov:2009bc,Gromov:2013pga,Gromov:2014caa,Minahan:2008hf,Gromov:2008qe,Cavaglia:2014exa,Bombardelli:2017vhk,Borsato:2013qpa,Borsato:2014hja,Hoare:2013pma,Frolov:2021bwp,Cavaglia:2021eqr,Ekhammar:2021pys} (see also work on three-point function calculations \cite{Escobedo:2010xs,Basso:2015zoa,Fleury:2016ykk,Jiang:2019xdz,Basso:2022nny,Bercini:2022jxo,Ekhammar:2026sli}). The conjectural solution is consistent with various nontrivial properties of semiclassical strings \cite{Gubser:2002tv,Frolov:2002av,Roiban:2007dq,Giombi:2010fa,Basso:2007wd}, gauge-theoretic planar perturbation theory \cite{Fiamberti:2007rj} and the flat-space spectrum of superstring theory.
  \item The \textbf{worldsheet bootstrap} \cite{Alday:2022uxp,Alday:2022xwz,Alday:2023jdk,Alday:2023mvu,Chester:2024esn,Chester:2024wnb,Alday:2026ukh} has emerged in recent years as a novel approach to superstrings in asymptotically AdS backgrounds based on bootstrapping the dilute flux expansion of four-point correlators of half-BPS operators by exploiting analyticity and crossing properties of their Penedones (Mellin + Borel) transform guided by would-be worldsheet ansatze. At the first few leading orders, this approach has been remarkably effective \cite{Alday:2023mvu,Julius:2023hre,Julius:2024ewf,Chester:2024esn,Chester:2024wnb,Alday:2026ukh}, yielding various new CFT data, yet at higher orders, it so far appears to require extra input to narrow down the undetermined coefficients, say from Green--Schwarz integrability.
\end{enumerate}

The paper is organized as follows. In section~\ref{sec:sft}, after reviewing the construction of massless effective SFT, we review necessary parts of our previous work on constructing the $AdS_5 \times S^5$ solution of SFT to the first few orders in ${\sqrt{\alpha'}\over R}$, and explain how to study linearized fluctuations around it, namely the one corresponding to the RR axion used as an asymptotic state in (\ref{eqn:introResult}). In section~\ref{sec:bdry}, we explain how to extract AdS boundary correlators from the massless effective $AdS_5 \times S^5$ SFT and further reduce the boundary four-point RR axion correlator computation to explicit worldsheet moduli integrals whose divergences are treated by SFT. The latter are then evaluated in terms of svMPLs in section~\ref{sec:moduli}. Section~\ref{sec:result} assembles the final result, lifts it to $AdS_5\times S^5$ in section~\ref{sec:lift}, properly reformulates and numerically evaluates it in section~\ref{sec:properlyMakingSenseofCorrelator}, and reads off the twists and OPE coefficients of heavy single-trace operators in section~\ref{sec:blocks}. We conclude in section~\ref{sec:summary} by summarizing the result and making further remarks. Appendix~\ref{app:conv} states our worldsheet SCFT conventions, and appendix~\ref{app:sft} reviews the general construction of SFT and our conventions for normalization of the string coupling, the curvature radius of $AdS_5 \times S^5$ and the asymptotic RR axion states. Appendix~\ref{app:backgroundAxionSolSFT} solves the SFT equations of motion for the $AdS_5 \times S^5$ background and for the RR axion fluctuation around it. Appendix~\ref{app:SFTdetails} explains in detail how the dependence of worldsheet moduli integrals of section~\ref{sec:bdry} on general SFT data drops out of the on-shell spacetime correlator and appendix~\ref{app:vertexComputations} explicitly evaluates the necessary worldsheet integrands to be integrated in section~\ref{sec:moduli}. Appendix~\ref{app:IBPred} discusses reduction of relevant expressions using integration by parts, together with the determination of the AdS spacetime integrand from its expression near a reference bulk point. Appendix~\ref{app:checks} then finally explains how our result compares with that of the standard worldsheet bootstrap and collects the details of the conformal block expansion.

\section{Superstring field theory on \texorpdfstring{$AdS_5\times S^5$}{AdS5xS5}}\label{sec:sft}
In this section, we briefly review the construction of the weakly curved $AdS_5 \times S^5$ background in SFT and of its RR axion fluctuation, whose four-point boundary correlator is the subject of this paper. Technical details are presented in appendix~\ref{app:backgroundAxionSolSFT}, and we refer the reader to \cite{Cho:2018nfn,Cho:2025coy,Cho:2026kue} for full details of this construction.

\subsection{The massless Wilsonian effective SFT}\label{sec:eft}
SFT is a spacetime description of string theory involving an infinite number of string fields, including massive fields. It is built on top of a reference critical RNS worldsheet theory, which in our case is that of Type IIB on $\mathbb{R}^{10}$, whose conventions and necessary CFT data we recap in appendix \ref{app:conv}. String fields $\Psi$ appearing in the classical action are ghost-number two states of the Hilbert space
\be\label{eqn:stateSpace}
\begin{aligned}
\mathcal H_0=\big\{&\Psi\in\mathcal H_{-1,-1}\oplus\mathcal H_{-1,-\frac12}\oplus\mathcal H_{-\frac12,-1}\oplus\mathcal H_{-\frac12,-\frac12}:\ \\ &b_0^-\Psi=L_0^-\Psi=0, (-1)^F\Psi=(-1)^{\bar F}\Psi=\Psi\big\},
\end{aligned}
\ee
where the $\mathcal{H}_{p, \bar{p}}$ denote the sectors of the worldsheet SCFT Hilbert space at picture $(p, \bar{p})$, $b_0^\pm \equiv b_0 \pm \bar{b}_0$, $c_0^\pm\equiv\frac12(c_0\pm\bar c_0)$, $L_0^\pm \equiv L_0 \pm \bar{L}_0$ and $(-1)^F, (-1)^{\bar{F}}$ implement the GSO projection. Auxiliary fields $\tilde{\Psi}$ are also needed to define the classical action and are elements of the Hilbert space
\be\label{eqn:stateSpaceAux}
\begin{aligned}
\tilde{\mathcal H}_0=\big\{&\tilde{\Psi}\in\mathcal H_{-1,-1}\oplus\mathcal H_{-1,-\frac32}\oplus\mathcal H_{-\frac32,-1}\oplus\mathcal H_{-\frac32,-\frac32}:\ \\ &b_0^-\tilde{\Psi}=L_0^-\tilde{\Psi}=0, (-1)^F\tilde{\Psi}=(-1)^{\bar F}\tilde{\Psi}=\tilde{\Psi}\big\}.
\end{aligned}
\ee
The classical SFT action then takes the form
\ie\label{eqn:action}
S[\Psi,\tilde\Psi]&=\frac1{g_s^2}\Big[-\frac12\langle\tilde\Psi,Q\cG\tilde\Psi\rangle+\langle\tilde\Psi,Q\Psi\rangle+\sum_{n\geq3}\frac1{n!}\{\Psi^{\otimes n}\}\Big],
\\
\langle\tilde\Psi,[A_2\otimes\cdots\otimes A_n]\rangle&=\{\cG\tilde\Psi\otimes A_2\otimes\cdots\otimes A_n\},
\fe
with $g_s$ the string coupling, whose relation to the gravitational constant is derived in appendix \ref{app:normalization}, \eqref{eqn:kappaC}, $\langle A,B\rangle=\langle\langle A|c_0^-|B\rangle$ the BPZ inner product \eqref{eqn:bpz} with an insertion of $c_0^-$, the string vertices $\{A_1\otimes\cdots\otimes A_n\}$ of \eqref{eqn:bracketsDef} with the $\otimes n$ superscript above denoting the $n$-fold tensor product of elements in $\mathcal{H}_0$, and the string brackets $[A_2\otimes\cdots\otimes A_n]$ defined by the second relation for all $\tilde\Psi\in\tilde{\mathcal H}_0$, with the picture-adjusting operator \cite{Sen:2015uaa,Sen:2024nfd,Yin:Foundations,Cho:2025coy}
\ie\label{eqn:pictureAdjust}
\cG=\begin{cases}1&\text{on }\mathcal H_{-1,-1},\\ \cX_0&\text{on }\mathcal H_{-\frac32,-1},\\ \bar\cX_0&\text{on }\mathcal H_{-1,-\frac32},\\ \cX_0\bar\cX_0&\text{on }\mathcal H_{-\frac32,-\frac32},\end{cases}
\fe
where $\cX_0$ and $\bar\cX_0$ are the zero-modes \eqref{eqn:pco} of the PCO in the local coordinate of the state. The auxiliary field enters only the kinetic terms and on NS--NS states, where $\cG=1$, it can be integrated out to give the standard NS--NS kinetic term $\frac12\langle\Psi,Q\Psi\rangle$. The above classical action yields the following equations of motion for the background
\ie\label{eqn:EOM}
Q\Psi+\sum_{n\geq2}\frac1{n!}[\Psi^{\otimes n}]=0
\fe
and given such a solution, we can define an SFT action for fluctuations $\Phi \in \mathcal{H}_0$ and $\tilde\Phi\in\tilde{\mathcal H}_0$ around this background to be $S[\Psi + \Phi,\tilde\Psi+\tilde\Phi]$, whose linearized equations of motion read
\ie\label{eqn:fullLinEOM}
Q\Phi+\sum_{n\geq1}\frac1{n!}[\Psi^{\otimes n}\otimes\Phi]=0.
\fe

When computing observables with external modes at a certain mass level, in our case the massless level, it is highly convenient to construct a Wilsonian effective SFT \cite{Sen:2016qap}, in our case a massless Wilsonian effective SFT, by integrating out all of the other modes (making no approximation in the process). In particular, when computing boundary correlators below, the massless effective SFT efficiently packages contributions involving bulk-bulk AdS propagation of an infinite tower of massive modes.\footnote{We emphasize that when observables of interest involve external massive string states, one can work with \eqref{eqn:action} directly to obtain them.}

To define this massless effective SFT, let $\mathbb{P}$ denote the projector onto the massless level, with arbitrary spatial profile, so that on the image of $\bar{\mathbb{P}} \equiv 1 - \mathbb{P}$, the propagator $h_0\equiv\frac{b_0^+}{L_0^+}$ is well-defined up to the poles of massive states, treated by analytic continuation. The spatial profile enters $L_0^+$ only through $-\frac12\Box$, so on polynomial profiles, where $\Box$ is nilpotent, as for the background, $\mathbb{P}$ is the subspace on which $L_0^+$ is nilpotent (a generalized kernel of $L_0^+$), and $h_0\bar{\mathbb{P}}$ has no poles. We integrate out states in the image of $\bar{\mathbb{P}}$ by imposing Siegel gauge $b_0^+ \Psi = 0$ on the image of $\bar{\mathbb{P}}$ and acting on (\ref{eqn:EOM}) with $h_0\bar{\mathbb{P}}$, which satisfies $\acomm{h_0\bar{\mathbb{P}}}{Q} = \bar{\mathbb{P}}$. This gives the massless effective action \cite{Sen:2016qap}
\ie\label{eqn:effAction}
S[\psi,\tilde\psi]=\frac1{g_s^2}\Big[-\frac12\langle\tilde\psi,Q\cG\tilde\psi\rangle+\langle\tilde\psi,Q\psi\rangle+\sum_{n\geq3}\frac1{n!}\{\psi^{\otimes n}\}'\Big]
\fe
of $\psi\equiv\mathbb{P}\Psi$ and $\tilde\psi\equiv\mathbb{P}\tilde\Psi$, with the effective vertices $\{A_1\otimes\cdots\otimes A_n\}'$ defined in appendix \ref{app:sftGeneral}, \eqref{eqn:effDef}, with examples in \eqref{eqn:eff4}--\eqref{eqn:eff6}. Its tree diagrams, with the massless fields propagating by $h_0$ on $\mathbb{P}$ in Siegel gauge, reproduce the tree amplitudes of \eqref{eqn:action}, including their massless poles. The effective brackets are defined from them as in \eqref{eqn:action},
\ie\label{eqn:effVertex}
\langle\tilde\psi,[A_2\otimes\cdots\otimes A_n]'\rangle=\{\cG\tilde\psi\otimes A_2\otimes\cdots\otimes A_n\}'.
\fe
These appear in the equations of motion for the background massless fields $\psi \equiv \mathbb{P} \Psi$
\ie\label{eqn:masslessEOM}
Q\psi+\sum_{n\geq2}\frac1{n!}[\psi^{\otimes n}]'=0
\fe
and, splitting $\Phi=\phi+\Gamma$ with $\phi\equiv\mathbb{P}\Phi$ and the massive modes $\Gamma\equiv(1-\mathbb{P})\Phi$ in Siegel gauge $b_0^+\Gamma=0$, and likewise $\tilde\phi\equiv\mathbb{P}\tilde\Phi$, for the massless linearized fluctuations
\ie\label{eqn:linEOM}
Q\phi+\sum_{n\geq1}\frac1{n!}[\psi^{\otimes n}\otimes\phi]'=0,
\fe
with the first effective brackets written out in \eqref{eqn:effBrackets}.

\subsection{The background}\label{sec:background}

The background is a solution of \eqref{eqn:masslessEOM} in the large radius expansion in $1/R$, which at the first few orders gives
\ie\label{eqn:bgExpansion}
\psi=\frac1R\,\psi^{(1)}+\frac1{R^2}\psi^{(2)}+\cO(R^{-3}),\qquad Q\psi^{(1)}=0,\qquad Q\psi^{(2)}=-\tfrac12[\psi^{(1)\otimes2}]'.
\fe
We work in coordinates $X^\mu$ ($\mu=1,2,\cdots,10$) that are harmonic, $\nabla^2_{AdS_5\times S^5}X^\mu=0$, and normal at $X=0$, i.e.\ $g_{\mu\nu}(0)=\delta_{\mu\nu}$ and $\partial_\rho g_{\mu\nu}(0)=0$. Unlike Riemann normal coordinates, which are also normal at $X=0$, they make the metric transverse at second order, so that $\psi^{(2)}$ below is a pure metric string field. With $Y\in\mathbb R^{1,5}$ and $\hat Y\in\mathbb R^6$ being points of $AdS_5$ and $S^5$ expressed in embedding coordinates, $Y\cdot Y=-R^2$, $\hat Y\cdot\hat Y=R^2$, consider a reference point $Y_0$ and $\hat Y_0$ and orthonormal frames $E_a$ and $\hat E_I$ there ($E_a\cdot E_b=\delta_{ab}$, $E_a\cdot Y_0=0$, $\hat E_I\cdot\hat E_J=\delta_{IJ}$, $\hat E_I\cdot\hat Y_0=0$, $a=1,\cdots,5$ for AdS and $I=6,\cdots,10$ for $S^5$). With $X^2=X_aX^a$, the harmonic normal coordinates centered around $Y_0$ and $\hat Y_0$ are related to the embedding coordinates by
\ie\label{eqn:harmonicChart}
&Y(\xi)=Y_0\sqrt{1+\xi_a\xi^a/R^2}+E_a\xi^a,\qquad \xi_a=X_a\Big[1+\frac{1}{R^2}\Big(\frac3{14}\,X^2+\frac15\,X_IX^I\Big)\Big]+\cO(R^{-4}),
\\
&\hat Y(\xi)=\hat Y_0\sqrt{1-\xi_I\xi^I/R^2}+\hat E_I\xi^I,\qquad \xi_I=X_I\Big[1-\frac{1}{R^2}\Big(\frac3{14}\,X_JX^J+\frac15\,X^2\Big)\Big]+\cO(R^{-4}).
\fe
In the coordinates $\xi$, the supergravity metric of $AdS_5\times S^5$ of radius $R$ is
\ie\label{eqn:AdSmetric}
\dd s^2=\dd\xi_a\dd\xi^a-\frac{(\xi_a\dd\xi^a)^2}{R^2+\xi_b\xi^b}+\dd\xi_I\dd\xi^I+\frac{(\xi_I\dd\xi^I)^2}{R^2-\xi_J\xi^J},
\fe
which becomes $g_{\mu\nu}=\delta_{\mu\nu}+h^{(2)}_{\mu\nu}/R^2+\cO(R^{-4})$ in the coordinates $X$, with
\ie\label{eqn:TTmetric}
h^{(2)}_{ab}&=-\tfrac17X_aX_b+\delta_{ab}\big(\tfrac37X^2+\tfrac25X_IX^I\big),
\\
h^{(2)}_{IJ}&=\tfrac17X_IX_J-\delta_{IJ}\big(\tfrac37X_KX^K+\tfrac25X^2\big),
\\
h^{(2)}_{aI}&=0.
\fe
Following \cite{Cho:2025coy}, the SFT equations \eqref{eqn:bgExpansion} are solved by (see appendix~\ref{app:backgroundEOMSFT} for details)
\ie\label{eqn:psi2}
\psi^{(1)}=F_{\alpha\beta}\,c\bar c\,e^{-\frac12\phi}S^\alpha e^{-\frac12\bar\phi}\bar S^\beta,\qquad\psi^{(2)}=-4r^{L_0^+}\left(h^{(2)}_{\mu\nu}(X)\,c\bar c\,e^{-\phi}\psi^\mu e^{-\bar\phi}\bar\psi^\nu\right),
\fe
with
\ie\label{eqn:flux}
F_{\alpha\beta}=-(L^1U^2L^3U^4L^5)_{\alpha\beta}.
\fe
Here, $r$ is the local chart radius appearing in the cubic string vertex (see appendix~\ref{app:stringVertexChoice} for details), and $L^\mu$, $U^\mu$ are the blocks of the gamma matrices \eqref{gamma:blocks}. Note that the first-order equation is solved by any constant $F_{\alpha \beta}$, by \eqref{brst:RR}, which we took to be the imaginary self-dual five-form RR flux. With the ghost-dilaton and auxiliary vector components of $\psi^{(2)}$ set to zero \cite{Cho:2025coy}, the second-order equation requires $h^{(2)}$ to be transverse with $2\Box h^{(2)}_{\mu\nu}=\tr(F^TU_\mu FU_\nu)$, which \eqref{eqn:TTmetric} satisfies by \eqref{cliff:flux}. Since $\al$ corrections to the supergravity solution enter only at higher orders in $1/R$, the background agrees with it to this order.

This background preserves the 32 supersymmetries of $AdS_5\times S^5$ \cite{Cho:2025coy}. To this order the super-isometry equations reduce to the integrability of the gravitino variation, which holds for the flux and the metric, and to the vanishing of the dilatino variation, which requires the physical dilaton to be constant. It vanishes here, since $h^{(2)}$ is traceless and the ghost-dilaton vanishes.

\subsection{The fluctuations}\label{sec:fluct}

A massless fluctuation $\phi$ around the background is subject to the linearized EOM \eqref{eqn:linEOM}, which we expand in $1/R$, leading to
\ie\label{eqn:legEq}
&\phi=\phi^{(0)}+\frac1R\phi^{(1)}+\frac1{R^2}\phi^{(2)}+\cO(R^{-3}),\qquad Q\phi^{(0)}=0,\qquad Q\phi^{(1)}=-[\psi^{(1)}\otimes\phi^{(0)}]',
\\
&Q\phi^{(2)}=-[\psi^{(1)}\otimes\phi^{(1)}]'-[\psi^{(2)}\otimes\phi^{(0)}]'-\tfrac12[\psi^{(1)\otimes2}\otimes\phi^{(0)}]'.
\fe
Following \cite{Cho:2025coy}, a solution corresponding to the axion, which we further take to be an $S^5$ singlet, is given by (see appendix~\ref{app:axionEOMSFT} for details)
\ie\label{eqn:axionVertex}
\phi=r^{L_0^+}\left(f_\mu(X)\,(L^{\mu})_{\alpha\beta}\,c\bar c\,e^{-\frac12\phi}S^\alpha e^{-\frac12\bar\phi}\bar S^\beta\right)+\cO(R^{-4}),\qquad f_{\mu}=\Big(\delta_\mu{}^\nu-\frac1{2R^2}h^{(2)}_{\mu}{}^{\nu}\Big)\partial_\nu C,
\fe
with $f_\mu$ the RR 1-form field strength, in the conventions of appendix \ref{app:conv}, and $C$ a solution of the wave equation $\nabla^2_{AdS_5\times S^5}C=0$, which in the coordinates $X$ reads
\ie\label{eqn:legSol}
\Big(\Box-\frac1{R^2}h^{(2)\mu\nu}\partial_\mu\partial_\nu+\cO(R^{-4})\Big)C=0.
\fe
In section \ref{sec:axionInsertions}, we will choose $C$ to be the bulk-boundary propagator that satisfies \eqref{eqn:legSol} away from the boundary.

\section{AdS boundary correlators from SFT}\label{sec:bdry}
In this section, we describe how the classical massless effective SFT action \eqref{eqn:effAction} expanded around the $AdS_5\times S^5$ solution $\psi$ provides ingredients to compute the AdS boundary correlators involving massless string fields at string tree-level. When the external states involve massive string fields, one can essentially repeat the procedures described below using the action \eqref{eqn:action} to study them. Also, even though our focus in this work is to use the classical SFT to extract observables at string tree-level, the extension to higher orders in $g_s$ is straightforward using the 1PI effective action of SFT~\cite{Sen:2014dqa,Sen:2015hha,Sen:2015uaa}.

\subsection{SFT action around the solution $\psi$}
Expanding the SFT action \eqref{eqn:effAction} around a background solution $\psi$ as $\psi\rightarrow\psi+\phi$, one obtains
\ie\label{eqn:shiftedAction}
S_\psi[\phi,\tilde\phi]={1\over g_s^2}\left[-{1\over2}\langle\tilde\phi,Q{\cal G}\tilde\phi\rangle+\langle\tilde\phi,Q\phi\rangle+\sum_{n=2}^\infty{1\over n!}\{\phi^{\otimes n}\}_\psi \right],
\fe
where
\ie
\{A_1\otimes\cdots\otimes A_n\}_\psi&=\sum_{m=0}^\infty{1\over m!}\{\psi^{\otimes m}\otimes A_1\otimes\cdots\otimes A_n\}',~~~n\geq3,
\\
\{A_1\otimes A_2\}_\psi&=\sum_{m=1}^\infty{1\over m!}\{\psi^{\otimes m}\otimes A_1\otimes A_2\}'.
\fe
The action $S_\psi$ provides Feynman rules for computing observables of the background $\psi$. The linearized EOM \eqref{eqn:linEOM} is obtained by varying the terms of $S_\psi$ quadratic in the string fields $\tilde\phi$ and $\phi$, which include the $n=2$ term in the sum. The inverse of the quadratic term, after fixing a gauge, provides the propagator. Interaction vertices, i.e.\ the $n\geq3$ terms in the sum, further provide other ingredients for building Feynman diagrams. Such Feynman diagrams are used to compute Euclidean Green's functions.

For fixed external string fields $\phi_i$ that are on-shell, i.e.\ solutions to the linearized EOM \eqref{eqn:linEOM}, their connected tree-level $n$-point Green's function can be computed by drawing all relevant tree-level Feynman diagrams using the propagator and interaction vertices of $S_\psi$ and attaching $\phi_i$ to the amputated diagrams. Concretely, the propagator in Siegel gauge can be written as
\ie\label{eqn:SFTbulkbulkPropagator}
h_\psi=(1+h_0 D_\psi)^{-1}h_0,
\fe
where
\ie
D_\psi A=\sum_{m=1}^\infty{1\over m!}[\psi^{\otimes m}\otimes A]'.
\fe
Then, the connected 3- and 4-point Euclidean Green's functions of the $\phi_i$'s are given by
\ie\label{eqn:GreensFunctions}
{\cal A}_3^\psi[\phi_i]&=-{1\over g_s^2}\{\phi_1\otimes\phi_2\otimes\phi_3\}_\psi,
\\
{\cal A}_4^\psi[\phi_i]&=-{1\over g_s^2}\bigg[ \{\phi_1\otimes\phi_2\otimes\phi_3\otimes\phi_4\}_\psi-\{\phi_1\otimes\phi_2\otimes h_\psi[\phi_3\otimes\phi_4]_\psi  \}_\psi
\\
&\qquad-\{\phi_1\otimes\phi_3\otimes h_\psi[\phi_2\otimes\phi_4]_\psi  \}_\psi-\{\phi_1\otimes\phi_4\otimes h_\psi[\phi_2\otimes\phi_3]_\psi  \}_\psi\bigg],
\fe
where string brackets for the background $\psi$ are defined by
\ie
[A_1\otimes\cdots\otimes A_k]_\psi=\sum_{m=0}^\infty{1\over m!}[\psi^{\otimes m}\otimes A_1\otimes\cdots\otimes A_k]',~~~k\geq2.
\fe
For ${\cal A}_4^\psi$, the first term is the quartic vertex, while the others are $s$-, $t$-, and $u$-channel Feynman diagrams obtained by connecting two cubic vertices with the propagator $h_\psi$. Higher-point Green's functions can be constructed similarly from relevant Feynman diagrams.

For the case where $\psi$ is the background solution describing Euclidean AdS, the kinetic term and interaction vertices of $S_{\psi}$ respectively provide the \textit{bulk-bulk} propagator and \textit{bulk} interaction vertices in AdS that serve as ingredients for building Witten diagrams. Euclidean Green's functions in \eqref{eqn:GreensFunctions} become the AdS boundary correlators when the external string fields $\phi_i$ are \textit{bulk-boundary} propagators. They are solutions $\phi_i$ to the bulk linearized EOM \eqref{eqn:linEOM} with appropriate dependence on the prescribed boundary points. In practice, we make use of the known form of the bulk-boundary propagators in supergravity, which are related to string fields $\phi_i$ via field redefinitions that can be obtained perturbatively in powers of the fields by performing the diffeomorphism analysis as discussed in \cite{Mazel:2025fxj}. Once the corresponding ${\cal A}_4^\psi$ is computed in a perturbative expansion in the inverse AdS radius $R^{-1}$, we will lift the resulting expression to a resummed covariant expression in the embedding coordinates, where the integration over $\mathbb R^{10}$ $X$ zero-modes becomes that over $AdS_5\times S^5$.

Note that integration over the bulk AdS positions, which is standard in Witten diagram computations, is in fact present in \eqref{eqn:GreensFunctions}. The $s$-channel diagram, for example, takes the schematic form
\ie
\int d\text{vol}(Y_a)d\text{vol}(Y_b)J_{12}(Y_a)G_\psi(Y_a,Y_b)J_{34}(Y_b)=\int d\text{vol}(Y_a)J_{12}(Y_a)\left(\int d\text{vol}(Y_b)G_\psi(Y_a,Y_b)J_{34}(Y_b)\right),
\fe
where $J_{12},J_{34}$ are cubic vertices and $G_\psi$ is the propagator. The first integration over $Y_a$ is provided by the free boson worldsheet CFT correlator, while the second integration over $Y_b$ is provided by the product of the propagator $h_\psi$ acting on the string two-bracket $[\phi_3,\phi_4]$, as usual in ordinary quantum field theory Feynman diagram computations in position space.

It is guaranteed by the general rules of SFT that on-shell Green's functions like ${\cal A}_3^\psi$ and ${\cal A}_4^\psi$ are free of ambiguities, being independent of any SFT parameters that enter in the choice of string vertices. We will indeed confirm that such a dependence, which is present at intermediate stages, drops out of the final answer for the AdS boundary correlators.

\subsection{Axion insertions}\label{sec:axionInsertions}
In this work, we focus on the boundary 4-point correlator of axions that are $S^5$ singlets, whose dual operators are scalars of conformal dimension 4. Their supergravity bulk-boundary propagator is given by
\ie\label{eqn:axionK}
K^i(Y;P_i)={\cal N}\left(-{2P_i\cdot Y\over R}\right)^{-4},
\fe
where ${\cal N}$ is the normalization factor \eqref{eqn:Nnorm}, $Y$ is the bulk embedding vector in $\mathbb{R}^{1,5}$ satisfying $Y^2=-R^2$, and $P_i\sim\lambda P_i$ is the null ray satisfying $P_i^2=0$ that represents the boundary point. It is straightforward to show that the bulk-boundary propagator satisfies the massless $AdS_5$ wave equation
\ie
\nabla_{AdS_5}^2 K^i(Y;P_i)=0,
\fe
in the bulk, and approaches a delta function at the boundary point $P_i$.
In the harmonic coordinates centered around a bulk point $Y_0$, its ${1\over R}$ expansion is given by
\ie\label{eqn:bulkbdrypropExpanded}
K^i(Y;P_i)&={\cal N}\left(Q_{i}^{-4}\left[ 1+p_{ia}X^a+{1\over R^2}{\cal U}_i(X) \right]^{-4}+{\cal O}(R^{-4})\right)
\\
&={\cal N}\left(Q_i^{-4}\left[ {1\over(1+p_{ia}X^a)^4}-{4\over R^2}{{\cal U}_i(X)\over (1+p_{ia}X^a)^5}\right]+{\cal O}(R^{-4})\right),
\fe
where
\ie
Q_i=-{2P_i\cdot Y_0\over R},~~~p_{ia}={P_i\cdot E_a\over P_i\cdot Y_0},~~~{\cal U}_i(X)= {X_aX^a\over2}+p_{ia}X^a\left( {3\over14}X_bX^b+{1\over5}X_IX^I \right),
\fe
Note that $p_i$ is of order $R^{-1}$ since $Y_0\sim R$, so that \eqref{eqn:bulkbdrypropExpanded} partially resums infinitely many $R^{-1}$ corrections. For later computations, we further rewrite it as
\ie\label{eqn:bubdryPropSch}
K^i(Y;P_i)={\cal N}\left(Q_{i}^{-4}\int_{0}^\infty{d\omega_i\over6}\omega_i^3 e^{-\omega_i}e^{-\omega_ip_{ia}X^a}\left[1-{1\over R^2}\omega_i{\cal U}_i(X)\right]+{\cal O}(R^{-4})\right).
\fe
The bulk-boundary propagator $K^i$ provides a solution to the linearized EOM \eqref{eqn:legEq} given by \eqref{eqn:axionVertex} with
\ie\label{eqn:bulkbdrySF}
C= K^i(Y;P_i).
\fe
With such axion insertions with bulk-boundary propagator profiles, the connected 4-point Euclidean Green's function ${\cal A}_4^\psi[\phi_i]$ in \eqref{eqn:GreensFunctions} provides the AdS boundary 4-point correlator of four axions. Note that modulo the normalization ${\cal N}$, $\phi_i$ starts at order $R^{-1}$ since the order $R^0$ term gives a vanishing contribution to $f^i_\mu$, which is the reason why we kept terms up to order $R^{-3}$ in \eqref{eqn:bulkbdrypropExpanded}. Therefore, $\phi_i$ solves the linearized EOM \eqref{eqn:linEOM} to the sub-subleading order in $R^{-1}$.

\subsection{Expanding out ${\cal A}_4^\psi[\phi_i]$}
Our goal is to evaluate ${\cal A}_4^\psi[\phi_i]$. This requires expanding the vertices and propagators in \eqref{eqn:shiftedAction} in terms of those in the original SFT action \eqref{eqn:action} so that we can perform relevant worldsheet correlator and moduli integral computations, with SFT prescriptions to deal with degenerating Riemann spheres. We therefore expand ${\cal A}_4^\psi[\phi_i]$ in terms of the original string vertices $\{\cdots\}$ and string brackets $[\cdots]$. It consists of three contributions, where the number of vertex operators on the worldsheet Riemann sphere is four, five, and six respectively:
\ie\label{eqn:bdryCorrel456}
{\cal A}_4^\psi[\phi_i]&=G_4[\phi_1,\phi_2,\phi_3,\phi_4]+{1\over R^2}G_5[\psi^{(2)};\phi_1,\phi_2,\phi_3,\phi_4]
\\
&\quad+{1\over 2R^2}G_6[\psi^{(1)},\psi^{(1)};\phi_1,\phi_2,\phi_3,\phi_4]+{\cal N}^4{\cal O}(R^{-7}).
\fe

Consider string brackets involving axion insertions $\phi_i$ and background insertions $\psi^{(1)}$ and $\psi^{(2)}$. On such brackets, define the operator ${\cal P}$ as
\ie
{\cal P}[A_1\otimes\cdots\otimes A_n]=\begin{cases}
    {b_0^+\over L_0^+}[A_1\otimes\cdots\otimes A_n], & \text{if exactly two of the $A_i$ are axions,}
    \\
    {b_0^+\over L_0^+}(1-\mathbb{P})[A_1\otimes\cdots\otimes A_n], & \text{otherwise.}
\end{cases}
\fe
To the order we work with, this subtracts off the ${\mathbb P}$-sector propagation from string brackets corresponding to the near-degeneration due to background-background collision or background-axion collision. In particular, such collisions generate a state with zero or null momentum respectively where $\mathbb P$ then projects to the $L_0^+$-nilpotent sector.
$G_4$ is given by
\ie\label{eqn:G4expanded}
-g_s^2 G_4[\phi_1,\phi_2,\phi_3,\phi_4]=\{\phi_1\otimes\phi_2\otimes\phi_3\otimes\phi_4\}-\sum_{ij|kl}\{\phi_i\otimes\phi_j\otimes{\cal P}[\phi_k\otimes\phi_l]\},
\fe
where the sum is over distinct separations of the indices $1,2,3,4$ into two subsets, i.e.\ $12|34$, $13|24$, and $14|23$. For $G_5$, introduce a vector $U$ of string fields as $U=(\psi^{(2)},\phi_1,\phi_2,\phi_3,\phi_4)$. Given a subset $I$ of the set of indices $1,\cdots,5$, define $U_I=\otimes_{i\in I} U_i$. Then,
\ie\label{eqn:G5expanded}
-g_s^2 G_5[\psi^{(2)};\phi_1,\phi_2,\phi_3,\phi_4]&=\{U_1\otimes\cdots\otimes U_5\}-\sum_{|I|=2}\{U_I\otimes{\cal P}[U_{I^c}]\}
\\
&\quad+\sum_{I|k|J}\{U_k\otimes{\cal P}[U_I]\otimes{\cal P}[U_J]\}.
\fe
The second term sums over all index subsets $I$ of length 2, and $I^c$ is the complement. The third term sums over distinct ways to split the indices $1,\cdots,5$ into two pairs $I$ and $J$ and a single index $k$. For $G_6$, we similarly introduce $U=(\psi^{(1)},\psi^{(1)},\phi_1,\phi_2,\phi_3,\phi_4)$ and $U_I$, giving 
\ie\label{eqn:G6expanded}
-g_s^2G_6[\psi^{(1)},\psi^{(1)};\phi_1,\phi_2,\phi_3,\phi_4]&=\{U_1\otimes\cdots\otimes U_6\}-\sum_{|I|=2}\{U_I\otimes{\cal P}[U_{I^c}]\}-\tfrac12\sum_{|I|=3}\{U_I\otimes{\cal P}[U_{I^c}]\}
\\
&\quad+\sum_{I|K|J}\{U_K\otimes{\cal P}[U_I]\otimes{\cal P}[U_J]\}+\sum_{I|k|J}\{U_k\otimes{\cal P}[U_I]\otimes{\cal P}[U_J]\}
\\
&\quad-\sum_{ab|c|d|ef}\{U_c\otimes{\cal P}[U_a\otimes U_b]\otimes{\cal P}_{def}[U_d\otimes{\cal P}[U_e\otimes U_f]]\}
\\
&\quad-\sum_{ab|cd|ef}\{ {\cal P}[U_a\otimes U_b]\otimes{\cal P}[U_c\otimes U_d]\otimes{\cal P}[U_e\otimes U_f] \}.
\fe
The first sum in the second line is over all distinct three pairs $I,K,J$, while the second sum in the second line is over all distinct ways to split the indices into one index, one pair of indices, and one triple of indices, i.e.\ $|I|=3$ and $|J|=2$. For the third line, we defined ${\cal P}_{def}$ which is ${b_0^+\over L_0^+}$ if exactly two of the indices $d,e,f$ are axion indices, while it is ${b_0^+\over L_0^+}(1-\mathbb P)$ otherwise.

\begin{figure}[!tbp]
\centering
\makebox[\textwidth][l]{\small $G_4$, \eqref{eqn:G4expanded}}\\[2pt]
\begin{minipage}[t]{.28\textwidth}\centering\includegraphics[width=\linewidth,page=1]{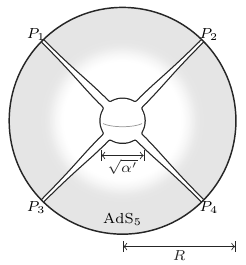}\\[-5pt]\makebox[\linewidth]{\fontsize{7}{8}\selectfont$\{\phi_1\otimes\phi_2\otimes\phi_3\otimes\phi_4\}$}\end{minipage}%
\hspace{.075\textwidth}%
\begin{minipage}[t]{.28\textwidth}\centering\includegraphics[width=\linewidth,page=2]{witten_G4}\\[-5pt]\makebox[\linewidth]{\fontsize{7}{8}\selectfont$\{\phi_1\otimes\phi_2\otimes{\cal P}[\phi_3\otimes\phi_4]\}$}\end{minipage}%
\\[8pt]
\makebox[\textwidth][l]{\small $G_5$, \eqref{eqn:G5expanded}}\\[2pt]
\begin{minipage}[t]{.28\textwidth}\centering\includegraphics[width=\linewidth,page=1]{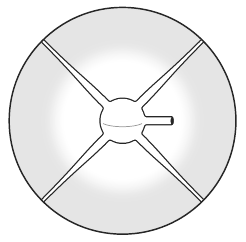}\\[-5pt]\makebox[\linewidth]{\fontsize{7}{8}\selectfont$\{\psi^{(2)}\otimes\phi_1\otimes\phi_2\otimes\phi_3\otimes\phi_4\}$}\end{minipage}%
\hspace{.075\textwidth}%
\begin{minipage}[t]{.28\textwidth}\centering\includegraphics[width=\linewidth,page=2]{witten_G5}\\[-5pt]\makebox[\linewidth]{\fontsize{7}{8}\selectfont$\{\phi_1\otimes\phi_2\otimes{\cal P}[\psi^{(2)}\otimes\phi_3\otimes\phi_4]\}$}\end{minipage}%
\hspace{.075\textwidth}%
\begin{minipage}[t]{.28\textwidth}\centering\includegraphics[width=\linewidth,page=3]{witten_G5}\\[-5pt]\makebox[\linewidth]{\fontsize{7}{8}\selectfont$\{\psi^{(2)}\otimes\phi_1\otimes{\cal P}[\phi_2\otimes\phi_3\otimes\phi_4]\}$}\end{minipage}%
\\[4pt]
\begin{minipage}[t]{.28\textwidth}\centering\includegraphics[width=\linewidth,page=4]{witten_G5}\\[-5pt]\makebox[\linewidth]{\fontsize{7}{8}\selectfont$\{\psi^{(2)}\otimes{\cal P}[\phi_1\otimes\phi_2]\otimes{\cal P}[\phi_3\otimes\phi_4]\}$}\end{minipage}%
\hspace{.075\textwidth}%
\begin{minipage}[t]{.28\textwidth}\centering\includegraphics[width=\linewidth,page=5]{witten_G5}\\[-5pt]\makebox[\linewidth]{\fontsize{7}{8}\selectfont$\{\phi_2\otimes{\cal P}[\psi^{(2)}\otimes\phi_1]\otimes{\cal P}[\phi_3\otimes\phi_4]\}$}\end{minipage}%
\caption{Diagrams for terms of \eqref{eqn:G4expanded}--\eqref{eqn:G6expanded}, where terms related by permutations of $\phi_i$'s are omitted. The white region is the stringy neighborhood (of size $\sqrt{\alpha'}$) of the reference bulk point $Y_0$, while the gray region covers the rest (of size $R$) including the boundary with axion $\phi_i$ insertions at boundary points $P_i$. In the white region, string worldsheets represent elementary string vertices $\{\cdots\}$ together with inner tubes being propagators in ${\cal P}$, while capped tubes represent background string field insertions $\psi^{(1)}$ or $\psi^{(2)}$.}\label{fig:witten}
\end{figure}
\begin{figure}[!tbp]
\ContinuedFloat
\centering
\makebox[\textwidth][l]{\small $G_6$, \eqref{eqn:G6expanded}}\\[2pt]
\begin{minipage}[t]{.28\textwidth}\centering\includegraphics[width=\linewidth,page=1]{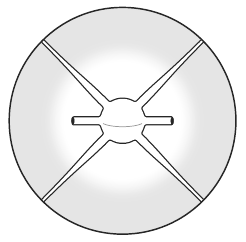}\\[-5pt]\makebox[\linewidth]{\fontsize{7}{8}\selectfont$\{\psi^{(1)}\otimes\psi^{(1)}\otimes\phi_1\otimes\phi_2\otimes\phi_3\otimes\phi_4\}$}\end{minipage}%
\hspace{.075\textwidth}%
\begin{minipage}[t]{.28\textwidth}\centering\includegraphics[width=\linewidth,page=2]{witten_G6}\\[-5pt]\makebox[\linewidth]{\fontsize{7}{8}\selectfont$\{\psi^{(1)}\otimes\psi^{(1)}\otimes{\cal P}[\phi_1\otimes\phi_2\otimes\phi_3\otimes\phi_4]\}$}\end{minipage}%
\hspace{.075\textwidth}%
\begin{minipage}[t]{.28\textwidth}\centering\includegraphics[width=\linewidth,page=3]{witten_G6}\\[-5pt]\makebox[\linewidth]{\fontsize{7}{8}\selectfont$\{\phi_1\otimes\phi_2\otimes{\cal P}[\psi^{(1)}\otimes\psi^{(1)}\otimes\phi_3\otimes\phi_4]\}$}\end{minipage}%
\\[4pt]
\begin{minipage}[t]{.28\textwidth}\centering\includegraphics[width=\linewidth,page=4]{witten_G6}\\[-5pt]\makebox[\linewidth]{\fontsize{7}{8}\selectfont$\{\psi^{(1)}\otimes\phi_1\otimes\phi_2\otimes{\cal P}[\psi^{(1)}\otimes\phi_3\otimes\phi_4]\}$}\end{minipage}%
\hspace{.075\textwidth}%
\begin{minipage}[t]{.28\textwidth}\centering\includegraphics[width=\linewidth,page=5]{witten_G6}\\[-5pt]\makebox[\linewidth]{\fontsize{7}{8}\selectfont$\{\psi^{(1)}\otimes\psi^{(1)}\otimes\phi_1\otimes{\cal P}[\phi_2\otimes\phi_3\otimes\phi_4]\}$}\end{minipage}%
\hspace{.075\textwidth}%
\begin{minipage}[t]{.28\textwidth}\centering\includegraphics[width=\linewidth,page=6]{witten_G6}\\[-5pt]\makebox[\linewidth]{\fontsize{7}{8}\selectfont$\{\psi^{(1)}\otimes\psi^{(1)}\otimes{\cal P}[\phi_1\otimes\phi_2]\otimes{\cal P}[\phi_3\otimes\phi_4]\}$}\end{minipage}%
\\[4pt]
\begin{minipage}[t]{.28\textwidth}\centering\includegraphics[width=\linewidth,page=7]{witten_G6}\\[-5pt]\makebox[\linewidth]{\fontsize{7}{8}\selectfont$\{\phi_2\otimes{\cal P}[\psi^{(1)}\otimes\psi^{(1)}\otimes\phi_1]\otimes{\cal P}[\phi_3\otimes\phi_4]\}$}\end{minipage}%
\hspace{.075\textwidth}%
\begin{minipage}[t]{.28\textwidth}\centering\includegraphics[width=\linewidth,page=8]{witten_G6}\\[-5pt]\makebox[\linewidth]{\fontsize{7}{8}\selectfont$\{\psi^{(1)}\otimes{\cal P}[\phi_1\otimes\phi_2]\otimes{\cal P}_{def}[\psi^{(1)}\otimes{\cal P}[\phi_3\otimes\phi_4]]\}$}\end{minipage}%
\hspace{.075\textwidth}%
\begin{minipage}[t]{.28\textwidth}\centering\includegraphics[width=\linewidth,page=9]{witten_G6}\\[-5pt]\makebox[\linewidth]{\fontsize{7}{8}\selectfont$\{{\cal P}[\psi^{(1)}\otimes\psi^{(1)}]\otimes{\cal P}[\phi_1\otimes\phi_2]\otimes{\cal P}[\phi_3\otimes\phi_4]\}$}\end{minipage}%
\caption{Continued.}
\end{figure}%

In Figure~\ref{fig:witten}, we present diagrams for each term that appears in $G_{4,5,6}$. The sum of all diagrams amounts to the full 4-point boundary correlator to order $R^{-2}$. For each of the diagrams, there is a bulk white region that stands for the stringy neighborhood, of size $\sqrt{\alpha'}$, of the AdS bulk point $Y_0$, which we approximate using the flat local chart together with ${1\over R}$ corrections given by insertions of background string fields that are represented by capped tubes. The gray region stands for the region away from this stringy regime, of size $R$, where AdS bulk-boundary propagators are present. In section \ref{sec:lift}, we will show how to covariantly ``lift'' stringy local chart expressions involving zero-modes of $\mathbb R^{10}$ to the AdS expressions. Furthermore in section \ref{sec:properlyMakingSenseofCorrelator}, we will discuss how to ``extend'' the results for the exchange Witten diagrams, whose white region of size $\sqrt{\alpha'}$ contains two bulk points, to those corresponding to the genuine AdS bulk-bulk propagator.

For $G_4$, we keep $\phi_i$ to the sub-subleading orders shown in \eqref{eqn:bubdryPropSch}. In contrast, $G_5$ and $G_6$ already contain order $R^{-2}$ background insertions, so that we only keep the leading term
\ie
K^i(Y;P_i)\rightarrow {\cal N}Q_{i}^{-4}\int_{0}^\infty{d\omega_i\over6}\omega_i^3 e^{-\omega_i}e^{-\omega_ip_{ia}X^a},
\fe
where partial resummation is also kept. Note that $\phi_i$ in $G_5$ and $G_6$ can be treated as being $Q$-closed to the order we work with, since they already carry a ${1\over R^2}$ factor. Also note that $K^i(Y;P_i)$ contains a first subleading order term, which one may suspect to make contributions not displayed in \eqref{eqn:bdryCorrel456} such as the sphere correlator with one $\psi^{(1)}$, one subleading order term in the axion, and three leading order terms in the axion. However, it trivially vanishes since the number of RR insertions is odd.

The above expressions for $G_{4,5,6}$ are equivalent to integrating the worldsheet correlator over the entire moduli space of punctured Riemann spheres modulo two subtleties. First, for $G_5$ and $G_6$, there are further subtractions of divergent terms in the degenerating sphere limits where $\psi^{(1)}$ or $\psi^{(2)}$, together with at most one axion insertion, approach each other, as dictated by the $(1-\mathbb P)$-projection, which is inside ${\cal P}$. Second, for all of $G_{4,5,6}$, there are degenerating sphere limits where two axions approach each other. SFT treats such degeneration limits by explicitly replacing them with the propagator expressions, which is equivalent to the ordinary analytic continuation in the external momenta. In our case, such analytic continuations are applied to the kinematic variables
\ie 
S_{ij}={\omega_i\omega_j\over2}p_i\cdot p_j.
\fe 
However, in section \ref{sec:properlyMakingSenseofCorrelator}, we will come back to the SFT treatment using the propagator which will help us promote it to the expected AdS bulk-bulk propagator. With these subtleties taken into account, we may use the ordinary worldsheet moduli integration to evaluate $G_{4,5,6}$.

\subsection{Worldsheet moduli integral expressions for ${\cal A}_4^\psi[\phi_i]$}\label{sec:moduliIntegralexpressionsA4}
We now present the worldsheet moduli integral expressions to be evaluated to obtain $G_{4,5,6}$. Details about how the $(1-\mathbb P)$-projection is performed by the rules of SFT are described in appendix~\ref{app:SFTdetails} and they result in the expressions below.

For $G_4$, the computation is essentially the same as the usual evaluation of the Virasoro--Shapiro amplitude except that the wavefunctions are given by bulk-boundary propagators. Write
\ie \label{eqn:axionGen}
\varphi_i=r^{L_0^+}\left(\tilde f^i_\mu (X;\omega_i) \left(L^\mu\right)_{\alpha\beta}c\bar c e^{-{1\over2}\phi}S^\alpha e^{-{1\over2}\bar\phi}\bar S^\beta\right),
\fe
with
\ie \label{eqn:axionFS}
\tilde f^i_\mu(X;\omega_i)=\left( \delta_{\mu\nu}-{1\over2R^2}h^{(2)}_{\mu\nu}(X) \right)\partial^\nu \left(e^{-\omega_ip_{ia}X^a}\left[1-{1\over R^2}\omega_i{\cal U}_i(X)\right] \right),
\fe
so that
\ie
\phi_i={\cal N}\left(Q_i^{-4}\int_0^\infty {d\omega_i\over6}\omega_i^3e^{-\omega_i}\varphi_i  +{\cal O}(R^{-4})\right).
\fe
Then,
\ie
G_4[\phi_1,\phi_2,\phi_3,\phi_4]=\tilde G_4[\phi_1,\phi_2,\phi_3,\phi_4]+{\cal R}_4,
\fe
where
\ie\label{tildeG4}
\tilde G_4[\phi_1,\phi_2,\phi_3,\phi_4]&={1\over g_s^2}\prod_{i=1}^4\left[{\cal N} Q_i^{-4}\right]\int_0^\infty\prod_{i=1}^4\left[{d\omega_i\over6}\omega_i^{3}e^{-\omega_i}\right]\times\int_{\mathbb C}{d^2z\over\pi}{\cal C}_4,
\\
{\cal C}_4&=\bigg\langle\varphi_1(0)(\bar b_{-1}b_{-1}\varphi_2)(z)\varphi_3(1)\varphi_4(\infty)\bigg\rangle\bigg|_{r=1},
\fe
and ${\cal R}_4$ is an SFT-parameter dependent part of $G_4$ which will cancel against other contributions later. Note that we substituted $r=1$ for this evaluation so that $\tilde G_4$ has no dependence on any SFT parameters.

For $G_5$, the $(1-\mathbb P)$-projection provides an explicit subtraction of the divergences as $\psi^{(2)}$ approaches one of the $\varphi_i$ insertions. Since $\psi^{(2)}$ is already of order $R^{-2}$, $\varphi_i$ insertions can be replaced by their leading order term
\ie
\varphi_i^{(0)}=r^{L_0^+}\left(\partial_\mu\left( e^{-\omega_ip_{ia}X^a} \right)\left(L^\mu\right)_{\alpha\beta}c\bar c e^{-{1\over2}\phi}S^\alpha e^{-{1\over2}\bar\phi}\bar S^\beta\right).
\fe
There are nontrivial logarithmic divergences as $\psi^{(2)}$ nears $\varphi_i^{(0)}$. On the Riemann sphere, say $\psi^{(2)}$ is at $w$ and $\varphi_i^{(0)}$ are at $z_i$ with $z_1=0,z_2=z,z_3=1,z_4=\infty$. The sphere correlator of interest is
\ie\label{eqn:C5}
{\cal C}_5(z,w)=-\bigg\langle \varphi_1^{(0)}(z_1)(\bar b_{-1}b_{-1}\varphi_2^{(0)})(z_2)\varphi_3^{(0)}(z_3)\varphi_4^{(0)}(z_4)\left( \bar b_{-1}b_{-1}{\mathcal X}_0\bar{\mathcal X}_0 \psi^{(2)}\right)(w)\bigg\rangle\bigg|_{r=1},
\fe
where we have fixed $r=1$. As $w\rightarrow z_i$ for $i=1,2,3$, its singular terms are given by
\ie
{\cal C}_5(z,w)\rightarrow {c_i(z)\over|w-z_i|^2}+\text{less singular terms},
\fe
for certain coefficients $c_{i}(z)$, while for $w\rightarrow z_4$,
\ie
{\cal C}_5(z,w)\rightarrow {c_4(z)\over|w|^2}+\text{less singular terms}.
\fe
This singularity is a result of the ${\mathbb P}$-sector state that appears in the bracket $[\psi^{(2)},\varphi_i^{(0)}]'$ as shown in \eqref{eqn:metricAxionSourceTerm}.

We define the sum of such singular terms over neighborhoods of the degeneration limits as
\ie
{\cal S}_5(z,w)=\sum_{i=1}^3{\theta(1-|w-z_i|)\over|w-z_i|^2}c_i(z)+{\theta(|w|-1)\over|w|^2}c_4(z),
\fe
where $\theta(y)$ is the Heaviside function that is 1 if $y>0$ and 0 if $y<0$. $G_5$ is then given by
\ie
G_5[\psi^{(2)};\phi_1,\phi_2,\phi_3,\phi_4]=\tilde G_5[\psi^{(2)};\phi_1,\phi_2,\phi_3,\phi_4]+{\cal R}_5,
\fe
where
\ie\label{eqn:tildeG5}
\tilde G_5[\psi^{(2)};\phi_1,\phi_2,\phi_3,\phi_4]&=-{1\over g_s^2}\prod_{i=1}^4\left[{\cal N}Q_i^{-4}\right]\int_0^\infty\prod_{i=1}^4\left[ {d\omega_i\over6}\omega_i^{3}e^{-\omega_i} \right]
\\
&\quad\times\int_{\mathbb C}{d^2z\over\pi}\int_{\mathbb C}{d^2w\over \pi}\left[ {\cal C}_5(z,w)-{\cal S}_5(z,w) \right],
\fe
and ${\cal R}_5$ is the SFT-parameter dependent part that cancels against other contributions. The $w$-integral in \eqref{eqn:tildeG5} is finite since we explicitly subtracted off the logarithmic divergences in regions supported by $\theta$-functions that include relevant degeneration limits. We will explicitly perform the $w$-integral in section \ref{sec:moduli}.

For $G_6$, we put $\varphi_i^{(0)}$ at $z_i$ for $z_1=0,z_2=z,z_3=1,z_4=\infty$ and further put one $\psi^{(1)}$ at $u$ and another $\psi^{(1)}$ at $w$. The relevant sphere correlator is
\ie\label{eqn:C6}
{\cal C}_6(z,u,w)&=\bigg\langle  \varphi_1^{(0)}(z_1)(\bar b_{-1}b_{-1}\varphi_2^{(0)})(z_2)\varphi_3^{(0)}(z_3)\varphi_4^{(0)}(z_4)
\\
&\qquad\times\left( \bar b_{-1}b_{-1} \psi^{(1)}\right)(u)   \left( \bar b_{-1}b_{-1}{\mathcal X}_0\bar{\mathcal X}_0 \psi^{(1)}\right)(w)     \bigg\rangle\bigg|_{r=1},
\fe
where $r$ is fixed to be 1. First, we fix $z$ and $w$ and integrate over $u$. Singular behavior as $u\rightarrow w$ is given by
\ie
{\cal C}_6(z,u,w)\rightarrow {a(z,w)\over|u-w|^2}+\text{less singular terms},
\fe
for some coefficients $a(z,w)$. This is a result of the $\mathbb P$-sector state that appears from $[\psi^{(1)},\psi^{(1)}]'$ shown in \eqref{eqn:fluxfluxSourceEOM}. There are no logarithmic divergences as $u\rightarrow z_i$ since $[\varphi^{(0)},\psi^{(1)}]'$ vanishes to the order we are interested in. Define
\ie
{\cal S}_{6,u}(z,u,w)={\theta(1-|u-w|)\over|u-w|^2}a(z,w),
\fe
and
\ie
{\cal G}_{6,u}(z,w)=\int_{\mathbb C}{d^2u\over\pi}\left[{\cal C}_6(z,u,w)-{\cal S}_{6,u}(z,u,w)\right].
\fe
At fixed $z,w$, this integral is finite, and there are no further divergences as one integrates over $w$.\footnote{At fixed $z$, there is a naive divergence as $w\rightarrow\infty$, whose coefficient is a total derivative in $X$ zero-mode. Throughout this work, we will assume that such total derivatives may be dropped. Proving such a statement seems rather subtle, as we discuss in section \ref{sec:totalD}.} Then, $G_6$ is given by
\ie
G_6[\psi^{(1)},\psi^{(1)};\phi_1,\phi_2,\phi_3,\phi_4]=\tilde G_6[\psi^{(1)},\psi^{(1)};\phi_1,\phi_2,\phi_3,\phi_4]+{\cal R}_6,
\fe
where
\ie\label{eqn:tildeG6}
\tilde G_6[\psi^{(1)},\psi^{(1)};\phi_1,\phi_2,\phi_3,\phi_4]&={1\over g_s^2}\prod_{i=1}^4\left[{\cal N}Q_i^{-4}\right]\int_0^\infty\prod_{i=1}^4\left[ {d\omega_i\over6}\omega_i^{3}e^{-\omega_i} \right]\int_{\mathbb C}{d^2z\over\pi}\int_{\mathbb C}{d^2w\over \pi}{\cal G}_{6,u}(z,w),
\fe
and ${\cal R}_6$ is an SFT-parameter dependent part which cancels against other contributions. The $w$-integral can be explicitly performed, as we will do in section \ref{sec:moduli}.

The final expression for the AdS boundary correlator is then given by
\ie\label{eqn:bdryCorreltildeG}
{\cal A}_4^\psi[\phi_i]&=\tilde G_4[\phi_1,\phi_2,\phi_3,\phi_4]+{1\over R^2}\tilde G_5[\psi^{(2)};\phi_1,\phi_2,\phi_3,\phi_4]
\\
&\quad+{1\over 2R^2}\tilde G_6[\psi^{(1)},\psi^{(1)};\phi_1,\phi_2,\phi_3,\phi_4]+{\cal N}^4{\cal O}(R^{-7}).
\fe
This is justified by
\ie\label{eqn:bdryCorrelR}
{\cal R}_4+{1\over R^2}{\cal R}_5+{1\over 2R^2}{\cal R}_6={\cal N}^4{\cal O}(R^{-7}),
\fe
implying that the SFT-parameter dependence of ${\cal A}_4^\psi[\phi_i]$ vanishes to the order we work with. This is shown in detail in appendix~\ref{app:SFTdetails}.

\section{Worldsheet moduli integration}\label{sec:moduli}
In this section, we use the explicit form of the worldsheet correlators (\ref{eqn:C5}) and (\ref{eqn:C6}), computed in appendices \ref{app:piece3} and \ref{app:piece4}, to show that worldsheet moduli integration can be recast as a sum of simple master integrals. Then, we use single-valued integration to express all such integrals as combinations of shuffle-regularized svMPLs. 

We will leave integration over the cross-ratio $z$ unperformed, while the $u$- and $w$-integrals, if present, are explicitly performed. For this reason, $\tilde G_4$ does not enter the discussion in this section.

\subsection{Moduli integration as sums of master integrals}
Both five- and six-point correlators can be directly computed with \StringCode\;and the explicit results are in appendix \ref{app:vertexComputations}. ${\cal{C}}_5$ can be written as 
\begin{align}
    {\cal{C}}_{5}(z,w)&=C_{S^2}\frac{|z|^{-2S_{12}}|1-z|^{-2S_{23}}}{|z|^2|1-z|^2}\int d^{10}x_0\,e^{-\sum_{k=1}^4\omega_kp_k\cdot x_0}\nonumber\\
    &\qquad\times\sum_{c,d=1}^3 \frac{1}{(w-z_c)(\bar w -\bar z_d)}\bigg[{\cal N}^{(0)}_{cd}(z,\bar z; \{S_{ij},x_0\})\nonumber\\
    &\qquad+\sum_{a=1}^3{\cal N}^{(1)}_{a|cd}(z,\bar z; \{S_{ij},x_0\})\,\log|w-z_a|^2\nonumber\\
    &\qquad+\sum_{a,b=1}^3{\cal N}^{(2)}_{ab|cd}(z,\bar z; \{S_{ij}\})\,\log|w-z_a|^2\,\log|w-z_b|^2\bigg],
\end{align}
and ${\cal{C}}_6$ has the form
\ie
{\cal{C}}_6(z,u,w)&=C_{S^2}\frac{|z|^{-2S_{12}}|1-z|^{-2S_{23}}}{|z|^2|1-z|^2}\int d^{10}x_0\,e^{-\sum_{k=1}^4\omega_kp_k\cdot x_0}\\
&\qquad\times\sum_{z_a,z_c\in\{0,1,z,w\}}\;\sum_{b,d=1}^3\frac{{\cal F}_{ab|cd}(z,\bar z;\{S_{ij}\})}{(u-z_a)(w-z_b)(\bar u-\bar z_c)(\bar w-\bar z_d)},
\fe
where ${\cal N}^{(k)}$ can be read off from \eqref{eqn:5ptFinalSnoMC} together with \eqref{eqn:5ptMetricBeforeX}, and ${\cal F}_{ab|cd}$ from \eqref{eqn:6ptFinalS} with \eqref{eqn:6pth}, in appendix~\ref{app:vertexComputations}, and their values are listed in tables~\ref{tab:n5} and~\ref{tab:f6}. Here, $x_0$ is the zero-mode of the worldsheet free boson $X$, whose integral is part of the worldsheet CFT correlator.
By comparing with (\ref{eqn:tildeG5}) and (\ref{eqn:tildeG6}), moduli integration then amounts to computing the set of master integrals 
\begin{align}
    J_0(z_c,z_d)&=\int\frac{d^2w}{\pi}\bigg[\frac{1}{(w-z_c)(\bar w-\bar z_d)}-{\cal S}_{cd}(w)\bigg],\label{J0}\\
    J_1(z_c,z_d;z_a)&=\int\frac{d^2w}{\pi}\bigg[\frac{\log|w-z_a|^2}{(w-z_c)(\bar w-\bar z_d)}-{\cal S}_{a|cd}(w)\bigg],\label{J1}\\
    J_2(z_c,z_d;z_a,z_b)&=\int\frac{d^2w}{\pi}\bigg[\frac{\log|w-z_a|^2\,\log|w-z_b|^2}{(w-z_c)(\bar w-\bar z_d)}-{\cal S}_{ab|cd}(w)\bigg],\label{J2}
\end{align}
where ${\cal{S}}$ corresponds to the leading singular term of each integrand \eqref{J0}--\eqref{J2} near the punctures,
\begin{align}
    {\cal S}_{cd}(w)={}&\delta_{cd}\,\frac{\theta(1-|w-z_d|)}{|w-z_d|^2}+\frac{\theta(|w|-1)}{|w|^2},\nn\\
    {\cal S}_{a|cd}(w)={}&\delta_{cd}\,\frac{\theta(1-|w-z_d|)}{|w-z_d|^2}\big(\delta_{ad}\log|w-z_d|^2+(1-\delta_{ad})\log|z_d-z_a|^2\big)\nn\\
    &+\frac{\theta(|w|-1)}{|w|^2}\log|w|^2,\nn\\
    {\cal S}_{ab|cd}(w)={}&\delta_{cd}\,\frac{\theta(1-|w-z_d|)}{|w-z_d|^2}\big(\delta_{ad}\log|w-z_d|^2+(1-\delta_{ad})\log|z_d-z_a|^2\big)\nn\\
    &\qquad\times\big(\delta_{bd}\log|w-z_d|^2+(1-\delta_{bd})\log|z_d-z_b|^2\big)\nn\\
    &+\frac{\theta(|w|-1)}{|w|^2}\big(\log|w|^2\big)^2.\label{eq:Smasters}
\end{align}
Note that the $w$ and $u$ integrations in the two-flux case are also taken into account, since the $u$ integration yields a sum of $J_1$ and $J_0$ integrands in $w$.
The log-power terms in $\mathcal S$ are needed only for individual master integrals. In $\mathcal C_5$ and $\mathcal C_6$, the masters with $\log|w-z_d|^2/|w-z_d|^2$ have vanishing coefficients at the finite punctures. The $\log|w|^2$ terms at infinity cancel once $\sum_jS_{ij}=0$ is imposed, which means they are total derivatives in $X$ zero-modes.

Explicitly, the $w$ integral of the five-point correlator, ${\cal G}_5(z)$, is
\begin{align}
    {\cal G}_5(z)\equiv\int_{\mathbb C}\frac{d^2w}{\pi}\big[{\cal C}_5-{\cal S}_5\big]={}&C_{S^2}\frac{|z|^{-2S_{12}}|1-z|^{-2S_{23}}}{|z|^2|1-z|^2}\int d^{10}x_0\,e^{-\sum_{k=1}^4\omega_kp_k\cdot x_0}\nn\\
    &\qquad\times\sum_{c,d=1}^3\bigg[{\cal N}^{(0)}_{cd}\,J_0(z_c,z_d)\nn\\
    &\qquad+\sum_{a=1}^3{\cal N}^{(1)}_{a|cd}\,J_1(z_c,z_d;z_a)+\sum_{a,b=1}^3{\cal N}^{(2)}_{ab|cd}\,J_2(z_c,z_d;z_a,z_b)\bigg],\label{eqn:G5masters}
\end{align}
and, since the $u$-integral $\mathcal{G}_{6,u}(z,w)=\int_{\mathbb{C}}\frac{\dd^2u}{\pi}\left({\cal C}_6-{\cal S}_{6,u}\right)$ is a sum of $J_0$ in $u$, the six-point one, ${\cal G}_6(z)$, is
\begin{align}
    {\cal G}_6(z)\equiv\int_{\mathbb C}\frac{d^2w}{\pi}\,{\cal G}_{6,u}={}&C_{S^2}\frac{|z|^{-2S_{12}}|1-z|^{-2S_{23}}}{|z|^2|1-z|^2}\int d^{10}x_0\,e^{-\sum_{k=1}^4\omega_kp_k\cdot x_0}\nn\\
    &\qquad\times\sum_{b,d=1}^3\bigg[-\sum_{a,c=1}^3(1-\delta_{ac})\,{\cal F}_{ab|cd}\log|z_a-z_c|^2\,J_0(z_b,z_d)\nn\\
    &\qquad\qquad-\sum_{a=1}^3\big({\cal F}_{ab|wd}+{\cal F}_{wb|ad}\big)J_1(z_b,z_d;z_a)\bigg],\label{eqn:G6masters}
\end{align}
where $w$ as an index stands for $z_a=w$ or $z_c=w$ and we have used the explicit result for the $J_0$ integrals in $u$, derived in \eqref{eqn:J0result} below, in writing \eqref{eqn:G6masters}.
\subsection{Computing master integrals}

We can use a trick to compute the master integrals $J_0$, $J_1$ and $J_2$. Excise small disks of radius $\delta$ around each puncture and a big disk of radius $1/\delta$ around infinity. Then, perform the integrals in the excised space (call it $\Sigma_{\delta}$) and since our SFT regularized integrals are finite, we have that e.g.
\begin{align}
    \lim_{\delta\to 0} \int_{\Sigma_\delta}\frac{d^2w}{\pi}\bigg[\frac{1}{(w-z_c)(\bar w-\bar z_d)}-{\cal S}_{cd}(w)\bigg]= J_0(z_c,z_d). \label{eqn:J0lim}
\end{align}
Analogous identities hold for (\ref{J1}) and (\ref{J2}). In this section we treat the simpler case of (\ref{eqn:J0lim}) and refer to appendix \ref{app:masters} for the more complicated (\ref{J1}) and (\ref{J2}).

The integral over $\mathcal{S}_{cd}$ is simpler and given by
\begin{equation}
     \int_{\Sigma_\delta}\frac{d^2w}{\pi}{\cal S}_{cd}(w)=\delta_{cd}\int_\delta^1\frac{2d\rho}{\rho}+\int_1^{1/\delta}\frac{2d\rho}{\rho}+\cO(\delta^2)=-(1+\delta_{cd})\log\delta^2+\cO(\delta^2)\label{eqn:LeadingSingRegJ0}
\end{equation} 
where we used that $\mathcal{S}_{cd}$ has support on $|w-z_d|<1$ and on $|w|>1$. To compute the first term in (\ref{eqn:J0lim}), we just need to find a primitive function $F_0(z_c,z_d;w)$, which is smooth and single-valued on $\Sigma_{\delta}$ such that
\begin{align}
    \partial_w F_0(z_c,z_d;w)&=\frac{1}{(w-z_c)(\bar w-\bar z_d)}. \label{eq:PrimitiveDiffEq}
\end{align} 
The primitive is simply
\begin{align}
    F_0(z_c,z_d;w)=\frac{\log|w-z_c|^2}{\bar w-\bar z_d}.
\end{align}
With $F_0$, we can just use Stokes' theorem to get
\begin{align}
    \int_{\Sigma_{\delta}} \frac{d^2w}{\pi}\,\partial_wF_0(z_c,z_d;w)={}&-\frac{1}{2\pi i}\oint_{|w|=1/\delta}d\bar w\,F_0(z_c,z_d;w)\nn\\
    &+\frac{1}{2\pi i}\oint_{|w-z_d|=\delta}d\bar w\,F_0(z_c,z_d;w)+\cO(\delta^2). \label{eq:StokesTheorem}
\end{align}

Expanding near the contours gives
\begin{align}
    F_0(z_c,z_d;w)={}&\frac{\delta_{cd}\log\delta^2+(1-\delta_{cd})\log|z_d-z_c|^2+\cO(\delta)}{\bar w-\bar z_d},\qquad |w-z_d|=\delta,\nn\\
    F_0(z_c,z_d;w)={}&-\frac{\log\delta^2}{\bar w}+\cO\big(\delta^2\log\delta^2\big),\qquad |w|=1/\delta
\end{align}
and plugging it into \eqref{eq:StokesTheorem} yields
\begin{align}
    \int_{\Sigma_{\delta}} \frac{d^2w}{\pi}\,\frac{1}{(w-z_c)(\bar w-\bar z_d)}={}&-\log\delta^2-\delta_{cd}\log\delta^2-(1-\delta_{cd})\log|z_d-z_c|^2, \quad \delta\ll 1 \label{eq:DivergentJ}
\end{align}
Finally, plugging (\ref{eqn:LeadingSingRegJ0}) and (\ref{eq:DivergentJ}) in (\ref{eqn:J0lim}) yields
\begin{align}
    J_0(z_c,z_d)={}&\lim_{\delta\to0}\Big[-\log\delta^2-\delta_{cd}\log\delta^2-(1-\delta_{cd})\log|z_d-z_c|^2+(1+\delta_{cd})\log\delta^2\Big]\nn\\
    ={}&-(1-\delta_{cd})\log|z_d-z_c|^2. \label{eqn:J0result}
\end{align}
The logic behind the computation of $J_1(z_c,z_d;z_a)$ and $J_2(z_c,z_d;z_a,z_b)$ is completely analogous, but the explicit expressions and manipulations are much clearer if we take advantage of the theory of svMPLs. The explicit derivations for these cases, as well as a table with the results for all integrals, can be found in appendix~\ref{app:masters} and Table \ref{tab:masters}.

\section{The boundary correlator: results}\label{sec:result}

All the necessary ingredients for the determination of the AdS boundary correlator have been computed in the preceding sections, with more details presented in appendices \ref{app:vertexComputations} and \ref{app:masters}. We proceed with the assembly of these results into the final expression for the correlator.

We start with $\tilde G_4[\phi_1,\phi_2,\phi_3,\phi_4]$. At leading order (order $R^0$), it is the ordinary flat-space Virasoro--Shapiro amplitude $\mathcal{C}_4^{(0)}$, but with the axion profile being the leading order part of $\varphi_i$. At next-to-leading order, we consider $\mathcal{C}_4^{(2)}$ which is given by taking one of the axion profiles to be the second-order correction to the axion, with the rest being the leading order. In both cases, we compute ${\cal C}_4^{(0)}$ and ${\cal C}_4^{(2)}$ in \eqref{eqn:4pt0final} and \eqref{eqn:4ptCorrected1}--\eqref{eqn:4ptCorrected4} of appendix~\ref{app:vertexComputations}, giving the result 
\ie \label{eqn:G4tilde}
\tilde G_4[\phi_1,\phi_2,\phi_3,\phi_4]={1\over g_s^2}\prod_{i=1}^4\left(\mathcal{N}Q_i^{-4}\int_0^{\infty}\frac{d\omega_i}{6}\omega_i^3e^{-\omega_i}\right)\int\frac{d^2z}{\pi} \left[{\cal C}_4^{(0)}(z,\bar{z},S_{ij})+{1\over R^2}{\cal C}_4^{(2)}(z,\bar{z},S_{ij},x_0)\right].
\fe

Next, we move on to $\tilde G_5[\psi^{(2)};\phi_1,\phi_2,\phi_3,\phi_4]$ and $\tilde G_6[\psi^{(1)},\psi^{(1)};\phi_1,\phi_2,\phi_3,\phi_4]$. Upon performing the moduli integral over the positions of background insertions following section \ref{sec:moduli} and appendix~\ref{app:masters}, 
\ie\label{eqn:result56}
&\frac{1}{R^2}\tilde G_5[\psi^{(2)};\phi_1,\phi_2,\phi_3,\phi_4]+\frac{1}{2R^2}\tilde G_6[\psi^{(1)},\psi^{(1)};\phi_1,\phi_2,\phi_3,\phi_4]
\\
=&\frac1{R^2}{1\over g_s^2}\prod_{i=1}^4\left(\mathcal{N}Q_i^{-4}\int_0^{\infty}\frac{d\omega_i}{6}\omega_i^3e^{-\omega_i}\right)\int_{\mathbb C}\frac{d^2z}{\pi}\left[-\mathcal{G}_5(z,\bar z,S_{ij},x_0)+\frac12\mathcal{G}_6(z,\bar z,S_{ij})\right],
\fe
where $\mathcal{G}_5(z,\bar z,S_{ij},x_0)$ and $\mathcal{G}_6(z,\bar z,S_{ij})$ are defined in \eqref{eqn:G5masters} and \eqref{eqn:G6masters} according to tables \ref{tab:n5} and \ref{tab:f6}.

Gathering all contributions and performing the integration by parts on the worldsheet variables $(z,\bar{z})$, using the reduction of appendix~\ref{app:IBPred} on ${\cal C}_4,\mathcal{G}_5(z,\bar z,S_{ij},x_0)$ and $\mathcal{G}_6(z,\bar z,S_{ij})$, we can rewrite the result in a smaller basis of svMPLs, arriving at
\ie\label{eqn:resultCentred}
\mathcal{A}_4^{\psi}[\phi_i]=&{16C_{S^2}\over g_s^2}\int\dd^{10}x_0\prod_{i=1}^4\left({\cal N}Q_i^{-4}\int_0^{\infty}\frac{d\omega_i}{6}\omega_i^3e^{-\omega_i}\right)e^{-\sum_i\omega_ip_i\cdot x_0}
\\
&\times\int_{\mathbb C}\frac{\dd^2z}{\pi}|z|^{-2S_{12}}|1-z|^{-2S_{23}}\bigg[\mathcal P(z;S_{ij})+\frac1{R^2}\frac{\mathcal V(z;S_{ij})+\mathcal V^{x_0}(z;S_{ij};x_0)}{|z|^2|1-z|^2}+\cO(R^{-4})\bigg],
\fe
\ie\label{eqn:resultFlatVertexS}
\mathcal P(z;S_{ij})={}&\frac8{|z|^2|1-z|^2}\Big[S_{12}S_{34}\big(|z|^2+3|2-z|^2\big)+S_{13}S_{24}\big(1+3|1-2z|^2\big)
\\
&+S_{14}S_{23}\big(|1-z|^2+3|1+z|^2\big)\Big],
\fe
where $\mathcal V(z;S_{ij})$ and $\mathcal V^{x_0}(z;S_{ij};x_0)$ are given after integration by parts in $(z,\bar{z})$ on \eqref{eqn:resultCentreOff} and \eqref{eqn:calVIBP}.

In the following sections, we perform two AdS lifts of the expression \eqref{eqn:resultCentred}. The first, performed in section \ref{sec:lift}, promotes the zero mode $x_0$ of $\mathbb{R}^{10}$ to that of $AdS_5\times S^5$, standing for the overall bulk position of interaction points of the Witten diagrams. The second, performed in section \ref{sec:properlyMakingSenseofCorrelator}, lifts $s$-, $t$-, and $u$-channel contributions to exchange Witten diagram expressions with AdS bulk-bulk propagator. This lifts the relative positions of two bulk interaction points in exchange diagrams to genuine AdS expressions.

\subsection{Lifting the zero-mode to $AdS_5\times S^5$}\label{sec:lift}
While the result \eqref{eqn:resultCentred} is encouraging, we should note that it does not constitute an AdS boundary correlator just yet. Indeed, even though $\mathcal{A}_4^{\psi}[\phi_i]$ is evidently capturing stringy physics in $AdS_5\times S^5$, the integral over the zero-modes $\int d^{10}x_0$ is still an integral over \textit{flat-space} variables for the local chart around a reference bulk point $Y_0$. Relating our result to a boundary correlator using the holographic dictionary necessarily involves \textit{lifting} our result to an integral over $AdS_5\times S^5$ variables, most notably relating $\int d^{10}x_0$ to $\int_{AdS_5\times S^5}\mathrm{dvol}(Y)\mathrm{dvol}(S)$. The lifting is largely simplified by the fact that there is a scale separation $\sqrt{\alpha'} \ll R$ (see Figure~\ref{fig:witten}).

In order to perform the lift, we proceed as follows. The boundary correlator, once the zero-modes $x_0$ are lifted to AdS zero-modes, is expected to take the following form:
\begin{equation}\label{eqn:liftWitten}
\begin{split}
  &\big\langle\mathcal{O}_1(P_1)\mathcal{O}_2(P_2)\mathcal{O}_3(P_3)\mathcal{O}_4(P_4)\big\rangle=\\
  &\Big(\frac{\mathcal{N}}{6}\Big)^4\int_{AdS_5\times S^5}\mathrm{dvol}(Y)\mathrm{dvol}(S^5)\prod_{i=1}^4 \int_0^{\infty}dt_i t_i^3 e^{2t_iP_i\cdot Y /R}~\widehat{\mathcal{V}}(\widehat{S}_{ij}(P_i,P_j,Y)),
\end{split}
\end{equation}
where $\frac{\mathcal N}6\int_0^\infty dt_i\,t_i^3e^{2t_iP_i\cdot Y/R}=K^i(Y;P_i)$ are the bulk-boundary propagators \eqref{eqn:axionK} and $\widehat{\mathcal{V}}(\widehat{S}_{ij}(P_i,P_j,Y))$ encodes the bulk interaction which depends on the operators $\mathcal{O}_i(P_i)$ with local kinematic invariants\footnote{The usual bulk-boundary propagator in the Schwinger representation is $K_i^t=e^{2t_iP_i\cdot Y/R}$. Then, $\widehat{S}_{ij}={1\over2}{\nabla K^t_i\cdot\nabla K^t_j\over K^t_i K^t_j}$, where $\nabla$ is the AdS covariant derivative. This covariantizes the expression $S_{ij}$ with identification $\omega_i=Q_it_i$.}
\begin{equation}\label{eqn:liftShat}
  \widehat{S}_{ij}(P_i,P_j,Y)=\frac{2t_it_j}{R^2}\left(P_i\cdot P_j+\frac{(P_i\cdot Y)(P_j\cdot Y)}{R^2}\right).
\end{equation}
We now investigate the expansion of such an expression around a point $Y_0\in AdS_5$.

We start by taking a harmonic chart centered at the expansion point $Y_0$, since in this chart the metric takes the form \eqref{eqn:TTmetric} of our transverse-traceless solution to the metric background string field $\psi^{(2)}$. In this chart, which constitutes the backdrop for our entire flat-space CFT computation, a generic point $x_0$ is reached from $Y_0$ by a translation, such that it corresponds to a bulk point $Y(x_0)$ in AdS. The harmonic chart expresses (see \eqref{eqn:harmonicChart})
\begin{equation}\label{eqn:liftChart}
  Y(x_0)-Y_0 = E_a(Y_0)\xi^a+Y_0\left(\sqrt{1+\frac{\xi_b\xi^b}{R^2}}-1\right),\quad \xi_a\equiv x_{0a}\left(1+\frac{1}{R^2}\left(\frac{3}{14}x_{0b}x_0^{b}+\frac{1}{5}x_{0I}x_0^I\right)+{\cal O}(R^{-4})\right).
\end{equation}
Under this relation, the measure gets mapped to
\begin{equation}\label{eqn:liftMeasure}
  \mathrm{dvol}(Y)\mathrm{dvol}(S^5)=d^{10}x_0+O(R^{-4}),
\end{equation}
since $\sqrt{g} = 1  + \frac{1}{2R^2}(h^{(2)})^{\mu}_{\mu} + O(R^{-4})$ and $h^{(2)}$ in \eqref{eqn:TTmetric} is traceless.
On the other hand, the bulk-boundary propagators get mapped to
\begin{equation}\label{eqn:liftK}
  K_i(Y(x_0))=\mathcal{N}Q_i^{-4}r_i(x_0)^{-4}=\mathcal{N}Q_i^{-4}\int_0^{\infty}\frac{d\omega_i}{6}\omega_i^3e^{-\omega_i}e^{-\omega_ip_i\cdot x_0}\left(1-\frac{\omega_i}{R^2}\mathcal{U}_i(x_0)\right)+O(R^{-4}),
\end{equation}
where $r_i(x_0)=1+p_{ia}x_0^a+\frac{1}{R^2}\mathcal{U}_i(x_0)+O(R^{-4})$. Finally, the $\widehat{S}_{ij}(P_i,P_j,Y)$ and $t_i$ get mapped to
\begin{equation}\label{eqn:liftShift}
  \widehat{S}_{ij}(P_i,P_j,Y)=S_{ij}(Y_0)+\frac{\omega_i\omega_j}{2R^2}\left(r_i(x_0)r_j(x_0)-1\right),\quad t_i=\frac{\omega_i}{Q_i},
\end{equation}
with $S_{ij}(Y_0)=\frac{\omega_i\omega_jp_i\cdot p_j}{2}$. Assembling all the ingredients and expanding them around $Y_0$, the integration measure together with the integrand in \eqref{eqn:liftWitten} becomes
\begin{equation}\label{eqn:liftAssembled}
  d\mu(Y_0)\equiv d^{10}x_0\prod_{i=1}^4\left[\mathcal{N}Q_i^{-4}\int_{0}^{\infty}\frac{d\omega_i}{6}\omega_i^3e^{-\omega_i}e^{-\omega_ip_i\cdot x_0}\right]\prod_{j=1}^4\left(1-\frac{\omega_j}{R^2}\mathcal{U}_j(x_0)\right)\widehat{\mathcal{V}}(\widehat{S}_{ij}),
\end{equation}
to the first nontrivial curvature correction.
This is precisely our $x_0$ zero-mode integrand, once we identify
\begin{equation}\label{eqn:VhatDef}
\begin{split}
  &\prod_{j=1}^4\Big(1-\frac{\omega_j}{R^2}\mathcal{U}_j(x_0)\Big)\widehat{\mathcal{V}}(\widehat{S}_{ij})=\\
  &\frac{16C_{S^2}}{g_s^2}\int_{\mathbb C}\frac{\dd^2z}{\pi}|z|^{-2S_{12}}|1-z|^{-2S_{23}}\bigg[\mathcal P(z;S_{ij})+\frac1{R^2}\frac{\mathcal V(z;S_{ij})+\mathcal V^{x_0}(z;S_{ij};x_0)}{|z|^2|1-z|^2}\bigg]+\cO(R^{-4}),
\end{split}
\end{equation}
with $\mathcal V(z;S_{ij})$ from \eqref{eqn:resultCentreOff} and $\mathcal V^{x_0}(z;S_{ij})$ from \eqref{eqn:calVIBP}. This equation provides what $\widehat{\mathcal{V}}(\widehat{S}_{ij})$ should be up to order $R^{-2}$, with $\widehat{S}_{ij}$ expanded around $Y_0$. The existence of such $\widehat{\mathcal{V}}(\widehat{S}_{ij})$ is shown by its explicit expression below. Note that this match includes the zero-modes along the $S^5$ directions such that, once lifted to $AdS_5\times S^5$, the integrand has no nontrivial dependence on $S^5$ and $\int\text{dvol}(S^5)$ thus gives the constant volume of $S^5$. Determination of $\widehat{\mathcal{V}}(\widehat{S}_{ij})$ from \eqref{eqn:VhatDef} is performed in appendix~\ref{app:IBPredx0}, resulting in
\ie\label{eqn:VhatSimple}
\widehat{\mathcal{V}}(\widehat{S}_{ij})={}&\frac{512\,C_{S^2}}{\pi g_s^2}\int\frac{\dd^2z}{|z|^2}|z|^{-2\widehat{S}_{12}}|1-z|^{-2\widehat{S}_{23}}
\\
&\biggl(\cK+\frac1{R^2}\Big[\cK\big(\widehat{S}_{12}^2\cL_{000}+\widehat{S}_{12}(\widehat{S}_{13}+\widehat{S}_{23})\cL_{001}+\widehat{S}_{12}\widehat{S}_{13}\cL_{010}
\\
&\quad+\widehat{S}_{23}(\widehat{S}_{12}+\widehat{S}_{13})\cL_{011}+\widehat{S}_{13}\widehat{S}_{23}\cL_{101}+\widehat{S}_{23}^2\cL_{111}
\\
&\quad+(\widehat{S}_{12}^2+(\widehat{S}_{13}+\widehat{S}_{23})^2)\,\zeta(3)\big)+\sum_{|\sigma|\leq2}c_\sigma\cL_\sigma\Big]+\cO(R^{-4})\biggr),
\fe
with
\ie
\cK&=\frac1{\widehat{S}_{23}^2}\Big[\widehat{S}_{12}\widehat{S}_{34}\big(\widehat{S}_{12}^2+3\widehat{S}_{12}\widehat{S}_{23}+3\widehat{S}_{23}^2\big)+\widehat{S}_{14}\widehat{S}_{23}\big(\widehat{S}_{23}^2+3\widehat{S}_{12}\widehat{S}_{23}+3\widehat{S}_{12}^2\big)
\\
&\qquad+\widehat{S}_{13}\widehat{S}_{24}\big(\widehat{S}_{12}^2-\widehat{S}_{12}\widehat{S}_{23}+\widehat{S}_{23}^2\big)\Big],
\fe
and $\sum_{|\sigma|\leq2}c_\sigma\cL_\sigma$ described in Table \ref{tab:csigma}.

\begin{table}[h]
\centering
\renewcommand{\arraystretch}{1.6}
\begin{tabular}{c|c}
$\cL_\sigma$ & $c_\sigma$\\
\hline
$\cL_\emptyset=1$ & $-\frac{56\widehat{S}_{12}^4+108\widehat{S}_{12}^3\widehat{S}_{23}+45\widehat{S}_{12}^2\widehat{S}_{23}^2-15\widehat{S}_{12}\widehat{S}_{23}^3-4\widehat{S}_{23}^4}{2\widehat{S}_{23}^3}$\\
$\cL_{0}$ & $\frac{20\widehat{S}_{12}^5+61\widehat{S}_{12}^4\widehat{S}_{23}+35\widehat{S}_{12}^3\widehat{S}_{23}^2+3\widehat{S}_{12}^2\widehat{S}_{23}^3-6\widehat{S}_{12}\widehat{S}_{23}^4-10\widehat{S}_{23}^5}{2\widehat{S}_{23}^3}$\\
$\cL_{1}$ & $-\frac{26\widehat{S}_{12}^4+54\widehat{S}_{12}^3\widehat{S}_{23}+85\widehat{S}_{12}^2\widehat{S}_{23}^2+57\widehat{S}_{12}\widehat{S}_{23}^3+3\widehat{S}_{23}^4}{2\widehat{S}_{23}^2}$\\
$\cL_{00}$ & $-\frac{2\widehat{S}_{12}^6+11\widehat{S}_{12}^5\widehat{S}_{23}+11\widehat{S}_{12}^4\widehat{S}_{23}^2+13\widehat{S}_{12}^3\widehat{S}_{23}^3+10\widehat{S}_{12}^2\widehat{S}_{23}^4+4\widehat{S}_{12}\widehat{S}_{23}^5}{\widehat{S}_{23}^3}$\\
$\cL_{01}$ & $\frac{2\big(5\widehat{S}_{12}^5+13\widehat{S}_{12}^4\widehat{S}_{23}+26\widehat{S}_{12}^3\widehat{S}_{23}^2+25\widehat{S}_{12}^2\widehat{S}_{23}^3+12\widehat{S}_{12}\widehat{S}_{23}^4+4\widehat{S}_{23}^5\big)}{\widehat{S}_{23}^2}$\\
$\cL_{11}$ & $3\big(\widehat{S}_{12}^2\widehat{S}_{23}+\widehat{S}_{12}\widehat{S}_{23}^2-\widehat{S}_{23}^3\big)$
\end{tabular}
\caption{Coefficients $c_\sigma$ of the weight $\leq2$ svMPLs, on the momentum-conservation surface.}
\label{tab:csigma}
\end{table}

The resulting AdS boundary correlator of four axions is given by
\ie\label{eqn:finalAnswer4pt}
\big\langle\cO(P_1)\cdots\cO(P_4)\big\rangle={}&\frac{2g_s^2}{9\pi R^{11}}\int_{AdS_5}\!\dd\vol(Y)\prod_{i=1}^4\int_0^\infty\!\dd t_i\,t_i^3e^{2t_iP_i\cdot Y/R}\!\int\frac{\dd^2z}{|z|^2}|z|^{-2\widehat{S}_{12}}|1-z|^{-2\widehat{S}_{23}}
\\
&\biggl(\cK+\frac1{R^2}\Big[\cK\big(\widehat{S}_{12}^2\cL_{000}+\widehat{S}_{12}(\widehat{S}_{13}+\widehat{S}_{23})\cL_{001}+\widehat{S}_{12}\widehat{S}_{13}\cL_{010}
\\
&\quad+\widehat{S}_{23}(\widehat{S}_{12}+\widehat{S}_{13})\cL_{011}+\widehat{S}_{13}\widehat{S}_{23}\cL_{101}+\widehat{S}_{23}^2\cL_{111}
\\
&\quad+(\widehat{S}_{12}^2+(\widehat{S}_{13}+\widehat{S}_{23})^2)\,\zeta(3)\big)+\sum_{|\sigma|\leq2}c_\sigma\cL_\sigma\Big]+\cO(R^{-4})\biggr),
\fe
with
\ie
\widehat{S}_{ij}&=\frac{2t_it_j}{R^2}\Big(P_i\cdot P_j+\frac{(P_i\cdot Y)(P_j\cdot Y)}{R^2}\Big),
\\
\cK&=\frac1{\widehat{S}_{23}^2}\Big[\widehat{S}_{12}\widehat{S}_{34}\big(\widehat{S}_{12}^2+3\widehat{S}_{12}\widehat{S}_{23}+3\widehat{S}_{23}^2\big)+\widehat{S}_{14}\widehat{S}_{23}\big(\widehat{S}_{23}^2+3\widehat{S}_{12}\widehat{S}_{23}+3\widehat{S}_{12}^2\big)
\\
&\qquad+\widehat{S}_{13}\widehat{S}_{24}\big(\widehat{S}_{12}^2-\widehat{S}_{12}\widehat{S}_{23}+\widehat{S}_{23}^2\big)\Big],
\fe
where $c_\sigma$ are rational functions of $\widehat{S}_{ij}$ associated with the $\mathcal{L}_{\sigma}$ svMPLs up to weight 2 given in Table \ref{tab:csigma}. We further remark that, even though the maximal transcendentality terms originate from $\tilde G_4$ and $\tilde G_5$ with metric insertion, less transcendental terms get nontrivial contributions from $\tilde G_6$ with two insertions of the background RR flux as well as $\tilde G_4$ and $\tilde G_5$.\footnote{We note that the maximal transcendental terms for this correlator have recently been obtained in \cite{Alday:2026pij}.}

\subsection{Evaluating the boundary correlator}\label{sec:properlyMakingSenseofCorrelator}
\eqref{eqn:finalAnswer4pt} is understood as the expression for the boundary correlator where the integrand is formally expanded in ${1\over R}$ with kinematic variables $\wS_{ij}$ being regarded as order $R^0$. Such an expression is completely valid at the formal level and one can indeed extract conformal data of ${\cal N}=4$ SYM from \eqref{eqn:finalAnswer4pt} as we show later in section \ref{sec:blocks}. Meanwhile, it is also a valid question to ask how to evaluate the boundary correlator once we explicitly choose the boundary insertion points $P_i$ and a numerical value of $R$. Even though \eqref{eqn:finalAnswer4pt} contains terms up to a finite order in ${1\over R}$-expansion, it should still allow for explicit evaluation once $R$ is set to be a certain number. This is the goal of this subsection.

Once $R$ is fixed to be a finite number, \eqref{eqn:finalAnswer4pt} is not a well-defined expression due to two types of divergences which are already visible at the leading order in ${1\over R}$. First, the $z$-integral leads to the ordinary Virasoro-Shapiro amplitude (together with ${1\over R^2}$ corrections) which has poles at $\widehat{S}_{ij}\in\mathbb{Z}_{\geq1}$ corresponding to the massive string states. The integration over $t_i$ and $Y$ will necessarily hit these poles, leading to divergent expressions. To be very explicit, say $Y=R(1,0,\cdots,0)$ and $P_i={1\over 2}(1,n_i),~n_i^2=1$. Then $\widehat{S}_{ij}={t_it_j\over2R^2}n_i\cdot n_j$, which may take any real value at fixed $R$ as $t_i$ and $t_j$ are integrated from $0$ to $\infty$ and $n_i$ varies. The regime $t_i\sim R$ is exactly where physics of massive string modes enters, while $t_i\ll R$ merely captures the supergravity regime. Therefore, we need to properly understand the origin of these poles.

In fact, this problem arises even in the ordinary Witten diagram computations. The bulk-bulk propagator takes the form $(m^2-\nabla^2)^{-1}$ for a scalar of mass $m$. When expanded in ${1\over R}$, this becomes ${1\over m^2-\Box}+{1\over R^2}{1\over m^2-\Box}\left( (\xi\cdot\partial)^2+4\xi\cdot\partial \right){1\over m^2-\Box}+\cdots$, where $\xi_a$ is the coordinate introduced around \eqref{eqn:AdSmetric}. In the Schwinger representation of the bulk-boundary propagator, the full Euclidean bulk-bulk propagator $(m^2-\nabla^2)^{-1}$ does not encounter any poles as $t_i$ is integrated over, but the latter expression which is expanded in ${1\over R}$ encounters a pole at each order in ${1\over R}$. Therefore, these poles are merely an artifact of ${1\over R}$-expansion of the bulk-bulk propagator.
  Physically, the $\frac{1}{R}$-expansion of an exchange Witten diagram breaks down near a would-be flat-space pole because the exchanged particle is then nearly on shell and propagates for a long proper time between the points where it is emitted and absorbed. The curvature corrections accumulate over this propagation and they need to be resummed into the AdS propagator.

The resolution is clear then. Similar to how we promoted $x_0$-expressions to AdS expressions in the previous subsection, we can promote the ${1\over R}$-expanded propagator to the full AdS bulk-bulk propagator. SFT provides a clear path to treat this as follows. The Feynman diagram decomposition of the four-point boundary correlator given by \eqref{eqn:GreensFunctions} is exactly the Witten diagram decomposition. $s$-, $t$-, and $u$-channel diagrams correspond to, at the level of the worldsheet moduli $z$, propagator regions covering the neighborhood of $z\sim0,1,\infty$. SFT dictates that moduli integrations over such regions be replaced by an explicit sum over intermediate string fields together with the intermediate propagator, which can be lifted to the full AdS bulk-bulk propagator expression.

The second divergence of \eqref{eqn:finalAnswer4pt} at fixed $R$ comes from the large $t_i$ regime. Define
\ie
x_i=t_i q_i(Y),~~~q_i(Y)=-{2P_i\cdot Y\over R}>0.
\fe
Then, $\widehat{S}_{ij}={x_ix_j\over2R^2}\cos\theta_{ij}$ with $\cos\theta_{ij}=1-{2P_{ij}\over q_iq_j}$, $P_{ij}=-2P_i\cdot P_j$. The measure factor in the $t_i$-integral gives exponential suppression by $e^{-\sum_i x_i}$. In contrast, the Koba-Nielsen factor contributes $e^{-\widehat{S}_{12}\log|z|^2-\widehat{S}_{23}\log|1-z|^2}$. Combined together, they lead to
\ie\label{eqn:tIntegralDivergence}
\exp\left[-\sum_i x_i-{x_1x_2\over 2R^2}\cos\theta_{12}\log|z|^2-{x_2x_3\over 2R^2}\cos\theta_{23}\log|1-z|^2  \right],
\fe
which diverges as $t_i\rightarrow\infty$ if the quadratic terms in the exponent carry positive coefficients. Integration over $z$, performed in the vertex region, does not provide a resolution for this as one can check directly, at least at the leading order in ${1\over R}$, from the ordinary Virasoro-Shapiro amplitude expression. If regarded as a formal expansion in ${1\over R}$, \eqref{eqn:tIntegralDivergence} does not pose any problem since the quadratic terms are already at the subleading order, but as an expression at fixed $R$, the regime where $t_i$ reaches $\sim R^2$ leads to the divergence. This regime is where the size of the string worldsheet becomes comparable to the size of AdS, leading to the breakdown of ${1\over R}$-expansion.

In the absence of knowledge about the integrand expression to all orders in ${1\over R}$, one practical fix is to introduce an $R$-dependent cutoff in the $t_i$-integral, or equivalently the $x_i$-integral, such that it is formally equivalent to \eqref{eqn:finalAnswer4pt} once expanded in ${1\over R}$. We will impose an upper cutoff $\rho_{max}$ on
\ie
\rho=\sum_{i=1}^4 x_i.
\fe
As discussed above, the contributions from the propagation of massive string modes arise near $t_i\sim R$. Therefore, we want to allow for $\rho$ to reach at least $\sim R$, leading to $R\ll\rho_{max}$. At the same time, we want the contribution from the Koba-Nielsen factor in \eqref{eqn:tIntegralDivergence} to be suppressed compared to the measure factor of the $t_i$-integral, leading to $\rho_{max}\ll R^2$.

Importantly, this cutoff $\rho\leq\rho_{max}$ is applied to the $z$-integral over the vertex region, together with regular parts of the propagator regions discussed below, and this leads to a further constraint. When the moduli space parameterized by $z$ is decomposed into vertex and propagator regions, the boundary of the vertex region may get close to the degeneration limit as local chart radii vary. The $z$-integral over the vertex region makes a nontrivial contribution to the exponent of \eqref{eqn:tIntegralDivergence} by a term $\sim{\log{r}\over R^2 }\rho^2$ since $|z|\sim r^2$ near the boundary around $z=0$, where $r$ is the cubic local chart radius.\footnote{Strictly speaking, the vertex region for $z$ descending from $G_5$ and $G_6$ computations in general differs from that from $G_4$, but such differences are immaterial since they merely amount to moving regular contributions between the vertex and the propagator regions. See \cite{Sen:2019jpm} for details.} We will later choose $r$ to also depend on $R$, which then leads to $R\ll\rho_{max}\ll {R^2\over|\log r|}$. Distributionally, $\lim_{R\rightarrow\infty}R^n(\theta(R^\alpha-\rho)-1)=0$ for any $n>0$ and $\alpha>0$, implying that our cutoff $\rho_{max}$ on $\rho$ with $R\ll\rho_{max}\ll {R^2\over|\log r|}$ is identical to \eqref{eqn:finalAnswer4pt} at the level of a formal ${1\over R}$-expansion.

Before moving on to more details, we transition from the full axion correlator \eqref{eqn:finalAnswer4pt} to the reduced correlator $H(u,v)$ \cite{Drummond:2006by} of 20$'$ operators of ${\cal N}=4$ SYM, defined in \eqref{eqn:axionFromH}. Here, $u={P_{12}P_{34}\over P_{13}P_{24}}$ and $v={P_{14}P_{23}\over P_{13}P_{24}}$ are boundary cross-ratios related to the ordinary cross-ratio $x$, where points are placed at $(0,x,1,\infty)$, by $u=|x|^2$ and $v=|1-x|^2$. It is given by
\ie\label{eqn:reducedCorrelatorExpression}
{u^2 H(u,v)\over (P_{12}P_{34})^4}={1\over\pi^2 R^{11}}\int_{AdS_5}\text{dvol}(Y)\prod_{i=1}^4\int_0^\infty dt_i t_i^3 e^{2t_iP_i\cdot Y/R}\tilde{\cal I}(\widehat{S}_{12},\widehat{S}_{23}),
\fe
with
\ie
\tilde{\cal I}(a_s,a_t)&=\int {d^2z\over\pi|z|^2}{|z|^{-2a_s}|1-z|^{-2a_t}\over a_t^2}\left[1+{1\over R^2}\tilde{\cal V}^{(1)}(z;a_s,a_t)+{\cal O}(R^{-4}) \right],
\\
\tilde{\cal V}^{(1)}(z;a_s,a_t)&=a_s^2{\cal L}_{000}-a_s^2{\cal L}_{001}-a_s(a_s+a_t){\cal L}_{010}-a_t^2{\cal L}_{011}-a_t(a_s+a_t){\cal L}_{101}+a_t^2{\cal L}_{111}
\\
&+2a_s^2\zeta(3)-{1\over a_t}+{2a_s+a_t\over a_t}{\cal L}_0-{a_s(a_s+2a_t)\over a_t}{\cal L}_{00}+{2a_s+a_t\over2}{\cal L}_0{\cal L}_1.
\fe
This is obtained by performing the transformation involving $\mathbb{D}$ defined in \eqref{eqn:axionFromH} to match with \eqref{eqn:finalAnswer4pt}, with manipulations explained in appendix \ref{app:blocksIntegral} and \eqref{eqn:blocksInverse}. We further consider the supergravity-subtracted reduced correlator $H_s(u,v)$ given by
\ie\label{eqn:reducedCorrelatorSugraSubtracted}
{u^2 H_s(u,v)\over (P_{12}P_{34})^4}={1\over\pi^2 R^{11}}\int_{AdS_5}\text{dvol}(Y)\prod_{i=1}^4\int_0^\infty dt_i t_i^3 e^{2t_iP_i\cdot Y/R}\left(\tilde{\cal I}(\widehat{S}_{12},\widehat{S}_{23})-\tilde{\cal I}_{sg}(\wS_{12},\wS_{23})\right),
\fe
where $\tilde{\cal I}_{sg}(a_s,a_t)={1\over a_s a_t a_u}$, with $a_u=-a_s-a_t$. In fact, its AdS completion is known to be the supergravity reduced correlator $H_{sg}(u,v)=-u^2\bar D_{2,4,2,2}(u,v)$ in \cite{Caron-Huot:2018kta}, whose corresponding order $R^{-2}$ part of $\tilde\cI$ identically vanishes as we show below \eqref{eqn:n0contributionSTU}. Therefore, to the order of our interest, subtracting $\tilde{\cal I}_{sg}(a_s,a_t)={1\over a_s a_t a_u}$ as in \eqref{eqn:reducedCorrelatorSugraSubtracted} amounts to subtracting the supergravity reduced correlator. We apply the worldsheet moduli space decomposition to $\tilde{\cal I}(a_s,a_t)$ and the $\rho$ cutoff discussed above to $H_s(u,v)$.

\subsubsection{Sum over states in the propagator region}\label{sec:propagatorRegionStateSum}
We provide more details about how to treat $\tilde{\cal I}(a_s,a_t)$ in the propagator regions ${\cal P}_{0,4}^{(s,t,u)}$ given by \eqref{eqn:4ptSphereVertexPropagatorRegions}. We focus on ${\cal P}_{0,4}^{(s)}$ that is the neighborhood of $z=0$ and other regions are related by crossing. As described in \eqref{ztoqviaPlumbing}, $z$ is related to the $s$-channel plumbing parameter $q$ by $z=Z(\lambda)={\lambda\over(1+\lambda/4)^2}$ with $\lambda=r^2q$. Introducing $\lambda=e^{-\ell/2+i\theta}$, the integration measure becomes $\int_{|\lambda|\leq r^2}{d^2\lambda\over\pi|\lambda|^2}=\int_{T}^\infty d\ell\int_0^{2\pi}{d\theta\over2\pi}$ with $T=-4\log r$. Its contribution to $\tilde{\cal I}(a_s,a_t)$ is given by
\ie
\tilde{\cal I}_s(a_s,a_t)=\int_{|\lambda|\leq r^2}{d^2\lambda\over\pi|\lambda|^2}\bigg|{\lambda Z'(\lambda)\over Z(\lambda)}\bigg|^2{1\over a_t^2}|Z(\lambda)|^{-2a_s}|1-Z(\lambda)|^{-2a_t}\left[1+{1\over R^2}\tilde{\cal V}^{(1)}(Z(\lambda);a_s,a_t)\right]+{\cal O}(R^{-4}).
\fe
At small $r$, we can series-expand the integrand in small $\lambda$ as
\ie
&\bigg|{\lambda Z'(\lambda)\over Z(\lambda)}\bigg|^2{1\over a_t^2}|Z(\lambda)|^{-2a_s}|1-Z(\lambda)|^{-2a_t}\left[1+{1\over R^2}\tilde{\cal V}^{(1)}\right]=
\\
&|\lambda|^{-2a_s}\sum_{m,n\geq0}\lambda^m\bar\lambda^n\left[ D^{(0)}_{mn}(a_s,a_t)+{1\over R^2}\sum_{k=0}^3 D^{(1,k)}_{mn}(a_s,a_t)\ell^k \right].
\fe
Here, the $k\geq1$ terms come from svMPLs. Integration over $\theta$ imposes the usual level-matching condition $L_0^-=0$ as $\int_0^{2\pi}{d\theta\over2\pi}\lambda^m\bar\lambda^n=\delta_{mn}e^{-n\ell}$. Defining $D^{(0)}_n=D^{(0)}_{nn}$ and $D^{(1,k)}_n=D^{(1,k)}_{nn}$, we arrive at
\ie\label{eqn:sChannelContributionExpanded}
\tilde{\cal I}_s(a_s,a_t)&=\sum_{n\geq0}\int_T^\infty d\ell e^{-(n-a_s)\ell}\left[ D_n^{(0)}(a_s,a_t)+{1\over R^2}\sum_{k=0}^3 D^{(1,k)}_n(a_s,a_t)\ell^k \right]+{\cal O}(R^{-4})
\\
&=\sum_{n\geq0}\left[ D_n^{(0)}(a_s,a_t){\cal J}_n[1]+{1\over R^2}\sum_{k=0}^3D_n^{(1,k)}(a_s,a_t){\cal J}_n[\ell^k] \right],
\fe
where
\ie
{}&{\cal J}_n[1]={e^{-Td_n}\over d_n},~~~{\cal J}_n[\ell]=e^{-Td_n}\left( {1\over d_n^2}+{T\over d_n}\right),~~~{\cal J}_n[\ell^2]=e^{-Td_n}\left( {2\over d_n^3}+{2T\over d_n^2}+{T^2\over d_n} \right),
\\
&{\cal J}_n[\ell^3]=e^{-Td_n}\left({6\over d_n^4}+{6T\over d_n^3}+{3T^2\over d_n^2}+{T^3\over d_n} \right),~~~d_n=n-a_s,
\fe
where the $\ell$-integral has been performed using the analytic continuation. The leading order contribution ${\cal J}_n[1]\sim{1\over d_n}$ is the ordinary on-shell pole of the Virasoro-Shapiro amplitude. There are higher order poles at order ${1\over R^2}$ which are nothing but the artifact of expanding the AdS bulk-bulk propagator in ${1\over R}$ as discussed above. We divide ${\cal J}_n$ into two parts as follows:
\ie\label{eqn:Jdecomposition}
{\cal J}_n[\ell^k]={k!\over(n-a_s)^{k+1}}-\int_0^Td\ell e^{-(n-a_s)\ell}\ell^k.
\fe
The first term is responsible for the poles and is independent of $r$. In contrast, the second term is regular at $a_s=n$ and depends on $r$. We similarly define $\tilde\cI_t(a_s,a_t)$ and $\tilde\cI_u(a_s,a_t)$ as the contribution to $\tilde\cI(a_s,a_t)$ from the $t$- and $u$-channels, where a series expansion similar to \eqref{eqn:sChannelContributionExpanded} is performed around $z=1$ and $z=\infty$ respectively.

We start with the $n=0$ case. This contains the contribution from the supergravity modes. Its contribution to propagator regions is given by
\ie\label{eqn:n0contributionSTU}
{}&\left(\tilde\cI_s+\tilde\cI_t+\tilde\cI_u\right)\bigg|_{n=0}={1\over a_s a_t a_u}+\tilde\cR^{(0)}(a_s,a_t),
\\
&\tilde\cR^{(0)}(a_s,a_t)=-{1\over a_t^2}\sum_{g=a_s,a_u}{1\over g}\left(e^{gT}-1\right)+{1\over R^2}{1\over a_t^2}\sum_{g=a_s,a_u}e^{gT}\left[ -2g\zeta(3)+{T\over a_t}+{g+a_t\over2a_t}T^2+{g\over6}T^3 \right]+{\cal O}(R^{-4}).
\fe
The first term ${1\over a_s a_t a_u}$ exactly cancels against the supergravity subtraction $\tilde\cI_{sg}$. The $t$-channel does not receive any nontrivial contribution from $n=0$, which is why the sum over $g$ is only over $a_s$ and $a_u$. Also note that there are no poles in $g$.

In fact, \eqref{eqn:n0contributionSTU} shows why there is no order $R^{-2}$ correction term to $\tilde\cI_{sg}$. The exact supergravity answer $H_{sg}(u,v)$ concerns the strict $R\rightarrow\infty$ limit and is independent of $R$. Therefore, upon rescaling $Y\rightarrow RY$ in the right-hand side of \eqref{eqn:reducedCorrelatorExpression}, it becomes clear that only order $R^6$ terms of $\tilde\cI$ may contribute to $H_{sg}(u,v)$. This is why ${1\over a_s a_t a_u}$ contributes since $a_s\sim a_t\sim a_u\sim R^{-2}$ in the strict $R\rightarrow\infty$ limit. The order $R^{-2}$ correction term of $\tilde\cI$ should have $a_s,a_t,a_u$-dependences giving an $R^8$ factor in order to contribute. Inside the vertex region, the integrand $\tilde\cV^{(1)}$ is at best of order $R^6$. Terms multiplying the explicit ${1\over R^2}$ in the propagator contribution \eqref{eqn:n0contributionSTU} are also at best of order $R^6$. This shows that $\tilde\cI_{sg}(a_s,a_t)={1\over a_s a_t a_u}$ reproduces $H_{sg}(u,v)$ already to the subleading order in $R^{-2}$.

We now move on to the massive states $n\geq1$. First, consider the leading order term. Define $p_n(a_t)=D^{(0)}_n(n,a_t) \equiv \left( {(1+a_t)_{n-1}\over n!} \right)^2$, where $(y)_m=y(y+1)\cdots(y+m-1)$. Then, its contribution to $\tilde{\cal I}_s$ is given by
\ie\label{eqn:leadingOrdersPole}
D_n^{(0)}(a_s,a_t){\cal J}_n[1]=p_n(a_t){e^{-Td_n}\over d_n}+e^{-T d_n}{D_n^{(0)}(a_s,a_t)-p_n(a_t)\over d_n}.
\fe
The first term is the flat propagator contribution while the second term is regular at $a_s=n$. We therefore lift only the first term to an AdS bulk-bulk propagator expression. Since $L_0^+=2\left(n-{\Box\over4}\right)$ when acting on a mass level $n$ state, its AdS lift is just $2\left(n-{\nabla^2\over4}\right)$. Since the Euclidean AdS Laplacian is negative semidefinite, the latter is invertible. When appearing in the AdS propagator in the inverse form, this is to be interpreted as a differential operator acting on the bulk-boundary propagators, which is implemented by the boundary Casimir $C_{12}$. In order to define it, we first define the following integral acting on a function $f(a_s,a_t)$:
\ie\label{eqn:Ddefinition}
{\cal D}[f] \equiv \int_{AdS_5}\text{dvol}(Y)\prod_{i=1}^4\left(\int_0^\infty dt_i t_i^3 e^{2t_iP_i\cdot Y/R}\right)f(a_s,a_t).
\fe
Therefore, the reduced correlator is given by ${u^2 H(u,v)\over(P_{12}P_{34})^4}={1\over\pi^2 R^{11}}{\cal D}[\tilde{\cal I}]$. Note that ${\cal D}[1]=\int_{AdS_5}\text{dvol}(Y)\cK_1(Y)\cK_2(Y)\cK_3(Y)\cK_4(Y)$, with $\cK_i(Y)={6\over\cN}K^i(Y;P_i)$ and $K^i$ the axion bulk-boundary propagator \eqref{eqn:axionK}, is the Witten diagram of the contact quartic interaction of the axions. The quadratic Casimir acting on the boundary insertions $1$ and $2$ is defined by
\ie\label{eqn:CasimirTS}
C_{12}=4R^2\tS_{12}=-{1\over2}(L_1+L_2)_{AB}(L_1+L_2)^{AB},~~~L_{i,AB}=P_{iA}{\partial\over\partial P_i^B}-P_{iB}{\partial\over\partial P_i^A}.
\fe
It is then straightforward to show that $\tS_{12}\cD[1]=\cD[\wS_{12}]$, or more generally, $\tS_{12}\cD[f]=\cD[\wS_{12}f]+{\cal O}(R^{-2})$. In fact, $\tS_{12}(\cK_1\cK_2)={1\over4}\nabla^2(\cK_1\cK_2)$ implies that
\ie\label{eqn:exchangeGn}
{1\over n-\tS_{12}}\cD[1]=4\int\text{dvol}(Y)\text{dvol}(Y')\cK_1(Y)\cK_2(Y)G_n(Y,Y')\cK_3(Y')\cK_4(Y'),
\fe
where $G_n(Y,Y')$ is the Euclidean AdS Green's function satisfying $(4n-\nabla^2_Y)G_n(Y,Y')=\delta_{AdS}(Y,Y')$ that is regular in the bulk away from $Y=Y'$ and vanishes at the boundary. The inverse operator $(n-\tS_{12})^{-1}$ is therefore the AdS lift of the bulk-bulk propagator we have been looking for. With $a_s=\wS_{12}$, we promote $d_n=n-a_s$ in the first term of \eqref{eqn:leadingOrdersPole} to $n-\tS_{12}$, with the understanding that the latter is a differential operator acting on $\cD[\cdot]$. Concretely, we promote
\ie
\cD\left[p_n(a_t){e^{-T(n-a_s)}\over n-a_s}\right]~\rightarrow ~{e^{-T(n-\tS_{12})}\over n-\tS_{12}}\cD[p_n(a_t)].
\fe
Therefore, the leading order $s$-channel contribution to $H(u,v)$ is promoted to
\ie\label{eqn:leadingOrderAdSLiftProp}
\cD[D_n^{(0)}(a_s,a_t)\cJ_n[1]]~\rightarrow~{e^{-T(n-\tS_{12})}\over n-\tS_{12}}\cD[p_n(a_t)]+\cD\left[ e^{-T(n-a_s)}{ D_n^{(0)}(a_s,a_t)-p_n(a_t)\over n-a_s } \right].
\fe
There is no longer any $s$-channel pole that used to be present in the $t_i$-integral. The $t_i$-integral in the first term can be explicitly performed on which operators involving $\tS_{12}$ act without any singularity. The argument of $\cD[\cdot]$ in the second term is regular at $n=a_s$. One can repeat essentially the same exercise for the $t$- and $u$-channels too. Note that this AdS lift includes subleading order terms in ${1\over R}$. In fact, some of them at order $R^{-2}$ are already present in $R^{-2}$ terms of $\tilde\cI_s(a_s,a_t)$, which we now investigate.

It is straightforward to show that
\ie\label{SOperatorActionOnD}
\tS_{12}\cD[f]=\cD\left[\left(a_s+{1\over R^2}\wL\right)f\right]+\cO(R^{-4}),
\fe
with
\ie\label{eqn:LhatDef}
\wL=-{a_s^2\over2}\partial_{a_s}^2+{a_s^2\over2}\partial_{a_s}\partial_{a_t}+{a_t(a_s+a_t)\over2}\partial_{a_t}^2-2a_s\partial_{a_s}+2(a_s+a_t)\partial_{a_t}.
\fe
We therefore obtain, at a formal level,
\ie\label{eqn:bulkbulkAdSliftExp}
{e^{-T(n-\tS_{12})}\over n-\tS_{12}}\cD[p_n]&=\int_T^\infty d\ell e^{-\ell(n-\tS_{12})}\cD[p_n]=\int_T^\infty d\ell e^{-\ell n}\cD\left[ \left( e^{\ell(a_s+R^{-2}\wL)}p_n \right) \right]
\\
&=\cD\left[p_n\cJ_n[1]+{1\over R^2}\cJ_n[g_n] \right]+\cO(R^{-4}),
\fe
with
\ie
g_n(\ell;a_s,a_t)=-{a_s^2p_n\over6}\ell^3+\left(-a_s p_n+{a_s^2\over4}p'_n\right)\ell^2+\left(2(a_s+a_t)p'_n+{a_t(a_s+a_t)\over2}p''_n \right)\ell.
\fe
These terms need to be subtracted from terms of order $R^{-2}$ in \eqref{eqn:sChannelContributionExpanded} to avoid double-counting. Defining $D^{(1)}_n(\ell;a_s,a_t)=\sum_{k=0}^3 D_n^{(1,k)}(a_s,a_t)\ell^k$, the surviving order $R^{-2}$ terms are then $\cJ_n\left[D^{(1)}_n-g_n\right]$. We therefore define $f_{n,k}(a_s,a_t)$ via
\ie
D^{(1)}_n-g_n=\sum_{k=0}^3 f_{n,k}(a_s,a_t)\ell^k.
\fe
In fact, explicitly plugging in $D^{(1)}_n$ values obtained from our $z$-integrand $\tilde\cV^{(1)}(z;a_s,a_t)$, one can show that quartic and cubic poles in $d_n$ at order $R^{-2}$ of $\tilde\cI_s(a_s,a_t)$ exactly cancel against those coming from $\cJ_n[g_n]$ in \eqref{eqn:bulkbulkAdSliftExp}. For the remaining double and simple poles, we define
\ie\label{eqn:qnrnDef}
q_n(a_t)=\left(f_{n,1}-2\partial_{a_s} f_{n,2}+3\partial_{a_s}^2 f_{n,3}\right)\bigg|_{a_s=n},~~~r_n(a_t)=\left(f_{n,0}-\partial_{a_s} f_{n,1}+\partial^2_{a_s} f_{n,2}-\partial_{a_s}^3 f_{n,3}\right)\bigg|_{a_s=n},
\fe
which leads to
\ie\label{eqn:JDgexpansion}
\cJ_n\left[D^{(1)}_n-g_n\right]&=\cJ_n\left[r_n+\ell q_n\right]+\cJ_n[D^{(1)}_n-g_n-r_n-\ell q_n]
\\
&=e^{-Td_n}\left[{q_n(a_t)\over d_n^2}+{r_n(a_t)+Tq_n(a_t)\over d_n}\right]+\cJ_n[D^{(1)}_n-g_n-r_n-\ell q_n]
\\
&={q_n(a_t)\over d_n^2}+{r_n(a_t)\over d_n}+(\text{terms regular at $d_n=0$}),
\fe
where we evaluated $\cJ_n\left[r_n+\ell q_n\right]$ directly in the second line while we used the decomposition \eqref{eqn:Jdecomposition} in the third line. This also shows that $\cJ_n[D^{(1)}_n-g_n-r_n-\ell q_n]$ is regular at $d_n=0$. This is the genuine order $R^{-2}$ contribution to $\tilde\cI_s$ once the leading order expression is already lifted to an AdS expression as in \eqref{eqn:leadingOrderAdSLiftProp}.

Before moving on to the more general case, we can see how to extract the mass shift $\gamma_n$ at order $R^{-2}$ if we assume that there is only one propagating supermultiplet at mass level $n$ in the $s$-channel. The expected structure of the $s$-channel contribution, when expanded in $R^{-2}$, is given by
\ie
{N^{(0)}(a_s,a_t)+R^{-2}N^{(1)}(a_s,a_t)\over n-a_s+R^{-2}\Sigma_n(a_s)},
\fe
where the numerator is the product of two cubic interactions and the denominator is the kinetic term, both of which include AdS geometric corrections. Near the pole, which is at $a_s=n+R^{-2}\gamma_n$ with $\gamma_n=\Sigma_n(n)$ to this order, its singular terms therefore take the form
\ie\label{eqn:singlePoleExpansion}
{p_n+R^{-2}r_n\over n+R^{-2}\gamma_n-a_s}={p_n\over n-a_s}+{1\over R^2}\left[{r_n\over n-a_s}-{\gamma_np_n\over(n-a_s)^2}\right]+{\cal O}(R^{-4}).
\fe
Comparing with the poles of \eqref{eqn:JDgexpansion} then gives
\ie
\gamma_n=-{q_n\over p_n}.
\fe
Therefore, the double pole term of the $R^{-2}$ contribution contains information about the mass shift, while the simple pole term of the $R^{-2}$ contribution contains information about the shift in the interaction coupling. For example, at $n=1$, we obtain $q_1=-1$, $r_1=2\zeta(3)-1$, and $\gamma_1=1$, which translates to the contribution to \eqref{eqn:reducedCorrelatorSugraSubtracted} with AdS lift to order $R^{-2}$ given by
\ie\label{eqn:masslevel1ShiftFromWS}
{e^{-T(1+R^{-2}-\tS_{12})}\over 1+R^{-2}-\tS_{12}}\left( 1+{2\zeta(3)-1\over R^2} \right)\cD[1].
\fe
In fact, it is straightforward to extract the conformal dimension of the Konishi multiplet from this expression. We ignore the $e^{-T(\cdots)}$ term for this discussion since it does not affect the singular term of \eqref{eqn:masslevel1ShiftFromWS}. To such an expression $\cW_1=\left( 1+{2\zeta(3)-1\over R^2} \right){1\over M_1}\cD[1]$ with $M_1=1+R^{-2}-\tS_{12}$, we apply $M_1$ to both sides to obtain
\ie
M_1\cW_1=\left( 1+{2\zeta(3)-1\over R^2} \right)\cD[1].
\fe
The right-hand side is the contact Witten diagram which gets contributions only from double-trace conformal blocks. In contrast, $\cW_1$ contains contributions from both double-trace and single-trace conformal blocks. Denote the latter by $\cW_s\sim{g_{\Delta_K+4,0}(u,v)\over(P_{12}P_{34})^4}$ (see \eqref{eqn:blocksG} for the definition of the conformal block $g_{\Delta,\ell}$). Therefore, we conclude $M_1\cW_s=0$. As explained in appendix \ref{app:blocksCasimir}, conformal blocks are eigenfunctions of $C_{12}$. For the Konishi-multiplet whose superconformal primary carries conformal dimension $\Delta_K$, we have $C_{12}\cW_s=4R^2\tS_{12}\cW_s=\Delta_K(\Delta_K+4)\cW_s$. Therefore, we arrive at
\ie\label{eqn:konishiExtractSimple}
1+R^{-2}-{\Delta_K(\Delta_K+4)\over4R^2}={\cal O}(R^{-3})~~~\Rightarrow~~~ \Delta_K=2R-2+2R^{-1}+{\cal O}(R^{-2}).
\fe

More generally, states of spin $j=0,2,4,\cdots,2n-2$ dual to superconformal primaries propagate as intermediate states at mass level $n$. At the leading order, following the ordinary partial wave decomposition, their information is contained in $p_n(a_t)$ which can be decomposed into Gegenbauer polynomials in dimension $D=5$ given by $C_j^{(D-3)/2}(y)=U_j(y)$\footnote{The first few are given by $U_0(y)=1$, $U_1(y)=2y$, $U_2(y)=4y^2-1$, $U_3(y)=8y^3-4y$.} with $y=1+{2a_t\over n}$, which coincides with the Chebyshev polynomial of the second kind. Once curvature corrections enter, we in principle need to consider the AdS lift of such a decomposition given by Mack polynomials (see e.g. \cite{Fitzpatrick:2011hu,Costa:2012cb}). However, to order $R^{-2}$ of our interest, such corrections enter only through the numerator of the AdS-lifted $s$-channel contribution expression since $p_n(a_t)$ at the leading order appeared in the numerator. We therefore need to consider just the decomposition of $p_n(a_t)$ in terms of $U_j(1+2a_t/n)$ given by
\ie\label{eqn:pnDecomposition}
p_n(a_t)=\sum_{j=0,2,\cdots,2n-2}P_{n,j}U_j(1+2a_t/n),
\fe
and similarly for $q_n(a_t)$ given by
\ie\label{eqn:qnDecomposition}
q_n(a_t)=\sum_{j=0,2,\cdots,2n-2}Q_{n,j}U_j(1+2a_t/n).
\fe
They give rise to the expected mass shift
\ie\label{eqn:gammanjDef}
\gamma_{n,j}=-{Q_{n,j}\over P_{n,j}},
\fe
and kinetic operator
\ie\label{eqn:MnjDef}
M_{n,j}=n+{\gamma_{n,j}\over R^2}-\tS_{12}.
\fe
Plugging \eqref{eqn:pnDecomposition} and \eqref{eqn:qnDecomposition} into \eqref{eqn:leadingOrderAdSLiftProp} and \eqref{eqn:JDgexpansion}, respectively, and recombining the poles of each spin $j$ as in \eqref{eqn:singlePoleExpansion}, we therefore arrive at the mass-level $n\geq1$ contribution to $H_s(u,v)$ with AdS lift given by
\ie\label{eqn:sChannelMassiveAdSLiftFinal}
\cD[\tilde\cI_s^{(n)}]~&\rightarrow~\cE_s^{(n)}+\cD[\tilde\cR_s^{(n)}],
\\
\cE_s^{(n)}&=\sum_{j=0,2,\cdots,2n-2}{e^{-TM_{n,j}}\over M_{n,j}}\cD\left[P_{n,j}U_j(1+2a_t/n)+{\eta_{n,j}(a_t)\over R^2}\right]
\\
\tilde\cR_s^{(n)}&=\cJ_n[D^{(0)}_n-p_n]+{1\over R^2}\cJ_n[D_n^{(1)}-g_n-r_n-\ell q_n],
\fe
where $\eta_{n,j}(a_t)$ is any decomposition $r_n(a_t)=\sum_j\eta_{n,j}(a_t)$ with $\eta_{n,j}$ of degree at most $j$ in $a_t$. The reason why any decomposition works is because $r_n$ appears only with a simple pole in $d_n$ in \eqref{eqn:JDgexpansion}, which merely corrects the numerator of the AdS-lifted propagator expression. In fact, $\eta_{n,j}$ are in principle determined by curvature corrections to the partial-wave decomposition discussed above, and we see that the specific decomposition is immaterial to the order of our interest. $\cD[\tilde\cR_s^{(n)}]$ stands for regular term contributions.

Of course, even at a given mass level $n$ and spin $j$, there could be multiple multiplets whose degeneracies are lifted at order $R^{-2}$. For example, if there are further order $R^{-2}$ splittings so that we have two mass-shifts $\gamma_1$ and $\gamma_2$, their AdS lifted $s$-channel contribution will combine into (we drop the $e^{-TM_{n,j}}$ factor for simplicity of discussion for now)
\ie\label{eqn:furthersplittingcombination}
\sum_{I=1,2}{\cD[\delta P_IU_j(y)]\over n+R^{-2}\gamma_I-\tS_{12}}={\cD[(\delta  P_1+\delta  P_2)U_j(y)]\over n+R^{-2}\gamma_{n,j}-\tS_{12}}+{\cal O}(R^{-4}),
\fe
with $\gamma_{n,j}={\gamma_1 \delta P_1+\gamma_2\delta P_2\over \delta P_1+ \delta P_2}$. We therefore see that such splittings can be combined into a single $s$-channel exchange expression, which is the reason why we do not need to worry about such splittings to the order of our interest and \eqref{eqn:sChannelMassiveAdSLiftFinal} suffices. In contrast, if we did not decompose the intermediate propagating states into different spins, we would not have been able to combine their contributions as in \eqref{eqn:furthersplittingcombination}, which is why we decomposed them into different spins to begin with.

We can repeat the same process for $t$- and $u$-channels, and denote $\cE_t^{(n)}$, $\cE_u^{(n)}$, $\tilde\cR_{t}^{(n)}$, and $\tilde\cR_{u}^{(n)}$ the mass-level $n$ contributions with AdS lift respectively in $t$ and $u$ channels as in \eqref{eqn:sChannelMassiveAdSLiftFinal}.\footnote{There is one subtlety with the $u$-channel since $\wS_{13}\neq-\wS_{12}-\wS_{23}$. However, the AdS lift given by the operators $\tS_{ij}$ satisfies $\tS_{13}\cD[f]=-(\tS_{12}+\tS_{23})\cD[f]$, making the treatment of the $u$-channel essentially the same as $s$- and $t$-channels.} Combining all the propagator region contributions and subtracting the supergravity contribution, we arrive at
\ie\label{eqn:HsAdSliftExpression}
{\pi^2 R^{11}u^2H_s(u,v)\over(P_{12}P_{34})^4}=\sum_{\alpha=s,t,u}\sum_{n=1}^\infty\cE_\alpha^{(n)}+\cD\left[\tilde\cI_V+\tilde\cR^{(0)}+\sum_{\alpha=s,t,u}\sum_{n=1}^\infty\tilde\cR_\alpha^{(n)}\right],
\fe
where $\tilde\cI_V(a_s,a_t)$ is the vertex region contribution given by
\ie
\tilde{\cal I}_V(a_s,a_t)=\int_{{\cal V}_{0,4}} {d^2z\over\pi|z|^2}{|z|^{-2a_s}|1-z|^{-2a_t}\over a_t^2}\left[1+{1\over R^2}\tilde{\cal V}^{(1)}(z;a_s,a_t)\right],
\fe
with ${\cal V}_{0,4}$ being the vertex region given by \eqref{eqn:4ptSphereVertexPropagatorRegions}. Note that even though individual terms inside $\cD[\cdot]$ of \eqref{eqn:HsAdSliftExpression} may still carry a pole at $a_t=0$, the final sum does not, since any massless poles have already been subtracted by subtracting the supergravity contribution $\tilde\cI_{sg}$.

The expression \eqref{eqn:HsAdSliftExpression} is the desired AdS-lifted expression of \eqref{eqn:finalAnswer4pt}. In contrast to the latter, which was formulated only around a local chart around a reference bulk point $Y_0$, the former lifts both the overall bulk position by promoting $x_0$ to $Y$ and the relative position between two bulk interaction points in exchange diagrams by promoting the flat bulk-bulk propagators to AdS bulk-bulk propagators. We emphasize that even though \eqref{eqn:finalAnswer4pt} was obtained from formal ${\sqrt{\alpha'}\over R}$-expansion, we were able to combine it with expectations for the covariant AdS expressions to arrive at \eqref{eqn:HsAdSliftExpression}.

\subsubsection{Imposing the cutoffs and numerical evaluation of the reduced correlator}\label{sec:numericalEvaluation}
\eqref{eqn:HsAdSliftExpression} still needs appropriate cutoffs in order to allow for an explicit evaluation that leads to a finite number. First, the $\cD[\cdot]$ term in \eqref{eqn:HsAdSliftExpression} should carry the cutoff $\rho_{max}$ in the integration over the Schwinger parameters as discussed previously. With $\nu_i={x_i\over\rho}$ satisfying $\sum_{i=1}^4\nu_i=1$, the measure becomes
\ie
\prod_{i=1}^4\left(dt_it_i^3e^{2t_iP_i\cdot Y/R}\right)=\rho^{15}e^{-\rho}d\rho\prod_{i=1}^4{\nu_i^3\over q_i(Y)^4}d\nu_1d\nu_2d\nu_3.
\fe
Then, in evaluating $\cD[\cdot]$ in \eqref{eqn:HsAdSliftExpression}, we integrate $\rho$ from 0 to $\rho_{max}$, together with $\int_0^1d\nu_1\int_0^{1-\nu_1}d\nu_2\int_0^{1-\nu_1-\nu_2}d\nu_3$. We will denote such a result by $\cD_{\rho_{max}}[\cdot]$.

Second, the first term of \eqref{eqn:HsAdSliftExpression} sums over mass-levels $n$, which we also truncate by imposing the maximal cutoff $n_{max}$ as $\sum_{n=1}^\infty\cE^{(n)}_\alpha\rightarrow\sum_{n=1}^{n_{max}}\cE^{(n)}_\alpha$. This cutoff $n_{max}$ is tied to the cutoff $\rho_{max}$ on $\rho$ since we would like to make sure that the truncation by $n_{max}$ still captures the physics explored by $\rho\sim\rho_{max}$. Note that the cutoff $\rho_{max}$ leads to $\max(|a_s|,|a_t|,|a_u|)\leq{\rho_{max}^2\over8R^2}$. Since the propagator takes the form ${1\over n-a_s}$, we therefore require $n_{max}\gg{\rho_{max}^2\over R^2}$. Another constraint we impose on $n_{max}$ comes from the cubic local chart radius $r$, or equivalently, $T=-4\log r$. Large $T$, also called the large stub length in the SFT literature, suppresses the contribution from higher mass-levels $n$ by a factor $e^{-Tn}$. We make such a suppression even more suppressed than $e^{-c_0R}$ by requiring $Tn_{max}\gg R$. We take a further constraint $n_{max}\ll R$. This is such that the mass shift of order ${n^2\over R^2}$ is indeed suppressed as a curvature correction.

Finally, we truncate over the level $n$ appearing in $\sum_n\tilde\cR_\alpha^{(n)}$, implemented by $n\leq n_r$.
Since $\tilde\cR_\alpha^{(n)}$ is regular and already contains overall stub suppression via ${\cal J}_n$'s, we can choose $n_r$ to be of order $R^0$. Combining all constraints, we take the scaling
\ie\label{eqn:cutoffScalings}
{}&T=c_TR^\delta,~~~\rho_{max}=c_\rho R^\beta,~~~n_{max}=\lceil c_nR^\gamma\rceil,~~~n_r=c_rR^0,
\\
&0<\delta<1,~~~1<\beta<\min(2-\delta,3/2),~~~\max(2\beta-2,1-\delta)<\gamma<1.
\fe
For the numerical evaluation to follow, we choose specifically $T=5R^{1/2}$, $\rho_{max}=R^{5/4}$, $n_{max}=\lceil R^{3/4} \rceil$, and $n_r=8$. We explore $R$ of order 10, which makes $R^{1/2}$ of order 1, which is the reason why we further inserted a factor 5 into $T$ to have large stub lengths. The final expression which is finite and can be evaluated numerically is
\ie\label{eqn:HsAdSliftExpressionNumeric}
{\pi^2 R^{11}u^2H^{num}_s(u,v)\over(P_{12}P_{34})^4}=\left[\sum_{\alpha=s,t,u}\sum_{n=1}^{n_{max}}\cE_\alpha^{(n)}+\cD_{\rho_{max}}\left[\tilde\cI_V+\tilde\cR^{(0)}+\sum_{\alpha=s,t,u}\sum_{n=1}^{n_r}\tilde\cR_\alpha^{(n)}\right]\right]\Bigg|_{T=c_TR^\delta}.
\fe
There is one subtlety for this final expression. As explained before, individual terms inside $\cD_{\rho_{max}}$ contain poles at $a_t=0$ that cancel against each other when combined, which in fact requires $n_r=\infty$. Therefore, in practice, we series-expand terms inside $\cD_{\rho_{max}}[\cdot]$ with a chosen finite value of $n_r$ around $a_t=0$ and discard by hand terms that are singular at $a_t=0$.

\begin{figure}
\centering
\includegraphics[width=0.6\textwidth]{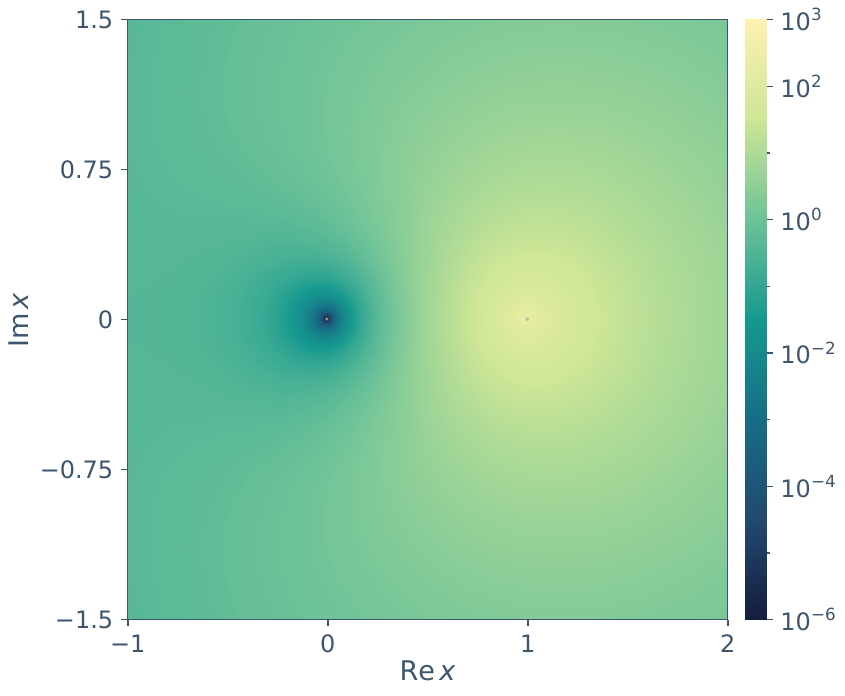}
\caption{Plot of $R^6H_s^{num}(u,v)$ as a function of the cross-ratio $x$ (related to $u$ and $v$ by $u=|x|^2$ and $v=|1-x|^2$) at $R=36$, evaluated using $T=5R^{1/2}$, $\rho_{max}=R^{5/4}$, $n_{max}=\lceil R^{3/4}\rceil$, and $n_r=8$.}\label{fig:HR36}
\end{figure}

In Fig. \ref{fig:HR36}, we present the numerically evaluated correlator $R^6H_s^{num}(u,v)$ as a function of the cross-ratio $x$ at $R=36$ (see appendix \ref{app:numericsDetails} for further details of numerical implementations). We further numerically extract the order $R^{-2}$ corrections to the mass and OPE coefficient of the Konishi multiplet ($n=1$) by investigating the behavior of $H_s(u,v)$ as $u\rightarrow0$ while $v=1$. This is a consistency check in the sense that, as we will show in section \ref{sec:blocks}, even the formal expression \eqref{eqn:finalAnswer4pt} suffices for the purpose of extracting such conformal data. In fact, as we already discussed, \eqref{eqn:masslevel1ShiftFromWS} shows how the AdS mass shift at level $n=1$ is visible and leads to \eqref{eqn:konishiExtractSimple}, and this is inherently built in as a part of our numerical evaluation. Nonetheless, numerically recovering such corrections by computing them at finite $R$ and then extrapolating to large $R$ provides a nontrivial consistency check.

With $v=1$, we have $x={u\over2}+i\sqrt{u-u^2/4}$. Even though supergravity contributions are subtracted in $H_s(u,v)$, there are still double-trace contributions which are more dominant than the Konishi multiplet as $u\rightarrow0$. At the leading order in ${1\over N}$, their dimensions are integer-valued so that as $u\rightarrow0$, we can write\footnote{Recall that double-trace operators contribute to $H_s(u,v)$ via both its order $N^0$ and $N^{-2}$ terms in its dimension and squared OPE coefficients with two axion operators. The resulting leading $N^0$ piece contributes to the disconnected correlator while the subleading $N^{-2}$ piece, which contains $\log u$ from expanding $u^{\Delta/2}$ to first order in the order $N^{-2}$ term of the dimension $\Delta$, contributes to our $H_s(u,v)$. This is in contrast to the Konishi multiplet whose squared OPE coefficient with two axion operators starts at order $N^{-2}$, so that the order $N^{-2}$ term of $\Delta_K$ contributes only at order $N^{-4}$.}
\ie
H_s(u,1)=u^2\sum_{m=0}^\infty(A_m+B_m\log u)u^m+C_K^2 u^{\Delta_K/2}+\cdots,
\fe
where the first sum over $m$ is the contribution from double-trace operators while the second term is from the Konishi multiplet with superconformal primary of conformal dimension $\Delta_K$ which scales like $R$ at the leading order. One can remove double-trace contributions as follows. Define $F(u)=u^{-2}H_s(u,1)$ and $\sigma={\Delta_K\over2}-2$. At fixed $R$, we numerically approach $u=0$ by $u_i=u_0q^i$ with $u_0\ll 1$ and $q<1$, and $i=0,1,\cdots,2K+1$ for $K$ determined below, so that as $i$ increases, $u_i$ approaches $u=0$. In practice, they were chosen to be $u_0=10^{-13}$, $q=0.73$. At each $u=u_i$, we evaluate $F_i=F(u_i)$. If we further define the shift operator $E_q$ by $E_qF(u)=F(qu)$, which leads to $E_q F_i=F_{i+1}$, we observe that $(E_q-q^m)u^m=0$ and $(E_q-q^m)^2u^m\log u=0$. Then, the operator
\ie\label{eqn:doubleTraceRemover}
P_K(E_q)=\prod_{m=0}^{K-1}(E_q-q^m)^2,
\fe
removes double-trace contributions up to $m=K-1$. In contrast, with $\sigma\notin \mathbb{Z}_{\geq0}$ at finite values of $R$,
\ie
P_K(E_q)u^\sigma=P_K(q^\sigma)u^\sigma.
\fe
Therefore, by choosing $K>\sigma$, as $u\rightarrow0$,
\ie
{\cal Z}(u)=P_K(E_q)F(u)\rightarrow C_K^2P_K(q^\sigma)u^\sigma.
\fe
In practice, we choose $K=\lfloor R\rfloor+7$. With numerically computed $F_i$, we have corresponding numerical values for ${\cal Z}(u_0)\approx C_K^2P_K(q^\sigma)u_0^\sigma$ and ${\cal Z}(u_1)\approx C_K^2P_K(q^\sigma)(qu_0)^\sigma$ so that ${\cal Z}(u_1)/{\cal Z}(u_0)\approx q^\sigma$, leading to
\ie
\Delta_K\approx4+2{\log({\cal Z}(u_1)/{\cal Z}(u_0))\over\log q},~~~C_K^2\approx {{\cal Z}(u_0)\over P_K(q^\sigma)u_0^\sigma}.
\fe
This is how we compute estimates for $\Delta_K(R)$ and $C_K^2(R)$. Then, we can fit against
\ie\label{eqn:numericalEvalKonishiDimOPEfit}
{\Delta_K(R)\over R}=\sum_{k=0}^{k_{max}}\tau_k R^{-k},~~~f(R)={2^{12+2\Delta_K(R)}\sin^2(\pi\Delta_K(R)/2)\over\pi^3\Delta_K^6(R)}C_K^2(R)=\sum_{k=0}^{k_{max}}f_k R^{-k},
\fe
where we removed certain kinematic factors for the OPE coefficient as in \eqref{eqn:blocksData} shown later.

\begin{figure}
\centering
\includegraphics[width=0.99\textwidth]{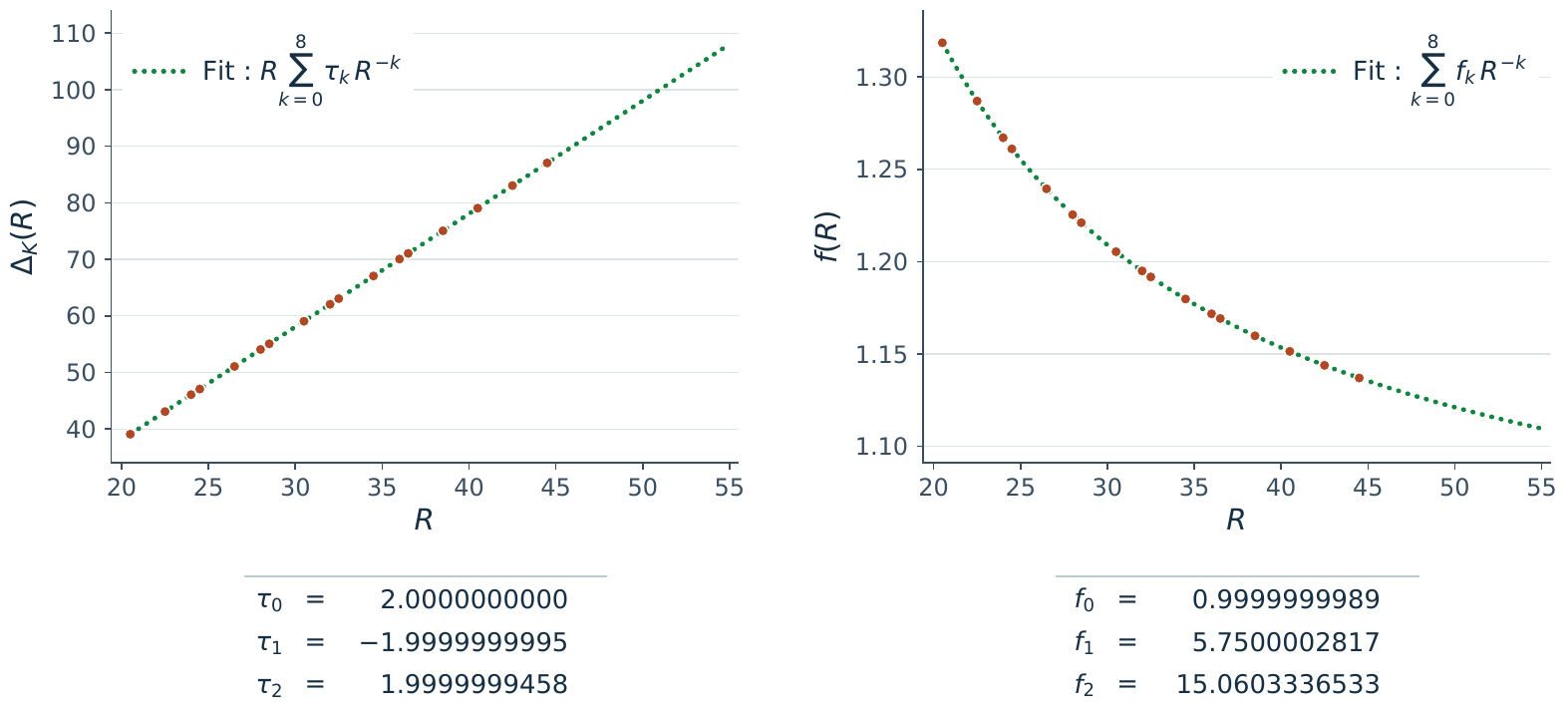}
\caption{Numerical evaluations of $\Delta_K(R)$ and $f(R)$ at various values of $R$ (red dots), together with the least-squares fitting \eqref{eqn:numericalEvalKonishiDimOPEfit} with $k_{max}=8$. Below the plots are values of $\tau_k$ and $f_k$ found by the fit for $k=0,1,2$.}\label{fig:KonishiFit}
\end{figure}

In Fig. \ref{fig:KonishiFit}, we present numerical estimates for $\Delta_K(R)$ and $f(R)$ obtained by the above procedures at several values of $R$, together with the fit \eqref{eqn:numericalEvalKonishiDimOPEfit}. In particular, the fit finds values of $\tau_k$ and $f_k$ for $k=0,1,2$ that are in good agreement with the known values (see section \ref{sec:blocks}) given by
\ie
{}&\tau_0=2,~~~\tau_1=-2,~~~\tau_2=2,
\\
&f_0=1,~~~f_1={23\over4}=5.75,~~~f_2={405\over32}+2\zeta(3)\approx15.06036381.
\fe
We emphasize again that these provide a numerical consistency check.

\subsection{Conformal block expansion}\label{sec:blocks}
We present how to systematically read off conformal data of $\mathcal{N}=4$ SYM from the reduced correlator \eqref{eqn:HsAdSliftExpression}, and how these data are encoded in the integrand of \eqref{eqn:introResult}, working in the planar limit at strong 't~Hooft coupling $\lambda$, with $\lambda^{1/4}=R + \ldots$.

The reduced correlator $H(u,v)$ of appendix~\ref{app:bootstrapMatch} is the function of the cross-ratios $u=\frac{P_{12}P_{34}}{P_{13}P_{24}}$ and $v=\frac{P_{14}P_{23}}{P_{13}P_{24}}$, with $P_{ij}=-2P_i\cdot P_j$, that superconformal symmetry leaves undetermined in the four-point function of the superconformal primary $\cO_2$ of the stress-tensor multiplet, and the superconformal Ward identity \eqref{eqn:axionFromH} determines the axion correlator \eqref{eqn:introResult} from $H$. The reduced correlator is also the object of the worldsheet bootstrap \cite{Alday:2022uxp,Alday:2023mvu,Alday:2026ukh}.

Its conformal block expansion in the channel $12\to34$ runs over double-trace operators, built from two half-BPS single-trace operators, and heavy single-trace operators, dual to massive string states, with dimensions of order $R$. The stringy content of \eqref{eqn:introResult} is in the twists and OPE coefficients of the heavy operators. These operators form long multiplets of the superconformal group, whose superconformal primaries are $SU(4)_R$ singlets and symmetric traceless tensors of rank $\ell$ of the rotation subgroup $SO(4)$ of the Euclidean conformal group $SO(1,5)$ \cite{Beem:2013qxa}, and each long multiplet contributes a single conformal block to $H$ \cite{Alday:2022uxp},
\ie\label{eqn:blocksT}
H(u,v)=\sum_{\tau,\ell}C^2_{\tau,\ell}\,u^{-2}g_{\tau+\ell+4,\ell}(u,v),
\fe
with $g_{\Delta,\ell}$ the four-dimensional conformal block of dimension $\Delta$ and spin $\ell$ \eqref{eqn:blocksG} and the sum over single-trace and double-trace multiplets. A long multiplet is thus characterized by the twist $\tau$ of its superconformal primary and by its squared OPE coefficient $C^2_{\tau,\ell}$. We therefore work with $H$ rather than with the axion correlator, in which a long multiplet enters the OPE of two axions through several conformal primaries, since the operator dual to the axion is a combination of the $Q^4$ and $\bar Q^4$ descendants of $\cO_2$.

Following \cite{Alday:2022uxp,Alday:2022xwz}, the data of each single-trace multiplet are expanded at large $\lambda$ as
\ie\label{eqn:blocksData}
\tau={}&\tau_0\lambda^{1/4}+\tau_1+\tau_2\lambda^{-1/4}+\dots,\\
C^2_{\tau,\ell}={}&\frac{\pi^3}{2^{12}}\,\frac{2^{-2\tau}\tau^6}{\sin^2\frac{\pi\tau}2\,2^{2\ell}(\ell+1)}\big(f_0+f_1\lambda^{-1/4}+f_2\lambda^{-1/2}+\dots\big).
\fe
The level $n$ of a multiplet is defined by $\tau_0=2\sqrt n$, so that its superconformal primary has dimension $\tau+\ell=2\sqrt n\,R+O(1)$. Since \eqref{eqn:introResult} is an expansion in $R^{-2}$, with no term of order $R^{-1}$, $\tau_1=-\ell-2$ and $f_1=\frac{12\ell+23}{4\sqrt n}f_0$ \cite{Alday:2022uxp}. The correction of order $R^{-2}$ in \eqref{eqn:introResult} determines $\tau_2$ and $f_2$. Detailed derivations are in appendix~\ref{app:blocksDetails}.

The reduced correlator is an integral over a bulk point $Y$ and the Schwinger parameters $t_i$ of the four bulk-boundary propagators, with an integrand $\tilde\cI$ of the invariants $\wS_{ij}$ \eqref{eqn:introDefs},
\ie\label{eqn:Hintegrand}
\frac{u^2H(u,v)}{(P_{12}P_{34})^4}=\frac{\cD[\tilde\cI]}{\pi^2R^{11}},\qquad\cD[\tilde\cI]=\int_{AdS_5}\dd\vol(Y)\prod_{i=1}^4\int_0^\infty\dd t_i\,t_i^3\,e^{2t_iP_i\cdot Y/R}\,\tilde\cI(\wS_{12},\wS_{23}),
\fe
as in \eqref{eqn:reducedCorrelatorExpression} and \eqref{eqn:Ddefinition}. For polynomial $\tilde\cI$, $\cD[\tilde\cI]$ is a contact Witten diagram, which contains only double-trace blocks and their derivatives in $\Delta$ \cite{Heemskerk:2009pn}.

To separate single-trace from double-trace multiplets, we act with the quadratic Casimir $C_{12}$ on points 1 and 2 \eqref{eqn:CasimirTS}, whose eigenvalue on $g_{\Delta,\ell}$ is $C_{\Delta,\ell}=\Delta(\Delta-4)+\ell(\ell+2)$, with $\Delta=\tau+\ell+4$ in \eqref{eqn:blocksT}. It acts on the integrand, $C_{12}\cD[\tilde\cI]=\cD[\hat C\tilde\cI]$, as a differential operator $\hat C$, with $\hat C=4R^2\wS_{12}+4\wL+O(R^{-2})$ by \eqref{SOperatorActionOnD} and $\wL$ of \eqref{eqn:LhatDef} at $a_s=\wS_{12}$ and $a_t=\wS_{23}$ (appendix~\ref{app:blocksCasimir}). Let $\tilde\cI_{\Delta,\ell}$ be the part of $\tilde\cI$ that gives the term $C^2_{\tau,\ell}\,u^{-2}g_{\Delta,\ell}$ of a single-trace multiplet in \eqref{eqn:blocksT}, up to double-trace blocks. Since $C_{12}-C_{\Delta,\ell}$ annihilates $g_{\Delta,\ell}$, $(\hat C-C_{\Delta,\ell})\tilde\cI_{\Delta,\ell}$ gives only double-trace blocks and is therefore a polynomial $Q_{\Delta,\ell}$ of degree $\ell$ in $\wS_{23}$ \cite{Heemskerk:2009pn}, so
\ie\label{eqn:exchangeZ}
\tilde\cI_{\Delta,\ell}=\big(\hat C-C_{\Delta,\ell}\big)^{-1}Q_{\Delta,\ell}.
\fe
With the inverse taken through the bulk-bulk propagator, as in \eqref{eqn:exchangeGn}, this is an exchange Witten diagram, and
\ie\label{eqn:exchangeBlocks}
\frac{(P_{12}P_{34})^4}{\pi^2R^{11}u^2}\,\cD\big[\tilde\cI_{\Delta,\ell}\big]=C^2_{\tau,\ell}\,u^{-2}g_{\Delta,\ell}+\text{(double-trace blocks)},
\fe
with $C^2_{\tau,\ell}$ given in \eqref{eqn:blocksBeta} by $[Q_{\Delta,\ell}]_\ell$, where $[f]_\ell$ denotes the coefficient of degree $\ell$ in $\wS_{23}$ of a polynomial $f$. At level $n$, \eqref{eqn:blocksData} gives $\Delta-2=2\sqrt n\,R+\tau_2R^{-1}+O(R^{-2})$, since $\tau_1=-\ell-2$, so that
\ie\label{eqn:blocksEigen}
C_{\Delta,\ell}=4nR^2+c_{\Delta,\ell}+O(R^{-2}),\qquad c_{\Delta,\ell}=4\sqrt n\,\tau_2+\ell(\ell+2)-4,
\fe
and with $Q_{\Delta,\ell}=-4R^2\big(Q^{(0)}_{\Delta,\ell}+R^{-2}Q^{(1)}_{\Delta,\ell}+O(R^{-4})\big)$, \eqref{eqn:blocksBeta} gives $f_0$ and $f_2$ from $[Q^{(0)}_{\Delta,\ell}]_\ell$ and $[Q^{(1)}_{\Delta,\ell}]_\ell$ \eqref{eqn:blocksF}.

The single-trace data of \eqref{eqn:HsAdSliftExpression} follow from \eqref{eqn:blocksEigen} and \eqref{eqn:blocksF}. Since $C_{12}\cD[\tilde\cI]=\cD[\hat C\tilde\cI]$ and, by \eqref{eqn:CasimirTS} and \eqref{eqn:MnjDef}, $M_{n,\ell}=(C_{\Delta,\ell}-C_{12})/4R^2$ with $C_{\Delta,\ell}=4nR^2+4\gamma_{n,\ell}$, its exchanges $\cE^{(n)}_s$ in \eqref{eqn:sChannelMassiveAdSLiftFinal} are
\ie\label{eqn:exchangeData}
\cE^{(n)}_s=\sum_\ell e^{-TM_{n,\ell}}\cD\big[\tilde\cI_{\Delta,\ell}\big],\qquad Q_{\Delta,\ell}=-4R^2\Big(P_{n,\ell}U_\ell\Big(1+\frac{2\wS_{23}}n\Big)+\frac{\eta_{n,\ell}}{R^2}\Big),
\fe
with $\tilde\cI_{\Delta,\ell}$ of \eqref{eqn:exchangeZ}, $P_{n,\ell}U_\ell$ of \eqref{eqn:pnDecomposition} and $\eta_{n,\ell}$ of degree at most $\ell$ in $\wS_{23}$. Since $M_{n,\ell}$ annihilates $g_{\Delta,\ell}$, the factor $e^{-TM_{n,\ell}}$ leaves the single-trace blocks unchanged. Its other terms, contact diagrams and exchanges in the channels $14\to23$ and $13\to24$, give only double-trace blocks in this channel, as does the subtracted $H-H_s$.

At level $n$ these exchanges have spins at most $L=2n-2$, the degree of $\sum_\ell Q^{(0)}_{\Delta,\ell}$ in $\wS_{23}$ \eqref{eqn:pnDecomposition}, with a single multiplet of spin $L$ on the leading Regge trajectory \cite{Alday:2023mvu}. Its $c_{\Delta,L}$ and $[Q^{(k)}_{\Delta,L}]_L$, to which no other multiplet contributes, follow from \eqref{eqn:gammanjDef} and \eqref{eqn:qnrnDef}, with the coefficients of \eqref{eqn:sChannelContributionExpanded}, and are
\ie\label{eqn:reggeData}
c_{\Delta,L}=2n(5n-3),\qquad[Q^{(0)}_{\Delta,L}]_L=\frac1{(n!)^2},\qquad\frac{[Q^{(1)}_{\Delta,L}]_L}{[Q^{(0)}_{\Delta,L}]_L}=-\frac{n(7n-5)}2+2n^2\zeta(3).
\fe
This $[Q^{(1)}_{\Delta,L}]_L$ does not depend on how $r_n=\sum_\ell\eta_{n,\ell}$ of \eqref{eqn:qnrnDef}, at $a_t=\wS_{23}$, is split into the $\eta_{n,\ell}$. Since each $\eta_{n,\ell}$ has degree at most $\ell$, $[Q^{(1)}_{\Delta,L}]_L=[\eta_{n,L}]_L=[r_n]_L$.
Inserting $c_{\Delta,L}$ into \eqref{eqn:blocksEigen} gives
\ie
\tau_2(n,2n-2)=\frac{3n^2-n+2}{2\sqrt n},
\fe
in agreement with the twists known from integrability \cite{Basso:2011rs,Gromov:2011bz} (see also \cite{Alday:2022xwz}) and found from SFT in \cite{Cho:2026kue}. Inserting \eqref{eqn:reggeData} into \eqref{eqn:blocksF} gives the OPE coefficients on this trajectory,
\ie
f_0=\frac{(2n-1)\,n^{2n-2}}{4^{2n-2}\,\Gamma(n)^2},\qquad\frac{f_2}{f_0}=-\frac{112n^3-1872n^2+344n+201}{96\,n}+2n^2\zeta(3),
\fe
in agreement with \cite{Alday:2022uxp,Alday:2022xwz}. At $n=1$ these are the data $\Delta_K=2\lambda^{1/4}-2+2\lambda^{-1/4} + \ldots$ and $f_2=\frac{405}{32}+2\zeta(3)$ for the Konishi multiplet.

The same data are encoded in poles of the integrand of \eqref{eqn:introResult}. Although \eqref{eqn:reducedCorrelatorSugraSubtracted} diverges at fixed $R$ (section~\ref{sec:properlyMakingSenseofCorrelator}), the poles at $\wS_{12}=n$ of its integrand, those of $\tilde\cI$, arise from expanding the exchanges $\cE^{(n)}_s$ of \eqref{eqn:HsAdSliftExpression} in $R^{-2}$ inside $\cD$ with \eqref{SOperatorActionOnD}, as in \eqref{eqn:bulkbulkAdSliftExp}. The coefficients of these poles of $\tilde\cI$ are thus fixed by the $C_{\Delta,\ell}$ and $Q_{\Delta,\ell}$ of \eqref{eqn:exchangeData}, as \eqref{eqn:exchangeExpansion} below shows. Expanded in $R^{-2}$ at fixed $\wS_{ij}$ as in \eqref{eqn:reducedCorrelatorExpression}, the integrand $\tilde\cI=\tilde\cI^{(0)}+R^{-2}\tilde\cI^{(1)}+O(R^{-4})$ of \eqref{eqn:Hintegrand} follows from \eqref{eqn:introResult} by the Ward identity (appendix~\ref{app:blocksIntegral}). With the expansions of $\hat C$ and of $C_{\Delta,\ell}$ \eqref{eqn:blocksEigen}, each exchange \eqref{eqn:exchangeZ} then gives
\ie\label{eqn:exchangeExpansion}
\tilde\cI_{\Delta,\ell}=\frac{Q^{(0)}_{\Delta,\ell}}{n-\wS_{12}}+R^{-2}\bigg[\frac{Q^{(1)}_{\Delta,\ell}}{n-\wS_{12}}+\frac1{4(n-\wS_{12})}\big(4\wL-c_{\Delta,\ell}\big)\frac{Q^{(0)}_{\Delta,\ell}}{n-\wS_{12}}\bigg]+O(R^{-4}).
\fe
The exchange itself is analytic at $\wS_{12}=n$ (appendix~\ref{app:blocksCasimir}), so the poles of \eqref{eqn:exchangeExpansion} arise only from expanding it in $R^{-2}$ at fixed $\wS_{ij}$. Since double-trace multiplets give no poles at $\wS_{12}=n$ for generic $\wS_{23}$, the coefficients $r^{(k)}_j(\wS_{23})$ of poles $(\wS_{12}-n)^{-j}$ in $\tilde\cI^{(k)}$ are the sums of those of \eqref{eqn:exchangeExpansion} over the single-trace multiplets at level $n$. Thus the leading residue is $r^{(0)}_1=-\sum_{\Delta,\ell}Q^{(0)}_{\Delta,\ell}$, and at order $R^{-2}$, with $\partial_{23}=\partial/\partial\wS_{23}$, the pole relations (appendix~\ref{app:blocksTwists}) are
\ie\label{eqn:blockConditions}
r^{(1)}_4&=n^2r^{(0)}_1,\qquad r^{(1)}_3=\frac{n^2}2\,\partial_{23}r^{(0)}_1,\\
4r^{(1)}_2&=-\mathrm{Res}_{\wS_{12}=n}\,4\wL\frac{r^{(0)}_1}{\wS_{12}-n}-\sum_{\Delta,\ell}c_{\Delta,\ell}Q^{(0)}_{\Delta,\ell},\\
r^{(1)}_1&=-\sum_{\Delta,\ell}Q^{(1)}_{\Delta,\ell}-\frac14\big(6\,\partial_{23}+2\wS_{23}\partial_{23}^2\big)r^{(0)}_1.
\fe
They fix $r^{(1)}_4$ and $r^{(1)}_3$ in terms of $r^{(0)}_1$, while $r^{(1)}_2$ and $r^{(1)}_1$ carry $\tau_2$ and $f_2$. A multiplet of spin $\ell$ contributes to the $r^{(k)}_j$ with degree $\ell$ in $\wS_{23}$, so the coefficients $[r^{(k)}_j]_L$, for the maximal spin $L$ at level $n$, isolate the multiplet of that spin when it is unique and give its $f_0$ and $f_2$ \eqref{eqn:blocksF}, with $[Q^{(k)}_{\Delta,L}]_L=-[r^{(k)}_1]_L$, and
\ie\label{eqn:ctop}
\tau_2=\frac1{\sqrt n}\bigg(\frac{[r^{(1)}_2]_L}{[r^{(0)}_1]_L}+\frac{(L+2)^2}4+1\bigg).
\fe
For \eqref{eqn:HsAdSliftExpression}, whose exchanges \eqref{eqn:exchangeData} alone produce these poles when expanded, the pole relations restate \eqref{eqn:bulkbulkAdSliftExp} and \eqref{eqn:JDgexpansion}, and so give the data without constructing \eqref{eqn:HsAdSliftExpression}.

The leading term \eqref{eqn:blocksFlat} of $\tilde\cI$ in \eqref{eqn:reducedCorrelatorExpression} has poles at $\wS_{12}=n=1,2,3,\dots$, with residues $r^{(0)}_1=-\big((\wS_{23}+1)_{n-1}\big)^2/(n!)^2$. The $r^{(1)}_j$ come from the region $z\to0$ of the worldsheet integral in $\tilde\cI$, as in \eqref{eqn:sChannelContributionExpanded}, where each power of $\log|z|^2$ raises the order of the pole by one (appendix~\ref{app:blocksResidues}). The $r^{(1)}_4$ and $r^{(1)}_3$ obtained from (\ref{eqn:introResult}) obey the pole relations \eqref{eqn:blockConditions}, giving a nontrivial check on the correlator, and moreover the extracted coefficients $[r^{(k)}_j]_L$ are
\ie\label{eqn:blocksLimits}
\frac{[r^{(1)}_2]_L}{[r^{(0)}_1]_L}=\frac{n(n-1)}2,\qquad\frac{[r^{(1)}_1]_L}{[r^{(0)}_1]_L}=-\frac{n(7n-5)}2+2n^2\zeta(3).
\fe
The coefficients \eqref{eqn:blocksLimits} determine the data of the leading Regge trajectory $\ell=2n-2$ through \eqref{eqn:ctop} and \eqref{eqn:blocksF}, while lower spins at each level mix several multiplets. By the pole relations, \eqref{eqn:blocksLimits} is equivalent to \eqref{eqn:reggeData}.

Conversely, the pole relations \eqref{eqn:blockConditions}, which only use that the poles at $\wS_{12}=n$ come from exchanges \eqref{eqn:exchangeZ}, determine $\tilde\cI$ from the crossing-symmetric worldsheet ansatz of \cite{Alday:2023jdk,Alday:2023mvu}, whose integrand at order $R^{-2}$ is, up to a term fixed by its leading order \eqref{eqn:blocksAnsatz}, a combination $G^{(1)}$ of svMPLs of weight three and $\zeta(3)$ with 11 free coefficients (appendix~\ref{app:blocksBootstrap}). Imposing them on the ansatz reduced to $\wS_{12}$ and $\wS_{23}$, with $r^{(1)}_2$ and $r^{(1)}_1$ of degree at most $2n-2$ in $\wS_{23}$, fixes 9 of the 11 coefficients, already at the levels $n=1,2,3$. The remaining two multiply combinations that integrate to zero, so the pole relations fix $\tilde\cI$. One can choose a representative of weight three with constant coefficients,
\ie\label{eqn:G1const}
G^{(1)}=\frac1{12}\log|z|^2\log|1-z|^2\log|z(1-z)|^2-\frac12\big(\cL_{010}(z)+\cL_{101}(z)\big),
\fe
which gives \eqref{eqn:introResult} through the Ward identity \eqref{eqn:wardMap}.

\section{Summary and discussion}\label{sec:summary}
In this work, we have demonstrated that SFT can systematically compute ${\sqrt{\alpha'}\over R}$ corrections to boundary correlators of superstring theory on weakly curved AdS spacetimes (generically supported by RR flux), extending previous work on such corrections to the non-BPS spectrum \cite{Cho:2025coy,Cho:2026kue}. The particular example we studied was the leading curvature correction to the four-point boundary correlator of four RR axions in Type IIB superstring theory on $AdS_5 \times S^5$, with the result \eqref{eqn:introResult}, providing a top-down derivation of results previously conjectured in the context of the worldsheet bootstrap \cite{Alday:2023jdk,Alday:2023mvu}.

Several future directions appear promising. The most immediate is to extend the present computation to higher orders in ${\sqrt{\alpha'}\over R}$ and different external states (for example those on the leading Regge trajectory constructed in \cite{Cho:2026kue}), yielding a plethora of planar CFT data beyond what can be obtained from the four-point correlators of half-BPS operators and beyond the present state of the art of AdS integrability where it applies. What really differentiates SFT from other approaches to superstrings in RR backgrounds is that it consistently defines superstring perturbation theory at the level of string loops, and systematically determining their $g_s$ effects in AdS backgrounds would yield new CFT data beyond the planar regime. Relatedly, D-instanton perturbation theory \cite{Balthazar:2019rnh,Sen:2020cef,Sen:2021qdk,Sen:2021tpp} offers a pathway to corrections nonperturbative in $g_s$ to CFT data (with the analogue for worldsheet instantons not yet available in SFT).
We do not see conceptual obstructions to such calculations and it thus seems pressing to devise efficient computational techniques for performing SFT calculations (see \cite{StringCode} for partial progress).
We also mention that the SFT framework generalizes to arbitrary weakly curved superstring backgrounds, and it would be especially interesting to apply it to phenomenologically interesting backgrounds \cite{Giddings:2001yu,Kachru:2003aw,Demirtas:2019sip,Demirtas:2021nlu,Demirtas:2021ote,McAllister:2024lnt}.

The SFT approach could also be combined with other approaches to holographic string backgrounds to expedite computations of observables. Our result suggests a version of the worldsheet bootstrap, where one postulates an ansatz directly at the level of the AdS boundary correlators, and efficiently constrains it by studying their conformal block expansion (as we demonstrated in section~\ref{sec:blocks}). As shown in section \ref{sec:moduli}, it is manifest that the functions resulting from SFT calculations are svMPLs. What remains unexplained are further assumptions regarding whether the result can be expressed in svMPLs of a certain specific weight (what is manifest is only the maximal possible weight at a given order in the curvature expansion).

\section*{Acknowledgments}
We thank Fernando Alday, Nathan Berkovits, Shai Chester, Manki Kim, Shota Komatsu, David Kutasov, Martin Schnabl, Shivansh Tomar, and Jakub Vo\v{s}mera for discussions. We also thank Xi Yin for discussions, encouragement and collaboration at the early stages of this work. JS thanks the Institute of Physics of the Czech Academy of Sciences for hospitality during the completion of this work. JS and JG acknowledge the support of the International Centre for Theoretical Sciences (ICTS), Bengaluru, for participating in the program Worldsheet String Theory and String Field Theory that took place during the course of this work. JG and RSP thank the Institut d'\'Etudes Scientifiques de Cargèse during the ``Advanced Summer School in Quantum Field Theory and Quantum Gravity'' for hospitality during part of the course of this work. MC is supported by the Simons Collaboration on Global Categorical Symmetries. JG is supported by FAPESP grants 2022/04105-0 and 2024/00082-1. RSP is supported by FAPESP grant 2022/05236-1. The work of JS is supported by DOE grant DE-SC0007870.

We acknowledge the use of Opus 5.5 (Anthropic) and GPT 6.1, Astra 6.2, and Astra 6.3 (OpenAI) in the following tasks:
\begin{enumerate}
\item Performing worldsheet CFT computations, which were independently verified using \StringCode; the code that produces every worldsheet CFT computation in this paper is available in the \StringCode\ repo \cite{StringCode} at \href{https://github.com/jscheinpflug/string-code/tree/application/AdS-boundary-correlators-from-SFT}{\texttt{application/\allowbreak AdS-boundary-correlators-from-SFT}}.
\item Post-processing and LaTeX-typesetting lengthy \StringCode\ output.
\item Checking the consistency of SFT and AdS conventions used in this work.
\item Assisting with justifying why the subtractions in $\tilde G_{4,5,6}$, which were initially guessed by the authors, are valid from an SFT perspective, leading in particular to \eqref{eqn:subtractionDifferencefinalExp}.
\item Planning and performing numerical computations described in section \ref{sec:numericalEvaluation} and appendix \ref{app:numericsDetails}, and producing the resulting Figures \ref{fig:HR36} and \ref{fig:KonishiFit}; also proposing the strategy of removing double-trace contributions using \eqref{eqn:doubleTraceRemover}.
\item Performing the conformal block expansion in section~\ref{sec:blocks} and writing its sketch which was modified by the authors.
  \item Drawing Figure~\ref{fig:witten} and sketching appendices~\ref{app:conv} and~\ref{app:sft} as in the above point.
\end{enumerate}

\appendix
\addtocontents{toc}{\protect\vspace{6pt}\protect\noindent\textbf{Appendix}\protect\par}
\section{Worldsheet conventions}\label{app:conv}
We now state our worldsheet SCFT conventions for Type IIB on Euclidean $\mathbb{R}^{10}$. Its worldsheet fields are $X^\mu$, $\psi^\mu$, $\bar\psi^\mu$, the bosonic ghosts $b,c,\bar b,\bar c$ and the superghosts $\beta=\partial\xi\,e^{-\phi}$, $\gamma=\eta\,e^{\phi}$ with their antiholomorphic counterparts. The conventions are those of \cite{Sen:2024nfd,Cho:2025coy,Cho:2026kue}, obtained from \cite{Polchinski:1998rr} by
\ie\label{ws:rescale}
\beta\to-\tfrac12\beta,\qquad\gamma\to2\gamma,\qquad\xi\to\tfrac12\xi,\qquad\eta\to2\eta,\qquad\psi^\mu\to-\tfrac i{\sqrt2}\,\psi^\mu.
\fe
Working in an $\alpha' = 1$ convention, we normalize the above fields so that
\ie\label{ws:ope}
&X^\mu(z)X^\nu(w)\sim-\tfrac12\delta^{\mu\nu}\log|z-w|^2,&&\psi^\mu(z)\psi^\nu(w)\sim-\frac{\delta^{\mu\nu}}{2(z-w)},
\\
&c(z)b(w)\sim\frac1{z-w},&&\eta(z)\xi(w)\sim\frac1{z-w},
\\
&\partial\phi(z)\partial\phi(w)\sim-\frac1{(z-w)^2},&&e^{q\phi}(z)\,e^{q'\phi}(w)\sim(z-w)^{-qq'}e^{(q+q')\phi}(w),
\fe
and the same in the antiholomorphic sector. The matter stress tensor and supercurrent then take the form
\ie\label{ws:TG}
T_m=-\partial X_\mu\partial X^\mu+\psi_\mu\partial\psi^\mu,\qquad G_m=-\psi_\mu\partial X^\mu .
\fe

It will be convenient for the purposes of bosonization to define the complex basis $\psi^{(+\ell)} \equiv (\psi^{2\ell-1}+i\psi^{2\ell})/\sqrt2$ and $\psi^{(-\ell)} \equiv (\psi^{2\ell-1}-i\psi^{2\ell})/\sqrt2$, $\ell=1,\dots,5$, in which $\delta^{(+\ell)(-m)}=\delta_{\ell m}$ in \eqref{ws:ope}. The gamma matrices below carry vector indices in this basis as well.

With $H_\ell(z)H_m(w)\sim-\delta_{\ell m}\log(z-w)$ and $\phi(z)\phi(w)\sim-\log(z-w)$, the fermions $\psi^{(\pm\ell)}$ and the superghost $\phi$ will be bosonized into the following system of bosons
\ie\label{ws:lattice}
&V_Q=c_Q\,e^{i\lambda\cdot H+q\phi},\qquad Q=(\lambda;q)\in\Gamma_{5,1},
\\
&\Gamma_{5,1}=\Big\{(\lambda;q)\in\mathbb Z^6\cup(\mathbb Z+\tfrac12)^6:\ \textstyle\sum_\ell\lambda_\ell+q\in2\mathbb Z\Big\},
\fe
with $\langle Q,Q'\rangle=\lambda\cdot\lambda'-qq'$ \cite{Kostelecky:1986xg}. The condition $\sum_\ell\lambda_\ell+q\in2\mathbb Z$ is the GSO projection. We use the cocycle factors $c_Q$ of \cite{Yin:Foundations}, which are fixed by
\ie\label{ws:cocycle}
&\Big\langle\prod_iV_{Q_i}(z_i)\Big\rangle=\prod_{i<j}\epsilon(Q_i,Q_j)\,z_{ij}^{\langle Q_i,Q_j\rangle}\quad\Big(\textstyle\sum_iQ_i=(0;-2)\Big),
\\
&\epsilon(Q,Q')=\exp\Big(i\pi\sum_{r,p=1}^6x_{rp}\,Q^rQ'^p\Big),\qquad(Q^1,\dots,Q^6)=(q,\lambda_1,\dots,\lambda_5),
\fe
and zero otherwise, with $z_{ij} \equiv z_i-z_j$ and $x_{rp}=-x_{pr}$, $x_{r1}=\frac12$ for $r>1$, $x_{rp}=\frac12(-1)^{rp}$ for $r>p\geq2$.
Writing $V_Q(z)V_{Q'}(w)=\epsilon(Q,Q')(z-w)^{\langle Q,Q'\rangle}V_{Q+Q'}(w)+\cdots$, it follows that $V_Q$ is Grassmann odd if and only if $\langle Q,Q\rangle$ is odd.

Let $(e_\ell)_m=\delta_{\ell m}$, let $s_\alpha$, $\alpha=1,\dots,16$, be the elements of $\{\pm\frac12\}^5\subset\mathbb R^5$ with an even number of negative entries, and $Q_{\pm\ell}=(\pm e_\ell;-1)$ and $Q_\alpha=(s_\alpha;-\frac12)$. We set $e^{-\phi}\psi^{(\pm\ell)}=\frac i{\sqrt2}V_{Q_{\pm\ell}}$, $e^{-\frac12\phi}S^\alpha=V_{Q_\alpha}$ and $e^{-\frac32\phi}S_\alpha=i\,V_{(-s_\alpha;-\frac32)}$. The other pictures follow from $e^{n\phi}(z)\,e^{q\phi}A(w)=(z-w)^{-nq}e^{(q+n)\phi}A(w)+\cdots$, $n\in2\mathbb Z$, which gives
\ie\label{ws:dictionary}
&e^{q\phi}\psi^{(\pm\ell)}=\frac{(-i)^q}{\sqrt2}\,V_{(\pm e_\ell;q)},&&e^{n\phi}=V_{(0;n)},
\\
&e^{(q-\frac12)\phi}S^\alpha=(-i)^{q/2}\,V_{(s_\alpha;q-\frac12)},&&e^{(q+\frac12)\phi}S_\alpha=-\,i^{q/2}\,V_{(-s_\alpha;q+\frac12)},
\fe
with $q$ odd and $n$ even in the first line and $q$ even in the second. These are precisely the pictures at which the vectors lie in $\Gamma_{5,1}$, so the GSO projection keeps these operators, and all powers of $i$ are integer. The first two are Grassmann even and the spin fields odd. Composites, such as products of several fermions, $\partial H_\ell$ and excited spin fields, are the OPE coefficients $\{AB\}_n(w)=\oint_w\frac{\dd z}{2\pi i}(z-w)^{n-1}A(z)B(w)$ of these, read off from the expansion of $V_Q(z)V_{Q'}(w)$ in $z-w$. For example, for $\ell\neq m$,
\ie\label{ws:examples}
&\big\{e^{-\phi}\psi^{(+\ell)}\,e^{-\phi}\psi^{(+m)}\big\}_1=-\tfrac12\,\epsilon(Q_{+\ell},Q_{+m})\,V_{Q_{+\ell}+Q_{+m}},
\\
&\big\{e^{-\phi}\psi^{(+\ell)}\,e^{\phi}\psi^{(-\ell)}\big\}_{-1}=\tfrac12\big(i\partial H_\ell-\partial\phi\big).
\fe

In order to go from the conventions above to those of \StringCode\ \cite{StringCode}, which we use for verification, note that there is a simple map between the fields above and those of \StringCode. For example, one has
\ie\label{ws:stringcode}
&\big(e^{-\frac12\phi}S^\alpha\big)(z)=\mathsf S(s_\alpha,-\tfrac12;z),&&\big(e^{-\phi}\psi^{2\ell-1}\big)(z)=\mathsf P(\ell,-1;z),
\\
&\big(e^{-\frac32\phi}S_\alpha\big)(z)=i\,\mathsf S(-s_\alpha,-\tfrac32;z),&&\big(e^{-\phi}\psi^{2\ell}\big)(z)=-\mathsf P(\ell+5,-1;z),
\\
&\big(e^{\frac12\phi}S_\alpha\big)(z)=-\mathsf S(-s_\alpha,\tfrac12;z),&&\big(e^{\phi}\psi^{2\ell-1}\big)(z)=-\mathsf P(\ell,1;z),
\\
&&&\big(e^{\phi}\psi^{2\ell}\big)(z)=\mathsf P(\ell+5,1;z),
\fe
where $\mathsf S(s,q;z)$ and $\mathsf P(\mu,q;z)$ stand for the \StringCode\ spin field and fermion as in
\ie
&\mathsf S(s_\alpha,q;z)\equiv\mathtt{S}\big[\{s_\alpha,\text{``chiral''}\},q,\{\},0,z\big],\quad\mathsf S(-s_\alpha,q;z)\equiv\mathtt{S}\big[\{-s_\alpha,\text{``antichiral''}\},q,\{\},0,z\big],
\\
&\mathsf P(\mu,q;z)\equiv\mathtt{R}\big[\mathtt{exp}\phi\mathtt{f}[q,z],\psi[\mu,0,z]\big].
\fe

The anti-chiral spin fields $S_\alpha$ and the chiral spin fields $S^\alpha$ are assembled into the Dirac spinor $S_A=(S_\alpha,S^\alpha)$. In this basis the ten-dimensional gamma matrices and the charge conjugation matrix are
\ie\label{gamma:blocks}
(\Gamma^\mu)_A{}^B=\begin{pmatrix}0&(L^\mu)_{\alpha\beta}\\(U^\mu)^{\alpha\beta}&0\end{pmatrix},\qquad C_{AB}=\begin{pmatrix}0&\delta_\alpha{}^\beta\\-\delta^\alpha{}_\beta&0\end{pmatrix},
\fe
where the $16\times16$ blocks are symmetric and obey $L^\mu U^\nu+L^\nu U^\mu=U^\mu L^\nu+U^\nu L^\mu=2\delta^{\mu\nu}$. They are defined by the three-point functions \eqref{corr:psiSS} and \eqref{corr:psiSL}, which by \eqref{ws:cocycle} and \eqref{ws:dictionary} give
\begin{equation}\label{gamma:cocycle}
(U^{(\pm\ell)})^{\alpha\beta}=-\sqrt2\,\epsilon(Q_{\pm\ell},Q_\alpha)\,\epsilon(Q_{\pm\ell},Q_\beta)\,\epsilon(Q_\alpha,Q_\beta)\,\delta_{Q_{\pm\ell}+Q_\alpha+Q_\beta,(0;-2)},
\end{equation}
with $U^{2\ell-1}=(U^{(+\ell)}+U^{(-\ell)})/\sqrt2$, $U^{2\ell}=-i(U^{(+\ell)}-U^{(-\ell)})/\sqrt2$. Explicitly, label the rows and columns by $|s_\alpha\rangle=|s_{\alpha,1}\rangle\otimes\cdots\otimes|s_{\alpha,5}\rangle\in(\mathbb C^2)^{\otimes5}$, with $|{+}\frac12\rangle,|{-}\frac12\rangle$ the basis of $\mathbb C^2$ on which $\tau_1=\big(\begin{smallmatrix}0&1\\1&0\end{smallmatrix}\big)$, $i\tau_2=\big(\begin{smallmatrix}0&1\\-1&0\end{smallmatrix}\big)$ and $\tau_3=\big(\begin{smallmatrix}1&0\\0&-1\end{smallmatrix}\big)$ act. Then in this basis, we have $(U^\mu)^{\alpha\beta}=\langle s_\alpha|U^\mu|s_\beta\rangle$ with
\begin{equation}\label{gamma:explicit}
\begin{aligned}
&U^1=\tau_3\otimes\tau_1\otimes\tau_1\otimes\tau_1\otimes\tau_1,&&U^2=i\,\mathbf 1\otimes\tau_1\otimes\tau_1\otimes\tau_1\otimes\tau_1,
\\
&U^3=-\tau_1\otimes\mathbf 1\otimes i\tau_2\otimes\tau_1\otimes i\tau_2,&&U^4=-i\,\tau_1\otimes\tau_3\otimes i\tau_2\otimes\tau_1\otimes i\tau_2,
\\
&U^5=-\tau_1\otimes\tau_1\otimes\mathbf 1\otimes i\tau_2\otimes i\tau_2,&&U^6=-i\,\tau_1\otimes\tau_1\otimes\tau_3\otimes i\tau_2\otimes i\tau_2,
\\
&U^7=-\tau_1\otimes i\tau_2\otimes\tau_1\otimes\mathbf 1\otimes i\tau_2,&&U^8=-i\,\tau_1\otimes i\tau_2\otimes\tau_1\otimes\tau_3\otimes i\tau_2,
\\
&U^9=\tau_1\otimes\tau_1\otimes\tau_1\otimes\tau_1\otimes\mathbf 1,&&U^{10}=i\,\tau_1\otimes\tau_1\otimes\tau_1\otimes\tau_1\otimes\tau_3,
\end{aligned}
\end{equation}
and $L^{2\ell-1}=U^{2\ell-1}$, $L^{2\ell}=-U^{2\ell}$.

With $\tr$ the trace over the spinor indices and $F$ the five-form bispinor of \eqref{eqn:flux},
\begin{align}
&\tr\big(U^\mu L^\rho U^\nu L^\sigma\big)=16\big(\delta^{\mu\rho}\delta^{\nu\sigma}-\delta^{\mu\nu}\delta^{\rho\sigma}+\delta^{\mu\sigma}\delta^{\nu\rho}\big),\label{cliff:trace4}
\\
&U^\mu L^aU^bL_\mu=4\delta^{ab}+6U^aL^b,\label{cliff:contract4}
\\
&L^\mu U^aL^bU^cL_\mu=-2L^cU^bL^a-6L^aU^bL^c,\label{cliff:contract5}
\\
&\tr\big(F^TU_\mu FU_\nu\big)=16\big(\delta_\mu^a\delta_\nu^b\,\delta_{ab}-\delta_\mu^I\delta_\nu^J\,\delta_{IJ}\big),\label{cliff:flux}
\\
&U^\mu FU_\mu=0,\label{cliff:fluxContract}
\\
&\tr\big(F^TU_\mu L^\nu U_\rho\big)=0,\label{cliff:fluxOdd}
\\
&L^6U^7L^8U^9L^{10}=-i\,L^1U^2L^3U^4L^5 .\label{cliff:dual}
\end{align}
Since the Clifford relations below \eqref{gamma:blocks} are symmetric under $L\leftrightarrow U$, \eqref{cliff:contract4} and \eqref{cliff:contract5} also hold with $L$ and $U$ exchanged. Longer contractions reduce to these by the same relations, which also give $U^\mu L_\mu=10$ and $U^\mu L^aU_\mu=-8U^a$.

For $|A\rangle=A(0)|0\rangle$ and $|B\rangle=B(0)|0\rangle$ the BPZ inner product is
\ie\label{eqn:bpz}
\langle\langle A|B\rangle\equiv\lim_{z\to0}\big\langle I\circ A(z)\,B(0)\big\rangle,\qquad I(z)=\frac1z,
\fe
with $I\circ A$ the conformal transform of $A$, e.g.\ $I\circ A(z)=(-z^{-2})^h(-\bar z^{-2})^{\bar h}A(1/z)$ for a primary of weights $(h,\bar h)$. Sphere correlators are normalized by the matrix element that saturates the zero-modes of $c$ and $\bar c$ and the background charge of $\phi$ and $\bar\phi$,
\begin{equation}\label{corr:sphere}
\langle\langle k|\,c_{-1}\bar c_{-1}c_0\bar c_0c_1\bar c_1\,e^{-2\phi}(0)e^{-2\bar\phi}(0)\,|k'\rangle=C_{S^2}\,(2\pi)^{10}\delta^{10}(k+k'),\qquad C_{S^2}=\frac1{2^8\pi^7},
\end{equation}
with $|k\rangle=e^{ik\cdot X}(0)|0\rangle$. The value of $C_{S^2}$ is fixed by the normalization of the action \eqref{eqn:action}, appendix \ref{app:normalization}. The correlator of $c$-ghosts is then
\begin{equation}\label{corr:ghost}
\big\langle c(z_1)c(z_2)c(z_3)\,\bar c(\bar z_1)\bar c(\bar z_2)\bar c(\bar z_3)\big\rangle=-C_{S^2}\,|z_{12}z_{13}z_{23}|^2.
\end{equation}

For normal-ordered profiles $P_a(X)$, with $\partial_a=\partial/\partial X_a$ and $x_0$ the zero-mode,
\begin{equation}\label{corr:X}
\Big\langle\prod_aP_a(X)(z_a)\Big\rangle=\int\dd^{10}x_0\prod_{a<b}|z_{ab}|^{-\partial_a\cdot\partial_b}\,\Big[\prod_aP_a(X_a)\Big]_{X_a=x_0}.
\end{equation}
Correlators with derivatives of $X$ follow by differentiation with respect to the $z_a$, and $\int\dd^{10}x_0$ is the $(2\pi)^{10}\delta^{10}(\sum k)$ of \eqref{corr:sphere}.
From \eqref{ws:cocycle} and \eqref{ws:dictionary}, and the same in the antiholomorphic sector,
\begin{align}
&\big\langle e^{-\phi}\psi^\mu(z_1)\,e^{-\phi}\psi^\nu(z_2)\big\rangle=\frac{\delta^{\mu\nu}}{2z_{12}^2},\label{corr:psipsi}
\\
&\big\langle e^{-\frac12\phi}S^\alpha(z_1)\,e^{-\frac32\phi}S_\beta(z_2)\big\rangle=\frac{\delta^\alpha{}_\beta}{z_{12}^2},\label{corr:psiS}
\\
&\big\langle e^{-\phi}\psi^\mu(z_1)\,e^{-\frac12\phi}S^\alpha(z_2)\,e^{-\frac12\phi}S^\beta(z_3)\big\rangle=-\frac i2\,\frac{(U^{\mu})^{\alpha\beta}}{z_{12}z_{13}z_{23}},\label{corr:psiSS}
\\
&\big\langle e^{-\phi}\psi^\mu(z_1)\,e^{\frac12\phi}S_\alpha(z_2)\,e^{-\frac32\phi}S_\beta(z_3)\big\rangle=-\frac i2\,\frac{(L^{\mu})_{\alpha\beta}}{z_{13}^2},\label{corr:psiSL}
\\
&\big\langle e^{-\frac12\phi}S^\alpha(z_1)\,e^{-\frac12\phi}S^\beta(z_2)\,e^{-\frac12\phi}S^\gamma(z_3)\,e^{-\frac12\phi}S^\delta(z_4)\big\rangle
\nonumber\\
&\qquad=-\frac{(U^\mu)^{\alpha\beta}(U_\mu)^{\gamma\delta}z_{14}z_{23}-(U^\mu)^{\alpha\delta}(U_\mu)^{\beta\gamma}z_{12}z_{34}}{2\,z_{12}z_{13}z_{14}z_{23}z_{24}z_{34}},\label{corr:fourS}
\\
&\Big\langle J^{\rho\mu}(w)\prod_iA_i(z_i)\Big\rangle=\sum_i\frac1{w-z_i}\Big\langle\cdots\big(T^{\rho\mu}A_i\big)(z_i)\cdots\Big\rangle,\label{corr:ward}
\end{align}
with $J^{\rho\mu}=-2\psi^\rho\psi^\mu$, $\Sigma^{\rho\mu}=\frac14(U^\mu L^\rho-U^\rho L^\mu)$, and $T^{\rho\mu}$ acting on the insertions $e^{q\phi}S^\alpha$, $e^{q\phi}S_\alpha$ and $e^{q\phi}\psi^\nu$ as $(\Sigma^{\rho\mu})^\alpha{}_\gamma\,e^{q\phi}S^\gamma$, $-(\Sigma^{\rho\mu})^\gamma{}_\alpha\,e^{q\phi}S_\gamma$ and $\delta^{\mu\nu}e^{q\phi}\psi^\rho-\delta^{\rho\nu}e^{q\phi}\psi^\mu$. Finally,
\begin{equation}\label{corr:sixS}
\begin{aligned}
&\Big\langle\prod_{i=1}^5e^{-\frac12\phi}S^{\alpha_i}(z_i)\,e^{\frac12\phi}S_\beta(z_6)\Big\rangle
\\
&\quad=\bigg[\delta^{\alpha_5}{}_\beta(U^\mu)^{\alpha_1\alpha_2}(U_\mu)^{\alpha_3\alpha_4}\Big(\frac{10}{z_{12}z_{13}z_{14}z_{25}z_{35}}-\frac5{z_{12}z_{13}z_{24}z_{34}z_{65}}\Big)
\\
&\qquad-(U^\mu)^{\alpha_1\alpha_2}(U^\nu)^{\alpha_3\alpha_4}(U_{[\mu}L_{\nu]})^{\alpha_5}{}_\beta\,\frac1{z_{12}z_{13}z_{15}z_{34}}\Big(\frac{12}{z_{24}}+\frac{10}{z_{45}}\Big)\bigg]_{[12345]},
\end{aligned}
\end{equation}
where $[\cdots]_{[12345]}$ antisymmetrizes, with unit weight, in the labels $1,\dots,5$ carried by the $\alpha_i$ and the $z_i$ together, and $U_{[\mu}L_{\nu]}=\frac12(U_\mu L_\nu-U_\nu L_\mu)$. Similarly,
\begin{equation}\label{corr:psiSfive}
\begin{aligned}
&\Big\langle e^{-\phi}\psi^\mu(z_1)\prod_{i=2}^4e^{-\frac12\phi}S^{\alpha_i}(z_i)\,e^{\frac12\phi}S_\beta(z_5)\Big\rangle
\\
&\quad=\frac i2\bigg[(U^\mu)^{\alpha_2\alpha_3}\delta^{\alpha_4}{}_\beta\Big(\frac{3z_{15}}{z_{12}z_{13}z_{14}z_{23}z_{45}}+\frac1{z_{12}z_{14}z_{23}z_{34}}\Big)+\frac{(U_\nu)^{\alpha_2\alpha_3}(U^{[\nu}L^{\mu]})^{\alpha_4}{}_\beta}{z_{13}z_{14}z_{23}z_{24}}\bigg]_{[234]},
\end{aligned}
\end{equation}
with $[\cdots]_{[234]}$ the same antisymmetrization in the labels $2,3,4$.

With contours counterclockwise in $z$, $Q=\oint\frac{\dd z}{2\pi i}\,j_B(z)-\oint\frac{\dd\bar z}{2\pi i}\,\bar j_B(\bar z)$, with
\ie\label{eqn:brst}
j_B=c\,T_m-e^{\phi}\eta\,G_m+bc\partial c+c\big(-\eta\partial\xi-\tfrac12\partial\phi\partial\phi-\partial^2\phi\big)-\tfrac14\,b\,e^{2\phi}\eta\partial\eta,
\fe
and $\bar j_B$ its antiholomorphic counterpart. The PCO and its zero-modes in the local coordinate $y$ of a state are
\ie\label{eqn:pco}
\cX=\{Q,\xi\}&=c\,\partial\xi+e^\phi G_m-\tfrac14\partial\eta\,e^{2\phi}b-\tfrac14\partial(\eta e^{2\phi}b),
\\
\cX_0&=\oint\frac{\dd y}{2\pi i\,y}\,\cX(y),\qquad\bar\cX_0=-\oint\frac{\dd\bar y}{2\pi i\,\bar y}\,\bar\cX(\bar y).
\fe
With $\Box=\partial_\mu\partial^\mu$, and the same in the antiholomorphic sector,
\begin{align}
&Q\cdot f(X)\,c\,e^{-\phi}\psi^\mu=\tfrac14\Box f(X)\,c\partial c\,e^{-\phi}\psi^\mu-\tfrac14\partial^\mu f(X)\,c\eta,\label{brst:NSNS}
\\
&Q\cdot f(X)\,c\partial c\,e^{-\phi}\psi^\mu=\tfrac14\partial^\mu f(X)\,c\partial c\,\eta,
\\
&Q\cdot f(X)\,c\,e^{-2\phi}\partial\xi=\tfrac14\Box f(X)\,c\partial c\,e^{-2\phi}\partial\xi-\tfrac12\partial_\mu f(X)\,c\,e^{-\phi}\psi^\mu,\label{brst:xi}
\\
&Q\cdot f(X)\,c\partial c\,e^{-2\phi}\partial\xi=-\tfrac12f(X)\,c\eta+\tfrac12\partial_\mu f(X)\,c\partial c\,e^{-\phi}\psi^\mu,
\\
&Q\cdot f(X)\,c\eta=\tfrac14\Box f(X)\,c\partial c\,\eta,\qquad Q\cdot f(X)\,c\partial c\,\eta=0,
\\
&Q\cdot f(X)\,c\,e^{-\frac12\phi}S^\alpha=\tfrac14\Box f(X)\,c\partial c\,e^{-\frac12\phi}S^\alpha-\tfrac i4(U^\kappa)^{\alpha\beta}\partial_\kappa f(X)\,c\eta\,e^{\frac12\phi}S_\beta,\label{brst:RR}
\\
&Q\cdot f(X)\,c\partial c\,e^{-\frac12\phi}S^\alpha=\tfrac i4(U^\kappa)^{\alpha\beta}\partial_\kappa f(X)\,c\partial c\,\eta\,e^{\frac12\phi}S_\beta+\tfrac14f(X)\,c\eta\partial\eta\,e^{\frac32\phi}S^\alpha,
\\
&Q\cdot f(X)\,c\,e^{-\frac32\phi}S_\alpha=\tfrac14\Box f(X)\,c\partial c\,e^{-\frac32\phi}S_\alpha,\qquad Q\cdot f(X)\,c\partial c\,e^{-\frac32\phi}S_\alpha=0,
\end{align}
and
\begin{align}
&\cX_0\cdot f(X)\,c\,e^{-\phi}\psi^\mu=c\big(-\tfrac12f(X)\,\partial X^\mu-\tfrac12\partial_\nu f(X)\,\psi^\nu\psi^\mu+\tfrac14\partial^\mu f(X)\,\partial\phi\big)-\tfrac14f(X)\,\eta\,e^{\phi}\psi^\mu,\label{pco:NS}
\\
&\cX_0\cdot c\,e^{-\frac12\phi}S^\alpha=-\tfrac i2\,(U^\kappa)^{\alpha\beta}\,c\,\partial X_\kappa\,e^{\frac12\phi}S_\beta-\tfrac14\big(2\partial\eta+\eta bc+2\eta\partial\phi\big)e^{\frac32\phi}S^\alpha,\label{pco:R}
\\
&\cX_0\cdot f(X)\,c\,e^{-\frac32\phi}S_\alpha=-\tfrac i4\,(L^\kappa)_{\alpha\beta}\,\partial_\kappa f(X)\,c\,e^{-\frac12\phi}S^\beta,\label{pco:R32}
\\
&\cX_0\cdot f(X)\,c\partial c\,e^{-\frac32\phi}S_\alpha=-\tfrac i4\,(L^\kappa)_{\alpha\beta}\,\partial_\kappa f(X)\,c\partial c\,e^{-\frac12\phi}S^\beta-\tfrac14f(X)\,c\eta\,e^{\frac12\phi}S_\alpha.\label{pco:R32ccd}
\end{align}

\section{Classical closed superstring field theory}\label{app:sft}

This appendix collects the definitions of classical closed superstring field theory \cite{Zwiebach:1992ie,Sen:2014dqa,Sen:2015hha,Sen:2015hia,Sen:2015uaa,deLacroix:2017lif,Sen:2024nfd, Yin:Foundations} used in the main text, in the conventions and notation of \cite{Yin:Foundations}, and derives the normalization of the classical SFT action.

\subsection{General construction of closed superstring field theory}\label{app:sftGeneral}

\subsubsection{Punctured spheres and the string form}

Let $\mathcal M_n$ be the moduli space of $n$-punctured spheres and $\mathcal P_n\to\mathcal M_n$ the (infinite-dimensional) fiber bundle whose fiber over a point of $\mathcal M_n$, i.e.\ a sphere $\Sigma$ with punctures $z_1,\dots,z_n$, is the space of choices of a local coordinate $w_i$ on a disc $D_i\subset\Sigma$ around each puncture $z_i$, specified by its transition map to the coordinate $z$ of the sphere,
\ie\label{eqn:section}
z=f_i(w_i)=\sum_{m\geq0}f_{i,m}w_i^m,\qquad f_{i,0}=z_i,
\fe
with $1/f_i$ in place of $f_i$ for a puncture at infinity. We call $|f_{i,1}|$ the mapping radius. $[\Psi(0)]^{f_i}$ denotes $\Psi(0)$ transformed by $f_i$,
\ie\label{eqn:polyInput}
&\big[\Psi(0)\big]^{f_i}=e^{z_iL_{-1}}f_{i,1}^{L_0}\exp\Big(\sum_{n\geq1}v_nL_n\Big)\Psi(0),
\\
&f_i(w_i)=z_i+f_{i,1}\exp\Big(\sum_{n\geq1}v_nw_i^{n+1}\partial_{w_i}\Big)w_i,
\fe
and the same antiholomorphically. For a string field annihilated by the $L_{n\geq1}$ and $\bar L_{n\geq1}$ it reduces to $e^{z_iL_{-1}}e^{\bar z_i\bar L_{-1}}|f_{i,1}|^{L_0^+}\Psi(0)$, which depends on $f_i$ only through $z_i$ and the mapping radius. The bundle $\mathcal Q_n\to\mathcal P_n$ adds as fiber coordinates the locations $x_1,\dots,x_{d_o}$ of the holomorphic PCOs and $\bar x_1,\dots,\bar x_{\bar d_o}$ of the antiholomorphic ones, so that $\mathcal Q_n\to\mathcal M_n$ is a fiber bundle with fiber the local coordinates and PCO locations, with $d_o=n_{\rm NS}+\frac12n_{\rm R}-2$ for $n_{\rm NS}$ NS and $n_{\rm R}$ R punctures in the holomorphic sector and the same for $\bar d_o$. $\widehat{\mathcal Q}_n\to\mathcal M_n$ is its quotient by the phase rotations $f_i(w_i)\sim f_i(e^{i\alpha_i}w_i)$ of the fibers.

For string fields $\underline\Psi=\Psi_1\otimes\cdots\otimes\Psi_n$,
\ie\label{eqn:Omega}
\Omega[\underline\Psi]&=\Big\langle e^{\cB}\prod_a\big[\cX(x_a)-\dd\xi(x_a)\big]\prod_{\bar a}\big[\bar\cX(\bar x_{\bar a})-\dd\bar\xi(\bar x_{\bar a})\big]\prod_{i=1}^n\big[\Psi_i(0)\big]^{f_i}\Big\rangle,
\\
\cB&=-\sum_{i=1}^n\oint_{\partial D_i}\Big(\frac{\dd z}{2\pi i}\,\delta f_i(w_i)\,b(z)-\frac{\dd\bar z}{2\pi i}\,\delta\bar f_i(\bar w_i)\,\bar b(\bar z)\Big),
\fe
with $\delta f_i(w_i)=\sum_{m\geq0}\dd f_{i,m}w_i^m$, is a differential form on $\mathcal Q_n$. It descends to $\widehat{\mathcal Q}_n$, i.e.\ it is the pullback of a form on $\widehat{\mathcal Q}_n$, because $L_0^-\Psi_i=0$ makes it invariant under the phase rotations and $b_0^-\Psi_i=0$ makes it vanish on their generators, and $\Omega[Q\underline\Psi]=-\dd\Omega[\underline\Psi]$.

\subsubsection{String vertices and brackets}\label{app:stringVerticesBrackets}

The $n$-string vertex $\Upsilon_n$, $n\geq3$, is a $(2n-6)$-dimensional chain in $\widehat{\mathcal Q}_n$, symmetric under the exchange of punctures of the same type. It consists of sections over regions of $\mathcal M_n$, on which the PCOs avoid each other and the punctures, and of vertical segments, on which a PCO moves at fixed modulus \cite{Sen:2015hia}. Near each degeneration the PCO locations are fixed by the two lower point vertices in \eqref{eqn:masterEq} (with an extra $\cX_0$ for R plumbing), which together with the symmetry of $\Upsilon_n$ under the exchange of punctures of the same type generally forces the section to be discontinuous. Where it jumps from PCO location $x$ to $x'$, a vertical segment joins the two, so that $\partial\Upsilon_n$ is only the boundary in \eqref{eqn:masterEq}, and the $-\dd\xi$ term of \eqref{eqn:Omega} integrates to $\xi(x)-\xi(x')$ on it. $\Upsilon_n$ obeys the geometric master equation
\ie\label{eqn:masterEq}
-\partial\Upsilon_n=\frac12\sum_{\substack{\mathcal A\sqcup\mathcal B=\{1,\dots,n\}\\|\mathcal A|,|\mathcal B|\geq2}}\widehat{\widehat\varrho\,}\!_{\mathcal A,\mathcal B}\big(\widetilde\Upsilon_{|\mathcal A|+1}\times\widetilde\Upsilon_{|\mathcal B|+1}\times\{q:|q|=1\}\big),
\fe
where $\widehat{\widehat\varrho\,}\!_{\mathcal A,\mathcal B}$ sews a sphere carrying the punctures $\mathcal A$ to one carrying $\mathcal B$ by the plumbing fixture $w'=q/w$, keeps their PCOs and adds $\cX_0$ ($\bar\cX_0$) when the sewn punctures are R in the holomorphic (antiholomorphic) sector, and $\widetilde\Upsilon$ is a lift of $\Upsilon$ to $\mathcal Q$.

The string vertex and the string bracket are
\ie\label{eqn:bracketsDef}
\{\Psi_1\otimes\cdots\otimes\Psi_n\}&=-\frac1{(-2\pi i)^{n-3}}\int_{\Upsilon_n}\Omega[\underline\Psi],
\\
\langle\langle\Phi|c_0^-|[\Psi_2\otimes\cdots\otimes\Psi_n]\rangle&=\{\cG\Phi\otimes\Psi_2\otimes\cdots\otimes\Psi_n\}\qquad\forall\,\Phi\in\tilde{\mathcal H}_0.
\fe
$\Omega[Q\underline\Psi]=-\dd\Omega[\underline\Psi]$ and \eqref{eqn:masterEq} give, for Grassmann-even $\Psi$, the $L_\infty$ relations
\ie\label{eqn:Linfty}
Q[\Psi^{\otimes n}]+n\,[Q\Psi\otimes\Psi^{\otimes(n-1)}]+\sum_{m=2}^{n-1}\binom nm\big[[\Psi^{\otimes m}]\otimes\Psi^{\otimes(n-m)}\big]=0,
\fe
so \eqref{eqn:EOM} is consistent and \eqref{eqn:action} is invariant under $\delta_\Lambda\Psi=Q\Lambda+\sum_{n\geq1}\frac1{n!}[\Psi^{\otimes n}\otimes\Lambda]$ \cite{Yin:Foundations}.

The chains $\Upsilon_n$, i.e.\ the local coordinates including the stub and the PCO locations, are choices. Different choices are related by field redefinitions, and on-shell quantities do not depend on them \cite{Hata:1993gf,Sen:2024nfd,Yin:Foundations}.

\subsubsection{Propagator and massless effective vertices}\label{sec:SFTpropagatorderivation}

In Siegel gauge, $b_0^+\Psi=0$, amplitudes are sums of trees of string vertices joined by the propagator $h_0=b_0^+/L_0^+$. A propagator is the plumbing fixture with $|q|\leq1$, and the normalization of \eqref{eqn:bracketsDef} is such that it enters with the measure $\dd^2q/\pi$,
\ie\label{eqn:plumbingNorm}
\int_{|q|\leq1}\frac{\dd^2q}{\pi|q|^2}\,q^{L_0}\bar q^{\bar L_0}=\frac2{L_0^+}\,\delta_{L_0,\bar L_0}.
\fe

The effective vertex $\{A_1\otimes\cdots\otimes A_n\}'$ is the vertex $\{A_1\otimes\cdots\otimes A_n\}$ plus all Feynman diagrams built with lower-point vertices on the $A_1,\dots,A_n$, whose internal lines are the propagators $h_0\bar\bP$, each with a minus sign,
\ie\label{eqn:effDef}
\{A_1\otimes\cdots\otimes A_n\}'=\sum_{\text{trees }T}(-1)^{e(T)}\,\{A_1\otimes\cdots\otimes A_n\}_T,
\fe
where $T$ runs over the trees with $n$ leaves labelled $1,\dots,n$ and internal vertices of valence at least three, $e(T)$ is the number of internal lines of $T$, and $\{A_1\otimes\cdots\otimes A_n\}_T$ is obtained by attaching $A_i$ to leaf $i$, placing a string vertex at one internal vertex and string brackets at the others, and joining them by $h_0\bar\bP$ along the internal lines. The tree without internal lines gives the vertex itself. For three and four inputs
\ie\label{eqn:eff4}
\{A_1\otimes A_2\otimes A_3\}'&=\{A_1\otimes A_2\otimes A_3\},
\\
\{A_1\otimes A_2\otimes A_3\otimes A_4\}'&=\{A_1\otimes A_2\otimes A_3\otimes A_4\}-\{A_1\otimes A_2\otimes h_0\bar\bP[A_3\otimes A_4]\}
\\
&\quad-\{A_1\otimes A_3\otimes h_0\bar\bP[A_2\otimes A_4]\}-\{A_1\otimes A_4\otimes h_0\bar\bP[A_2\otimes A_3]\}.
\fe
For a set of labels $I=\{i_1,\dots,i_m\}$ write $A_I=A_{i_1}\otimes\cdots\otimes A_{i_m}$, and $I^c$ for the complement. For five and six inputs,
\ie\label{eqn:eff5}
\{A_1\otimes\cdots\otimes A_5\}'={}&\{A_1\otimes\cdots\otimes A_5\}-\sum_{|I|=2}\{A_I\otimes h_0\bar\bP[A_{I^c}]\}
\\
&+\sum_{(I|k|J)}\{A_k\otimes h_0\bar\bP[A_I]\otimes h_0\bar\bP[A_J]\},
\fe
with $(I|k|J)$ running over the $15$ splittings of the five labels into a single label $k$ and two unordered pairs $I$, $J$, and
\ie\label{eqn:eff6}
\{A_1\otimes\cdots\otimes A_6\}'={}&\{A_1\otimes\cdots\otimes A_6\}-\sum_{|I|=2}\{A_I\otimes h_0\bar\bP[A_{I^c}]\}-\frac12\sum_{|I|=3}\{A_I\otimes h_0\bar\bP[A_{I^c}]\}
\\
&+\sum_{(I|K|J)}\{A_I\otimes h_0\bar\bP[A_K\otimes h_0\bar\bP[A_J]]\}+\sum_{(I|k|J)}\{A_I\otimes h_0\bar\bP[A_k\otimes h_0\bar\bP[A_J]]\}
\\
&-\sum_{(ab|c|d|ef)}\{A_a\otimes A_b\otimes h_0\bar\bP[A_c\otimes h_0\bar\bP[A_d\otimes h_0\bar\bP[A_e\otimes A_f]]]\}
\\
&-\sum_{(ab|cd|ef)}\{h_0\bar\bP[A_a\otimes A_b]\otimes h_0\bar\bP[A_c\otimes A_d]\otimes h_0\bar\bP[A_e\otimes A_f]\},
\fe
where $(I|K|J)$ runs over the $45$ splittings of the six labels into three pairs with $K$ the middle one, $(I|k|J)$ over the $60$ splittings into a triple $I$, a single label $k$ and a pair $J$, $(ab|c|d|ef)$ over the $90$ chains, each counted once with its reversal, and $(ab|cd|ef)$ over the $15$ splittings into three unordered pairs. By \eqref{eqn:effVertex} and \eqref{eqn:eff4}, the first effective brackets are
\ie\label{eqn:effBrackets}
[A_1\otimes A_2]'&=\bP[A_1\otimes A_2],
\\
[A_1\otimes A_2\otimes A_3]'&=\bP[A_1\otimes A_2\otimes A_3]-\bP[A_1\otimes h_0\bar\bP[A_2\otimes A_3]]
\\
&\quad-\bP[A_2\otimes h_0\bar\bP[A_1\otimes A_3]]-\bP[A_3\otimes h_0\bar\bP[A_1\otimes A_2]].
\fe
The effective brackets obey the $L_\infty$ relations \eqref{eqn:Linfty} with $[\cdots]\to[\cdots]'$ \cite{Sen:2016qap,Yin:Foundations}.

\subsection{Normalization of the classical string field action}\label{app:normalization}

We fix $C_{S^2}$ of \eqref{corr:sphere} and relate $g_s$ to the ten-dimensional gravitational coupling $\kappa$, \eqref{eqn:kappaC}, and to the S-duality covariant Type IIB coupling $g_B$, \eqref{eqn:gB}. Consider the off-shell graviton string field $\Psi_h=4a\,h_{\mu\nu}(X)\,c\bar c\,e^{-\phi}\psi^\mu e^{-\bar\phi}\bar\psi^\nu$, with $\partial^\mu h_{\mu\nu}=h^\mu{}_\mu=0$, and compare \eqref{eqn:action} with $S_{\rm EH}=-\frac1{2\kappa^2}\int\dd^{10}x\sqrt G\,R(G)$, $G=\delta+h$. By \eqref{corr:psipsi},
\ie\label{eqn:EHquad}
&\frac1{g_s^2}\cdot\frac12\langle\langle\Psi_h|c_0^-Q|\Psi_h\rangle=\frac{a^2C_{S^2}}{2g_s^2}\int\dd^{10}x\,\partial_\lambda h_{\mu\nu}\partial^\lambda h^{\mu\nu},
\\
&S_{\rm EH}=\frac1{8\kappa^2}\int\dd^{10}x\,\partial_\lambda h_{\mu\nu}\partial^\lambda h^{\mu\nu}+\cO(h^3),
\fe
so $\kappa^2=g_s^2/(4a^2C_{S^2})$. For three on-shell gravitons $\Psi_{h^{(i)}}$, $h^{(i)}=\varepsilon^{(i)}\varepsilon^{(i)}e^{ik_i\cdot x}$, with $T=\varepsilon^{(1)}\!\cdot\varepsilon^{(2)}\,\varepsilon^{(3)}\!\cdot k_1+\varepsilon^{(2)}\!\cdot\varepsilon^{(3)}\,\varepsilon^{(1)}\!\cdot k_2+\varepsilon^{(3)}\!\cdot\varepsilon^{(1)}\,\varepsilon^{(2)}\!\cdot k_3$, the correlators \eqref{corr:psipsi}, \eqref{corr:X} and the PCO zero-mode \eqref{pco:NS} on the third graviton give
\ie\label{eqn:EHcubic}
&\frac1{g_s^2}\{\Psi_{h^{(1)}}\otimes\Psi_{h^{(2)}}\otimes\Psi_{h^{(3)}}\}=\frac{a^3C_{S^2}}{g_s^2}\,T^2\,(2\pi)^{10}\delta^{10}\Big(\sum_{i=1}^3k_i\Big),
\\
&S_{\rm EH}\Big|_{h^3}=-\frac1{4\kappa^2}\,T^2\,(2\pi)^{10}\delta^{10}\Big(\sum_{i=1}^3k_i\Big),
\fe
so $\kappa^2=-g_s^2/(4a^3C_{S^2})$. Together these fix $a=-1$, the normalization used in \eqref{eqn:psi2}, and
\ie\label{eqn:kappaC}
\kappa^2=\frac{g_s^2}{4C_{S^2}}.
\fe
Every term of the classical action is proportional to $C_{S^2}/g_s^2$, so only this combination is physical and $C_{S^2}$ amounts to a definition of $g_s$ \cite{Yin:Foundations}. We identify $g_s$ with the S-duality covariant Type IIB coupling $g_B$, defined through the D$p$-brane tensions $T_p=(2\pi)^{-p}g_B^{-1}$. The annulus amplitude between two parallel D$p$-branes is a one-loop trace over open-string states and, after the modular transformation exchanging the two cycles of the annulus, a tree-level exchange of closed strings between the branes. At large separation the NS--NS part of the latter is the exchange of the graviton and dilaton between two sources of tension $T_p$, proportional to $\kappa^2T_p^2$, and comparing the two channels gives $\kappa^2T_p^2=\pi(4\pi^2)^{3-p}$ \cite{Polchinski:1998rr,Sen:2021tpp,Yin:Foundations}, hence
\ie\label{eqn:gB}
\kappa^2=2^6\pi^7g_B^2,
\fe
and $g_s=g_B$ fixes
\ie\label{eqn:kappaGs}
C_{S^2}=\frac1{2^8\pi^7},\qquad\kappa^2=2^6\pi^7g_s^2.
\fe
This holds at leading order, beyond which both couplings are a priori renormalized and $g_B=g_s(1+\cO(g_s^2))$ with corrections that depend on the choice of string vertices $\Upsilon_n$ of appendix \ref{app:stringVerticesBrackets} \cite{Bergman:1994qq,Yin:Foundations}.

\subsection{Normalization of the axion propagator}\label{app:axionNorm}

On $\Psi=\cG\tilde\Psi$ the quadratic action in the Ramond sector is $\frac1{2g_s^2}\langle\langle\tilde\Psi|c_0^-Q|\Psi\rangle$, and the field $\Psi-\cG\tilde\Psi$ decouples. The normalization of the axion \eqref{eqn:axionVertex} at leading order in $1/R$ follows most directly from its coupling to the graviton, as for $\kappa$ in appendix~\ref{app:normalization}. For two axions with $f_\mu=\partial_\mu C_i$, $C_i=e^{ik_i\cdot x}$, and the graviton $\Psi_h$ of appendix~\ref{app:normalization}, the total picture needs no PCO, and \eqref{corr:psiSS}, \eqref{corr:ghost} and $\mathrm{tr}(L^\rho U^\mu L^\sigma U^\nu)=16(\delta^{\rho\mu}\delta^{\sigma\nu}-\delta^{\rho\sigma}\delta^{\mu\nu}+\delta^{\rho\nu}\delta^{\mu\sigma})$ give a cubic vertex of magnitude $(32C_{S^2}/g_s^2)\,k_1\!\cdot h\cdot k_2$. A kinetic term $Z\int\dd^{10}x\,(\partial C)^2$ with the covariant completion $Z\int\dd^{10}x\sqrt g\,g^{\mu\nu}\partial_\mu C\partial_\nu C$ has the cubic term $2Z\,k_1\!\cdot h\cdot k_2$, so $Z=16C_{S^2}/g_s^2$, which the kinetic term with a regular auxiliary field $\tilde\Psi$ reproduces. The canonically normalized axion is therefore $\sqrt{2Z}\,C$.

A field $C$ on the $S^5$ zero-mode with this quadratic action is dual to a unit-normalized boundary operator of dimension $\Delta$ if its bulk-to-boundary propagator is $K^i(Y;P_i)={\cal N}(-2P_i\cdot Y/R)^{-\Delta}$ with \cite{Freedman:1998tz}
\ie\label{eqn:Nnorm}
{\cal N}=\sqrt{\frac{C_\Delta}{2\Delta-d}}\,\frac{R^{-(d-1)/2}}{\sqrt{2Z\pi^3R^5}},\qquad C_\Delta=\frac{\Gamma(\Delta)}{\pi^{d/2}\,\Gamma(\Delta-\frac d2)},
\fe
where $d$ is the dimension of the boundary of $AdS_{d+1}$, $R^{-(d-1)/2}$ converts to the unit $AdS_{d+1}$ and $\pi^3R^5$ is the volume of $S^5$. For the axion, plugging in $d=4$, $\Delta=4$ and $Z=16C_{S^2}/g_s^2$ gives ${\cal N}=\sqrt3\,\kappa/(4\pi^{5/2}R^4)=2\sqrt3\,\pi g_s/R^4$.

\subsection{\texorpdfstring{Relation between $g_s, R$ and $g_{\rm{YM}}, N$}{Relation between R, gs and gYM, N}}\label{app:dictionary}

The radius $R$ is the parameter of the SFT solution \eqref{eqn:bgExpansion}, normalized by \eqref{eqn:psi2} so that the solution agrees with the $AdS_5 \times S^5$ solution of Type IIB supergravity of radius $R$, \eqref{eqn:AdSmetric}, at the leading orders in $\al$. Flux quantization, $\frac1{2\kappa^2}\int_{S^5}F_5=T_3N$, and the Einstein equation give \cite{Maldacena:1997re,Aharony:1999ti,Yin:Foundations}
\ie\label{eqn:dictionary}
R^4=4\pi g_BN,\qquad\lambda=g_{\rm YM}^2N=R^4,\qquad g_{\rm YM}^2=4\pi g_B.
\fe
These a priori hold at leading order in $g_s$ and $\al$, with $g_B=g_s$ to this order. For example, the relation between schemes $R=\lambda^{1/4}$ can receive curvature corrections, and at first order in $\al$ we define $R$ by matching our computation \cite{Cho:2026kue} of the dimension of the Konishi operator with integrability \cite{Gromov:2011bz}, giving $R = \lambda^{\frac{1}{4}} + O(\lambda^{-\frac{3}{4}})$. The dimensions of the other states on the leading Regge trajectory are then predictions, and they agree with integrability \cite{Cho:2026kue}.

\section{Background and axion solutions in SFT}\label{app:backgroundAxionSolSFT}
In this appendix, we provide details for the background EOM and its linearized EOM that lead to the $AdS_5\times S^5$ solution and the axion solution respectively. The same exercise was already carried out in \cite{Cho:2025coy}, with the only difference being the string vertices employed for the computations.

\subsection{Background EOM}\label{app:backgroundEOMSFT}
To the second order in the ${1\over R}$-expansion, the relevant background EOM is given by
\ie
Q\psi^{(1)}=0,~~~Q\psi^{(2)}=-{1\over2}[\psi^{(1)},\psi^{(1)}]'.
\fe
We choose $\psi^{(1)}$ to be the 5-form RR flux
\ie
\psi^{(1)}=F_{\alpha\beta}c\bar c e^{-\phi/2}S^\alpha e^{-\bar\phi/2}\bar S^{\beta},~~~F_{\alpha\beta}=-(L^1U^2L^3U^4L^5)_{\alpha\beta}.
\fe
This leads to, using the vertex \eqref{eqn:SL2cubicVertex} and \eqref{cliff:flux}, \eqref{corr:psiSS},
\ie\label{eqn:fluxfluxSourceEOM}
{1\over2}[\psi^{(1)},\psi^{(1)}]'=-\tr(F^TU_\mu F U_\nu)c_0^+c\bar c e^{-\phi}\psi^\mu e^{-\bar\phi}\bar\psi^\nu=4c_0^+T_{NS},~~~T_{NS}=-4T_{\mu\nu}c\bar c e^{-\phi}\psi^\mu e^{-\bar\phi}\bar\psi^\nu,
\fe
with $T_{\mu\nu}=\text{diag}(\delta_{ab},-\delta_{IJ})$. We write a pure-metric ansatz for $\psi^{(2)}$ as
\ie
\psi^{(2)}=-4h^{(2)}_{\mu\nu}c\bar c e^{-\phi}\psi^\mu e^{-\bar\phi}\bar\psi^\nu,
\fe
leading to (using \eqref{brst:NSNS})
\ie
Q\psi^{(2)}=2\Box h^{(2)}_{\mu\nu} c_0^+c\bar c e^{-\phi}\psi^\mu e^{-\bar\phi}\bar\psi^\nu,
\fe
where we further imposed $\partial^\mu h^{(2)}_{\mu\nu}=\left(h^{(2)}\right)^\mu_\mu=0$. These combine with $\Box h^{(2)}_{\mu\nu}=8T_{\mu\nu}$, all of which are satisfied by the $AdS_5\times S^5$ metric in harmonic normal coordinates
\ie
h^{(2)}_{ab}=-{1\over7}X_aX_b+\delta_{ab}\left( {3\over7}X_cX^c+{2\over5}X_IX^I \right),~~~h^{(2)}_{IJ}={1\over7}X_IX_J-\delta_{IJ}\left( {3\over7}X_KX^K+{2\over5}X_aX^a \right),
\fe
with $h_{aI}^{(2)}=0$. The solution $\psi^{(2)}$ allows for the addition of any $Q$-closed terms to the order we work with. In fact, the Hata--Zwiebach analysis of the dependence of string fields on the cubic local chart radius $r$ (see appendix~\ref{app:stringVertexChoice} for its precise definition) dictates that \cite{Hata:1993gf,Cho:2025coy,Cho:2026kue} we use the solution
\ie\label{eqn:secondOrderBgdSolution}
\psi^{(2)}=-4r^{L_0^+}\left( h^{(2)}_{\mu\nu} c\bar c e^{-\phi}\psi^\mu e^{-\bar\phi}\bar\psi^\nu\right)=-4h^{(2)}_{\mu\nu}c\bar c e^{-\phi}\psi^\mu e^{-\bar\phi}\bar\psi^\nu-4\log r T_{NS},
\fe
where the last term $T_{NS}$ is $Q$-exact (using \eqref{brst:NSNS}, \eqref{brst:xi})
\ie
T_{NS}=Q\cdot\left(-4c\bar cT_{\mu\nu}X^\nu\left( e^{-\phi}\psi^\mu e^{-2\bar\phi}\bar\partial\bar\xi+e^{-2\phi}\partial\xi e^{-\bar\phi}\bar\psi^\mu \right)\right).
\fe
We work with the second order background solution \eqref{eqn:secondOrderBgdSolution} in this work. It is straightforward to show that there are 32 supersymmetries preserved by this solution, following the exercises performed in \cite{Cho:2025coy}.

\subsection{Linearized EOM for axion}\label{app:axionEOMSFT}
The linearized EOM around the background solution in the previous subsection up to the second order in ${1\over R}$ is
\ie
{}&Q\phi^{(0)}=0,~~~Q\phi^{(1)}=-[\psi^{(1)},\phi^{(0)}]',
\\
&Q\phi^{(2)}=-[\psi^{(1)},\phi^{(1)}]'-[\psi^{(2)},\phi^{(0)}]'-{1\over2}[\psi^{(1)},\psi^{(1)},\phi^{(0)}]'.
\fe
We focus on the axion that is an $S^5$ singlet. We take
\ie
\phi=f_\mu L^\mu_{\alpha\beta}c\bar c e^{-\phi/2}S^\alpha e^{-\bar\phi/2}\bar S^\beta,
\fe
where $f_\mu$ is expanded in ${1\over R}$ as $f_\mu=f_\mu^{(0)}+{1\over R}f_\mu^{(1)}+\cdots$. At the zeroth order, the solution is $f^{(0)}_\mu=\partial_\mu C_0$ with $\Box C_0=0$. The $S^5$-singlet constraint further imposes that
\ie
C_0=C_0(X_a),~~~\Box_5 C_0=0,~~~\Box_5=\sum_{a=1}^5\partial_a^2.
\fe
At the first order, using \eqref{cliff:fluxOdd} and \eqref{corr:psiSS}, the source term $[\psi^{(1)},\phi^{(0)}]'$ vanishes identically as it is proportional to $\tr(F^TU_\mu L^\nu U_\rho)\partial_\nu C_0=0$ for our choice of the 5-form flux $F$. Therefore, we can choose any $f_\mu^{(1)}=\partial_\mu C_1$ such that
\ie
C_1=C_1(X_a),~~~\Box_5 C_1=0.
\fe

Moving on to the second order, we first note that $[\psi^{(1)},\phi^{(1)}]'=0$ from our choice of $F$ again. Another term $[\psi^{(1)},\psi^{(1)},\phi^{(0)}]'$ was computed in (F.9) of \cite{Cho:2025coy} using flat string vertices, which is the same as $[\psi^{(1)},\psi^{(1)},\phi^{(0)}]'$ computed using the string vertices in this work up to an overall SFT parameter dependent multiplicative factor. Their (F.9) identically vanishes for $S^5$-singlet $C_0$, which then implies that $[\psi^{(1)},\psi^{(1)},\phi^{(0)}]'=0$ for our string vertices too. The only nontrivial source term then comes from (using \eqref{corr:psiSS}, \eqref{pco:R32}, \eqref{pco:R32ccd})
\ie\label{eqn:metricAxionSourceTerm}
[\psi^{(2)},\phi^{(0)}]'&={1\over4}(2\partial_\mu\partial^\nu B_\nu-\Box B_\mu)L^\mu_{\alpha\beta}c_0^+c\bar ce^{-\phi/2}S^\alpha e^{-\bar\phi/2}\bar S^\beta
\\
&-{i\over8}(\partial_\nu B_\mu)(L^\nu U^\mu)_\alpha^{~\beta}ce^{-\phi/2}S^\alpha\bar c \bar\eta e^{\bar\phi/2}\bar S_\beta
\\
&-{i\over8}(\partial_\nu B_\mu)(U^\mu L^\nu)^\alpha_{~\beta}c\eta e^{\phi/2}S_\alpha \bar c e^{-\bar\phi/2}\bar S^\beta,
\fe
where $B_\mu=h^{(2)}_{\mu\nu}\partial^\nu C_0$. With \eqref{brst:RR}, the second-order linearized EOM then becomes
\ie\label{eqn:2ndOrderAxionSFTEOM}
\partial^\mu f^{(2)}_\mu={1\over2}\partial^\mu B_\mu,~~~\partial_{[\mu}f^{(2)}_{\nu]}=-{1\over2}\partial_{[\mu}B_{\nu]},~~~\Box f^{(2)}_\mu=\partial_\mu \partial_\nu B^\nu-{1\over2}\Box B_\mu.
\fe
Writing $f^{(2)}_\mu=\partial_\mu C_2-{1\over2}B_\mu$, we obtain
\ie
\Box C_2=h^{(2)}_{\mu\nu}\partial^\mu\partial^\nu C_0.
\fe
Defining $C=C_0+{1\over R} C_1+{1\over R^2}C_2+\cdots$ and $f_\mu=\left( \delta_\mu^{~\nu}-{1\over2R^2}\left(h^{(2)}\right)_\mu^{~\nu} \right)\partial_\nu C$, where the latter involves the inverse vielbein, \eqref{eqn:2ndOrderAxionSFTEOM} then implies
\ie
\nabla^2_{AdS_5\times S^5}C=\left(\Box-{1\over R^2}h^{(2)}_{\mu\nu}\partial^\mu\partial^\nu \right)C+{\cal O}(R^{-4})={\cal O}(R^{-4}),
\fe
which is the massless wave equation in $AdS_5\times S^5$ for a scalar $C$. Similarly to the background solution, we employ the following $r$-dependent solution in this work,
\ie
\phi=r^{L_0^+}\left(f_\mu L^\mu_{\alpha\beta}c\bar c e^{-\phi/2}S^\alpha e^{-\bar\phi/2}\bar S^\beta\right),
\fe
which differs from the one without $r^{L_0^+}$ by a $Q$-closed term and therefore still solves the linearized EOM to the desired order. Such a scaling by $L_0^+$ was found to be useful in the recent derivation of the AdS leading Regge trajectory in \cite{Cho:2026kue}.

\section{SFT-parameter dependence of $G_{4,5,6}$}\label{app:SFTdetails}
In this appendix, we present the details of SFT expressions for $G_{4,5,6}$ in section \ref{sec:moduliIntegralexpressionsA4}. The final result will be \eqref{eqn:bdryCorreltildeG} where all the SFT-parameter dependences cancel each other.

\subsection{Choice of string vertices}\label{app:stringVertexChoice}
As discussed in appendix~\ref{app:stringVerticesBrackets}, geometric string vertices in classical SFT are specified by choices of local charts around punctures on the Riemann spheres together with the location of PCO's. Both in general depend on the worldsheet moduli, and have to define a ``section'' on the total space of these choices fibered over the worldsheet moduli space. For local charts, these are captured by the geometric master equation. For PCO's, it could further be made complete by vertical integrations.

We first discuss PCO locations. For $G_4$, we only have four RR insertions on the sphere, requiring no PCO insertions. For $G_5$ and $G_6$, we need one holomorphic and one anti-holomorphic PCO. All the insertions on $G_6$ are $Q$-closed to the relevant order and do not contain $\eta$-ghosts, implying that the result will be independent of PCO locations. We choose to put both holomorphic and anti-holomorphic PCO's on $\psi^{(1)}$ inserted at location $w$. For $G_5$, even though $\psi^{(2)}$ is not $Q$-closed, $Q\psi^{(2)}\sim[\psi^{(1)},\psi^{(1)}]'$ contains no $\eta$ ghost due to \eqref{brst:NSNS} and $\partial^\mu h^{(2)}_{\mu\nu}=0$. Therefore, it is again independent of PCO locations. We choose to put them on $\psi^{(2)}$ at $w$.\footnote{Note that the order of $b_{-1}$ and ${\cal X}_0$ when acting on $\psi^{(1)}$ or $\psi^{(2)}$ in $G_6$ and $G_5$ is immaterial since $[b_{-1},{\cal X}_0]=\xi_{-1}$, which has no $\eta$ ghost to contract with for $G_5$ and $G_6$.}

We now move on to the choice of local charts. We are going to employ $SL(2,\mathbb C)$ vertices \cite{Mazel:2024alu} where local charts around all punctures are built by $SL(2,\mathbb C)$ maps. For a 3-punctured sphere with punctures at $z=0,1,\infty$, their respective local coordinates $\zeta$ are related to $z$ by the maps
\ie\label{eqn:SL2cubicVertex}
z=f_0(\zeta)={r\zeta\over1+r\zeta/2},~~~z=f_1(\zeta)={1+r\zeta/2\over1-r\zeta/2},~~~z=f_\infty(\zeta)={1\over r\zeta}+{1\over2}.
\fe
Here, $r$ is a constant giving the local chart ``radius,'' obeying $0<r<{2\over3}$ so that the charts do not overlap. For $n$-punctured spheres with punctures at $z=z_i$, for $i=1,\cdots,n$, we in general have
\ie
z=F^{(n)}_i(\zeta;m)=z^{(n)}_i(m)+{a^{(n)}_i(m)\zeta\over1+b^{(n)}_i(m)\zeta},
\fe
where $m$ stands for the moduli. We introduce the local chart ``radii'' $r^{(n)}_i(m)=|a^{(n)}_i(m)|$.
For the computations below, we do not need explicit expressions for $a^{(n)}_i(m)$ and $b^{(n)}_i(m)$'s and we simply assume that they solve the geometric master equation.

Since the operators inserted at the punctures are annihilated by $L_{n\geq1}$ modes, local chart effects on them appear only through the action by $L_0$ that is accompanied with the radii $r^{(n)}_i(m)$'s. Concretely, the insertion of $\Psi_i$ at $z=z_i$ where $\Psi_i$ is one of the insertions we consider in this work appears in the worldsheet CFT correlator with
\ie
\left(r^{(n)}_i(m)\right)^{L_0^+}\Psi_i(z_i)=\exp\left[ -{1\over2}\log r^{(n)}_i(m) \Box \right]\Psi_i(z_i).
\fe

Consider two Riemann spheres with $n_L$ and $n_R$ number of punctures, and denote their respective global coordinates by $z_L$ and $z_R$. Consider one puncture with local chart $z_L=F^{(n_L)}_{i_L}(\zeta_L;m_L)$ on the first sphere and another puncture with local chart $z_R=F^{(n_R)}_{i_R}(\zeta_R;m_R)$, with the punctures located at $\zeta_L=\zeta_R=0$. We can plumb the two spheres by identifying these local charts using the plumbing parameter $q$ as
\ie\label{eqn:plumbingConstruction}
\zeta_L\zeta_R=\left(F_{i_L}^{(n_L)}\right)^{-1}(z_L)\left(F_{i_R}^{(n_R)}\right)^{-1}(z_R)=q,~~~q=e^{-l+i\theta},
\fe
for $l>0$ and $\theta\in[0,2\pi)$. The result is a one-complex-parameter family of Riemann spheres with $n_L+n_R-2$ punctures, labeled by the plumbing parameter $q$ with the range $|q|\leq1$. This region $|q|\leq1$ is covered by Feynman diagrams with a propagator connecting two sub-Feynman diagrams along their respective legs corresponding to $\zeta_L=0$ and $\zeta_R=0$.

For example, the moduli space of a four-punctured Riemann sphere, labeled by the cross ratio $z$ with the other three points at $0,1,\infty$, decomposes into the following $s$, $t$, $u$-channel propagator regions ${\cal P}_{0,4}^{(s,t,u)}$ and vertex region ${\cal V}_{0,4}$:
\ie\label{eqn:4ptSphereVertexPropagatorRegions}
{}&{\cal P}_{0,4}^{(s)}=\left\{z~:~{|z|\over1+|1-z|}\leq\kappa(r) \right\},~~~{\cal P}_{0,4}^{(t)}=\left\{z~:~{|1-z|\over1+|z|}\leq\kappa(r) \right\},
\\
&{\cal P}_{0,4}^{(u)}=\left\{z~:~{1\over|z|+|1-z|}\leq\kappa(r) \right\},~~~{\cal V}_{0,4}=\mathbb{CP}^1\setminus\left({\cal P}_{0,4}^{(s)}\cup {\cal P}_{0,4}^{(t)}\cup {\cal P}_{0,4}^{(u)}\right),~~~\kappa(r)={8r^2\over16+r^4},
\fe
which is obtained by the plumbing construction \eqref{eqn:plumbingConstruction} giving
\ie\label{ztoqviaPlumbing}
z={\lambda\over(1+\lambda/4)^2},~~~\lambda=r^2q.
\fe

\subsection{Local chart radius dependence}
Among the string fields we consider in this work, the metric $\psi^{(2)}$ and axion $\phi_i$ transform nontrivially under the local chart effect given by the action $\rho^{L_0^+}$ since they carry a nontrivial $X$-profile, where $\rho$ is the local chart radius for the puncture where these string fields are inserted. Both string fields obey equations of the form
\ie
Q\chi=-J,~~~b_0^+\chi=0,
\fe
where $\chi$ is either $\psi^{(2)}$ or $\phi_i$ and $J$ is the source term given by ${1\over2}[\psi^{(1)},\psi^{(1)}]'$ or ${1\over R^2}\bigg([\psi^{(2)},\phi_i]'+{1\over2}[\psi^{(1)},\psi^{(1)},\phi_i]'\bigg)$ respectively. Then, $L_0^+\chi=-b_0^+J$, leading to
\ie\label{eqn:radiusDependenceInsertion}
\left[ \rho^{L_0^+}-1 \right]\chi=-\int_{0}^{\log \rho}ds e^{sL_0^+}b_0^+J.
\fe
This stands for the difference between ignoring the local chart effect and taking it into account. Later, this difference will be shown to cancel against a similar difference for the $(1-{\mathbb P})$-projection that we discuss now.

\subsection{$(1-{\mathbb P})$-projection}\label{app:projectorSubtract}
Logarithmic singularities involving the background string fields in the naive worldsheet expressions are taken care of by $(1-{\mathbb P})$-projectors in SFT. We briefly discuss how such a projection is performed below. See \cite{Sen:2019jpm} for more details.

Say we want to compute a Euclidean AdS correlator using the original SFT action \eqref{eqn:action}. Denote the relevant worldsheet CFT correlator as
\ie
{\cal F}(w;m),
\fe
which depends on the parameters $a_i^{(n)}$ and $b_i^{(n)}$ appearing in the local charts. Here, $w$ is one of the punctures whose position we integrate over, while other moduli are fixed and collectively denoted by $m$. As $w$ nears other punctures $z_i$, it develops a degeneration channel represented by a Feynman diagram with the corresponding propagator connecting two spheres via the plumbing discussed in \eqref{eqn:plumbingConstruction}. One of the spheres has three punctures including $w$ and $z_i$, whose last puncture is then connected to another puncture of the other sphere, which in addition contains all the punctures other than $w$ and $z_i$. The region of moduli space covered by such a Feynman diagram, at fixed $m$, is given by $|q_i|\leq1$ where $q_i$ is the plumbing parameter. The relation between $w$ and $q_i$, say $w=w_i(q_i;m)$, can be in principle derived from the local charts, which take the form
\ie
w_i(q_i;m)-z_i=\tilde r_i(m)q_i e^{l_i(q_i;m)},~~~l_i(q;m)=\sum_{u\geq1}l_{i,u}q^u,
\fe
where $\tilde r_i$ is the product of $r$, the local chart radius of the three-punctured sphere, and $(r_i)_p$, the local chart radius of the plumbed puncture belonging to the second sphere. The combination $q_ie^{l_i(q_i;m)}$ encodes the remaining nontrivial relation between $w_i$ and $q_i$ that is holomorphic.

Assume that in the limit $w\rightarrow z_i$, the singular terms of ${\cal F}(w;m)$ giving rise to logarithmic singularities under the $w$-integral take the form
\ie\label{eqn:singularTermwCoord}
{\cal S}_i(w;m)={c_i(m)\over|w-z_i|^2}.
\fe
Such cases happen when $\psi^{(2)}(w)$ approaches $\phi_i(z_i)$ in $G_5$ and also when $\psi^{(1)}(w)$ and $\psi^{(1)}(u)$ approach each other in $G_6$, both with $K_i=0$ in \eqref{eqn:subtractionLogs}.

The naive $w$-integral then leads to a divergent answer from this singular contribution $\sim\int d^2w{\cal S}_i(w;m)$. In terms of $q_i$, this becomes $\int d^2q_i|w_i'(q_i;m)|^2{\cal S}_i(w_i(q_i;m),m)$, where the prime means the derivative with respect to $q_i$. The explicit expression for this integrand is
\ie\label{eqn:singularInq}
{c_i(m)|1+q_i l'_i(q_i;m)|^2\over|q_i|^2}.
\fe
If a $(1-\mathbb P)$-projector is present on the propagator associated with $q_i$, it amounts to subtracting only the logarithmically divergent terms $\sim|q_i|^{-2}$ from \eqref{eqn:singularInq} within the region $|q_i|\leq1$. Since $l_i(q_i;m)$ starts at order $q_i$, terms projected out by the $(1-\mathbb P)$-projector are
\ie\label{eqn:projectedTerms}
{c_i(m)\over|q_i|^2}.
\fe
Therefore, at fixed $m$, we divide the integration region of $w$ into $D_i(m)=\{w~|~w=w_i(q_i;m),~|q_i|\leq1\}$ and the rest $R_w(m)=\mathbb {CP}^1\setminus\cup_i D_i(m)$, leading to the $w$-integral with $(1-\mathbb P)$-projectors given by
\ie\label{eqn:projectedIntegral}
I(\tilde r_i;m)&=\int_{R_w(m)}{d^2w\over\pi}{\cal F}(w;m) 
\\
&+ \sum_i\int_{|q_i|<1}{d^2q_i\over\pi}\bigg[ |w_i'(q_i;m)|^2{\cal F}(w_i(q_i;m);m) - {c_i(m)\over|q_i|^2}\bigg].
\fe

Note that this subtraction in general is different from the $\theta$-function subtraction we implemented in section \ref{sec:moduliIntegralexpressionsA4}. Our goal is to compute their differences, which will cancel against terms appearing in \eqref{eqn:radiusDependenceInsertion}. Focus on a single $i$, and write
\ie
\delta=w-z_i=\tilde r_i q_i e^{l(q_i)}.
\fe
The $\theta$-function subtraction term discussed in section \ref{sec:moduliIntegralexpressionsA4} amounts to subtracting the divergent piece in the region $|\delta|<1$, while the $(1-\mathbb P)$-projection amounts to subtracting it in the region $|q_i|<1$. Their difference is
\ie\label{eqn:subtractDiffNaive}
{\cal Q}=\int_{|\delta|<1}{d^2\delta\over\pi}{c_i\over|\delta|^2}-\int_{|q_i|<1}{d^2q_i\over\pi}{c_i\over|q_i|^2},
\fe
where it is understood that the two expressions should be combined such that they cancel each other in the neighborhood of $\delta\sim q_i\sim0$ and thus provide a finite expression. We now write this in terms of the string brackets that are responsible for these singularities, which will turn out to be useful in comparing against \eqref{eqn:radiusDependenceInsertion} later.

For now, assume that ${\cal F}(w;m)$ is the worldsheet correlator of operators on which local chart radii effects are trivial. For the computations of our interest shown below, the subtracted terms $-\int_{|q_i|<1}{d^2q_i\over\pi}{c_i\over|q_i|^2}$ in \eqref{eqn:projectedIntegral} will correspond to $\mathbb P$-sector states that emerge out of $J_H=[\psi^{(1)},\psi^{(1)}]'$ or $j_i=[r^{-L_0^+}\psi^{(2)},\phi_i]'$, representing two $\psi^{(1)}$'s approaching each other or $\psi^{(2)}$ approaching $\phi_i$ respectively. The three punctured sphere with two insertions in the two-brackets is plumbed to the second sphere with one plumbed puncture and other punctures with other state insertions. The second sphere can be equivalently interpreted as a dual surface state ${\cal W}[~\cdot~]$ one of whose punctures is left open for the insertion of an input state. Say the local chart around this input puncture has radius $r_p$ so that $\tilde r_i = rr_p$. We also define the ``unit-scaled'' dual surface state ${\cal L}[~\cdot~]$ such that ${\cal W}[~\cdot~]={\cal L}[r_p^{L_0^+}\cdot~]$.

The terms to be subtracted as dictated by the $(1-\mathbb P)$-projection, which is the last term in \eqref{eqn:subtractDiffNaive}, with other moduli held fixed, are then $-{\cal L}[\tilde r^{L_0^+}h_0 j]$, where $j$ is either $J_H$ or $j_i$ above.\footnote{Precisely speaking, $h_0$ is not well-defined on $j$ since $L_0^+$ acts nilpotently on the latter. However, the final combination appearing in ${\cal Q}$ is well-defined since the common support of $q$ and $\delta$ integral includes the divergent part so that they cancel each other in the neighborhood of $q\sim\delta\sim0$. We proceed with this understanding in writing intermediate expressions below.} Note that $L_0^+$ acts trivially on $j$ for these cases so that the $\tilde r$ dependence here can be dropped. An integral expression involving the plumbing parameter $q$ appears once we write the Schwinger representation $h_0=\int_0^\infty d\tau e^{-\tau L_0^+}b_0^+$ together with the level-matching condition $\int_0^{2\pi}{d\theta\over2\pi}e^{i\theta L_0^-}$, and identify $q_i=e^{-\tau+i\theta}$:\footnote{See e.g. \cite{Sen:2024nfd} for a detailed discussion and also section \ref{sec:SFTpropagatorderivation}.}
\ie
{\cal L}[\tilde r^{L_0^+}h_0 j]={\cal L}[h_0 j]=\int_{|q_i|<1}{d^2q_i\over2\pi|q_i|^2}{\cal L}\left[ b_0^+j \right].
\fe
Therefore, we see that $c_i={1\over2}{\cal L}[b_0^+j]$, leading to
\ie\label{eqn:subtractionDifferencefinalExp}
{\cal Q}=-{\cal L}[b_0^+j]\left( \int_{|q|<1}{d^2q\over2\pi|q|^2}- \int_{|\delta|<1}{d^2\delta\over2\pi|\delta|^2} \right)=-{\cal L}[b_0^+j]\log\tilde r=-\int_0^{\log\tilde r}ds{\cal L}\left[e^{sL_0^+}b_0^+j  \right],
\fe
where we have written the $L_0^+$-dependent term that acts trivially on the $j$ of our interest for later manipulation. To show the second equality, define $D=\{\delta:|q|<1\}$, $B=\{\delta:|\delta|<1\}$, and $\alpha={\log|\delta|^2\over2\pi}d\arg\delta$ so that $d\alpha={d^2\delta\over\pi|\delta|^2}$. Then,
\ie
{\cal Q}={{\cal L}[b_0^+j]\over2}\left[ \int_{|q|<1}{d^2q\over\pi}\left(\left| {\delta'\over\delta} \right|^2-{1\over|q|^2}   \right)+\int_{B\setminus D}{d^2\delta\over\pi|\delta|^2}-\int_{D\setminus B}{d^2\delta\over\pi|\delta|^2} \right].
\fe
Recall $\delta=\tilde r q e^{l(q)}$ with $l(q)=\sum_{n\geq1}l_nq^n$. A straightforward computation shows that the first $q$-integral becomes $\sum_{n\geq1}n|l_n|^2$. Using Stokes' theorem, the second and third integrals over $\delta$ reduce to $\left(\oint_{\partial B}-\oint_{\partial D}\right)\alpha=-\oint_{\partial D}\alpha$, where we used $\log|\delta|^2=0$ along $\partial B$. Writing $q=e^{i\theta}$ along $\partial D$, we get $\oint_{\partial D}\alpha={1\over{2\pi}}\int_0^{2\pi}(\log\tilde r^2+2\Re l(e^{i\theta}))(d\theta+d\Im l(e^{i\theta}))$. With the holomorphicity of $l(q)$ and $l(0)=0$, it is straightforward to arrive at $\oint_{\partial D}\alpha=\log\tilde r^2+\sum_{n\geq1}n|l_n|^2$. This gives the desired result \eqref{eqn:subtractionDifferencefinalExp}.

\subsection{Splitting into parts dependent and independent of local chart radii}
The three relevant worldsheet correlators are
\ie
{\cal D}_4(z;\phi_i)&=\bigg\langle r_1^{L_0^+}\phi_1(0)(\bar b_{-1}b_{-1}r_2^{L_0^+}\phi_2)(z)r_3^{L_0^+}\phi_3(1)r_4^{L_0^+}\phi_4(\infty) \bigg\rangle,
\\
{\cal D}_5(z,w;\phi_i,\psi^{(2)})&=-\bigg\langle \phi_1(0)(\bar b_{-1}b_{-1}\phi_2)(z)\phi_3(1)\phi_4(\infty)(\bar b_{-1}b_{-1}{\cal X}_0\bar{\cal X}_0 r_h^{L_0^+}\psi^{(2)})(w)  \bigg\rangle,
\\
{\cal D}_6(z,u,w;\phi_i,\psi^{(1)})&=\bigg\langle \phi_1(0)(\bar b_{-1}b_{-1}\phi_2)(z)\phi_3(1)\phi_4(\infty)
\\
&\qquad\times(\bar b_{-1}b_{-1}\psi^{(1)})(u)(\bar b_{-1}b_{-1}{\cal X}_0\bar{\cal X}_0\psi^{(1)})(w)  \bigg\rangle,
\fe
where $r_i$ and $r_h$ are moduli-dependent local chart radii. For ${\cal D}_4$, their effects show up at the sub-subleading order, which is the same order as ${\cal D}_{5}$ and ${\cal D}_{6}$. We further introduce the following notations for $\psi^{(2)}$ and $\phi_i$:
\ie
\psi^{(2)}=r^{L_0^+}\psi^{(2)}_0,~~~\phi_i=r^{L_0^+}\phi'_i.
\fe
$\psi^{(2)}_0$ and $\phi'_i$ are then string fields that do not have explicit dependence on the local chart radii.

Connected Euclidean AdS correlators of SFT require integrating ${\cal D}_{4,5,6}$ over the appropriate worldsheet moduli space, with the $(1-\mathbb P)$-projection discussed in section \ref{app:projectorSubtract}. Denote them by $G_{4,5,6}$. We now split these into two parts. The first part is where both worldsheet correlators and subtraction terms are independent of local chart radii. The second part is the rest, carrying explicit dependence on the latter. The first part will become $\tilde G_{4,5,6}$ in \eqref{eqn:bdryCorreltildeG}, while the second part will become ${\cal R}_{4,5,6}$ in \eqref{eqn:bdryCorrelR}.

We define ``unit''-radius worldsheet correlators as
\ie
{\cal D}_4^u(z;\phi'_i)&={\cal D}_4(z;\phi_i)\bigg|_{r=r_i=1},
\\
{\cal D}_5^u(z,w;\phi'_i,\psi^{(2)}_0)&={\cal D}_5(z,w;\phi_i,\psi^{(2)})\bigg|_{r=r_h=1}
\\
{\cal D}_6^u(z,u,w;\phi'_i)&={\cal D}_6(z,u,w;\phi_i)\bigg|_{r=1}.
\fe
Note that to the order we are interested in, ${\cal D}_6$ and ${\cal D}_6^u$ are the same since the inserted states are zero weight primaries. These ${\cal D}^u_{n}$ agree with the ${\cal C}_n$ that appeared in section~\ref{sec:moduliIntegralexpressionsA4} once integration over $\omega_i$ is taken into account. Say we want to integrate ${\cal D}^u_n$ over a chosen modulus $y$. As $y$ nears other points $p_i$, say ${\cal D}_n^u$ develops logarithmic singularities given by
\ie\label{eqn:subtractionLogs}
{\cal S}^u_{n,i}(y,m)={1\over|y-p_i|^2}\sum_{k=0}^{K_i} d_{i,k}(m)\log^k|y-p_i|^2,
\fe
where $m$ stands for other moduli which are fixed. Then, we define the singularity-subtracted $y$-integral at unit radius as
\ie\label{eqn:unitRadiusIntegral}
I^u_{n,y}(m)=\int {d^2y\over\pi}\left[ {\cal D}^u_n(y,m)-\sum_i\theta(1-|y-p_i|){\cal S}^u_{n,i}(y,m) \right].
\fe
We are interested in how this unit-radius expression differs from the full SFT answer.

For the $n=4$ case, there are no subtractions and the only difference comes from the radii explicitly entering the inserted states. The full SFT result to the relevant order can be written as
\ie
G_4&={1\over g_s^2}\int{d^2z\over\pi}\bigg[{\cal D}^u_4(z;\phi'_i)+\sum_{i=1}^4{\cal D}_4^u\left(z;\phi'_1,\cdots, ((rr_i)^{L_0^+}-1)\phi'_i ,\cdots,\phi'_4\right)   \bigg]
\\
&={1\over g_s^2}\int{d^2z\over\pi}\bigg[{\cal D}^u_4(z;\phi'_i)
\\
&-{1\over R^2}\sum_{i=1}^4{\cal D}_4^u\bigg(z;\phi'_1,\cdots, \int_0^{\log(rr_i)}ds e^{sL_0^+}b_0^+r^{-L_0^+}\Big( [\psi^{(2)},\phi_i]'
\\
&\qquad+{1\over2}[\psi^{(1)},\psi^{(1)},\phi_i]' \Big) ,\cdots,\phi'_4\bigg)   \bigg],
\fe
where we have used \eqref{eqn:radiusDependenceInsertion}. The first term is independent of local chart radii, while the second term is dependent on them. Also note that we can drop the $[\psi^{(1)},\psi^{(1)},\phi_i]'$ term in the last line since it identically vanishes for our case. We further introduce ${\cal L}_i$ the unit-scaled dual surface state for a four-punctured sphere whose $i$-th puncture is left open as discussed below \eqref{eqn:subtractDiffNaive}, with the other three insertions being axions whose dependence is omitted in writing ${\cal L}_i$ below. $r_i$ is the local chart radius around the $i$-th puncture whose dependence on $z$ is suppressed. Then, modulo the overall $\int {d^2z\over\pi}$, the last line can be equivalently written as
\ie\label{eqn:4ptNonUnitPart}
-{1\over g_s^2R^2}\sum_{i=1}^4{\cal L}_i\left[ \int_0^{\log(rr_i)}ds e^{sL_0^+}b_0^+r^{-L_0^+}\left( [\psi^{(2)},\phi_i]'\right) \right].
\fe

For $n=5$, axion insertions are not affected by local chart radii while $\psi^{(2)}=r^{L_0^+}\psi^{(2)}_0$ is, which is further acted on by $r_h^{L_0^+}$. There are also nontrivial $(1-\mathbb P)$-projectors as $\psi^{(2)}(w)$ nears other axion insertions at $z_i$, giving rise to the subtraction terms as shown in \eqref{eqn:projectedIntegral}. We can use ${\cal D}_5(z,w;\phi_i,\psi^{(2)})$ in place of ${\cal F}(w;m)$ in section \ref{app:projectorSubtract} and follow the subtraction rule there to write the full SFT answer as
\ie
G_5=-{1\over g_s^2}\int{d^2z\over\pi}{\cal I}_{w}[(rr_h)^{L_0^+}\psi^{(2)}_0],
\fe
where ${\cal I}_w[(rr_h)^{L_0^+}\psi^{(2)}_0]$ has already performed the $w$-integral over ${\cal D}_5(z,w;\phi_i,\psi^{(2)})$ with subtractions as in \eqref{eqn:projectedIntegral}. Similarly extend the definition of ${\cal I}_w$ acting on other insertions by subtracting off the singular terms using the plumbing parameter $q_i$ following the procedures leading to \eqref{eqn:projectedIntegral}. We split the $r_h^{L_0^+}\psi^{(2)}$ insertion appearing in ${\cal D}_5(z,w;\phi_i,\psi^{(2)})$ as $\psi^{(2)}_0+\left( (rr_h)^{L_0^+} -1\right)\psi^{(2)}_0$, or equivalently by linearity of ${\cal D}_5(z,w;\phi_i,\psi^{(2)})$ in the $\psi^{(2)}$ insertion,
\ie\label{eqn:5ptSplitUnitnonUnit}
{\cal I}_w[(rr_h)^{L_0^+}\psi^{(2)}_0]&={\cal I}_w[\psi^{(2)}_0]+{\cal I}_w\left[\left((rr_h)^{L_0^+}-1\right)\psi^{(2)}_0\right]
\\
&={\cal I}^u_w[\psi^{(2)}_0]-{1\over2}{\cal I}_w\left[\int_0^{\log (rr_h)}dse^{sL_0^+}b_0^+r^{-L_0^+}[\psi^{(1)},\psi^{(1)}]'\right]+({\cal I}_w-{\cal I}_w^u)[\psi^{(2)}_0]
\\
&={\cal I}^u_w[\psi^{(2)}_0]-{1\over2}{\cal I}_w\left[\log (rr_h)b_0^+[\psi^{(1)},\psi^{(1)}]'\right]
\\
&\quad-\sum_{i=1}^4{\cal L}_i\left[\int_0^{\log(rr_i)}ds e^{sL_0^+}b_0^+r^{-L_0^+}[\psi^{(2)}_0,\phi_i]'\right].
\fe
Here, ${\cal I}^u_w[\psi^{(2)}_0]=I^u_{n=5,y=w}(m=z)$ defined in \eqref{eqn:unitRadiusIntegral}, which is the singularity-subtracted $w$-integral at unit radius. We used \eqref{eqn:radiusDependenceInsertion} to turn the second term of the first line to the second term of the second line, which then becomes the second term of the third line due to $L_0^+[\psi^{(1)},\psi^{(1)}]'=0$. The third term on the second line is nothing but the difference ${\cal Q}$ between the subtracted terms studied in \eqref{eqn:subtractionDifferencefinalExp}, since the parts other than the subtracted terms in ${\cal I}_w[\psi^{(2)}_0]$ and ${\cal I}^u_w[\psi^{(2)}_0]$ are identical. Therefore,
\ie
({\cal I}_w-{\cal I}_w^u)[\psi^{(2)}_0]=\sum_{i=1}^4{\cal Q}_i(z),
\fe
with the identifications $j_i=[\psi^{(2)}_0,\phi_i]'$, $\tilde r_i=rr_i(z)$, and ${\cal L}={\cal L}_i(z)$. We further inserted $r^{-L_0^+}$ in front of $[\psi^{(2)}_0,\phi_i]'$ using that the latter vanishes under the action by $L_0^+$, which is straightforward to check using \eqref{eqn:metricAxionSourceTerm}.

We immediately note that \eqref{eqn:4ptNonUnitPart} and $-{1\over g_s^2R^2}$ times the last term in \eqref{eqn:5ptSplitUnitnonUnit} cancel each other since $[\psi^{(2)}-\psi^{(2)}_0,\phi_i]'=0$. Note that the very fact that the $r_i$'s appearing in these canceling contributions are the same for $G_4$ and $G_5$ is a result of the geometric master equation.

We further process the second term in the last line of \eqref{eqn:5ptSplitUnitnonUnit}. Since $[b_0^+[\psi^{(1)},\psi^{(1)}]',\phi_i]'=0$, there is no nontrivial subtraction term for this term. Therefore, it is equal to the insertion of the state $\log(rr_h)b_0^+[\psi^{(1)},\psi^{(1)}]'$ to the puncture where $\psi^{(2)}$ used to be, leading to
\ie\label{eqn:5ptRemainderH}
-{1\over2}{\cal I}_w\left[\log (rr_h)b_0^+[\psi^{(1)},\psi^{(1)}]'\right]=-{1\over2}\int{d^2w\over\pi}\log(rr_h){\cal L}_h[b_0^+[\psi^{(1)},\psi^{(1)}]'],
\fe
where we defined the unit-scaled dual surface state ${\cal L}_h$ for the five-punctured sphere with one puncture left open while the other four insertions are axions.

For $n=6$, none of the insertions are affected by local chart radii at this order. There is a nontrivial $(1-\mathbb{P})$-projection as two $\psi^{(1)}$'s approach each other, which can be treated following the procedure \eqref{eqn:projectedIntegral} by considering the singular behavior of ${\cal D}_6(z,u,w;\phi_i)$ as $u\rightarrow w$. First, we integrate over $u$ while fixing $z$ and $w$, where the singular terms have already been subtracted following \eqref{eqn:projectedIntegral}. Say the result is ${\cal J}_u(w,z)$. We also separately define ${\cal J}_u^u(w,z)$ to be $I^u_{n,y}(m)$ in \eqref{eqn:unitRadiusIntegral} with $n=6,y=u,m=(w,z)$. Then, we get
\ie
G_6={1\over g_s^2}\int{d^2zd^2w\over\pi^2}{\cal J}_u(w,z)&={1\over g_s^2}\left[\int{d^2zd^2w\over\pi^2}{\cal J}^u_u(w,z)+\int{d^2zd^2w\over\pi^2}\left({\cal J}_u(w,z)-{\cal J}_u^u(w,z)\right)\right]
\\
&={1\over g_s^2}\left[\int{d^2zd^2w\over\pi^2}{\cal J}^u_u(w,z)-\int{d^2zd^2w\over\pi^2 }{\cal L}_h[b_0^+[\psi^{(1)},\psi^{(1)}]']\log(rr_h)\right],
\fe
where we used \eqref{eqn:subtractionDifferencefinalExp}. The last term, taking into account the ${1\over2}$ factor multiplying $G_6$, exactly cancels the contribution of \eqref{eqn:5ptRemainderH} to $G_5$ where $-{1\over g_s^2}$ is further multiplied.

We have therefore shown that the SFT-parameter dependent parts in $G_{4,5,6}$ cancel against each other to the order considered in this work, and the final result is simply given by the ``unit-radius'' subtraction answer
\ie
G_4+{1\over R^2}G_5+{1\over 2R^2}G_6={1\over g_s^2}\int{d^2z\over\pi}\left[{\cal D}^u_4(z;\phi_i')+{1\over R^2}\left( -{\cal I}^u_w[\psi^{(2)}_0]+{1\over2}\int{d^2w\over\pi}{\cal J}_u^u(w,z) \right)   \right],
\fe
which is what we computed in \eqref{eqn:bdryCorreltildeG}.

\section{Worldsheet correlator computations}\label{app:vertexComputations}
Four worldsheet correlators contribute to the boundary four-point correlator computation through order $1/R^2$. First, we split the axion $\varphi_i$ into its order $R^0$ part and order $R^{-2}$ part as
\ie
{}&\varphi_i=\varphi_i^{(0)}+{1\over R^2}\varphi^{(2)}_i,
\\
&\varphi^{(0)}=r^{L_0^+}\left[\partial_\mu e^{-\omega_i p_i\cdot X}V^\mu_{RR}\right],~~~\varphi^{(2)}=r^{L_0^+}\left[ \left(-\omega_i\partial_\mu({\cal U}_ie^{-\omega_ip_i\cdot X})-{1\over2}h^{(2)}_{\mu\nu}\partial^\nu e^{-\omega_i p_i\cdot X}V^\mu_{RR}  \right) \right],
\\
&V^\mu_{RR}=(L^\mu)_{\alpha\beta}c\bar c e^{-\phi/2}S^\alpha e^{-\bar\phi/2}\bar S^\beta.
\fe
Since we are interested in the ``unit-radii'' expressions, we will set $r=1$, which is assumed throughout the rest of the section. Contributions are: four $\varphi^{(0)}$ on the four-punctured sphere, one $\varphi^{(2)}$ and three $\varphi^{(0)}$ on the four-punctured sphere, the metric $\psi^{(2)}$ and four $\varphi^{(0)}$ on the five-punctured sphere, and two RR fluxes $\psi^{(1)}$ and four $\varphi^{(0)}$ on the six-punctured sphere. Throughout, we insert a factor of $-C_{S^2}$ by hand in all the correlators computed using \StringCode\ due to a difference in normalization convention for the ghost correlator between \eqref{corr:ghost} and \StringCode. We also refer the reader back to the map between \StringCode\ and appendix \ref{app:conv} in \eqref{ws:stringcode}. Finally, we denote by $\int\dd^{10}x_0$ the integral over the zero-modes associated with the worldsheet field $X^{\mu}$.

Throughout the computations, one axion insertion will be placed at $\infty$, while the remaining (axion and background) insertions will be placed at $z_p\in\{0,1,z,w,u\}$. However, \StringCode\ does not handle insertions placed directly at infinity, so that we have to place the axion at a finite $z_{4}=\frac{1}{\epsilon}$ and take the $\epsilon\to0$ limit step by step. In general, this procedure will lead to terms proportional to $\log^n{\epsilon}$, that have to be taken care of carefully. We will show how to do so in the next subsection, so that all results presented from appendix~\ref{app:piece1} onwards effectively are the expressions for $z_{4}$ at $\infty$, free of $\epsilon$. Note that this procedure is simply a tool for computations, and should not be confused with any of the regularization schemes discussed in the rest of the text.

\subsection{The fate of $\log{\epsilon}$ terms}

In performing the worldsheet correlator computation, we use a Fourier transformed representation for polynomial profiles in $X^{\mu}$, which will be introduced in appendices \ref{app:piece2} and \ref{app:piece3} (see also \cite{Belopolsky:1995vi}). The $\log{\epsilon}$ terms arise from contractions of the axion profile at $\frac{1}{\epsilon}$ with the other profiles, including the one for the metric, giving rise to $\left|\frac{1}{\epsilon}-z_p\right|^{-k_4\cdot k_p}$ where $k_4^{\mu}=\omega_4p_4^{\mu}$ for $\varphi^{(0)}$ and $-i\widetilde{q}^{\mu}$ for the Fourier-transformed $\varphi^{(2)}$, $z_p\in\{0,1,z,w,u\}$ and $k_p^{\mu}$ stands for $\omega_ip_i^{\mu}$ for other axions or $-iq^{\mu}$ for the Fourier-transformed background metric insertion. The terms also arise from the conformal mapping factor $\epsilon^{-2L_0^+}$ associated with $\varphi_4^{(2)}$ at $\frac{1}{\epsilon}$. For each of these cases, the position space expression at large $1/\epsilon$ and fixed $z_p$ is
\begin{equation}
  \left|\frac{1}{\epsilon}-z_p\right|^{-\partial_4\cdot\partial_p}\sim e^{\partial_4\cdot\partial_p\log\epsilon}\sim1+\partial_4\cdot\partial_p\log{\epsilon}+\cdots.
\end{equation}
Summing over all the sources of these $\log{\epsilon}$ terms, we find that they are proportional to $\partial_4\cdot\partial_{tot}$ acting on the integrand of the zero-mode integral where $\partial_{tot}=\partial_1+\partial_2+\partial_3+\partial_4+\partial_q=\partial_{x_0}$ is the sum of derivatives acting on all insertions carrying (complex) momenta or $x_0$-dependence. More precisely, we will have expressions of the form
\begin{equation} \label{eqn:totalDepsilon}
  \int d^{10}x_0e^{\partial_4\cdot\partial_{tot}\log\epsilon}\mathcal{I}(x_0).
\end{equation}
Note that not all terms in $\mathcal{I}(x_0)$ have dependence on all the variables whose derivatives constitute $\partial_{tot}$, in which case the associated term $\partial_i$ acts trivially. Furthermore, the fact that these $\log{\epsilon}$ terms arise from $e^{-\omega_4p_4\cdot X}$ and an overall scaling factor is decisive in being able to write \eqref{eqn:totalDepsilon}, where $\partial_{tot}$ acts on the full $\mathcal{I}(x_0)$, the expression that is lifted to $AdS_5\times S^5$ in section \ref{sec:lift}. We thus discard these extra contributions proportional to $\log\epsilon$ and proceed with the $\epsilon\to0$ limit of the worldsheet correlators by restricting to the $\epsilon$-independent terms. This procedure is assumed for the rest of the section.

\subsection{${\cal C}_4(z,\bar z,S_{ij})$}

\subsubsection{Zeroth-order ${\cal C}_4^{(0)}(z,\bar{z},S_{ij})$}\label{app:piece1}
We start with the zeroth-order computation where all axion insertions $\varphi_i^{(0)}$ are $Q$-closed, a standard on-shell worldsheet CFT computation. The calculation is carried out in \StringCode\ to maintain consistency with the conventions used in higher-point correlators. As usual, we fix three out of the four insertions to be positioned at $0,1$ and $\frac{1}{\epsilon}$ (before taking $\epsilon\to 0$), with the position of the unfixed insertion denoted by $z$.
\begin{equation}
    (z_1,z_2,z_3,z_4)\mapsto\left(0,z,1,\frac{1}{\epsilon}\right)\mapsto\left(0,z,1,\infty\right)
\end{equation}
Furthermore, since all vertex operators are in the RR sector at picture $(-\frac{1}{2},-\frac{1}{2})$, we do not need to insert any PCOs. We find
\begin{equation}
\begin{split}
&{\cal C}_4^{(0)}(z,\bar{z},S_{ij})=\Big\langle\varphi_4(\infty)\varphi_1(0)\varphi_3(1)\left(\bar{b}_{-1}b_{-1}\varphi_2\right)(z,\bar z)\Big\rangle
=-C_{S^2}\int d^{10}x_0 e^{-\sum_{i=1}^4\omega_ip_i\cdot x_0}\mathrm{KN}(S_{ij})\times\\
&\times\Bigg[-\frac{1}{4|1-z|^2}\mathrm{Tr}\big(U^{\mu}A_4U^{\nu}A_1\big)\mathrm{Tr}\big(U_{\mu}A_3U_{\nu}A_2\big)
+\frac{1}{4z(1-\bar z)}\mathrm{Tr}\big(U^{\mu}A_4U^{\nu}A_1U_{\mu}A_2U_{\nu}A_3\big)\\
&\qquad+\frac{1}{4(1-z)\bar z}\mathrm{Tr}\big(U^{\nu}A_4U^{\mu}A_1U_{\nu}A_2U_{\mu}A_3\big)
-\frac1{4|z|^2}\mathrm{Tr}\big(U^{\mu}A_4U^{\nu}A_3\big)\mathrm{Tr}\big(U_{\mu}A_1U_{\nu}A_2\big)\Bigg],
\label{eqn:4pt0}
\end{split}
\end{equation}
as can be verified with (\ref{corr:fourS}). Here, $\mathrm{KN}(S_{ij})$ denotes the standard Koba--Nielsen factor
\begin{equation}
    \mathrm{KN}(S_{ij})\equiv |1-z|^{-2S_{23}}|z|^{-2S_{12}}.
\label{eqn:KN}
\end{equation}
The axion kinematics appears through $\left(A_i\right)_{\alpha\beta}\equiv -\omega_ip_i^{\mu}(L_{\mu})_{\alpha\beta}e^{-\omega_i p_i\cdot (x_0)_i}$ and $S_{ij}\equiv\frac{1}{2}\partial^{A_i}\cdot\partial^{A_j}=\frac{1}{2}\omega_i\omega_jp_i\cdot p_j$. The gamma-traces in (\ref{eqn:4pt0}) can be computed explicitly using \StringCode's gamma-matrix basis yielding quadratic polynomials in the $S_{ij}$. Alternatively, \eqref{cliff:trace4}, \eqref{cliff:contract4} and \eqref{cliff:contract5} give the relevant expressions. We arrive at
\begin{equation} \label{eqn:4pt0final}
\begin{split}
    {\cal C}_4^{(0)}(z,\bar{z},S_{ij})=~C_{S^2}\int d^{10}x_0e^{-\sum_{i=1}^4\omega_ip_i\cdot x_0}\frac{256\mathrm{KN}(S_{ij})}{|z|^2|1-z|^2}\Big[&\big(2-3(z+\bar z)+6|z|^2\big)S_{13}S_{24}\\
&+\big(6-3(z+\bar z)+2|z|^2\big)S_{12}S_{34}\\
&+\big(2+z+\bar z+2|z|^2\big)S_{14}S_{23}\Big].
\end{split}
\end{equation}

\subsubsection{Second-order ${\cal C}_4^{(2)}(z,\bar{z},S_{ij},x_0)$}\label{app:piece2}
For the four-punctured sphere with one insertion of $\varphi^{(2)}$ and three insertions of $\varphi^{(0)}$, the computations are very similar to ${\cal C}_4^{(0)}$ discussed above. The computation with \StringCode\ yields \eqref{eqn:4pt0}, where now one of the $(A_i)_{\alpha\beta}$'s is not $Q$-closed. There is a new ingredient, however, that will show up again in the 5-point computation involving $\psi^{(2)}$: at second order in $\frac{1}{R}$, the profile is a polynomial in $X^{\mu}$ as dictated by \eqref{eqn:axionGen} and \eqref{eqn:axionFS}. From the point of view of \StringCode, this means we will work with a Fourier-transformed representation \cite{Belopolsky:1995vi} for $\varphi^{(2)}$ as
\begin{equation}
\begin{split}
\widetilde{\widetilde f^i_a}(X;\omega_i)={}&\int d^{10}\widetilde{q}~e^{i\widetilde q\cdot X}\bigg[i\widetilde q_af_i(\widetilde q)\\
&+\frac{\omega_i}{2R^2}\Big(\frac17p_i^b\frac{\partial}{\partial\widetilde q^a}\frac{\partial}{\partial\widetilde q^b}-p_{ia}\Big(\frac37\frac{\partial}{\partial\widetilde q_c}\frac{\partial}{\partial\widetilde q^c}+\frac25\frac{\partial}{\partial\widetilde q_I}\frac{\partial}{\partial\widetilde q^I}\Big)\Big)\delta^{10}\big(\widetilde q-i\omega_ip_i\big)\bigg],\\
\widetilde{\widetilde f^i_I}(X;\omega_i)={}&\int d^{10}\widetilde{q}~e^{i\widetilde q\cdot X}i\widetilde q_If_i(\widetilde q),
\label{eqn:axionFSFourier}
\end{split}
\end{equation}
where
\begin{equation}
f_i(\widetilde q)=\Big[1+\frac{\omega_i}{2R^2}\frac{\partial}{\partial\widetilde q_a}\frac{\partial}{\partial\widetilde q^a}+\frac{i\omega_i}{R^2}p_{ia}\frac{\partial}{\partial\widetilde q_a}\Big(\frac3{14}\frac{\partial}{\partial\widetilde q_b}\frac{\partial}{\partial\widetilde q^b}+\frac15\frac{\partial}{\partial\widetilde q_I}\frac{\partial}{\partial\widetilde q^I}\Big)\Big]\delta^{10}\big(\widetilde q-i\omega_ip_i\big).
\label{eqn:axionFourierWeight}
\end{equation}
Then, the computation involves the extra steps of performing an integration by parts on $\widetilde{q}$, and then integrating the $\delta$-function that sets $\widetilde q=i\omega_ip_i$. The required pieces are
\begin{equation}
\begin{split}
&{\cal C}_4^{(2),1}(z,\bar{z},S_{ij})=\Big\langle\varphi_4(\infty)\varphi_1^{(2)}(0)\varphi_3(1)\left(\bar{b}_{-1}b_{-1}\varphi_2\right)(z,\bar z)\Big\rangle\\
&\quad=C_{S^2}\int d^{10}x_0e^{-\sum_{i=1}^4\omega_ip_i\cdot x_0}\frac{128\mathrm{KN}(S_{ij})}{|z|^2|1-z|^2}\big(2-(z+\bar z)+4|z|^2\big)S_{23}S_{24}\log|z|^2\big(S_{12}\log|z|^2+2\omega_1\big)\\
&\qquad+{\cal C}_4^{(2),1,x_0}(z,\bar{z},S_{ij},x_0),
\label{eqn:4ptCorrected1}
\end{split}
\end{equation}
\begin{equation}
\begin{split}
&{\cal C}_4^{(2),2}(z,\bar{z},S_{ij})=\Big\langle\varphi_4(\infty)\varphi_1(0)\varphi_3(1)\left(\bar{b}_{-1}b_{-1}\varphi_2^{(2)}\right)(z,\bar z)\Big\rangle\\
&\quad=C_{S^2}\int d^{10}x_0e^{-\sum_{i=1}^4\omega_ip_i\cdot x_0}\frac{128\mathrm{KN}(S_{ij})}{|z|^2|1-z|^2}S_{13}\bigg\{\Big[\big(2-(z+\bar z)+4|z|^2\big)S_{14}\log|z|^2\\
&\qquad+\big(4-3(z+\bar z)+4|z|^2\big)S_{34}\log|1-z|^2\Big]\big(S_{12}\log|z|^2+S_{23}\log|1-z|^2+2\omega_2\big)\\
&\qquad-\tfrac17\mathcal{C}_4^{fr}(z,\bar z,S_{ij})\log|z|^2\log|1-z|^2\big(3S_{12}\log|z|^2+3S_{23}\log|1-z|^2+7\omega_2\big)\bigg\}\\
&\qquad+{\cal C}_4^{(2),2,x_0}(z,\bar{z},S_{ij},x_0),
\label{eqn:4ptCorrected2}
\end{split}
\end{equation}
\begin{equation}
\begin{split}
&{\cal C}_4^{(2),3}(z,\bar{z},S_{ij})=\Big\langle\varphi_4(\infty)\varphi_1(0)\varphi_3^{(2)}(1)\left(\bar{b}_{-1}b_{-1}\varphi_2\right)(z,\bar z)\Big\rangle\\
&\quad=C_{S^2}\int d^{10}x_0e^{-\sum_{i=1}^4\omega_ip_i\cdot x_0}\frac{128\mathrm{KN}(S_{ij})}{|z|^2|1-z|^2}\big(4-3(z+\bar z)+4|z|^2\big)S_{12}S_{24}\log|1-z|^2\big(S_{23}\log|1-z|^2+2\omega_3\big)\\
&\qquad+{\cal C}_4^{(2),3,x_0}(z,\bar{z},S_{ij},x_0),
\label{eqn:4ptCorrected3}
\end{split}
\end{equation}
\begin{equation}
{\cal C}_4^{(2),4}(z,\bar{z},S_{ij})=\Big\langle\varphi_4^{(2)}(\infty)\varphi_1(0)\varphi_3(1)\left(\bar{b}_{-1}b_{-1}\varphi_2\right)(z,\bar z)\Big\rangle=0+{\cal C}_4^{(2),4,x_0}(z,\bar{z},S_{ij},x_0),
\label{eqn:4ptCorrected4}
\end{equation}
where ${\cal C}_4^{fr}$ is given in \eqref{eqn:4ptRed} and the $x_0$-dependent contributions ${\cal C}_4^{(2),n,x_0}(z,\bar{z},S_{ij},x_0)$ are presented in appendix~\ref{app:zeroModes}. The final answer is
\begin{equation}
  {\cal C}_4^{(2)}(z,\bar{z},S_{ij},x_0) = \sum_{n=1}^4{\cal C}_4^{(2),n}(z,\bar{z},S_{ij},x_0)
\end{equation}

\subsection{${\cal C}_5(z,\bar{z},S_{ij},x_0)$}\label{app:piece3}

We move on to the five-point sphere correlator with the insertion of four $\varphi_i^{(0)}$'s and one background metric string field $\psi^{(2)}$, which is integrated over $d^2w$. As mentioned in appendix~\ref{app:SFTdetails}, the total picture of the insertions is $(-3,-3)$, so we place the holomorphic/anti-holomorphic PCO pair $\mathcal{X}_0\bar{\mathcal{X}}_0$ on $\psi^{(2)}$. This operation involves \eqref{pco:NS}, and the $\eta$ term drops from the correlator by $\phi$-charge conservation, \eqref{ws:cocycle}, while the $\partial\phi$ term vanishes due to the transversality of the metric profile. We compute
\begin{equation}
    {\cal C}_5(z,\bar{z},S_{ij},x_0) = -\Big\langle\varphi_4(\infty)\varphi_1(0)\varphi_3(1)\left(\bar{b}_{-1}b_{-1}\varphi_2\right)(z,\bar z)\left(\bar{b}_{-1}b_{-1}\mathcal{X}_0\bar{\mathcal{X}}_0\psi^{(2)}\right)(w,\bar{w})\Big\rangle.
\end{equation}
Direct evaluation produces
\begin{equation}\label{eqn:5ptcompact}
\begin{aligned}
{\mathcal{C}}_5(z,\bar{z},&S_{ij},x_0)=-C_{S^2}\int d^{10}x_0e^{-\sum_{i=1}^4\omega_ip_i\cdot x_0}\frac{\KN_5(z,\bar{z},w,\bar{w})}{4}\sum_{i,j=1}^{4}\Bigg(\frac{h^{(2)}_{\mu_1\mu_2}}{(w-z_i)(\bar w-\bar z_j)}\\
&\times\Bigg[\frac{1}{4z(1-\bar z)}\Tr\big(U^{\mu}\tilde A_4U^{\nu}\tilde A_1^TU_{\mu}\tilde A_2U_{\nu}\tilde A_3^T\big)
+\frac{1}{4(1-z)\bar z}\Tr\big(U^{\nu}\tilde A_4^TU^{\mu}\tilde A_1U_{\nu}\tilde A_2^TU_{\mu}\tilde A_3\big)\\
&-\frac1{4|z|^2}\Tr\big(U^{\mu}\tilde A_4U^{\nu}\tilde A_3^T\big)\Tr\big(U_{\mu}\tilde A_1U_{\nu}\tilde A_2^T\big)-\frac{1}{4|1-z|^2}\Tr\big(U^{\mu}\tilde A_4U^{\nu}\tilde A_1^T\big)\Tr\big(U_{\mu}\tilde A_3U_{\nu}\tilde A_2^T\big)\Bigg]\Bigg),
\end{aligned}
\end{equation}
where for each $i,j$ pair in the sum,
\ie
\tilde A_k=\begin{cases}
A_k,~~~\text{if $k\neq i$, $k\neq j$}
\\
\Big(\partial^{A_i}_{\mu_1}+\tfrac12\partial^h_\kappa L^\kappa U^{\mu_1}\Big)A_i,~~~\text{if $k=i$, $k\neq j$}
\\
A_j\Big(\partial^{A_j}_{\mu_2}-\tfrac12\partial^h_\lambda U^\lambda L^{\mu_2}\Big),~~~\text{if $k=j$, $k\neq i$}
\\
\Big(\partial^{A_i}_{\mu_1}+\tfrac12\partial^h_\kappa L^\kappa U^{\mu_1}\Big)A_i\Big(\partial^{A_j}_{\mu_2}-\tfrac12\partial^h_\lambda U^\lambda L^{\mu_2}\Big),~~~\text{if $k=i=j$}.
\end{cases}
\fe
Here, $\partial^{A_i}_\mu$ is the derivative ${\partial\over\partial X^\mu}$ that acts only on $A_i$ and $\partial^h_\lambda$ is the derivative ${\partial\over\partial X^\lambda}$ that acts only on $h^{(2)}_{\mu\nu}$, with the understanding that the location of the derivatives is immaterial and they always act on the target $A_i$ or $h^{(2)}_{\mu\nu}$. Also, we defined
\begin{equation} \label{eqn:KN5}
    \KN_5(z,\bar{z},w,\bar{w})\equiv\KN(S_{ij})|w|^{-2S_{1h}}|1-w|^{-2S_{3h}}|z-w|^{-2S_{2h}},\quad S_{ih}=\tfrac12\partial^{A_i}\cdot\partial^h.
\end{equation}
Next, we turn to a Fourier transformed representation of the metric profile (\ref{eqn:TTmetric})
\begin{equation}
    h^{(2)}_{\mu\nu}(X) = \int d^{10}q~\widetilde{h}_{\mu\nu}(q)e^{iq\cdot X},
\end{equation}
leading to
\ie\label{eqn:TTmetricFourier}
\widetilde h_{ab}(q)&=\Big[\frac17\frac{\partial}{\partial q^a}\frac{\partial}{\partial q^b}-\delta_{ab}\Big(\frac37\frac{\partial}{\partial q_c}\frac{\partial}{\partial q^c}+\frac25\frac{\partial}{\partial q_I}\frac{\partial}{\partial q^I}\Big)\Big]\delta^{10}(q),
\\
\widetilde h_{IJ}(q)&=\Big[-\frac17\frac{\partial}{\partial q^I}\frac{\partial}{\partial q^J}+\delta_{IJ}\Big(\frac37\frac{\partial}{\partial q_K}\frac{\partial}{\partial q^K}+\frac25\frac{\partial}{\partial q_c}\frac{\partial}{\partial q^c}\Big)\Big]\delta^{10}(q),
\\
\widetilde h_{aI}(q)&=0,
\fe
which is the natural representation from the point of view of \StringCode. Once this is done, (\ref{eqn:5ptcompact}) is completely expressed in terms of axion and background momenta. To proceed, we perform the same gamma-traces as above, followed by integration by parts of the derivatives acting on $\delta^{10}(q)$, where the last step sets $q^{\mu}\to 0$. In particular, note that we have not performed any integration over the $x_0$ zero-modes. We obtain
{\allowdisplaybreaks
\begin{align}
&{\mathcal{C}}_5(z,\bar{z},S_{ij},x_0)=-C_{S^2}\int d^{10}x_0e^{-\sum_{i=1}^4\omega_ip_i\cdot x_0}\frac{64\mathrm{KN}(S_{ij})}{|z|^2|1-z|^2}\notag\\
&\times\Bigg[\mathcal{C}_4^{fr}(z,\bar z,S_{ij})\bigg\{\frac1{|w|^2}\Big[4-S_{12}\log|w-z|^2\notag\\
&\qquad+\tfrac17S_{12}^2\log^2|w-z|^2-S_{13}\log|1-w|^2\notag\\
&\qquad+\tfrac27S_{12}S_{13}\log|1-w|^2\log|w-z|^2+\tfrac17S_{13}^2\log^2|1-w|^2\Big]\notag\\
&\quad+\frac1{|1-w|^2}\Big[4-S_{23}\log|w-z|^2+\tfrac17S_{23}^2\log^2|w-z|^2-S_{13}\log|w|^2\notag\\
&\qquad+\tfrac27S_{13}S_{23}\log|w|^2\log|w-z|^2+\tfrac17S_{13}^2\log^2|w|^2\Big]\notag\\
&\quad+\frac1{|w-z|^2}\Big[4-S_{12}\log|w|^2-S_{23}\log|1-w|^2+\tfrac17S_{12}^2\log^2|w|^2\notag\\
&\qquad+\tfrac27S_{12}S_{23}\log|w|^2\log|1-w|^2+\tfrac17S_{23}^2\log^2|1-w|^2\Big]\notag\\
&\quad+\Big(\frac1{w(\bar w-1)}+\frac1{(w-1)\bar w}\Big)\Big[\tfrac12S_{13}\big(\log|w|^2+\log|1-w|^2\big)+\tfrac17S_{12}S_{23}\log^2|w-z|^2\notag\\
&\qquad-\tfrac57S_{13}S_{23}\log|1-w|^2\log|w-z|^2-\tfrac57S_{12}S_{13}\log|w|^2\log|w-z|^2\notag\\
&\qquad-\tfrac57S_{13}^2\log|w|^2\log|1-w|^2\Big]\notag\\
&\quad+\Big(\frac1{w(\bar w-\bar z)}+\frac1{(w-z)\bar w}\Big)\Big[\tfrac12S_{12}\big(\log|w|^2+\log|w-z|^2\big)+\tfrac17S_{13}S_{23}\log^2|1-w|^2\notag\\
&\qquad-\tfrac57S_{12}S_{23}\log|1-w|^2\log|w-z|^2-\tfrac57S_{12}^2\log|w|^2\log|w-z|^2\notag\\
&\qquad-\tfrac57S_{12}S_{13}\log|w|^2\log|1-w|^2\Big]\notag\\
&\quad+\Big(\frac1{(w-1)(\bar w-\bar z)}+\frac1{(w-z)(\bar w-1)}\Big)\Big[\tfrac12S_{23}\big(\log|1-w|^2+\log|w-z|^2\big)\notag\\
&\qquad-\tfrac57S_{23}^2\log|1-w|^2\log|w-z|^2+\tfrac17S_{12}S_{13}\log^2|w|^2\notag\\
&\qquad-\tfrac57S_{13}S_{23}\log|w|^2\log|1-w|^2-\tfrac57S_{12}S_{23}\log|w|^2\log|w-z|^2\Big]\bigg\}\notag\\
&\quad+\bigg\{\Big(\frac1{w(\bar w-1)}+\frac1{(w-1)\bar w}\Big)\Big[-\big(5-6(z+\bar z)+12|z|^2\big)S_{13}S_{24}\notag\\
&\qquad-\tfrac32\big(4-5(z+\bar z)+4|z|^2\big)S_{12}S_{34}+\tfrac32\big(2-z-\bar z-4|z|^2\big)S_{14}S_{23}\Big]\notag\\
&\quad+\tfrac14\log|w-z|^2\bigg[\frac1{w(\bar w-1)}\Big((16-15z-9\bar z+16|z|^2)S_{12}S_{13}S_{24}\notag\\
&\qquad+(8-7z-\bar z+16|z|^2)S_{13}S_{23}S_{24}-(16-z-7\bar z+8|z|^2)S_{12}S_{23}(S_{14}+S_{34})\notag\\
&\qquad+3(z-\bar z)(S_{12}^2S_{34}+S_{14}S_{23}^2)\Big)+\frac1{(w-1)\bar w}\Big((16-9z-15\bar z+16|z|^2)S_{12}S_{13}S_{24}\notag\\
&\qquad+(8-z-7\bar z+16|z|^2)S_{13}S_{23}S_{24}-(16-7z-\bar z+8|z|^2)S_{12}S_{23}(S_{14}+S_{34})\notag\\
&\qquad-3(z-\bar z)(S_{12}^2S_{34}+S_{14}S_{23}^2)\Big)\bigg]\notag\\
&\quad+\Big(\frac1{w(\bar w-\bar z)}+\frac1{(w-z)\bar w}\Big)\Big[-\big(12-6(z+\bar z)+5|z|^2\big)S_{12}S_{34}\notag\\
&\qquad-\tfrac32\big(4-5(z+\bar z)+4|z|^2\big)S_{13}S_{24}-\tfrac32\big(4+z+\bar z-2|z|^2\big)S_{14}S_{23}\Big]\notag\\
&\quad+\tfrac14\log|1-w|^2\bigg[\frac1{w(\bar w-\bar z)}\Big((16-9z-15\bar z+16|z|^2)S_{12}S_{13}S_{34}\notag\\
&\qquad+(16-z-7\bar z+8|z|^2)S_{12}S_{23}S_{34}-(8-7z-\bar z+16|z|^2)S_{13}S_{23}(S_{14}+S_{24})\notag\\
&\qquad-3(z-\bar z)(S_{13}^2S_{24}+S_{14}S_{23}^2)\Big)+\frac1{(w-z)\bar w}\Big((16-15z-9\bar z+16|z|^2)S_{12}S_{13}S_{34}\notag\\
&\qquad+(16-7z-\bar z+8|z|^2)S_{12}S_{23}S_{34}-(8-z-7\bar z+16|z|^2)S_{13}S_{23}(S_{14}+S_{24})\notag\\
&\qquad+3(z-\bar z)(S_{13}^2S_{24}+S_{14}S_{23}^2)\Big)\bigg]\notag\\
&\quad+\Big(\frac1{(w-1)(\bar w-\bar z)}+\frac1{(w-z)(\bar w-1)}\Big)\Big[-\big(5+z+\bar z+5|z|^2\big)S_{14}S_{23}\notag\\
&\qquad-\tfrac32\big(4+z+\bar z-2|z|^2\big)S_{12}S_{34}+\tfrac32\big(2-z-\bar z-4|z|^2\big)S_{13}S_{24}\Big]\notag\\
&\quad+\tfrac14\log|w|^2\bigg[\frac1{(w-1)(\bar w-\bar z)}\Big((16-7z-\bar z+8|z|^2)S_{12}S_{14}S_{23}\notag\\
&\qquad+(8-7z-\bar z+16|z|^2)S_{13}S_{14}S_{23}-(16-9z-15\bar z+16|z|^2)S_{12}S_{13}(S_{24}+S_{34})\notag\\
&\qquad+3(z-\bar z)(S_{12}^2S_{34}+S_{13}^2S_{24})\Big)+\frac1{(w-z)(\bar w-1)}\Big((16-z-7\bar z+8|z|^2)S_{12}S_{14}S_{23}\notag\\
&\qquad+(8-z-7\bar z+16|z|^2)S_{13}S_{14}S_{23}-(16-15z-9\bar z+16|z|^2)S_{12}S_{13}(S_{24}+S_{34})\notag\\
&\qquad-3(z-\bar z)(S_{12}^2S_{34}+S_{13}^2S_{24})\Big)\bigg]\bigg\}\Bigg]\notag\\
&\qquad+{\mathcal{C}}_5^{x_0}(z,\bar{z},S_{ij},x_0),
\label{eqn:5ptFinalSnoMC}
\end{align}}
where the $x_0$-dependent terms ${\mathcal{C}}_5^{x_0}(z,\bar{z},S_{ij},x_0)$ are written down in appendix~\ref{app:zeroModes} and we have defined the reduced 4-point worldsheet correlator
\begin{equation} \label{eqn:4ptRed}
  \begin{split}
    \mathcal{C}_4^{fr}(z,\bar{z},S_{ij})\equiv{}&\Big[\big(2-3(z+\bar z)+6|z|^2\big)S_{13}S_{24}+\big(6-3(z+\bar z)+2|z|^2\big)S_{12}S_{34}
    \\
    &+\big(2+z+\bar z+2|z|^2\big)S_{14}S_{23}\Big]
  \end{split}
\end{equation}
that appears in (\ref{eqn:4pt0final}).

\subsection{The origin of zero-modes}\label{app:zeroModes}
From the point of view of performing Wick contractions, the existence of the zero-mode dependent terms in the final expression for the correlators is evident. However, in the Fourier-transformation route of \cite{Belopolsky:1995vi}, recognizing their appearance is more delicate. Since we think that this way of performing these computations is more convenient and must be generalized for other backgrounds treated under our SFT framework (such as in \cite{Kim:2026kex}), we dedicate this subsection to explaining it in detail and providing the explicit expressions.

Schematically, the full computation involving zero-mode integration and the Fourier-transformed profile involves, at the stage that precedes integration by parts of the differential operator $\Delta^k_{A_k}$ built out of $\frac{\partial}{\partial q_k}$ with the index structure $A_k$ of the $k$-th background insertion, acting on the $k$-th background momentum $\delta$-function, considering the following expression
\begin{equation}\label{eqn:zeroModeSchematic}
  \int d^{10}x_0\int \prod_{j=1}^nd^{10}q_j~ e^{-\sum_{i=1}^4\omega_i\cdot p_i x_0+\sum_{j=1}^niq_j\cdot x_0}\widetilde{\mathcal{C}}_{4+n}(\omega_ip_i,z,\bar{z},w_j)\KN_{4+n}(\omega_ip_i,q_j,w_j,z)\prod_{k=1}^n\Delta^k_{A_k}\delta^{10}(q_k)
\end{equation}
where $\widetilde{\mathcal{C}}_{4+n}(\omega_ip_i,z,\bar{z},w_j)$ involves contractions among the external state insertions, as well as contractions of the latter with the background insertions, with the exception of their Fourier-transformed profiles $e^{iq_j\cdot X}$. Then, performing integration by parts on $\Delta^k_{A_k}$ will involve, in particular, terms where it acts only on $\KN_{4+n}(\omega_ip_i,q_j,w_j,z)$, as well as mixed terms where it acts on both $\KN_{4+n}(\omega_ip_i,q_j,w_j,z)$ and $e^{-\sum_{i=1}^4\omega_ip_i x_0+\sum_{j=1}^niq_jx_0}$, or solely on $e^{-\sum_{i=1}^4\omega_ip_i x_0+\sum_{j=1}^niq_jx_0}$. The first case produces precisely the $x_0$-independent terms presented in the last two subsections. The last two cases are precisely the terms which produce nontrivial $x_0$-dependent terms. These are important for obtaining the final covariant expression in section \ref{sec:result}, and in our cases of interest lead to
{\allowdisplaybreaks
\begin{align}
&{\cal C}_4^{(2),1,x_0}(z,\bar{z},S_{ij},x_0)=C_{S^2}\int d^{10}x_0e^{-\sum_{i=1}^4\omega_ip_i\cdot x_0}\frac{128\KN(S_{ij})}{|z|^2|1-z|^2}\Big[\tfrac{1}{2}\big(2\omega_1+\omega_1(p_1\cdot x_0)\notag\\
&\qquad +\log|z|^2S_{12}\big)\big(\big(2+2|z|^2+(z+\bar z)\big)\omega_4(p_4\cdot x_0)S_{23}\notag\\
&\qquad +\big(2+6|z|^2-3(z+\bar z)\big)\omega_3(p_3\cdot x_0)S_{24}+\big(6+2|z|^2-3(z+\bar z)\big)\omega_2(p_2\cdot x_0)S_{34}\big)\notag\\
&\qquad +\log|z|^2\big(2+4|z|^2-(z+\bar z)\big)\omega_1(p_1\cdot x_0)S_{23}S_{24}+\mathcal{C}_4^{fr}(z,\bar z,S_{ij})\Big[\notag\\
&\qquad -\tfrac{1}{7}\log|z|^2\omega_2(p_2\cdot x_0)\big(7\omega_1+3\omega_1(p_1\cdot x_0)+3\log|z|^2S_{12}\big)\notag\\
&\qquad -\tfrac{1}{35}\big(15x_{0a}x_0^a+14x_{0I}x_0^I\big)\big(\omega_1(p_1\cdot x_0)+\log|z|^2S_{12}\big)-x_{0a}x_0^a\omega_1\Big]\Big].\label{eqn:4ptCorrected1X}
\end{align}}

{\allowdisplaybreaks
\begin{align}
&{\cal C}_4^{(2),2,x_0}(z,\bar{z},S_{ij},x_0)=C_{S^2}\int d^{10}x_0e^{-\sum_{i=1}^4\omega_ip_i\cdot x_0}\frac{128\KN(S_{ij})}{|z|^2|1-z|^2}\notag\\
&\times\Big[\tfrac{1}{2}\big(2\omega_2+\omega_2(p_2\cdot x_0)+\log|z|^2S_{12}+\log|1-z|^2S_{23}\big)\notag\\
&\qquad \big(\big(2+6|z|^2-3(z+\bar z)\big)\omega_4(p_4\cdot x_0)S_{13}+\big(2+2|z|^2+(z+\bar z)\big)\omega_3(p_3\cdot x_0)S_{14}\notag\\
&\qquad +\big(6+2|z|^2-3(z+\bar z)\big)\omega_1(p_1\cdot x_0)S_{34}\big)+\omega_2(p_2\cdot x_0)S_{13}\big(\notag\\
&\qquad \log|z|^2\big(2+4|z|^2-(z+\bar z)\big)S_{14}+\log|1-z|^2\big(4+4|z|^2-3(z+\bar z)\big)S_{34}\big)\notag\\
&\qquad +\mathcal{C}_4^{fr}(z,\bar z,S_{ij})\Big[-\tfrac{1}{7}\big(\log|z|^2\omega_1(p_1\cdot x_0)+\log|1-z|^2\omega_3(p_3\cdot x_0)\big)\big(7\omega_2+3\omega_2(p_2\cdot x_0)\notag\\
&\qquad +3\log|z|^2S_{12}+3\log|1-z|^2S_{23}\big)-\tfrac{3}{7}\log|z|^2\log|1-z|^2\omega_2(p_2\cdot x_0)S_{13}\notag\\
&\qquad -\tfrac{1}{35}\big(15x_{0a}x_0^a+14x_{0I}x_0^I\big)\big(\omega_2(p_2\cdot x_0)+\log|z|^2S_{12}+\log|1-z|^2S_{23}\big)-x_{0a}x_0^a\omega_2\Big]\Big].\label{eqn:4ptCorrected2X}
\end{align}}

{\allowdisplaybreaks
\begin{align}
&{\cal C}_4^{(2),3,x_0}(z,\bar{z},S_{ij},x_0)=C_{S^2}\int d^{10}x_0e^{-\sum_{i=1}^4\omega_ip_i\cdot x_0}\frac{128\KN(S_{ij})}{|z|^2|1-z|^2}\Big[\tfrac{1}{2}\big(2\omega_3+\omega_3(p_3\cdot x_0)\notag\\
&\qquad +\log|1-z|^2S_{23}\big)\big(\big(6+2|z|^2-3(z+\bar z)\big)\omega_4(p_4\cdot x_0)S_{12}\notag\\
&\qquad +\big(2+2|z|^2+(z+\bar z)\big)\omega_2(p_2\cdot x_0)S_{14}+\big(2+6|z|^2-3(z+\bar z)\big)\omega_1(p_1\cdot x_0)S_{24}\big)\notag\\
&\qquad +\log|1-z|^2\big(4+4|z|^2-3(z+\bar z)\big)\omega_3(p_3\cdot x_0)S_{12}S_{24}+\mathcal{C}_4^{fr}(z,\bar z,S_{ij})\Big[\notag\\
&\qquad -\tfrac{1}{7}\log|1-z|^2\omega_2(p_2\cdot x_0)\big(7\omega_3+3\omega_3(p_3\cdot x_0)+3\log|1-z|^2S_{23}\big)\notag\\
&\qquad -\tfrac{1}{35}\big(15x_{0a}x_0^a+14x_{0I}x_0^I\big)\big(\omega_3(p_3\cdot x_0)+\log|1-z|^2S_{23}\big)-x_{0a}x_0^a\omega_3\Big]\Big].\label{eqn:4ptCorrected3X}
\end{align}}

{\allowdisplaybreaks
\begin{align}
&{\cal C}_4^{(2),4,x_0}(z,\bar{z},S_{ij},x_0)=C_{S^2}\int d^{10}x_0e^{-\sum_{i=1}^4\omega_ip_i\cdot x_0}\frac{128\KN(S_{ij})}{|z|^2|1-z|^2}\notag\\
&\times\Big[\tfrac{1}{2}\omega_4\big(2+(p_4\cdot x_0)\big)\big(\big(6+2|z|^2-3(z+\bar z)\big)\omega_3(p_3\cdot x_0)S_{12}\notag\\
&\qquad +\big(2+6|z|^2-3(z+\bar z)\big)\omega_2(p_2\cdot x_0)S_{13}+\big(2+2|z|^2+(z+\bar z)\big)\omega_1(p_1\cdot x_0)S_{23}\big)\notag\\
&\qquad +\mathcal{C}_4^{fr}(z,\bar z,S_{ij})\Big[-\tfrac{1}{35}\big(15x_{0a}x_0^a+14x_{0I}x_0^I\big)\omega_4(p_4\cdot x_0)-x_{0a}x_0^a\omega_4\Big]\Big].\label{eqn:4ptCorrected4X}
\end{align}}

{\allowdisplaybreaks
\begin{align}
&{\cal C}_5^{x_0}(z,\bar{z},S_{ij},x_0)=-C_{S^2}\int d^{10}x_0e^{-\sum_{i=1}^4\omega_ip_i\cdot x_0}\frac{64\KN(S_{ij})}{|z|^2|1-z|^2}\notag\\
&\times\Big[\Big(\tfrac{1}{w(\bar w-1)}+\tfrac{1}{(w-1)\bar w}\Big)\tfrac{1}{2}\big(\big(6+2|z|^2-3(z+\bar z)\big)\omega_4(p_4\cdot x_0)S_{12}S_{13}\notag\\
&\qquad -2\big(4+2|z|^2-(z+\bar z)\big)\omega_3(p_3\cdot x_0)S_{12}S_{14}+\big(2+2|z|^2+(z+\bar z)\big)\omega_2(p_2\cdot x_0)S_{13}S_{14}\notag\\
&\qquad +\big(2+2|z|^2+(z+\bar z)\big)\omega_4(p_4\cdot x_0)S_{13}S_{23}+\big(2+6|z|^2-3(z+\bar z)\big)\big(\omega_1(p_1\cdot x_0)\notag\\
&\qquad +\omega_3(p_3\cdot x_0)\big)S_{13}S_{24}+\big(6+2|z|^2-3(z+\bar z)\big)\omega_2(p_2\cdot x_0)S_{13}S_{34}\notag\\
&\qquad -2\big(4+2|z|^2-(z+\bar z)\big)\omega_1(p_1\cdot x_0)S_{23}S_{34}\big)-(z-\bar z)\Big(\tfrac{1}{w(\bar w-1)}\notag\\
&\qquad -\tfrac{1}{(w-1)\bar w}\Big)\tfrac{3}{4}\big(\omega_4(p_4\cdot x_0)S_{12}S_{13}-\omega_2(p_2\cdot x_0)S_{13}S_{14}+\omega_4(p_4\cdot x_0)S_{13}S_{23}\notag\\
&\qquad +\omega_1(p_1\cdot x_0)S_{14}S_{23}-\omega_3(p_3\cdot x_0)S_{14}S_{23}-\omega_1(p_1\cdot x_0)S_{12}S_{34}+\omega_3(p_3\cdot x_0)S_{12}S_{34}\notag\\
&\qquad -\omega_2(p_2\cdot x_0)S_{13}S_{34}\big)+\Big(\tfrac{1}{w(\bar w-\bar z)}+\tfrac{1}{(w-z)\bar w}\Big)\tfrac{1}{2}\big(\big(2+6|z|^2-3(z+\bar z)\big)\omega_4(p_4\cdot x_0)S_{12}S_{13}\notag\\
&\qquad +\big(2+2|z|^2+(z+\bar z)\big)\omega_3(p_3\cdot x_0)S_{12}S_{14}+\big(2+2|z|^2+(z+\bar z)\big)\omega_4(p_4\cdot x_0)S_{12}S_{23}\notag\\
&\qquad +\big(2+6|z|^2-3(z+\bar z)\big)\omega_3(p_3\cdot x_0)S_{12}S_{24}+\big(6+2|z|^2-3(z+\bar z)\big)\big(\omega_1(p_1\cdot x_0)\notag\\
&\qquad +\omega_2(p_2\cdot x_0)\big)S_{12}S_{34}-2\big(2+4|z|^2-(z+\bar z)\big)\omega_2(p_2\cdot x_0)S_{13}S_{14}\notag\\
&\qquad -2\big(2+4|z|^2-(z+\bar z)\big)\omega_1(p_1\cdot x_0)S_{23}S_{24}\big)+(z-\bar z)\Big(\tfrac{1}{w(\bar w-\bar z)}\notag\\
&\qquad -\tfrac{1}{(w-z)\bar w}\Big)\tfrac{3}{4}\big(\omega_4(p_4\cdot x_0)S_{12}S_{13}-\omega_3(p_3\cdot x_0)S_{12}S_{14}+\omega_4(p_4\cdot x_0)S_{12}S_{23}\notag\\
&\qquad +\omega_1(p_1\cdot x_0)S_{14}S_{23}-\omega_2(p_2\cdot x_0)S_{14}S_{23}-\omega_3(p_3\cdot x_0)S_{12}S_{24}\notag\\
&\qquad -\omega_1(p_1\cdot x_0)S_{13}S_{24}+\omega_2(p_2\cdot x_0)S_{13}S_{24}\big)+\Big(\tfrac{1}{(w-1)(\bar w-\bar z)}+\tfrac{1}{(w-z)(\bar w-1)}\Big)\tfrac{1}{2}\big(\notag\\
&\qquad \big(6+2|z|^2-3(z+\bar z)\big)\omega_4(p_4\cdot x_0)S_{12}S_{23}-2\big(4+4|z|^2-3(z+\bar z)\big)\omega_3(p_3\cdot x_0)S_{12}S_{24}\notag\\
&\qquad +\big(2+6|z|^2-3(z+\bar z)\big)\omega_4(p_4\cdot x_0)S_{13}S_{23}\notag\\
&\qquad -2\big(4+4|z|^2-3(z+\bar z)\big)\omega_2(p_2\cdot x_0)S_{13}S_{34}+\big(2+2|z|^2+(z+\bar z)\big)\big(\omega_2(p_2\cdot x_0)\notag\\
&\qquad +\omega_3(p_3\cdot x_0)\big)S_{14}S_{23}+\big(2+6|z|^2-3(z+\bar z)\big)\omega_1(p_1\cdot x_0)S_{23}S_{24}\notag\\
&\qquad +\big(6+2|z|^2-3(z+\bar z)\big)\omega_1(p_1\cdot x_0)S_{23}S_{34}\big)-(z-\bar z)\Big(\tfrac{1}{(w-1)(\bar w-\bar z)}\notag\\
&\qquad -\tfrac{1}{(w-z)(\bar w-1)}\Big)\tfrac{3}{4}\big(\omega_4(p_4\cdot x_0)S_{12}S_{23}+\omega_4(p_4\cdot x_0)S_{13}S_{23}+\omega_2(p_2\cdot x_0)S_{13}S_{24}\notag\\
&\qquad -\omega_3(p_3\cdot x_0)S_{13}S_{24}-\omega_1(p_1\cdot x_0)S_{23}S_{24}-\omega_2(p_2\cdot x_0)S_{12}S_{34}+\omega_3(p_3\cdot x_0)S_{12}S_{34}\notag\\
&\qquad -\omega_1(p_1\cdot x_0)S_{23}S_{34}\big)+\mathcal{C}_4^{fr}(z,\bar z,S_{ij})\Big[\tfrac{1}{|w|^2}\tfrac{1}{7}\omega_1(p_1\cdot x_0)\big(-7+\omega_1(p_1\cdot x_0)\notag\\
&\qquad +2\log|w-z|^2S_{12}+2\log|1-w|^2S_{13}\big)+\tfrac{1}{|1-w|^2}\tfrac{1}{7}\omega_3(p_3\cdot x_0)\big(-7\notag\\
&\qquad +\omega_3(p_3\cdot x_0)+2\log|w|^2S_{13}+2\log|w-z|^2S_{23}\big)+\tfrac{1}{|w-z|^2}\tfrac{1}{7}\omega_2(p_2\cdot x_0)\big(\notag\\
&\qquad -7+\omega_2(p_2\cdot x_0)+2\log|w|^2S_{12}+2\log|1-w|^2S_{23}\big)+\Big(\tfrac{1}{w(\bar w-1)}\notag\\
&\qquad +\tfrac{1}{(w-1)\bar w}\Big)\tfrac{1}{35}\big(5\omega_1\omega_3(p_1\cdot x_0)(p_3\cdot x_0)+5\log|w-z|^2\omega_3(p_3\cdot x_0)S_{12}\notag\\
&\qquad -30x_{0a}x_0^aS_{13}-28x_{0I}x_0^IS_{13}-25\log|w|^2\omega_1(p_1\cdot x_0)S_{13}\notag\\
&\qquad -30\log|w-z|^2\omega_2(p_2\cdot x_0)S_{13}-25\log|1-w|^2\omega_3(p_3\cdot x_0)S_{13}\notag\\
&\qquad +5\log|w-z|^2\omega_1(p_1\cdot x_0)S_{23}\big)+\Big(\tfrac{1}{w(\bar w-\bar z)}+\tfrac{1}{(w-z)\bar w}\Big)\tfrac{1}{35}\big(5\omega_1\omega_2(p_1\cdot x_0)(p_2\cdot x_0)\notag\\
&\qquad -30x_{0a}x_0^aS_{12}-28x_{0I}x_0^IS_{12}-25\log|w|^2\omega_1(p_1\cdot x_0)S_{12}\notag\\
&\qquad -25\log|w-z|^2\omega_2(p_2\cdot x_0)S_{12}-30\log|1-w|^2\omega_3(p_3\cdot x_0)S_{12}\notag\\
&\qquad +5\log|1-w|^2\omega_2(p_2\cdot x_0)S_{13}+5\log|1-w|^2\omega_1(p_1\cdot x_0)S_{23}\big)+\Big(\tfrac{1}{(w-1)(\bar w-\bar z)}\notag\\
&\qquad +\tfrac{1}{(w-z)(\bar w-1)}\Big)\tfrac{1}{35}\big(5\omega_2\omega_3(p_2\cdot x_0)(p_3\cdot x_0)+5\log|w|^2\omega_3(p_3\cdot x_0)S_{12}\notag\\
&\qquad +5\log|w|^2\omega_2(p_2\cdot x_0)S_{13}-30x_{0a}x_0^aS_{23}-28x_{0I}x_0^IS_{23}-30\log|w|^2\omega_1(p_1\cdot x_0)S_{23}\notag\\
&\qquad -25\log|w-z|^2\omega_2(p_2\cdot x_0)S_{23}-25\log|1-w|^2\omega_3(p_3\cdot x_0)S_{23}\big)\Big]\Big].\label{eqn:5ptMetricBeforeX}
\end{align}}

\subsection{$\mathcal{C}_6(z,\bar{z},S_{ij})$}\label{app:piece4}
Finally, we consider the 6-point sphere correlator with four $\varphi^{(0)}$ and two background flux string fields $\psi^{(1)}$. The unfixed axion is integrated over $(z,\bar{z})$, while the two fluxes are integrated over $(u,\bar{u})$ and $(w,\bar{w})$. Since the total picture of the insertions is $(-3,-3)$ and all operators are $Q$-closed, we choose to place the holomorphic/anti-holomorphic PCO pair on the second flux insertion as described by \eqref{pco:R}. In particular, its $e^{\frac32\phi}$ term drops by $\phi$-charge conservation, \eqref{ws:cocycle}. Therefore, we are interested in the correlator
\begin{equation}
    \mathcal{C}_6(z,\bar{z},S_{ij}) = \Big\langle\varphi_4(\infty)\varphi_1(0)\varphi_3(1)\left(\bar{b}_{-1}b_{-1}\varphi_2\right)(z,\bar z)\left(\bar{b}_{-1}b_{-1}\psi^{(1)}\right)(u,\bar{u})\left(\bar{b}_{-1}b_{-1}\mathcal{X}_0\bar{\mathcal{X}}_0\psi^{(1)}\right)(w,\bar{w})\Big\rangle.
\end{equation}
Obtaining the correlator is straightforward using \StringCode, or (\ref{corr:sixS}) alternatively. We find
{\allowdisplaybreaks
\begin{align}
&\mathcal{C}_6(z,\bar{z},S_{ij})=\\
&C_{S^2}\int d^{10}x_0e^{-\sum_{i=1}^4\omega_ip_i\cdot x_0}\frac{\mathrm{KN}(S_{ij})}{256}\sum_{i,j=1}^{3}\frac{\partial^{A_i}_{\mu}\partial^{A_j}_{\lambda}\big[(A_1)_{\alpha_1\beta_1}(A_2)_{\alpha_2\beta_2}(A_3)_{\alpha_3\beta_3}(A_4)_{\alpha_4\beta_4}\big](F_1)_{\alpha_5\beta_5}(F_2)_{\alpha_6\beta_6}}{(w-z_i)(\bar w-\bar z_j)}\notag\\
&\quad\times\bigg[\frac{u^2-uw-2uz+2z^2+2uwz-uz^2-wz^2}{z(u-1)(1-z)(u-w)(u-z)}(U^{\nu})^{\alpha_4\alpha_1}(U_{\nu})^{\alpha_3\alpha_2}(U^{\mu})^{\alpha_5\alpha_6}\notag\\
&\qquad+\frac{1}{(1-z)(u-z)}(U^{\nu})^{\alpha_4\alpha_1}(U^{\rho})^{\alpha_3\alpha_2}(U_{[\nu}L_{\rho]}U^{\mu})^{\alpha_5\alpha_6}\notag\\
&\qquad-\frac{uw+uz-2wz}{z(u-1)(u-z)(w-z)}(U^{\nu})^{\alpha_4\alpha_1}(U_{\nu})^{\alpha_3\alpha_5}(U^{\mu})^{\alpha_2\alpha_6}\notag\\
&\qquad-\frac{u}{z(u-1)(u-z)}(U^{\nu})^{\alpha_4\alpha_1}(U^{\rho})^{\alpha_3\alpha_5}(U_{[\nu}L_{\rho]}U^{\mu})^{\alpha_2\alpha_6}\notag\\
&\qquad+\frac{2w}{z(w-1)(u-z)}(U^{\nu})^{\alpha_4\alpha_1}(U^{\mu})^{\alpha_3\alpha_6}(U_{\nu})^{\alpha_2\alpha_5}\notag\\
&\qquad+\frac{u+w-2z-2uw+uz+wz}{z(u-1)(u-w)(u-z)}(U^{\nu})^{\alpha_4\alpha_3}(U_{\nu})^{\alpha_1\alpha_2}(U^{\mu})^{\alpha_5\alpha_6}\notag\\
&\qquad-\frac{1}{z(u-z)}(U^{\nu})^{\alpha_4\alpha_3}(U^{\rho})^{\alpha_1\alpha_2}(U_{[\nu}L_{\rho]}U^{\mu})^{\alpha_5\alpha_6}\notag\\
&\qquad-\frac{2u-w-z-uw-uz+2wz}{u(1-z)(u-z)(w-z)}(U^{\nu})^{\alpha_4\alpha_3}(U_{\nu})^{\alpha_1\alpha_5}(U^{\mu})^{\alpha_2\alpha_6}\notag\\
&\qquad+\frac{u-1}{u(1-z)(u-z)}(U^{\nu})^{\alpha_4\alpha_3}(U^{\rho})^{\alpha_1\alpha_5}(U_{[\nu}L_{\rho]}U^{\mu})^{\alpha_2\alpha_6}\notag\\
&\qquad-\frac{2(w-1)}{w(1-z)(u-z)}(U^{\nu})^{\alpha_4\alpha_3}(U^{\mu})^{\alpha_1\alpha_6}(U_{\nu})^{\alpha_2\alpha_5}\notag\\
&\qquad+\frac{1}{z(u-1)}(U^{\nu})^{\alpha_4\alpha_2}(U^{\rho})^{\alpha_1\alpha_3}(U_{[\nu}L_{\rho]}U^{\mu})^{\alpha_5\alpha_6}\notag\\
&\qquad+\frac{u-2w+z+uw-2uz+wz}{uz(u-1)(w-1)(1-z)}(U^{\nu})^{\alpha_4\alpha_2}(U_{\nu})^{\alpha_1\alpha_5}(U^{\mu})^{\alpha_3\alpha_6}\notag\\
&\qquad+\frac{u-z}{uz(u-1)(1-z)}(U^{\nu})^{\alpha_4\alpha_2}(U^{\rho})^{\alpha_1\alpha_5}(U_{[\nu}L_{\rho]}U^{\mu})^{\alpha_3\alpha_6}\notag\\
&\qquad-\frac{2(w-z)}{wz(u-1)(1-z)}(U^{\nu})^{\alpha_4\alpha_2}(U^{\mu})^{\alpha_1\alpha_6}(U_{\nu})^{\alpha_3\alpha_5}\notag\\
&\qquad-\frac{2(u-w)}{u(1-z)(u-z)}(U^{\mu})^{\alpha_4\alpha_6}(U^{\nu})^{\alpha_1\alpha_3}(U_{\nu})^{\alpha_2\alpha_5}\notag\\
&\qquad-\frac{2(u-w)}{uz(u-1)(1-z)}(U^{\mu})^{\alpha_4\alpha_6}(U^{\nu})^{\alpha_1\alpha_2}(U_{\nu})^{\alpha_3\alpha_5}\bigg]\notag\\
&\quad\times\bigg[\frac{\bar u^2-\bar u\bar w-2\bar u\bar z+2\bar z^2+2\bar u\bar w\bar z-\bar u\bar z^2-\bar w\bar z^2}{\bar z(\bar u-1)(1-\bar z)(\bar u-\bar w)(\bar u-\bar z)}(U^{\kappa})^{\beta_4\beta_1}(U_{\kappa})^{\beta_3\beta_2}(U^{\lambda})^{\beta_5\beta_6}\notag\\
&\qquad+\frac{1}{(1-\bar z)(\bar u-\bar z)}(U^{\kappa})^{\beta_4\beta_1}(U^{\sigma})^{\beta_3\beta_2}(U_{[\kappa}L_{\sigma]}U^{\lambda})^{\beta_5\beta_6}\notag\\
&\qquad-\frac{\bar u\bar w+\bar u\bar z-2\bar w\bar z}{\bar z(\bar u-1)(\bar u-\bar z)(\bar w-\bar z)}(U^{\kappa})^{\beta_4\beta_1}(U_{\kappa})^{\beta_3\beta_5}(U^{\lambda})^{\beta_2\beta_6}\notag\\
&\qquad-\frac{\bar u}{\bar z(\bar u-1)(\bar u-\bar z)}(U^{\kappa})^{\beta_4\beta_1}(U^{\sigma})^{\beta_3\beta_5}(U_{[\kappa}L_{\sigma]}U^{\lambda})^{\beta_2\beta_6}\notag\\
&\qquad+\frac{2\bar w}{\bar z(\bar w-1)(\bar u-\bar z)}(U^{\kappa})^{\beta_4\beta_1}(U^{\lambda})^{\beta_3\beta_6}(U_{\kappa})^{\beta_2\beta_5}\notag\\
&\qquad+\frac{\bar u+\bar w-2\bar z-2\bar u\bar w+\bar u\bar z+\bar w\bar z}{\bar z(\bar u-1)(\bar u-\bar w)(\bar u-\bar z)}(U^{\kappa})^{\beta_4\beta_3}(U_{\kappa})^{\beta_1\beta_2}(U^{\lambda})^{\beta_5\beta_6}\notag\\
&\qquad-\frac{1}{\bar z(\bar u-\bar z)}(U^{\kappa})^{\beta_4\beta_3}(U^{\sigma})^{\beta_1\beta_2}(U_{[\kappa}L_{\sigma]}U^{\lambda})^{\beta_5\beta_6}\notag\\
&\qquad-\frac{2\bar u-\bar w-\bar z-\bar u\bar w-\bar u\bar z+2\bar w\bar z}{\bar u(1-\bar z)(\bar u-\bar z)(\bar w-\bar z)}(U^{\kappa})^{\beta_4\beta_3}(U_{\kappa})^{\beta_1\beta_5}(U^{\lambda})^{\beta_2\beta_6}\notag\\
&\qquad+\frac{\bar u-1}{\bar u(1-\bar z)(\bar u-\bar z)}(U^{\kappa})^{\beta_4\beta_3}(U^{\sigma})^{\beta_1\beta_5}(U_{[\kappa}L_{\sigma]}U^{\lambda})^{\beta_2\beta_6}\notag\\
&\qquad-\frac{2(\bar w-1)}{\bar w(1-\bar z)(\bar u-\bar z)}(U^{\kappa})^{\beta_4\beta_3}(U^{\lambda})^{\beta_1\beta_6}(U_{\kappa})^{\beta_2\beta_5}\notag\\
&\qquad+\frac{1}{\bar z(\bar u-1)}(U^{\kappa})^{\beta_4\beta_2}(U^{\sigma})^{\beta_1\beta_3}(U_{[\kappa}L_{\sigma]}U^{\lambda})^{\beta_5\beta_6}\notag\\
&\qquad+\frac{\bar u-2\bar w+\bar z+\bar u\bar w-2\bar u\bar z+\bar w\bar z}{\bar u\bar z(\bar u-1)(\bar w-1)(1-\bar z)}(U^{\kappa})^{\beta_4\beta_2}(U_{\kappa})^{\beta_1\beta_5}(U^{\lambda})^{\beta_3\beta_6}\notag\\
&\qquad+\frac{\bar u-\bar z}{\bar u\bar z(\bar u-1)(1-\bar z)}(U^{\kappa})^{\beta_4\beta_2}(U^{\sigma})^{\beta_1\beta_5}(U_{[\kappa}L_{\sigma]}U^{\lambda})^{\beta_3\beta_6}\notag\\
&\qquad-\frac{2(\bar w-\bar z)}{\bar w\bar z(\bar u-1)(1-\bar z)}(U^{\kappa})^{\beta_4\beta_2}(U^{\lambda})^{\beta_1\beta_6}(U_{\kappa})^{\beta_3\beta_5}\notag\\
&\qquad-\frac{2(\bar u-\bar w)}{\bar u(1-\bar z)(\bar u-\bar z)}(U^{\lambda})^{\beta_4\beta_6}(U^{\kappa})^{\beta_1\beta_3}(U_{\kappa})^{\beta_2\beta_5}\notag\\
&\qquad-\frac{2(\bar u-\bar w)}{\bar u\bar z(\bar u-1)(1-\bar z)}(U^{\lambda})^{\beta_4\beta_6}(U^{\kappa})^{\beta_1\beta_2}(U_{\kappa})^{\beta_3\beta_5}\bigg],\qquad(z_1,z_2,z_3)=(0,z,1).
\label{eqn:6ptCompact}
\end{align}}
Upon computing the traces \eqref{cliff:contract4}, \eqref{cliff:contract5}, \eqref{cliff:flux}, \eqref{cliff:fluxContract}, and \eqref{cliff:dual}, we find the condensed representation
\begin{align}
\mathcal{C}_6(z,\bar{z},&S_{ij})=-C_{S^2}\int\dd^{10}x_0e^{-\sum_{i=1}^4\omega_ip_i\cdot x_0}\frac{16\mathrm{KN}(S_{ij})}{|z|^2|1-z|^2}\notag\\
&\times\sum_{1\le x<y\le15}\Big[M_{xy}(S_{ij},z,\bar z) h_x(u,w,z)h_y(\bar u,\bar w,\bar z)+M_{xy}(S_{ij},\bar z,z)h_y(u,w,z)h_x(\bar u,\bar w,\bar z)\Big],
\label{eqn:6ptFinalS}
\end{align}
where $M_{xy}(S_{ij},z,\bar{z})$ is a strictly upper triangular $15\times 15$ matrix of polynomials in the $S_{ij}$, whose nonzero entries are given by Table \ref{tab:6ptM} below,
{\small
\begin{longtable}{@{}l@{${}={}$}>{\raggedright\arraybackslash}p{0.84\textwidth}@{}}
\caption{The nonzero $M_{xy}(S_{ij},z,\bar z)$ with $x<y$ in \eqref{eqn:6ptFinalS}; all other $M_{xy}$ with $x<y$ vanish.}\label{tab:6ptM}\\
\toprule
\endfirsthead
\toprule
\endhead
\bottomrule
\endfoot
$M_{1,7}(z,\bar z)$ & $3S_{13}S_{23}S_{24}+2S_{12}S_{13}S_{24}+5S_{13}^2S_{24}+S_{12}S_{23}S_{34}-4S_{12}^2S_{34}-7S_{12}S_{13}S_{34}-3S_{14}S_{23}^2+2S_{12}S_{14}S_{23}-5S_{13}S_{14}S_{23}-(5S_{13}S_{23}S_{24}+3S_{13}^2S_{24}-S_{12}S_{23}S_{34}-2S_{12}^2S_{34}-5S_{12}S_{13}S_{34}+S_{14}S_{23}^2+2S_{12}S_{14}S_{23}+3S_{13}S_{14}S_{23})\bar z$ \\[2pt]
$M_{1,8}(z,\bar z)$ & $-8(S_{13}S_{23}S_{24}+S_{13}^2S_{24}+S_{12}S_{23}S_{34}-S_{12}S_{13}S_{34}-S_{14}S_{23}^2-S_{13}S_{14}S_{23})+(13S_{13}S_{23}S_{24}+7S_{13}^2S_{24}+S_{12}S_{23}S_{34}-7S_{12}S_{13}S_{34}-S_{14}S_{23}^2+5S_{13}S_{14}S_{23})\bar z$ \\[2pt]
$M_{1,9}(z,\bar z)$ & $5S_{13}S_{23}S_{24}-2S_{12}S_{13}S_{24}+3S_{13}^2S_{24}+7S_{12}S_{23}S_{34}+4S_{12}^2S_{34}-S_{12}S_{13}S_{34}-5S_{14}S_{23}^2-2S_{12}S_{14}S_{23}-3S_{13}S_{14}S_{23}-2(4S_{13}S_{23}S_{24}+2S_{13}^2S_{24}+S_{12}S_{23}S_{34}+S_{12}^2S_{34}-S_{12}S_{13}S_{34}-S_{14}S_{23}^2-S_{12}S_{14}S_{23}+S_{13}S_{14}S_{23})\bar z$ \\[2pt]
$M_{1,10}(z,\bar z)$ & $S_{13}S_{23}S_{24}+5S_{12}S_{13}S_{24}+2S_{13}^2S_{24}-5S_{12}S_{23}S_{34}-3S_{12}^2S_{34}-S_{14}S_{23}^2-3S_{12}S_{14}S_{23}-2S_{13}S_{14}S_{23}+(S_{13}S_{23}S_{24}-7S_{12}S_{13}S_{24}-4S_{13}^2S_{24}+3S_{12}S_{23}S_{34}+5S_{12}^2S_{34}+2S_{12}S_{13}S_{34}-3S_{14}S_{23}^2-5S_{12}S_{14}S_{23}+2S_{13}S_{14}S_{23})\bar z$ \\[2pt]
$M_{1,11}(z,\bar z)$ & $-2(S_{13}S_{23}S_{24}-S_{12}S_{13}S_{24}+S_{13}^2S_{24}+4S_{12}S_{23}S_{34}+2S_{12}^2S_{34}-S_{14}S_{23}^2+S_{12}S_{14}S_{23}-S_{13}S_{14}S_{23})+(7S_{13}S_{23}S_{24}-S_{12}S_{13}S_{24}+4S_{13}^2S_{24}+5S_{12}S_{23}S_{34}+3S_{12}^2S_{34}-2S_{12}S_{13}S_{34}-5S_{14}S_{23}^2-3S_{12}S_{14}S_{23}-2S_{13}S_{14}S_{23})\bar z$ \\[2pt]
$M_{1,12}(z,\bar z)$ & $S_{13}S_{23}S_{24}-7S_{12}S_{13}S_{24}+13S_{12}S_{23}S_{34}+7S_{12}^2S_{34}-S_{14}S_{23}^2+5S_{12}S_{14}S_{23}-8(S_{13}S_{23}S_{24}-S_{12}S_{13}S_{24}+S_{12}S_{23}S_{34}+S_{12}^2S_{34}-S_{14}S_{23}^2-S_{12}S_{14}S_{23})\bar z$ \\[2pt]
$M_{1,13}(z,\bar z)$ & $-(5S_{12}S_{13}S_{24}+S_{13}^2S_{24}+3S_{12}^2S_{34}+7S_{12}S_{13}S_{34}-3S_{12}S_{14}S_{23}-S_{13}S_{14}S_{23})-(7S_{12}S_{13}S_{24}+3S_{13}^2S_{24}+S_{12}^2S_{34}+5S_{12}S_{13}S_{34}-S_{12}S_{14}S_{23}-3S_{13}S_{14}S_{23})\bar z$ \\[2pt]
$M_{1,14}(z,\bar z)$ & $S_{13}S_{23}S_{24}+5S_{13}^2S_{24}+9S_{12}S_{23}S_{34}-5S_{12}S_{13}S_{34}-9S_{14}S_{23}^2-13S_{13}S_{14}S_{23}-3(7S_{13}S_{23}S_{24}+3S_{13}^2S_{24}-S_{12}S_{23}S_{34}-3S_{12}S_{13}S_{34}+S_{14}S_{23}^2+5S_{13}S_{14}S_{23})\bar z$ \\[2pt]
$M_{1,15}(z,\bar z)$ & $3(S_{13}S_{23}S_{24}+3S_{12}S_{13}S_{24}-7S_{12}S_{23}S_{34}-3S_{12}^2S_{34}-S_{14}S_{23}^2-5S_{12}S_{14}S_{23})+(9S_{13}S_{23}S_{24}-5S_{12}S_{13}S_{24}+S_{12}S_{23}S_{34}+5S_{12}^2S_{34}-9S_{14}S_{23}^2-13S_{12}S_{14}S_{23})\bar z$ \\[2pt]
$M_{2,4}(z,\bar z)$ & $-(5S_{12}S_{13}S_{24}-S_{13}^2S_{24}+7S_{12}^2S_{34}+13S_{12}S_{13}S_{34}-7S_{12}S_{14}S_{23}+S_{13}S_{14}S_{23})+(13S_{12}S_{13}S_{24}+7S_{13}^2S_{24}-S_{12}^2S_{34}+5S_{12}S_{13}S_{34}+S_{12}S_{14}S_{23}-7S_{13}S_{14}S_{23})\bar z$ \\[2pt]
$M_{2,5}(z,\bar z)$ & $-2(S_{13}S_{23}S_{24}-S_{12}S_{13}S_{24}+S_{13}^2S_{24}-2S_{12}^2S_{34}-4S_{12}S_{13}S_{34}-S_{14}S_{23}^2+S_{12}S_{14}S_{23}-S_{13}S_{14}S_{23})-(5S_{12}S_{13}S_{24}+3S_{13}^2S_{24}+2S_{12}S_{23}S_{34}+S_{12}^2S_{34}+3S_{12}S_{13}S_{34}-2S_{14}S_{23}^2-S_{12}S_{14}S_{23}-5S_{13}S_{14}S_{23})\bar z$ \\[2pt]
$M_{2,6}(z,\bar z)$ & $2S_{13}S_{23}S_{24}+3S_{12}S_{13}S_{24}+S_{13}^2S_{24}+3S_{12}^2S_{34}+5S_{12}S_{13}S_{34}-2S_{14}S_{23}^2-5S_{12}S_{14}S_{23}-S_{13}S_{14}S_{23}-2(4S_{12}S_{13}S_{24}+2S_{13}^2S_{24}-S_{12}S_{23}S_{34}-S_{12}^2S_{34}+S_{12}S_{13}S_{34}+S_{14}S_{23}^2+S_{12}S_{14}S_{23}-S_{13}S_{14}S_{23})\bar z$ \\[2pt]
$M_{2,10}(z,\bar z)$ & $-(S_{13}S_{23}S_{24}+5S_{12}S_{13}S_{24}+2S_{13}^2S_{24}-5S_{12}S_{23}S_{34}-3S_{12}^2S_{34}-S_{14}S_{23}^2-3S_{12}S_{14}S_{23}-2S_{13}S_{14}S_{23})-(S_{13}S_{23}S_{24}-7S_{12}S_{13}S_{24}-4S_{13}^2S_{24}+3S_{12}S_{23}S_{34}+5S_{12}^2S_{34}+2S_{12}S_{13}S_{34}-3S_{14}S_{23}^2-5S_{12}S_{14}S_{23}+2S_{13}S_{14}S_{23})\bar z$ \\[2pt]
$M_{2,11}(z,\bar z)$ & $2(S_{13}S_{23}S_{24}-S_{12}S_{13}S_{24}+S_{13}^2S_{24}+4S_{12}S_{23}S_{34}+2S_{12}^2S_{34}-S_{14}S_{23}^2+S_{12}S_{14}S_{23}-S_{13}S_{14}S_{23})-(7S_{13}S_{23}S_{24}-S_{12}S_{13}S_{24}+4S_{13}^2S_{24}+5S_{12}S_{23}S_{34}+3S_{12}^2S_{34}-2S_{12}S_{13}S_{34}-5S_{14}S_{23}^2-3S_{12}S_{14}S_{23}-2S_{13}S_{14}S_{23})\bar z$ \\[2pt]
$M_{2,12}(z,\bar z)$ & $-(S_{13}S_{23}S_{24}-7S_{12}S_{13}S_{24}+13S_{12}S_{23}S_{34}+7S_{12}^2S_{34}-S_{14}S_{23}^2+5S_{12}S_{14}S_{23})+8(S_{13}S_{23}S_{24}-S_{12}S_{13}S_{24}+S_{12}S_{23}S_{34}+S_{12}^2S_{34}-S_{14}S_{23}^2-S_{12}S_{14}S_{23})\bar z$ \\[2pt]
$M_{2,13}(z,\bar z)$ & $4(5S_{12}S_{13}S_{24}+S_{13}^2S_{24}+3S_{12}^2S_{34}+7S_{12}S_{13}S_{34}-3S_{12}S_{14}S_{23}-S_{13}S_{14}S_{23})-3(7S_{12}S_{13}S_{24}+3S_{13}^2S_{24}+S_{12}^2S_{34}+5S_{12}S_{13}S_{34}-S_{12}S_{14}S_{23}-3S_{13}S_{14}S_{23})\bar z$ \\[2pt]
$M_{2,14}(z,\bar z)$ & $4(3S_{13}S_{23}S_{24}+S_{13}^2S_{24}-S_{12}S_{23}S_{34}-S_{12}S_{13}S_{34}+S_{14}S_{23}^2+3S_{13}S_{14}S_{23})-(7S_{13}S_{23}S_{24}+3S_{13}^2S_{24}-S_{12}S_{23}S_{34}-3S_{12}S_{13}S_{34}+S_{14}S_{23}^2+5S_{13}S_{14}S_{23})\bar z$ \\[2pt]
$M_{2,15}(z,\bar z)$ & $-4(S_{13}S_{23}S_{24}+3S_{12}S_{13}S_{24}-7S_{12}S_{23}S_{34}-3S_{12}^2S_{34}-S_{14}S_{23}^2-5S_{12}S_{14}S_{23})-(5S_{13}S_{23}S_{24}-9S_{12}S_{13}S_{24}+13S_{12}S_{23}S_{34}+9S_{12}^2S_{34}-5S_{14}S_{23}^2-S_{12}S_{14}S_{23})\bar z$ \\[2pt]
$M_{3,4}(z,\bar z)$ & $5S_{12}S_{13}S_{24}-S_{13}^2S_{24}+7S_{12}^2S_{34}+13S_{12}S_{13}S_{34}-7S_{12}S_{14}S_{23}+S_{13}S_{14}S_{23}-(13S_{12}S_{13}S_{24}+7S_{13}^2S_{24}-S_{12}^2S_{34}+5S_{12}S_{13}S_{34}+S_{12}S_{14}S_{23}-7S_{13}S_{14}S_{23})\bar z$ \\[2pt]
$M_{3,5}(z,\bar z)$ & $2(S_{13}S_{23}S_{24}-S_{12}S_{13}S_{24}+S_{13}^2S_{24}-2S_{12}^2S_{34}-4S_{12}S_{13}S_{34}-S_{14}S_{23}^2+S_{12}S_{14}S_{23}-S_{13}S_{14}S_{23})+(5S_{12}S_{13}S_{24}+3S_{13}^2S_{24}+2S_{12}S_{23}S_{34}+S_{12}^2S_{34}+3S_{12}S_{13}S_{34}-2S_{14}S_{23}^2-S_{12}S_{14}S_{23}-5S_{13}S_{14}S_{23})\bar z$ \\[2pt]
$M_{3,6}(z,\bar z)$ & $-(2S_{13}S_{23}S_{24}+3S_{12}S_{13}S_{24}+S_{13}^2S_{24}+3S_{12}^2S_{34}+5S_{12}S_{13}S_{34}-2S_{14}S_{23}^2-5S_{12}S_{14}S_{23}-S_{13}S_{14}S_{23})+2(4S_{12}S_{13}S_{24}+2S_{13}^2S_{24}-S_{12}S_{23}S_{34}-S_{12}^2S_{34}+S_{12}S_{13}S_{34}+S_{14}S_{23}^2+S_{12}S_{14}S_{23}-S_{13}S_{14}S_{23})\bar z$ \\[2pt]
$M_{3,7}(z,\bar z)$ & $-(3S_{13}S_{23}S_{24}+2S_{12}S_{13}S_{24}+5S_{13}^2S_{24}+S_{12}S_{23}S_{34}-4S_{12}^2S_{34}-7S_{12}S_{13}S_{34}-3S_{14}S_{23}^2+2S_{12}S_{14}S_{23}-5S_{13}S_{14}S_{23})+(5S_{13}S_{23}S_{24}+3S_{13}^2S_{24}-S_{12}S_{23}S_{34}-2S_{12}^2S_{34}-5S_{12}S_{13}S_{34}+S_{14}S_{23}^2+2S_{12}S_{14}S_{23}+3S_{13}S_{14}S_{23})\bar z$ \\[2pt]
$M_{3,8}(z,\bar z)$ & $8(S_{13}S_{23}S_{24}+S_{13}^2S_{24}+S_{12}S_{23}S_{34}-S_{12}S_{13}S_{34}-S_{14}S_{23}^2-S_{13}S_{14}S_{23})-(13S_{13}S_{23}S_{24}+7S_{13}^2S_{24}+S_{12}S_{23}S_{34}-7S_{12}S_{13}S_{34}-S_{14}S_{23}^2+5S_{13}S_{14}S_{23})\bar z$ \\[2pt]
$M_{3,9}(z,\bar z)$ & $-(5S_{13}S_{23}S_{24}-2S_{12}S_{13}S_{24}+3S_{13}^2S_{24}+7S_{12}S_{23}S_{34}+4S_{12}^2S_{34}-S_{12}S_{13}S_{34}-5S_{14}S_{23}^2-2S_{12}S_{14}S_{23}-3S_{13}S_{14}S_{23})+2(4S_{13}S_{23}S_{24}+2S_{13}^2S_{24}+S_{12}S_{23}S_{34}+S_{12}^2S_{34}-S_{12}S_{13}S_{34}-S_{14}S_{23}^2-S_{12}S_{14}S_{23}+S_{13}S_{14}S_{23})\bar z$ \\[2pt]
$M_{3,13}(z,\bar z)$ & $-3(5S_{12}S_{13}S_{24}+S_{13}^2S_{24}+3S_{12}^2S_{34}+7S_{12}S_{13}S_{34}-3S_{12}S_{14}S_{23}-S_{13}S_{14}S_{23})+4(7S_{12}S_{13}S_{24}+3S_{13}^2S_{24}+S_{12}^2S_{34}+5S_{12}S_{13}S_{34}-S_{12}S_{14}S_{23}-3S_{13}S_{14}S_{23})\bar z$ \\[2pt]
$M_{3,14}(z,\bar z)$ & $-(13S_{13}S_{23}S_{24}+9S_{13}^2S_{24}+5S_{12}S_{23}S_{34}-9S_{12}S_{13}S_{34}-5S_{14}S_{23}^2-S_{13}S_{14}S_{23})+4(7S_{13}S_{23}S_{24}+3S_{13}^2S_{24}-S_{12}S_{23}S_{34}-3S_{12}S_{13}S_{34}+S_{14}S_{23}^2+5S_{13}S_{14}S_{23})\bar z$ \\[2pt]
$M_{3,15}(z,\bar z)$ & $S_{13}S_{23}S_{24}+3S_{12}S_{13}S_{24}-7S_{12}S_{23}S_{34}-3S_{12}^2S_{34}-S_{14}S_{23}^2-5S_{12}S_{14}S_{23}-4(S_{13}S_{23}S_{24}+S_{12}S_{13}S_{24}-3S_{12}S_{23}S_{34}-S_{12}^2S_{34}-S_{14}S_{23}^2-3S_{12}S_{14}S_{23})\bar z$ \\[2pt]
$M_{4,7}(z,\bar z)$ & $-4(3S_{13}S_{24}+3S_{12}S_{34}-S_{14}S_{23}-2(3S_{13}S_{24}+S_{12}S_{34}+S_{14}S_{23})z)(S_{12}+S_{13}\bar z)$ \\[2pt]
$M_{4,8}(z,\bar z)$ & $-S_{13}(4(7S_{13}S_{24}+11S_{12}S_{34}+S_{14}S_{23})-20(2S_{13}S_{24}+S_{12}S_{34}-S_{14}S_{23})(z+\bar z)+80S_{13}S_{24}|z|^2)$ \\[2pt]
$M_{4,9}(z,\bar z)$ & $-4(7S_{12}S_{13}S_{24}+2S_{12}^2S_{34}+S_{12}S_{14}S_{23})+2(11S_{12}S_{13}S_{24}-3S_{12}^2S_{34}-S_{12}S_{14}S_{23})z+4(5S_{12}S_{13}S_{24}-2S_{13}^2S_{24}+S_{12}^2S_{34}+2S_{12}S_{13}S_{34}-S_{12}S_{14}S_{23}+2S_{13}S_{14}S_{23})\bar z-(39S_{12}S_{13}S_{24}-7S_{13}^2S_{24}-3S_{12}^2S_{34}+7S_{12}S_{13}S_{34}+3S_{12}S_{14}S_{23}-5S_{13}S_{14}S_{23})|z|^2$ \\[2pt]
$M_{4,10}(z,\bar z)$ & $4(2(S_{13}S_{24}+3S_{12}S_{34}+S_{14}S_{23})-(3S_{13}S_{24}+3S_{12}S_{34}-S_{14}S_{23})z)(S_{12}+S_{13}\bar z)$ \\[2pt]
$M_{4,11}(z,\bar z)$ & $-(7S_{12}S_{13}S_{24}-3S_{13}^2S_{24}-7S_{12}^2S_{34}+39S_{12}S_{13}S_{34}-5S_{12}S_{14}S_{23}+3S_{13}S_{14}S_{23})+4(2S_{12}S_{13}S_{24}+S_{13}^2S_{24}-2S_{12}^2S_{34}+5S_{12}S_{13}S_{34}+2S_{12}S_{14}S_{23}-S_{13}S_{14}S_{23})z-2(3S_{13}^2S_{24}-11S_{12}S_{13}S_{34}+S_{13}S_{14}S_{23})\bar z-4(2S_{13}^2S_{24}+7S_{12}S_{13}S_{34}+S_{13}S_{14}S_{23})|z|^2$ \\[2pt]
$M_{4,12}(z,\bar z)$ & $-S_{12}(80S_{12}S_{34}-20(S_{13}S_{24}+2S_{12}S_{34}-S_{14}S_{23})(z+\bar z)+4(11S_{13}S_{24}+7S_{12}S_{34}+S_{14}S_{23})|z|^2)$ \\[2pt]
$M_{4,14}(z,\bar z)$ & $16S_{13}\mathcal{C}_4^{fr}(z,\bar z,S_{ij})$ \\[2pt]
$M_{4,15}(z,\bar z)$ & $16S_{12}\mathcal{C}_4^{fr}(z,\bar z,S_{ij})$ \\[2pt]
$M_{5,7}(z,\bar z)$ & $-2(3S_{13}S_{23}S_{24}+S_{12}S_{13}S_{24}-8S_{13}^2S_{24}+7S_{12}S_{23}S_{34}-5S_{12}^2S_{34}+12S_{12}S_{13}S_{34}-3S_{14}S_{23}^2+S_{12}S_{14}S_{23}+8S_{13}S_{14}S_{23})-4(S_{13}S_{23}S_{24}+2S_{12}S_{13}S_{24}+S_{13}^2S_{24}-3S_{12}S_{23}S_{34}-3S_{12}S_{13}S_{34}-S_{14}S_{23}^2-S_{13}S_{14}S_{23})z+4(2S_{13}S_{23}S_{24}+S_{12}S_{13}S_{24}+S_{13}^2S_{24}-S_{12}^2S_{34}+3S_{12}S_{13}S_{34}-3S_{12}S_{14}S_{23}+S_{13}S_{14}S_{23})\bar z-16(S_{12}S_{13}S_{34}+S_{13}S_{14}S_{23})|z|^2$ \\[2pt]
$M_{5,8}(z,\bar z)$ & $4(S_{23}+S_{13}-S_{13}z)(3S_{13}S_{24}+3S_{12}S_{34}-S_{14}S_{23}-2(3S_{13}S_{24}+S_{12}S_{34}+S_{14}S_{23})\bar z)$ \\[2pt]
$M_{5,9}(z,\bar z)$ & $13S_{13}S_{23}S_{24}+12S_{12}S_{13}S_{24}-5S_{13}^2S_{24}+3S_{12}S_{23}S_{34}-2S_{12}^2S_{34}+7S_{12}S_{13}S_{34}-13S_{14}S_{23}^2+5S_{13}S_{14}S_{23}+(S_{13}S_{23}S_{24}-14S_{12}S_{13}S_{24}+S_{13}^2S_{24}-7S_{12}S_{23}S_{34}+4S_{12}^2S_{34}-3S_{12}S_{13}S_{34}-S_{14}S_{23}^2-4S_{12}S_{14}S_{23}-S_{13}S_{14}S_{23})z-(2S_{13}S_{23}S_{24}+13S_{12}S_{13}S_{24}-7S_{13}^2S_{24}+6S_{12}S_{23}S_{34}+5S_{12}^2S_{34}+9S_{12}S_{13}S_{34}-8S_{14}S_{23}^2-7S_{12}S_{14}S_{23}+S_{13}S_{14}S_{23})\bar z+(15S_{12}S_{13}S_{24}-3S_{13}^2S_{24}+6S_{12}S_{23}S_{34}+3S_{12}^2S_{34}+5S_{12}S_{13}S_{34}-6S_{14}S_{23}^2-3S_{12}S_{14}S_{23}-3S_{13}S_{14}S_{23})|z|^2$ \\[2pt]
$M_{5,10}(z,\bar z)$ & $-(3S_{13}S_{23}S_{24}+3S_{12}S_{13}S_{24}+6S_{13}^2S_{24}-15S_{12}S_{23}S_{34}+3S_{12}^2S_{34}-3S_{14}S_{23}^2-5S_{12}S_{14}S_{23}-6S_{13}S_{14}S_{23})+(7S_{13}S_{23}S_{24}+4S_{12}S_{13}S_{24}+7S_{13}^2S_{24}-S_{12}S_{23}S_{34}+2S_{12}^2S_{34}-S_{12}S_{13}S_{34}-7S_{14}S_{23}^2-2S_{12}S_{14}S_{23}+S_{13}S_{14}S_{23})z-2(2S_{13}S_{23}S_{24}-2S_{12}S_{13}S_{24}+S_{13}^2S_{24}+S_{12}S_{23}S_{34}+2S_{12}^2S_{34}-S_{12}S_{13}S_{34}-S_{14}S_{23}^2-2S_{12}S_{14}S_{23})\bar z-4(3S_{13}^2S_{24}-3S_{12}S_{13}S_{34}+S_{13}S_{14}S_{23})|z|^2$ \\[2pt]
$M_{5,12}(z,\bar z)$ & $-(3S_{13}S_{23}S_{24}-5S_{12}S_{13}S_{24}+39S_{12}S_{23}S_{34}-7S_{12}^2S_{34}-3S_{14}S_{23}^2+7S_{12}S_{14}S_{23})+(5S_{13}S_{23}S_{24}-5S_{12}S_{13}S_{24}+17S_{12}S_{23}S_{34}-7S_{12}^2S_{34}+3S_{14}S_{23}^2+7S_{12}S_{14}S_{23})z+(7S_{13}S_{23}S_{24}-13S_{12}S_{13}S_{24}+19S_{12}S_{23}S_{34}+S_{12}^2S_{34}-7S_{14}S_{23}^2-S_{12}S_{14}S_{23})\bar z-(13S_{13}S_{23}S_{24}-13S_{12}S_{13}S_{24}+25S_{12}S_{23}S_{34}+S_{12}^2S_{34}+7S_{14}S_{23}^2-S_{12}S_{14}S_{23})|z|^2$ \\[2pt]
$M_{5,13}(z,\bar z)$ & $3S_{12}S_{13}S_{24}+3S_{13}^2S_{24}-3S_{12}^2S_{34}+21S_{12}S_{13}S_{34}-5S_{12}S_{14}S_{23}-3S_{13}S_{14}S_{23}-4(3S_{13}^2S_{24}+3S_{12}S_{13}S_{34}-S_{13}S_{14}S_{23})z-4(S_{12}S_{13}S_{24}+3S_{13}^2S_{24}-S_{12}^2S_{34}+5S_{12}S_{13}S_{34}-3S_{12}S_{14}S_{23}-3S_{13}S_{14}S_{23})\bar z+8(3S_{13}^2S_{24}+S_{12}S_{13}S_{34}+S_{13}S_{14}S_{23})|z|^2$ \\[2pt]
$M_{5,14}(z,\bar z)$ & $-4(S_{23}+S_{13}-S_{13}z)(3S_{13}S_{24}+3S_{12}S_{34}-S_{14}S_{23}-2(3S_{13}S_{24}+S_{12}S_{34}+S_{14}S_{23})\bar z)$ \\[2pt]
$M_{5,15}(z,\bar z)$ & $-3(3S_{13}S_{23}S_{24}+5S_{12}S_{13}S_{24}-21S_{12}S_{23}S_{34}+3S_{12}^2S_{34}-3S_{14}S_{23}^2-3S_{12}S_{14}S_{23})-(9S_{13}S_{23}S_{24}-15S_{12}S_{13}S_{24}+33S_{12}S_{23}S_{34}-9S_{12}^2S_{34}-S_{14}S_{23}^2+9S_{12}S_{14}S_{23})z-2(3S_{13}S_{23}S_{24}-14S_{12}S_{13}S_{24}+19S_{12}S_{23}S_{34}-2S_{12}^2S_{34}-3S_{14}S_{23}^2+2S_{12}S_{14}S_{23})\bar z+4(3S_{13}S_{23}S_{24}-7S_{12}S_{13}S_{24}+11S_{12}S_{23}S_{34}-S_{12}^2S_{34}+5S_{14}S_{23}^2+S_{12}S_{14}S_{23})|z|^2$ \\[2pt]
$M_{6,7}(z,\bar z)$ & $4(3S_{12}S_{13}S_{24}-3S_{12}^2S_{34}-S_{12}S_{14}S_{23})-2(S_{13}S_{23}S_{24}-S_{12}S_{13}S_{24}+2S_{13}^2S_{24}+2S_{12}S_{23}S_{34}+S_{12}^2S_{34}-2S_{12}S_{13}S_{34}-S_{14}S_{23}^2-2S_{13}S_{14}S_{23})z-(S_{13}S_{23}S_{24}+S_{12}S_{13}S_{24}-2S_{13}^2S_{24}-7S_{12}S_{23}S_{34}-7S_{12}^2S_{34}-4S_{12}S_{13}S_{34}+7S_{14}S_{23}^2-S_{12}S_{14}S_{23}+2S_{13}S_{14}S_{23})\bar z+(15S_{13}S_{23}S_{24}-3S_{13}^2S_{24}-3S_{12}S_{23}S_{34}-6S_{12}^2S_{34}-3S_{12}S_{13}S_{34}+3S_{14}S_{23}^2+6S_{12}S_{14}S_{23}+5S_{13}S_{14}S_{23})|z|^2$ \\[2pt]
$M_{6,8}(z,\bar z)$ & $-(25S_{13}S_{23}S_{24}+S_{13}^2S_{24}+13S_{12}S_{23}S_{34}-13S_{12}S_{13}S_{34}+7S_{14}S_{23}^2-S_{13}S_{14}S_{23})+(19S_{13}S_{23}S_{24}+S_{13}^2S_{24}+7S_{12}S_{23}S_{34}-13S_{12}S_{13}S_{34}-7S_{14}S_{23}^2-S_{13}S_{14}S_{23})z+(17S_{13}S_{23}S_{24}-7S_{13}^2S_{24}+5S_{12}S_{23}S_{34}-5S_{12}S_{13}S_{34}+3S_{14}S_{23}^2+7S_{13}S_{14}S_{23})\bar z-(39S_{13}S_{23}S_{24}-7S_{13}^2S_{24}+3S_{12}S_{23}S_{34}-5S_{12}S_{13}S_{34}-3S_{14}S_{23}^2+7S_{13}S_{14}S_{23})|z|^2$ \\[2pt]
$M_{6,10}(z,\bar z)$ & $-16(S_{12}S_{13}S_{24}+S_{12}S_{14}S_{23})+4(3S_{12}S_{13}S_{24}-S_{13}^2S_{24}+2S_{12}S_{23}S_{34}+S_{12}^2S_{34}+S_{12}S_{13}S_{34}+S_{12}S_{14}S_{23}-3S_{13}S_{14}S_{23})z+4(3S_{13}S_{23}S_{24}+3S_{12}S_{13}S_{24}-S_{12}S_{23}S_{34}-S_{12}^2S_{34}-2S_{12}S_{13}S_{34}+S_{14}S_{23}^2+S_{12}S_{14}S_{23})\bar z-2(7S_{13}S_{23}S_{24}+12S_{12}S_{13}S_{24}-5S_{13}^2S_{24}+3S_{12}S_{23}S_{34}-8S_{12}^2S_{34}+S_{12}S_{13}S_{34}-3S_{14}S_{23}^2+8S_{12}S_{14}S_{23}+S_{13}S_{14}S_{23})|z|^2$ \\[2pt]
$M_{6,11}(z,\bar z)$ & $6S_{13}S_{23}S_{24}+5S_{12}S_{13}S_{24}+3S_{13}^2S_{24}-3S_{12}^2S_{34}+15S_{12}S_{13}S_{34}-6S_{14}S_{23}^2-3S_{12}S_{14}S_{23}-3S_{13}S_{14}S_{23}-(6S_{13}S_{23}S_{24}+9S_{12}S_{13}S_{24}+5S_{13}^2S_{24}+2S_{12}S_{23}S_{34}-7S_{12}^2S_{34}+13S_{12}S_{13}S_{34}-8S_{14}S_{23}^2+S_{12}S_{14}S_{23}-7S_{13}S_{14}S_{23})z-(7S_{13}S_{23}S_{24}+3S_{12}S_{13}S_{24}-4S_{13}^2S_{24}-S_{12}S_{23}S_{34}-S_{12}^2S_{34}+14S_{12}S_{13}S_{34}+S_{14}S_{23}^2+S_{12}S_{14}S_{23}+4S_{13}S_{14}S_{23})\bar z+(3S_{13}S_{23}S_{24}+7S_{12}S_{13}S_{24}-2S_{13}^2S_{24}+13S_{12}S_{23}S_{34}-5S_{12}^2S_{34}+12S_{12}S_{13}S_{34}-13S_{14}S_{23}^2+5S_{12}S_{14}S_{23})|z|^2$ \\[2pt]
$M_{6,12}(z,\bar z)$ & $4(S_{12}-(S_{23}+S_{12})z)(2(S_{13}S_{24}+3S_{12}S_{34}+S_{14}S_{23})-(3S_{13}S_{24}+3S_{12}S_{34}-S_{14}S_{23})\bar z)$ \\[2pt]
$M_{6,13}(z,\bar z)$ & $8(S_{12}S_{13}S_{24}+3S_{12}^2S_{34}+S_{12}S_{14}S_{23})-4(5S_{12}S_{13}S_{24}-S_{13}^2S_{24}+3S_{12}^2S_{34}+S_{12}S_{13}S_{34}-3S_{12}S_{14}S_{23}-3S_{13}S_{14}S_{23})z-4(3S_{12}S_{13}S_{24}+3S_{12}^2S_{34}-S_{12}S_{14}S_{23})\bar z+(21S_{12}S_{13}S_{24}-3S_{13}^2S_{24}+3S_{12}^2S_{34}+3S_{12}S_{13}S_{34}-3S_{12}S_{14}S_{23}-5S_{13}S_{14}S_{23})|z|^2$ \\[2pt]
$M_{6,14}(z,\bar z)$ & $4(11S_{13}S_{23}S_{24}-S_{13}^2S_{24}+3S_{12}S_{23}S_{34}-7S_{12}S_{13}S_{34}+5S_{14}S_{23}^2+S_{13}S_{14}S_{23})-2(19S_{13}S_{23}S_{24}-2S_{13}^2S_{24}+3S_{12}S_{23}S_{34}-14S_{12}S_{13}S_{34}-3S_{14}S_{23}^2+2S_{13}S_{14}S_{23})z-(33S_{13}S_{23}S_{24}-9S_{13}^2S_{24}+9S_{12}S_{23}S_{34}-15S_{12}S_{13}S_{34}-S_{14}S_{23}^2+9S_{13}S_{14}S_{23})\bar z+3(21S_{13}S_{23}S_{24}-3S_{13}^2S_{24}-3S_{12}S_{23}S_{34}-5S_{12}S_{13}S_{34}+3S_{14}S_{23}^2+3S_{13}S_{14}S_{23})|z|^2$ \\[2pt]
$M_{6,15}(z,\bar z)$ & $-4(S_{12}-(S_{23}+S_{12})z)(2(S_{13}S_{24}+3S_{12}S_{34}+S_{14}S_{23})-(3S_{13}S_{24}+3S_{12}S_{34}-S_{14}S_{23})\bar z)$ \\[2pt]
$M_{7,11}(z,\bar z)$ & $5S_{13}S_{23}S_{24}-13S_{13}^2S_{24}+7S_{12}S_{23}S_{34}-2S_{12}^2S_{34}+3S_{12}S_{13}S_{34}-5S_{14}S_{23}^2+12S_{12}S_{14}S_{23}+13S_{13}S_{14}S_{23}-(4S_{13}S_{23}S_{24}+7S_{12}S_{13}S_{24}-5S_{13}^2S_{24}-2S_{12}S_{23}S_{34}-7S_{12}^2S_{34}-3S_{12}S_{13}S_{34}+2S_{14}S_{23}^2-S_{12}S_{14}S_{23}+11S_{13}S_{14}S_{23})z-2(2S_{13}S_{23}S_{24}-2S_{12}S_{13}S_{24}-7S_{13}^2S_{24}+2S_{12}S_{23}S_{34}+S_{12}^2S_{34}-2S_{12}S_{13}S_{34}-2S_{14}S_{23}^2-S_{12}S_{14}S_{23}+7S_{13}S_{14}S_{23})\bar z-4(3S_{13}^2S_{24}+S_{12}S_{13}S_{34}-3S_{13}S_{14}S_{23})|z|^2$ \\[2pt]
$M_{7,12}(z,\bar z)$ & $-4(S_{12}S_{13}S_{24}+2S_{12}^2S_{34}+7S_{12}S_{14}S_{23})-4(2S_{13}S_{23}S_{24}-2S_{12}S_{13}S_{24}+2S_{12}S_{23}S_{34}-S_{12}^2S_{34}-2S_{14}S_{23}^2-2S_{12}S_{14}S_{23})z+2(3S_{12}S_{13}S_{24}+7S_{12}^2S_{34}+3S_{12}S_{14}S_{23})\bar z+(13S_{13}S_{23}S_{24}-13S_{12}S_{13}S_{24}+S_{12}S_{23}S_{34}-7S_{12}^2S_{34}-S_{14}S_{23}^2-25S_{12}S_{14}S_{23})|z|^2$ \\[2pt]
$M_{7,13}(z,\bar z)$ & $4(S_{12}+S_{13}z)(3S_{13}S_{24}+3S_{12}S_{34}-S_{14}S_{23}-2(3S_{13}S_{24}+S_{12}S_{34}+S_{14}S_{23})\bar z)$ \\[2pt]
$M_{7,14}(z,\bar z)$ & $-(S_{13}S_{23}S_{24}-3S_{13}^2S_{24}-7S_{12}S_{23}S_{34}-21S_{12}S_{13}S_{34}-S_{14}S_{23}^2+3S_{13}S_{14}S_{23})-4(3S_{13}^2S_{24}+3S_{12}S_{13}S_{34}-S_{13}S_{14}S_{23})z+4(S_{13}S_{23}S_{24}-3S_{13}^2S_{24}-3S_{12}S_{23}S_{34}-5S_{12}S_{13}S_{34}-S_{14}S_{23}^2+3S_{13}S_{14}S_{23})\bar z+8(3S_{13}^2S_{24}+S_{12}S_{13}S_{34}+S_{13}S_{14}S_{23})|z|^2$ \\[2pt]
$M_{7,15}(z,\bar z)$ & $-12(S_{12}S_{13}S_{24}-3S_{12}^2S_{34}-3S_{12}S_{14}S_{23})+(13S_{13}S_{23}S_{24}-3S_{12}S_{13}S_{24}+5S_{12}S_{23}S_{34}-21S_{12}^2S_{34}-5S_{14}S_{23}^2-11S_{12}S_{14}S_{23})z-2(3S_{12}S_{13}S_{24}+13S_{12}^2S_{34}+3S_{12}S_{14}S_{23})\bar z-4(7S_{13}S_{23}S_{24}-3S_{12}S_{13}S_{24}-S_{12}S_{23}S_{34}-5S_{12}^2S_{34}+S_{14}S_{23}^2-11S_{12}S_{14}S_{23})|z|^2$ \\[2pt]
$M_{8,10}(z,\bar z)$ & $S_{13}S_{23}S_{24}-7S_{13}^2S_{24}+13S_{12}S_{23}S_{34}-13S_{12}S_{13}S_{34}-S_{14}S_{23}^2-25S_{13}S_{14}S_{23}-4(2S_{13}S_{23}S_{24}-S_{13}^2S_{24}+2S_{12}S_{23}S_{34}-2S_{12}S_{13}S_{34}-2S_{14}S_{23}^2-2S_{13}S_{14}S_{23})z+2(7S_{13}^2S_{24}+3S_{12}S_{13}S_{34}+3S_{13}S_{14}S_{23})\bar z-4(2S_{13}^2S_{24}+S_{12}S_{13}S_{34}+7S_{13}S_{14}S_{23})|z|^2$ \\[2pt]
$M_{8,11}(z,\bar z)$ & $-4(S_{13}S_{24}-3S_{12}S_{34}-3S_{14}S_{23}-(3S_{13}S_{24}-S_{12}S_{34}+3S_{14}S_{23})z)(S_{23}+S_{13}-S_{13}\bar z)$ \\[2pt]
$M_{8,12}(z,\bar z)$ & $-S_{23}(4(S_{13}S_{24}+11S_{12}S_{34}+7S_{14}S_{23})-12(2S_{13}S_{24}+2S_{12}S_{34}-S_{14}S_{23})(z+\bar z)+4(11S_{13}S_{24}+S_{12}S_{34}+7S_{14}S_{23})|z|^2)$ \\[2pt]
$M_{8,13}(z,\bar z)$ & $16S_{13}\mathcal{C}_4^{fr}(z,\bar z,S_{ij})$ \\[2pt]
$M_{8,15}(z,\bar z)$ & $16S_{23}\mathcal{C}_4^{fr}(z,\bar z,S_{ij})$ \\[2pt]
$M_{9,10}(z,\bar z)$ & $-4(S_{12}S_{13}S_{24}+3S_{12}^2S_{34}-3S_{12}S_{14}S_{23})+(2S_{13}S_{23}S_{24}+3S_{12}S_{13}S_{24}+7S_{13}^2S_{24}-4S_{12}S_{23}S_{34}+5S_{12}^2S_{34}-7S_{12}S_{13}S_{34}-2S_{14}S_{23}^2-11S_{12}S_{14}S_{23}+S_{13}S_{14}S_{23})z-2(2S_{13}S_{23}S_{24}-2S_{12}S_{13}S_{24}+S_{13}^2S_{24}+2S_{12}S_{23}S_{34}-7S_{12}^2S_{34}-2S_{12}S_{13}S_{34}-2S_{14}S_{23}^2+7S_{12}S_{14}S_{23}-S_{13}S_{14}S_{23})\bar z+(7S_{13}S_{23}S_{24}+3S_{12}S_{13}S_{24}-2S_{13}^2S_{24}+5S_{12}S_{23}S_{34}-13S_{12}^2S_{34}-5S_{14}S_{23}^2+13S_{12}S_{14}S_{23}+12S_{13}S_{14}S_{23})|z|^2$ \\[2pt]
$M_{9,11}(z,\bar z)$ & $-2(8S_{13}S_{23}S_{24}+S_{12}S_{13}S_{24}-3S_{13}^2S_{24}+12S_{12}S_{23}S_{34}-5S_{12}^2S_{34}+7S_{12}S_{13}S_{34}-8S_{14}S_{23}^2+S_{12}S_{14}S_{23}+3S_{13}S_{14}S_{23})+2(6S_{13}S_{23}S_{24}+7S_{12}S_{13}S_{24}-3S_{13}^2S_{24}+6S_{12}S_{23}S_{34}-3S_{12}^2S_{34}+7S_{12}S_{13}S_{34}-10S_{14}S_{23}^2-S_{12}S_{14}S_{23}-S_{13}S_{14}S_{23})z+2(6S_{13}S_{23}S_{24}+S_{12}S_{13}S_{24}-5S_{13}^2S_{24}+6S_{12}S_{23}S_{34}-5S_{12}^2S_{34}+S_{12}S_{13}S_{34}-6S_{14}S_{23}^2+5S_{12}S_{14}S_{23}+5S_{13}S_{14}S_{23})\bar z-2(12S_{13}S_{23}S_{24}+7S_{12}S_{13}S_{24}-5S_{13}^2S_{24}+8S_{12}S_{23}S_{34}-3S_{12}^2S_{34}+S_{12}S_{13}S_{34}-8S_{14}S_{23}^2+3S_{12}S_{14}S_{23}+S_{13}S_{14}S_{23})|z|^2$ \\[2pt]
$M_{9,12}(z,\bar z)$ & $4(S_{12}-(S_{23}+S_{12})z)(S_{13}S_{24}-3S_{12}S_{34}-3S_{14}S_{23}-(3S_{13}S_{24}-S_{12}S_{34}+3S_{14}S_{23})\bar z)$ \\[2pt]
$M_{9,13}(z,\bar z)$ & $12(3S_{12}S_{13}S_{24}+3S_{12}^2S_{34}-S_{12}S_{14}S_{23})-(25S_{12}S_{13}S_{24}-5S_{13}^2S_{24}+15S_{12}^2S_{34}+5S_{12}S_{13}S_{34}-15S_{12}S_{14}S_{23}+13S_{13}S_{14}S_{23})z-2(15S_{12}S_{13}S_{24}+5S_{12}^2S_{34}-9S_{12}S_{14}S_{23})\bar z+3(21S_{12}S_{13}S_{24}-3S_{13}^2S_{24}+3S_{12}^2S_{34}+3S_{12}S_{13}S_{34}-3S_{12}S_{14}S_{23}-5S_{13}S_{14}S_{23})|z|^2$ \\[2pt]
$M_{9,14}(z,\bar z)$ & $-(3S_{13}S_{23}S_{24}-S_{13}^2S_{24}-21S_{12}S_{23}S_{34}-7S_{12}S_{13}S_{34}-3S_{14}S_{23}^2+S_{13}S_{14}S_{23})-(S_{13}S_{23}S_{24}+S_{13}^2S_{24}+9S_{12}S_{23}S_{34}+7S_{12}S_{13}S_{34}-9S_{14}S_{23}^2-S_{13}S_{14}S_{23})z-(9S_{13}S_{23}S_{24}-3S_{13}^2S_{24}+S_{12}S_{23}S_{34}-5S_{12}S_{13}S_{34}-9S_{14}S_{23}^2+3S_{13}S_{14}S_{23})\bar z+(21S_{13}S_{23}S_{24}-3S_{13}^2S_{24}-3S_{12}S_{23}S_{34}-5S_{12}S_{13}S_{34}+3S_{14}S_{23}^2+3S_{13}S_{14}S_{23})|z|^2$ \\[2pt]
$M_{9,15}(z,\bar z)$ & $-4(S_{12}-(S_{23}+S_{12})z)(S_{13}S_{24}-3S_{12}S_{34}-3S_{14}S_{23}-(3S_{13}S_{24}-S_{12}S_{34}+3S_{14}S_{23})\bar z)$ \\[2pt]
$M_{10,13}(z,\bar z)$ & $-4(S_{12}+S_{13}z)(2(S_{13}S_{24}+3S_{12}S_{34}+S_{14}S_{23})-(3S_{13}S_{24}+3S_{12}S_{34}-S_{14}S_{23})\bar z)$ \\[2pt]
$M_{10,14}(z,\bar z)$ & $4(S_{13}S_{23}S_{24}+5S_{13}^2S_{24}-7S_{12}S_{23}S_{34}+3S_{12}S_{13}S_{34}-S_{14}S_{23}^2+11S_{13}S_{14}S_{23})-2(13S_{13}^2S_{24}+3S_{12}S_{13}S_{34}+3S_{13}S_{14}S_{23})z+(5S_{13}S_{23}S_{24}-21S_{13}^2S_{24}+13S_{12}S_{23}S_{34}-3S_{12}S_{13}S_{34}-5S_{14}S_{23}^2-11S_{13}S_{14}S_{23})\bar z+12(3S_{13}^2S_{24}-S_{12}S_{13}S_{34}+3S_{13}S_{14}S_{23})|z|^2$ \\[2pt]
$M_{10,15}(z,\bar z)$ & $8(S_{12}S_{13}S_{24}+3S_{12}^2S_{34}+S_{12}S_{14}S_{23})-4(3S_{13}S_{23}S_{24}+5S_{12}S_{13}S_{24}-S_{12}S_{23}S_{34}+3S_{12}^2S_{34}+S_{14}S_{23}^2-3S_{12}S_{14}S_{23})z-4(3S_{12}S_{13}S_{24}+3S_{12}^2S_{34}-S_{12}S_{14}S_{23})\bar z+(7S_{13}S_{23}S_{24}+21S_{12}S_{13}S_{24}-S_{12}S_{23}S_{34}+3S_{12}^2S_{34}+S_{14}S_{23}^2-3S_{12}S_{14}S_{23})|z|^2$ \\[2pt]
$M_{11,13}(z,\bar z)$ & $3(3S_{12}S_{13}S_{24}+3S_{13}^2S_{24}-3S_{12}^2S_{34}+21S_{12}S_{13}S_{34}-5S_{12}S_{14}S_{23}-3S_{13}S_{14}S_{23})-2(5S_{13}^2S_{24}+15S_{12}S_{13}S_{34}-9S_{13}S_{14}S_{23})z-(5S_{12}S_{13}S_{24}+15S_{13}^2S_{24}-5S_{12}^2S_{34}+25S_{12}S_{13}S_{34}+13S_{12}S_{14}S_{23}-15S_{13}S_{14}S_{23})\bar z+12(3S_{13}^2S_{24}+3S_{12}S_{13}S_{34}-S_{13}S_{14}S_{23})|z|^2$ \\[2pt]
$M_{11,14}(z,\bar z)$ & $4(S_{23}+S_{13}-S_{13}z)(S_{13}S_{24}-3S_{12}S_{34}-3S_{14}S_{23}-(3S_{13}S_{24}-S_{12}S_{34}+3S_{14}S_{23})\bar z)$ \\[2pt]
$M_{11,15}(z,\bar z)$ & $-(3S_{13}S_{23}S_{24}+5S_{12}S_{13}S_{24}-21S_{12}S_{23}S_{34}+3S_{12}^2S_{34}-3S_{14}S_{23}^2-3S_{12}S_{14}S_{23})-(S_{13}S_{23}S_{24}-5S_{12}S_{13}S_{24}+9S_{12}S_{23}S_{34}-3S_{12}^2S_{34}-9S_{14}S_{23}^2+3S_{12}S_{14}S_{23})z-(9S_{13}S_{23}S_{24}+7S_{12}S_{13}S_{24}+S_{12}S_{23}S_{34}+S_{12}^2S_{34}-9S_{14}S_{23}^2-S_{12}S_{14}S_{23})\bar z+(21S_{13}S_{23}S_{24}+7S_{12}S_{13}S_{24}-3S_{12}S_{23}S_{34}+S_{12}^2S_{34}+3S_{14}S_{23}^2-S_{12}S_{14}S_{23})|z|^2$ \\[2pt]
$M_{12,13}(z,\bar z)$ & $16S_{12}\mathcal{C}_4^{fr}(z,\bar z,S_{ij})$ \\[2pt]
$M_{12,14}(z,\bar z)$ & $16S_{23}\mathcal{C}_4^{fr}(z,\bar z,S_{ij})$ \\[2pt]
$M_{13,14}(z,\bar z)$ & $-32S_{13}\mathcal{C}_4^{fr}(z,\bar z,S_{ij})$ \\[2pt]
$M_{13,15}(z,\bar z)$ & $-32S_{12}\mathcal{C}_4^{fr}(z,\bar z,S_{ij})$ \\[2pt]
$M_{14,15}(z,\bar z)$ & $-32S_{23}\mathcal{C}_4^{fr}(z,\bar z,S_{ij})$ \\[2pt]
\end{longtable}}
and $h_{x}(u,w,z)$ is a $15$-dimensional vector made up of rational functions of $(u,w,z)$ whose entries are
{\small\allowdisplaybreaks
\begin{align}
h_{1}(u,w,z)&=\frac1{u},&h_{2}(u,w,z)&=\frac1{u-1},\notag\\
h_{3}(u,w,z)&=\frac1{u-z},&h_{4}(u,w,z)&=\frac1{uw},\notag\\
h_{5}(u,w,z)&=\frac1{u(w-1)},&h_{6}(u,w,z)&=\frac1{u(w-z)},\notag\\
h_{7}(u,w,z)&=\frac1{(u-1)w},&h_{8}(u,w,z)&=\frac1{(u-1)(w-1)},\notag\\
h_{9}(u,w,z)&=\frac1{(u-1)(w-z)},&h_{10}(u,w,z)&=\frac1{(u-z)w},\notag\\
h_{11}(u,w,z)&=\frac1{(u-z)(w-1)},&h_{12}(u,w,z)&=\frac1{(u-z)(w-z)},\notag\\
h_{13}(u,w,z)&=\frac1{(u-w)w},&h_{14}(u,w,z)&=\frac1{(u-w)(w-1)},\notag\\
h_{15}(u,w,z)&=\frac1{(u-w)(w-z)}.
\label{eqn:6pth}
\end{align}}

\section{Single-valued multiple polylogarithms and master integrals}\label{app:masters}
All moduli integrals can be written in terms of single-valued multiple polylogarithms (svMPLs) \cite{Brown:2004ugm,Schnetz:2013hqa,Schnetz:2021ebf}. Moreover, their properties play an important role in our computations. In this appendix we define svMPLs, discuss their properties and show how to compute the more complicated master integrals. We also show the results for all master integrals in table~\ref{tab:masters}. In tables~\ref{tab:n5} and~\ref{tab:f6} of appendix~\ref{app:masterCoeffs} we list the coefficients ${\cal N}^{(k)}$ and ${\cal F}_{ab|cd}$ of ${\cal C}_5$ and ${\cal C}_6$.
\subsection{Definitions and properties}
\paragraph{Single-valued multiple polylogarithms}
svMPLs are an infinite set of single-valued polylogarithmic functions on the punctured sphere. They are most naturally seen as the images of multiple polylogarithms \cite{Goncharov:2001iea,Remiddi:1999ew} under a single-valued map \cite{Brown:2004ugm,Dixon:2012yy,Schnetz:2021ebf}, but this is not relevant to the discussions in this paper. In particular, assume a set  of $n$ punctures $\mathcal{A}=\{z_1,\ldots,z_{n}\}$. An svMPL in such a space is labelled by words whose letters are elements of $\mathcal{A}$. For a word $w$ in the $u$-plane, we denote the associated svMPL by $\mathcal{L}_w(u)$.
It will be very useful to us that they satisfy \cite{Schnetz:2013hqa,Schnetz:2021ebf}
 \begin{align}
    \partial_u\mathcal{L}_{z_jw}(u)=\frac{\mathcal{L}_w(u)}{u-z_j}\label{eqn:holoKZ}
 \end{align}
Together with $\partial_{\bar u}\mathcal{L}_{wz_j}(u)=\mathcal{L}_w(u)/(\bar u-\bar z_j)$, which holds only on the alphabet $\{0,1\}$ and for words of length at most three, $\mathcal{L}_\varnothing=1$, $\mathcal{L}_{0^n}(u)=(\log|u|^2)^n/n!$, and the boundary condition $\mathcal{L}_w(u)\to0$ as $u\to0$ if $w$ contains a letter other than $0$, this fixes these $\mathcal{L}_w$ uniquely.
Some simple examples are
 \begin{align}
    \mathcal{L}_0(u)&=\log|u|^2,\qquad \mathcal{L}_1(u)=\log|1-u|^2,\qquad \mathcal{L}_z(u)=\log\Big|1-\frac{u}{z}\Big|^2,\nn\\
    \mathcal{L}_{00}(u)&=\tfrac12\mathcal{L}_0(u)^2,\qquad \mathcal{L}_{zz}(u)=\tfrac12\mathcal{L}_z(u)^2,\nn\\
    \mathcal{L}_{01}(u)&=\mathrm{Li}_2(\bar u)-\mathrm{Li}_2(u)+\log|u|^2\log(1-\bar u),\nn\\
    \mathcal{L}_{10}(u)&=\mathrm{Li}_2(u)-\mathrm{Li}_2(\bar u)+\log|u|^2\log(1-u). \label{eqn:svMPLexs}
 \end{align}
 \paragraph{Shuffle identities}
In computing the master integrals it is going to be very useful that svMPLs satisfy the so-called \emph{shuffle identities}. To discuss these identities, we first introduce the shuffle product between words \cite{Goncharov:2001iea,Duhr:2011zq,Duhr:2012fh,Duhr:2014woa}. Given two words $w_1=l_1l_2\ldots l_n$ and $w_2=l_{n+1}\ldots l_{n+r}$, where $l_j\in\mathcal{A}$, let $\mathrm{Sh}(w_1,w_2)$ be the set of all permutations of the $n+r$ letters that respect the relative orderings of $w_1$ and $w_2$. We call it the set of shuffles of $w_1$ and $w_2$. The shuffle product $\shuffle$ between words is defined as
\begin{equation}
    w_1\shuffle w_2= \sum_{\sigma\in \mathrm{Sh}(w_1,w_2)}   l_{\sigma(1)}l_{\sigma(2)}\ldots l_{\sigma(n+r)}.
\end{equation}
In particular, this induces a notion of shuffle products for svMPLs given by
\begin{align}
    \mathcal{L}_{w_1}\shuffle \mathcal{L}_{w_2}\equiv\sum_{\sigma\in \mathrm{Sh}(w_1,w_2)}   \mathcal{L}_{l_{\sigma(1)}l_{\sigma(2)}\ldots l_{\sigma(n+r)}}.
\end{align}
Quite nontrivially, the shuffle product coincides with the usual multiplication for svMPLs, i.e.
\begin{equation}
    \mathcal{L}_{w_1}\shuffle \mathcal{L}_{w_2}= \mathcal{L}_{w_1}\mathcal{L}_{w_2}, \label{eqn:shuffId}
\end{equation}
which leads to a plethora of identities between these special functions. For instance, it is easy to check that the examples above satisfy
\begin{equation}
    \mathcal{L}_0^2=2\mathcal{L}_{00},\qquad
    \mathcal{L}_z^2=2\mathcal{L}_{zz},\qquad
    \mathcal{L}_0\mathcal{L}_1=\mathcal{L}_{01}+\mathcal{L}_{10}.
\end{equation}
Analogous manipulations can be done at the puncture at infinity by switching $u=z_i+u_i$ to $u=1/u_\infty$ in all changes of variables above. 
\paragraph{Divergences at punctures}
Assume we are working on a punctured sphere and want to understand the behavior near a finite puncture $z_i$. First of all, an svMPL is regular in $z_i$ unless its first letter is $z_i$. So we can restrict to $w=z_i^n w^\prime$ and if we use the unit mapping radius coordinate $u_i$ around $z_i$ defined by $u=z_i+u_i$ we have
\begin{align}
    \mathcal{L}_{z_i^n w^\prime}(u)&=a_0(\{z_j\})+\sum_{k=1}^{n} a_k(\{z_j\})\,\mathcal{L}_{0^k}(u_i)\nn\\
    &\quad+\sum_{k=1}^{m} c_k(\{z_j\})\,\mathcal{L}_{0^n(l_1-z_i)\ldots(l_k-z_i)}(u_i),\qquad w^\prime=l_1\ldots l_m.\label{eqn:FibrationBasis}
\end{align}
Note that $a_k$ and $c_k$ will in general depend on the set of positions of all punctures $\{z_j\}$. Now, the shuffle identities imply
\begin{align}
    \mathcal{L}_{0^k}(u_i)=\frac{\mathcal{L}_0(u_i)^k}{k!}=\frac{\big(\log|u_i|^2\big)^k}{k!}.
\end{align}
Moreover, all terms proportional to $c_k$ vanish at $u_i=0$. This therefore means
\begin{align}
    \mathcal{L}_{z_i^n w^\prime}(z_i+\delta_i)=a_0+\sum_{k=1}^{n} a_k\,\frac{\big(\log|\delta_i|^2\big)^k}{k!}+\cO\Big(|\delta_i|\big(\log|\delta_i|^2\big)^{n+m-1}\Big), \label{eqn:nearPunctureSVMPL}
\end{align}
where the last term vanishes as $\delta_i \to 0$. Moreover, this motivates the definition of the regularized value at a given puncture \cite{Brown:2006pmz,Panzer:2015ida} as
\begin{align}
    \mathrm{Reg}_{z_i}\mathcal{L}_{z_i^n w^\prime}=a_0(\{z_j\})
\end{align}
Both the knowledge of the leading singularities and the regularized value will be very important when integrating. These can be easily extracted from \texttt{PolyLogTools} \cite{Duhr:2019tlz} for any word from
\begin{lstlisting}
fib = ToFibrationBasis[cG[l1, ..., ln, zi + ui], {ui, z},
                       FitValue -> {ui -> u0, z -> z0}];
ser = ExpandPolyLogs[fib, {ui, 0, 0}] /.
      HoldPattern[G[zs : 0 .., 0]] :> (logd/2)^Length[{zs}]/Length[{zs}]!;
a0  = ShuffleRegulate[fib /. ui -> 0] /. HPL[__, 1] -> 0;
\end{lstlisting}
where \texttt{cG[l1,...,ln,x]} $=\mathcal{L}_{l_1\ldots l_n}(x)$ and \texttt{u0}, \texttt{z0} are generic complex numerical points used by \texttt{ToFibrationBasis} to fix the constants. The first line gives (\ref{eqn:FibrationBasis}). The second gives the expansion (\ref{eqn:nearPunctureSVMPL}) with \texttt{logd} $=\log|\delta_i|^2$, where \texttt{ExpandPolyLogs} writes $\log|u_i|$ at $u_i=0$ as \texttt{G[0,0]}, and its powers through \texttt{G[0,...,0,0]}. The third sets $u_i\to0$, where \texttt{ShuffleRegulate} turns the divergent $\mathcal{L}_{0^k}(u_i)$ into the symbols \texttt{HPL[\char`\{1,...\char`\},1]}, which are dropped. For instance, for $w=z1$ around $z_i=z$ one finds
\begin{align}
    \mathcal{L}_{z1}(z+u_i)&=-\mathcal{L}_{10}(z)-\mathcal{L}_{11}(z)+\mathcal{L}_{1}(z)\,\mathcal{L}_0(u_i)+\mathcal{L}_{0,\,1-z}(u_i),\nn\\
    \mathcal{L}_{z1}(z+\delta_i)&=-\mathcal{L}_{10}(z)-\mathcal{L}_{11}(z)+\mathcal{L}_{1}(z)\log|\delta_i|^2+\cO\big(|\delta_i|\log|\delta_i|^2\big),\nn\\
    \mathrm{Reg}_z\mathcal{L}_{z1}&=-\mathcal{L}_{10}(z)-\mathcal{L}_{11}(z).
\end{align}
\subsection{Master integrals}
Now that we have discussed the necessary svMPL technology, let us show how the master integrals $J_1(z_c,z_d;z_a)$ and $J_2(z_c,z_d;z_a,z_b)$ are computed.
\paragraph{Computing $\mathbf{J_1}$}
We start with (\ref{J1}). Using the analogous trick in the excised space, we have
\begin{align}
    \lim_{\delta\to 0} \int_{\Sigma_\delta}\frac{d^2w}{\pi}\bigg[\frac{\log|w-z_a|^2}{(w-z_c)(\bar w-\bar z_d)}-{\cal S}_{a|cd}(w)\bigg]= J_1(z_c,z_d;z_a). \label{eqn:J1lim}
\end{align}
As in section \ref{sec:moduli}, we start by studying the integrals of ${\cal S}_{a|cd}$ at small $\delta$
\begin{align}
    \int_{\Sigma_\delta}\frac{d^2w}{\pi}{\cal S}_{a|cd}(w)&=\delta_{cd}\int_\delta^1\frac{2d\rho}{\rho}\big(\delta_{ad}\log\rho^2+(1-\delta_{ad})\log|z_d-z_a|^2\big)\nn\\
    &\quad+\int_1^{1/\delta}\frac{2d\rho}{\rho}\log\rho^2+\cO(\delta^2)\nn\\
    &=\tfrac12\big(1-\delta_{cd}\delta_{ad}\big)\big(\log\delta^2\big)^2-\delta_{cd}(1-\delta_{ad})\log|z_d-z_a|^2\log\delta^2,\; \delta\ll1.\label{eqn:LeadingSingRegJ1}
\end{align}
Now we need to compute the first term in (\ref{eqn:J1lim}), where we follow the same procedure of finding a single-valued primitive for the integrand. This can be most directly done in svMPL language, by first writing 
\begin{align}
    \frac{\log|w-z_a|^2}{(w-z_c)(\bar w-\bar z_d)}=\frac{\mathcal{L}_{z_a}(w)+\delta_{a2}\log|z|^2}{(w-z_c)(\bar w-\bar z_d)}.
\end{align}
Then, the integrand's primitive is 
\begin{equation}
    F_1(z_c,z_d;z_a;w)=\frac{\mathcal{L}_{z_c z_a}(w)+\delta_{a2}\log|z|^2\,\mathcal{L}_{z_c}(w)}{\bar w-\bar z_d}.
\end{equation}
Now, we just use Stokes' theorem again and expand near $z_d$ and infinity. In particular it is easy to show
\begin{align}
    \mathcal{L}_{z_cz_a}(w)+\delta_{a2}\log|z|^2\mathcal{L}_{z_c}(w)={}&\tfrac12\big(\log\delta^2\big)^2\nn\\
    &+\mathrm{Reg}_{\infty}\mathcal{L}_{z_cz_a}+\delta_{a2}\log|z|^2\,\mathrm{Reg}_{\infty}\mathcal{L}_{z_c}\nn\\
    &+\cO\big(\delta\log\delta^2\big),\qquad |w|=1/\delta,\nn\\
    \mathcal{L}_{z_cz_a}(w)+\delta_{a2}\log|z|^2\mathcal{L}_{z_c}(w)={}&\delta_{cd}\Big(\tfrac12\delta_{ad}\big(\log\delta^2\big)^2+(1-\delta_{ad})\log|z_d-z_a|^2\log\delta^2\Big)\nn\\
    &+\mathrm{Reg}_{z_d}\mathcal{L}_{z_cz_a}+\delta_{a2}\log|z|^2\,\mathrm{Reg}_{z_d}\mathcal{L}_{z_c}\nn\\
    &+\cO\big(\delta\log\delta^2\big),\qquad |w-z_d|=\delta,
\end{align}
which can be easily verified for all cases with the \texttt{PolyLogTools} code given after (\ref{eqn:nearPunctureSVMPL}). Note that while the divergent part has a simple analytic expression, the regular parts are more complicated and computed case by case with \texttt{PolyLogTools}. Plugging these expansions into (\ref{eq:StokesTheorem}) with $F_0\to F_1$ yields
\begin{align}
    \int_{\Sigma_{\delta}} \frac{d^2w}{\pi}\,\frac{\log|w-z_a|^2}{(w-z_c)(\bar w-\bar z_d)}={}&\tfrac12\big(\log\delta^2\big)^2-\delta_{cd}\Big(\tfrac12\delta_{ad}\big(\log\delta^2\big)^2+(1-\delta_{ad})\log|z_d-z_a|^2\log\delta^2\Big)\nn\\
    &+\mathrm{Reg}_{\infty}\mathcal{L}_{z_cz_a}-\mathrm{Reg}_{z_d}\mathcal{L}_{z_cz_a}\nn\\
    &+\delta_{a2}\log|z|^2\big(\mathrm{Reg}_{\infty}\mathcal{L}_{z_c}-\mathrm{Reg}_{z_d}\mathcal{L}_{z_c}\big), \quad \delta\ll 1. \label{eq:DivergentJ1}
\end{align}
Then plugging (\ref{eqn:LeadingSingRegJ1}) and (\ref{eq:DivergentJ1}) in (\ref{eqn:J1lim}) yields
\begin{align}
    J_1(z_c,z_d;z_a)={}&\mathrm{Reg}_{\infty}\mathcal{L}_{z_cz_a}-\mathrm{Reg}_{z_d}\mathcal{L}_{z_cz_a}+\delta_{a2}\log|z|^2\big(\mathrm{Reg}_{\infty}\mathcal{L}_{z_c}-\mathrm{Reg}_{z_d}\mathcal{L}_{z_c}\big). \label{eqn:J1result}
\end{align}
\paragraph{Computing $\mathbf{J_2}$}
The computation of (\ref{J2}) follows the same steps. In the excised space we have
\begin{align}
    \lim_{\delta\to 0} \int_{\Sigma_\delta}\frac{d^2w}{\pi}\bigg[\frac{\log|w-z_a|^2\,\log|w-z_b|^2}{(w-z_c)(\bar w-\bar z_d)}-{\cal S}_{ab|cd}(w)\bigg]= J_2(z_c,z_d;z_a,z_b), \label{eqn:J2lim}
\end{align}
and the integral of ${\cal S}_{ab|cd}$ at small $\delta$ is
\begin{align}
    \int_{\Sigma_\delta}\frac{d^2w}{\pi}{\cal S}_{ab|cd}(w)={}&\delta_{cd}\int_\delta^1\frac{2d\rho}{\rho}\big(\delta_{ad}\log\rho^2+(1-\delta_{ad})\log|z_d-z_a|^2\big)\nn\\
    &\qquad\times\big(\delta_{bd}\log\rho^2+(1-\delta_{bd})\log|z_d-z_b|^2\big)\nn\\
    &+\int_1^{1/\delta}\frac{2d\rho}{\rho}\big(\log\rho^2\big)^2+\cO(\delta^2)\nn\\
    ={}&-\tfrac13\big(\log\delta^2\big)^3-\delta_{cd}\Big(\tfrac13\delta_{ad}\delta_{bd}\big(\log\delta^2\big)^3\nn\\
    &+\tfrac12\big(\delta_{ad}(1-\delta_{bd})\log|z_d-z_b|^2+\delta_{bd}(1-\delta_{ad})\log|z_d-z_a|^2\big)\big(\log\delta^2\big)^2\nn\\
    &+(1-\delta_{ad})(1-\delta_{bd})\log|z_d-z_a|^2\log|z_d-z_b|^2\log\delta^2\Big),\; \delta\ll1.\label{eqn:LeadingSingRegJ2}
\end{align}
The only new step in writing the integrand in svMPL language is the shuffle identity (\ref{eqn:shuffId}), $\mathcal{L}_{z_a}\mathcal{L}_{z_b}=\mathcal{L}_{z_az_b}+\mathcal{L}_{z_bz_a}$, which gives
\begin{align}
    \frac{\log|w-z_a|^2\,\log|w-z_b|^2}{(w-z_c)(\bar w-\bar z_d)}={}&\frac{1}{(w-z_c)(\bar w-\bar z_d)}\Big(\mathcal{L}_{z_az_b}(w)+\mathcal{L}_{z_bz_a}(w)+\delta_{b2}\log|z|^2\,\mathcal{L}_{z_a}(w)\nn\\
    &+\delta_{a2}\log|z|^2\,\mathcal{L}_{z_b}(w)+\delta_{a2}\delta_{b2}\big(\log|z|^2\big)^2\Big).
\end{align}
Then, the integrand's primitive is
\begin{align}
    F_2(z_c,z_d;z_a,z_b;w)={}&\frac{1}{\bar w-\bar z_d}\Big(\mathcal{L}_{z_cz_az_b}(w)+\mathcal{L}_{z_cz_bz_a}(w)+\delta_{b2}\log|z|^2\,\mathcal{L}_{z_cz_a}(w)\nn\\
    &+\delta_{a2}\log|z|^2\,\mathcal{L}_{z_cz_b}(w)+\delta_{a2}\delta_{b2}\big(\log|z|^2\big)^2\mathcal{L}_{z_c}(w)\Big).
\end{align}
Expanding near $z_d$ and infinity as before,
\begin{align}
    (\bar w-\bar z_d)F_2(z_c,z_d;z_a,z_b;w)={}&-\tfrac13\big(\log\delta^2\big)^3\nn\\
    &+\mathrm{Reg}_{\infty}\big((\bar w-\bar z_d)F_2\big)+\cO\big(\delta(\log\delta^2)^2\big),\qquad |w|=1/\delta,\nn\\
    (\bar w-\bar z_d)F_2(z_c,z_d;z_a,z_b;w)={}&\delta_{cd}\Big(\tfrac13\delta_{ad}\delta_{bd}\big(\log\delta^2\big)^3\nn\\
    &+\tfrac12\delta_{ad}(1-\delta_{bd})\log|z_d-z_b|^2\big(\log\delta^2\big)^2\nn\\
    &+\tfrac12\delta_{bd}(1-\delta_{ad})\log|z_d-z_a|^2\big(\log\delta^2\big)^2\nn\\
    &+(1-\delta_{ad})(1-\delta_{bd})\log|z_d-z_a|^2\log|z_d-z_b|^2\log\delta^2\Big)\nn\\
    &+\mathrm{Reg}_{z_d}\big((\bar w-\bar z_d)F_2\big)+\cO\big(\delta(\log\delta^2)^2\big),\qquad |w-z_d|=\delta,
\end{align}
where $\mathrm{Reg}$ acts on each svMPL in $(\bar w-\bar z_d)F_2$, and the same \texttt{PolyLogTools} code verifies these expansions. Plugging them into (\ref{eq:StokesTheorem}) with $F_0\to F_2$ yields
\begin{align}
    \int_{\Sigma_{\delta}} \frac{d^2w}{\pi}\,\frac{\log|w-z_a|^2\,\log|w-z_b|^2}{(w-z_c)(\bar w-\bar z_d)}={}&-\tfrac13\big(\log\delta^2\big)^3\nn\\
    &-\delta_{cd}\Big(\tfrac13\delta_{ad}\delta_{bd}\big(\log\delta^2\big)^3\nn\\
    &+\tfrac12\delta_{ad}(1-\delta_{bd})\log|z_d-z_b|^2\big(\log\delta^2\big)^2\nn\\
    &+\tfrac12\delta_{bd}(1-\delta_{ad})\log|z_d-z_a|^2\big(\log\delta^2\big)^2\nn\\
    &+(1-\delta_{ad})(1-\delta_{bd})\log|z_d-z_a|^2\log|z_d-z_b|^2\log\delta^2\Big)\nn\\
    &+\mathrm{Reg}_{\infty}\big((\bar w-\bar z_d)F_2\big)-\mathrm{Reg}_{z_d}\big((\bar w-\bar z_d)F_2\big), \quad \delta\ll 1, \label{eq:DivergentJ2}
\end{align}
and plugging (\ref{eqn:LeadingSingRegJ2}) and (\ref{eq:DivergentJ2}) in (\ref{eqn:J2lim}) gives
\begin{align}
    J_2(z_c,z_d;z_a,z_b)={}&\mathrm{Reg}_{\infty}\mathcal{L}_{z_cz_az_b}-\mathrm{Reg}_{z_d}\mathcal{L}_{z_cz_az_b}+\mathrm{Reg}_{\infty}\mathcal{L}_{z_cz_bz_a}-\mathrm{Reg}_{z_d}\mathcal{L}_{z_cz_bz_a}\nn\\
    &+\delta_{b2}\log|z|^2\big(\mathrm{Reg}_{\infty}\mathcal{L}_{z_cz_a}-\mathrm{Reg}_{z_d}\mathcal{L}_{z_cz_a}\big)\nn\\
    &+\delta_{a2}\log|z|^2\big(\mathrm{Reg}_{\infty}\mathcal{L}_{z_cz_b}-\mathrm{Reg}_{z_d}\mathcal{L}_{z_cz_b}\big)\nn\\
    &+\delta_{a2}\delta_{b2}\big(\log|z|^2\big)^2\big(\mathrm{Reg}_{\infty}\mathcal{L}_{z_c}-\mathrm{Reg}_{z_d}\mathcal{L}_{z_c}\big). \label{eqn:J2result}
\end{align}
All relevant regularized values of primitives were computed with \texttt{PolyLogTools} and the results for all master integrals are in table \ref{tab:masters}.
{\small
\begin{longtable}{@{}l@{${}={}$}l@{\qquad}l@{${}={}$}l@{}}
\caption{The master integrals \eqref{J0}--\eqref{J2} for $z_a,z_b,z_c,z_d\in\{0,z,1\}$, with $\mathcal{L}_\sigma=\mathcal{L}_\sigma(z)$. $J_2$ is symmetric in its last two arguments.}\label{tab:masters}\\
\toprule
\endfirsthead
\toprule
\endhead
\bottomrule
\endfoot
$J_0(0,0)$ & $0$ & $J_0(0,z)$ & $-\mathcal{L}_{0}$ \\
$J_0(0,1)$ & $0$ & $J_0(z,0)$ & $-\mathcal{L}_{0}$ \\
$J_0(z,z)$ & $0$ & $J_0(z,1)$ & $-\mathcal{L}_{1}$ \\
$J_0(1,0)$ & $0$ & $J_0(1,z)$ & $-\mathcal{L}_{1}$ \\
$J_0(1,1)$ & $0$ & $J_1(0,0;0)$ & $0$ \\
$J_1(0,0;z)$ & $\mathcal{L}_{00}$ & $J_1(0,0;1)$ & $0$ \\
$J_1(0,z;0)$ & $-\mathcal{L}_{00}$ & $J_1(0,z;z)$ & $-\mathcal{L}_{00}$ \\
$J_1(0,z;1)$ & $-\mathcal{L}_{01}$ & $J_1(0,1;0)$ & $0$ \\
$J_1(0,1;z)$ & $\mathcal{L}_{01}$ & $J_1(0,1;1)$ & $0$ \\
$J_1(z,0;0)$ & $-\mathcal{L}_{00}$ & $J_1(z,0;z)$ & $-\mathcal{L}_{00}$ \\
$J_1(z,0;1)$ & $-\mathcal{L}_{10}$ & $J_1(z,z;0)$ & $\mathcal{L}_{00}$ \\
$J_1(z,z;z)$ & $0$ & $J_1(z,z;1)$ & $\mathcal{L}_{11}$ \\
$J_1(z,1;0)$ & $-\mathcal{L}_{01}$ & $J_1(z,1;z)$ & $-\mathcal{L}_{11}$ \\
$J_1(z,1;1)$ & $-\mathcal{L}_{11}$ & $J_1(1,0;0)$ & $0$ \\
$J_1(1,0;z)$ & $\mathcal{L}_{10}$ & $J_1(1,0;1)$ & $0$ \\
$J_1(1,z;0)$ & $-\mathcal{L}_{10}$ & $J_1(1,z;z)$ & $-\mathcal{L}_{11}$ \\
$J_1(1,z;1)$ & $-\mathcal{L}_{11}$ & $J_1(1,1;0)$ & $0$ \\
$J_1(1,1;z)$ & $\mathcal{L}_{11}$ & $J_1(1,1;1)$ & $0$ \\
$J_2(0,0;0,0)$ & $0$ & $J_2(0,0;0,z)$ & $\mathcal{L}_{000}$ \\
$J_2(0,0;0,1)$ & $0$ & $J_2(0,0;z,z)$ & $4\mathcal{L}_{000}+4\zeta(3)$ \\
$J_2(0,0;z,1)$ & $\mathcal{L}_{010}$ & $J_2(0,0;1,1)$ & $4\zeta(3)$ \\
$J_2(0,z;0,0)$ & $-2\mathcal{L}_{000}$ & $J_2(0,z;0,z)$ & $-2\mathcal{L}_{000}-2\zeta(3)$ \\
$J_2(0,z;0,1)$ & $-\mathcal{L}_{001}-\mathcal{L}_{010}$ & $J_2(0,z;z,z)$ & $-2\mathcal{L}_{000}$ \\
$J_2(0,z;z,1)$ & $-\mathcal{L}_{001}-\mathcal{L}_{011}$ & $J_2(0,z;1,1)$ & $-2\mathcal{L}_{011}+4\zeta(3)$ \\
$J_2(0,1;0,0)$ & $0$ & $J_2(0,1;0,z)$ & $\mathcal{L}_{001}$ \\
$J_2(0,1;0,1)$ & $-2\zeta(3)$ & $J_2(0,1;z,z)$ & $2\mathcal{L}_{001}+2\mathcal{L}_{011}$ \\
$J_2(0,1;z,1)$ & $\mathcal{L}_{011}-2\zeta(3)$ & $J_2(0,1;1,1)$ & $0$ \\
$J_2(z,0;0,0)$ & $-2\mathcal{L}_{000}$ & $J_2(z,0;0,z)$ & $-2\mathcal{L}_{000}-2\zeta(3)$ \\
$J_2(z,0;0,1)$ & $-\mathcal{L}_{010}-\mathcal{L}_{100}$ & $J_2(z,0;z,z)$ & $-2\mathcal{L}_{000}$ \\
$J_2(z,0;z,1)$ & $-\mathcal{L}_{100}-\mathcal{L}_{110}$ & $J_2(z,0;1,1)$ & $-2\mathcal{L}_{110}+4\zeta(3)$ \\
$J_2(z,z;0,0)$ & $4\mathcal{L}_{000}+4\zeta(3)$ & $J_2(z,z;0,z)$ & $\mathcal{L}_{000}$ \\
$J_2(z,z;0,1)$ & \multicolumn{3}{@{}l}{$\mathcal{L}_{001}+\mathcal{L}_{011}+\mathcal{L}_{100}+\mathcal{L}_{110}$} \\
$J_2(z,z;z,z)$ & $0$ & $J_2(z,z;z,1)$ & $\mathcal{L}_{111}$ \\
$J_2(z,z;1,1)$ & $4\mathcal{L}_{111}+4\zeta(3)$ & $J_2(z,1;0,0)$ & $-2\mathcal{L}_{001}$ \\
$J_2(z,1;0,z)$ & $-\mathcal{L}_{001}-\mathcal{L}_{011}$ & $J_2(z,1;0,1)$ & $-\mathcal{L}_{011}-\mathcal{L}_{101}-2\zeta(3)$ \\
$J_2(z,1;z,z)$ & $-2\mathcal{L}_{111}$ & $J_2(z,1;z,1)$ & $-2\mathcal{L}_{111}-2\zeta(3)$ \\
$J_2(z,1;1,1)$ & $-2\mathcal{L}_{111}$ & $J_2(1,0;0,0)$ & $0$ \\
$J_2(1,0;0,z)$ & $\mathcal{L}_{100}$ & $J_2(1,0;0,1)$ & $-2\zeta(3)$ \\
$J_2(1,0;z,z)$ & $2\mathcal{L}_{100}+2\mathcal{L}_{110}$ & $J_2(1,0;z,1)$ & $\mathcal{L}_{110}-2\zeta(3)$ \\
$J_2(1,0;1,1)$ & $0$ & $J_2(1,z;0,0)$ & $-2\mathcal{L}_{100}$ \\
$J_2(1,z;0,z)$ & $-\mathcal{L}_{100}-\mathcal{L}_{110}$ & $J_2(1,z;0,1)$ & $-\mathcal{L}_{101}-\mathcal{L}_{110}-2\zeta(3)$ \\
$J_2(1,z;z,z)$ & $-2\mathcal{L}_{111}$ & $J_2(1,z;z,1)$ & $-2\mathcal{L}_{111}-2\zeta(3)$ \\
$J_2(1,z;1,1)$ & $-2\mathcal{L}_{111}$ & $J_2(1,1;0,0)$ & $4\zeta(3)$ \\
$J_2(1,1;0,z)$ & $\mathcal{L}_{101}+4\zeta(3)$ & $J_2(1,1;0,1)$ & $0$ \\
$J_2(1,1;z,z)$ & $4\mathcal{L}_{111}+4\zeta(3)$ & $J_2(1,1;z,1)$ & $\mathcal{L}_{111}$ \\
$J_2(1,1;1,1)$ & $0$ & \multicolumn{2}{l}{} \\
\end{longtable}
}

\subsection{Coefficients of the master integrals}\label{app:masterCoeffs}
The coefficients ${\cal N}^{(k)}$ of \eqref{eqn:G5masters} and ${\cal F}_{ab|cd}$ of \eqref{eqn:G6masters} are listed in tables \ref{tab:n5} and \ref{tab:f6}.
{\small
\begin{longtable}{@{}l>{\raggedright\arraybackslash}p{0.82\textwidth}@{}}
\caption{The coefficients ${\cal N}^{(k)}$ of ${\cal C}_5$ and \eqref{eqn:G5masters}. Subscripts denote the punctures $z_a,z_b,z_c,z_d\in\{0,z,1\}$, and ${\cal N}^{(2)}_{ab|cd}={\cal N}^{(2)}_{ba|cd}$. We list $(z_c,z_d)$ with $z_c$ before $z_d$ in the order $0,z,1$; the remaining ones follow from ${\cal N}_{\cdots|dc}(z,\bar z)={\cal N}_{\cdots|cd}(\bar z,z)$. Entries not listed vanish.}\label{tab:n5}\\
\toprule
Coefficient & Value \\
\midrule
\endfirsthead
\toprule
Coefficient & Value \\
\midrule
\endhead
\bottomrule
\endfoot
${\cal N}^{(0)}_{00}$ & $-\tfrac{64}{7}\mathcal{C}_4^{fr}(28 - 7\omega_1(p_1\cdot x_0) + \omega_1^2(p_1\cdot x_0)^2)$ \\[2pt]
${\cal N}^{(0)}_{0z}$ & $-32((-24 + 12z + 12\bar z - 10|z|^2)S_{12}S_{34} + (-12 + 15z + 15\bar z - 12|z|^2)S_{13}S_{24} + (-12 - 3z - 3\bar z + 6|z|^2)S_{14}S_{23}) - 16\omega_1(p_1\cdot x_0)\,((12 - 6z - 6\bar z + 4|z|^2)S_{12}S_{34} + (-3z + 3\bar z)S_{13}S_{24} + (3z - 3\bar z)S_{14}S_{23} + (-8 + 4z + 4\bar z - 16|z|^2)S_{23}S_{24}) + 16\omega_2(p_2\cdot x_0)\,((-12 + 6z + 6\bar z - 4|z|^2)S_{12}S_{34} + (8 - 4z - 4\bar z + 16|z|^2)S_{13}S_{14} + (-3z + 3\bar z)S_{13}S_{24} + (3z - 3\bar z)S_{14}S_{23}) - 16\omega_3(p_3\cdot x_0)\,S_{12}((4 - z + 5\bar z + 4|z|^2)S_{14} + (4 - 9z - 3\bar z + 12|z|^2)S_{24}) - 16\omega_4(p_4\cdot x_0)\,S_{12}((4 - 3z - 9\bar z + 12|z|^2)S_{13} + (4 + 5z - \bar z + 4|z|^2)S_{23}) + \tfrac{384}{7}x_{0a}x_0^a\,S_{12}\mathcal{C}_4^{fr} + \tfrac{256}{5}x_{0I}x_0^I\,S_{12}\mathcal{C}_4^{fr} - \tfrac{64}{7}\omega_1\omega_2(p_1\cdot x_0)(p_2\cdot x_0)\,\mathcal{C}_4^{fr}$ \\[2pt]
${\cal N}^{(0)}_{01}$ & $32((12 - 15z - 15\bar z + 12|z|^2)S_{12}S_{34} + (10 - 12z - 12\bar z + 24|z|^2)S_{13}S_{24} + (-6 + 3z + 3\bar z + 12|z|^2)S_{14}S_{23}) + 16\omega_1(p_1\cdot x_0)\,((-3z + 3\bar z)S_{12}S_{34} + (-4 + 6z + 6\bar z - 12|z|^2)S_{13}S_{24} + (3z - 3\bar z)S_{14}S_{23} + (16 - 4z - 4\bar z + 8|z|^2)S_{23}S_{34}) - 16\omega_2(p_2\cdot x_0)\,S_{13}((4 + 5z - \bar z + 4|z|^2)S_{14} + (12 - 3z - 9\bar z + 4|z|^2)S_{34}) + 16\omega_3(p_3\cdot x_0)\,((16 - 4z - 4\bar z + 8|z|^2)S_{12}S_{14} + (3z - 3\bar z)S_{12}S_{34} + (-4 + 6z + 6\bar z - 12|z|^2)S_{13}S_{24} + (-3z + 3\bar z)S_{14}S_{23}) - 16\omega_4(p_4\cdot x_0)\,S_{13}((12 - 9z - 3\bar z + 4|z|^2)S_{12} + (4 - z + 5\bar z + 4|z|^2)S_{23}) + \tfrac{384}{7}x_{0a}x_0^a\,S_{13}\mathcal{C}_4^{fr} + \tfrac{256}{5}x_{0I}x_0^I\,S_{13}\mathcal{C}_4^{fr} - \tfrac{64}{7}\omega_1\omega_3(p_1\cdot x_0)(p_3\cdot x_0)\,\mathcal{C}_4^{fr}$ \\[2pt]
${\cal N}^{(0)}_{zz}$ & $-\tfrac{64}{7}\mathcal{C}_4^{fr}(28 - 7\omega_2(p_2\cdot x_0) + \omega_2^2(p_2\cdot x_0)^2)$ \\[2pt]
${\cal N}^{(0)}_{z1}$ & $32((12 + 3z + 3\bar z - 6|z|^2)S_{12}S_{34} + (-6 + 3z + 3\bar z + 12|z|^2)S_{13}S_{24} + (10 + 2z + 2\bar z + 10|z|^2)S_{14}S_{23}) - 16\omega_1(p_1\cdot x_0)\,S_{23}((4 - 9z - 3\bar z + 12|z|^2)S_{24} + (12 - 9z - 3\bar z + 4|z|^2)S_{34}) - 16\omega_2(p_2\cdot x_0)\,((-3z + 3\bar z)S_{12}S_{34} + (3z - 3\bar z)S_{13}S_{24} + (-16 + 12z + 12\bar z - 16|z|^2)S_{13}S_{34} + (4 + 2z + 2\bar z + 4|z|^2)S_{14}S_{23}) - 16\omega_3(p_3\cdot x_0)\,((-16 + 12z + 12\bar z - 16|z|^2)S_{12}S_{24} + (3z - 3\bar z)S_{12}S_{34} + (-3z + 3\bar z)S_{13}S_{24} + (4 + 2z + 2\bar z + 4|z|^2)S_{14}S_{23}) - 16\omega_4(p_4\cdot x_0)\,((12 - 3z - 9\bar z + 4|z|^2)S_{12} + (4 - 3z - 9\bar z + 12|z|^2)S_{13})S_{23} + \tfrac{384}{7}x_{0a}x_0^a\,S_{23}\mathcal{C}_4^{fr} + \tfrac{256}{5}x_{0I}x_0^I\,S_{23}\mathcal{C}_4^{fr} - \tfrac{64}{7}\omega_2\omega_3(p_2\cdot x_0)(p_3\cdot x_0)\,\mathcal{C}_4^{fr}$ \\[2pt]
${\cal N}^{(0)}_{11}$ & $-\tfrac{64}{7}\mathcal{C}_4^{fr}(28 - 7\omega_3(p_3\cdot x_0) + \omega_3^2(p_3\cdot x_0)^2)$ \\[2pt]
${\cal N}^{(1)}_{z|00}$ & $-\tfrac{64}{7}S_{12}\mathcal{C}_4^{fr}(-7 + 2\omega_1(p_1\cdot x_0))$ \\[2pt]
${\cal N}^{(1)}_{1|00}$ & $-\tfrac{64}{7}S_{13}\mathcal{C}_4^{fr}(-7 + 2\omega_1(p_1\cdot x_0))$ \\[2pt]
${\cal N}^{(1)}_{0|0z}$ & $\tfrac{32}{7}S_{12}\mathcal{C}_4^{fr}(-7 + 10\omega_1(p_1\cdot x_0))$ \\[2pt]
${\cal N}^{(1)}_{z|0z}$ & $\tfrac{32}{7}S_{12}\mathcal{C}_4^{fr}(-7 + 10\omega_2(p_2\cdot x_0))$ \\[2pt]
${\cal N}^{(1)}_{1|0z}$ & $16((-16 + 9z + 15\bar z - 16|z|^2)S_{12}S_{13}S_{34} + (-16 + z + 7\bar z - 8|z|^2)S_{12}S_{23}S_{34} + (3z - 3\bar z)S_{13}^2S_{24} + (8 - 7z - \bar z + 16|z|^2)S_{13}S_{14}S_{23} + (8 - 7z - \bar z + 16|z|^2)S_{13}S_{23}S_{24} + (3z - 3\bar z)S_{14}S_{23}^2) - \tfrac{64}{7}\omega_1(p_1\cdot x_0)\,S_{23}\mathcal{C}_4^{fr} - \tfrac{64}{7}\omega_2(p_2\cdot x_0)\,S_{13}\mathcal{C}_4^{fr} + \tfrac{384}{7}\omega_3(p_3\cdot x_0)\,S_{12}\mathcal{C}_4^{fr}$ \\[2pt]
${\cal N}^{(1)}_{0|01}$ & $\tfrac{32}{7}S_{13}\mathcal{C}_4^{fr}(-7 + 10\omega_1(p_1\cdot x_0))$ \\[2pt]
${\cal N}^{(1)}_{z|01}$ & $-16((3z - 3\bar z)S_{12}^2S_{34} + (16 - 15z - 9\bar z + 16|z|^2)S_{12}S_{13}S_{24} + (-16 + z + 7\bar z - 8|z|^2)S_{12}S_{14}S_{23} + (-16 + z + 7\bar z - 8|z|^2)S_{12}S_{23}S_{34} + (8 - 7z - \bar z + 16|z|^2)S_{13}S_{23}S_{24} + (3z - 3\bar z)S_{14}S_{23}^2) - \tfrac{64}{7}\omega_1(p_1\cdot x_0)\,S_{23}\mathcal{C}_4^{fr} + \tfrac{384}{7}\omega_2(p_2\cdot x_0)\,S_{13}\mathcal{C}_4^{fr} - \tfrac{64}{7}\omega_3(p_3\cdot x_0)\,S_{12}\mathcal{C}_4^{fr}$ \\[2pt]
${\cal N}^{(1)}_{1|01}$ & $\tfrac{32}{7}S_{13}\mathcal{C}_4^{fr}(-7 + 10\omega_3(p_3\cdot x_0))$ \\[2pt]
${\cal N}^{(1)}_{0|zz}$ & $-\tfrac{64}{7}S_{12}\mathcal{C}_4^{fr}(-7 + 2\omega_2(p_2\cdot x_0))$ \\[2pt]
${\cal N}^{(1)}_{1|zz}$ & $-\tfrac{64}{7}S_{23}\mathcal{C}_4^{fr}(-7 + 2\omega_2(p_2\cdot x_0))$ \\[2pt]
${\cal N}^{(1)}_{0|z1}$ & $16((3z - 3\bar z)S_{12}^2S_{34} + (16 - 15z - 9\bar z + 16|z|^2)S_{12}S_{13}S_{24} + (16 - 15z - 9\bar z + 16|z|^2)S_{12}S_{13}S_{34} + (-16 + z + 7\bar z - 8|z|^2)S_{12}S_{14}S_{23} + (3z - 3\bar z)S_{13}^2S_{24} + (-8 + z + 7\bar z - 16|z|^2)S_{13}S_{14}S_{23}) + \tfrac{384}{7}\omega_1(p_1\cdot x_0)\,S_{23}\mathcal{C}_4^{fr} - \tfrac{64}{7}\omega_2(p_2\cdot x_0)\,S_{13}\mathcal{C}_4^{fr} - \tfrac{64}{7}\omega_3(p_3\cdot x_0)\,S_{12}\mathcal{C}_4^{fr}$ \\[2pt]
${\cal N}^{(1)}_{z|z1}$ & $\tfrac{32}{7}S_{23}\mathcal{C}_4^{fr}(-7 + 10\omega_2(p_2\cdot x_0))$ \\[2pt]
${\cal N}^{(1)}_{1|z1}$ & $\tfrac{32}{7}S_{23}\mathcal{C}_4^{fr}(-7 + 10\omega_3(p_3\cdot x_0))$ \\[2pt]
${\cal N}^{(1)}_{0|11}$ & $-\tfrac{64}{7}S_{13}\mathcal{C}_4^{fr}(-7 + 2\omega_3(p_3\cdot x_0))$ \\[2pt]
${\cal N}^{(1)}_{z|11}$ & $-\tfrac{64}{7}S_{23}\mathcal{C}_4^{fr}(-7 + 2\omega_3(p_3\cdot x_0))$ \\[2pt]
${\cal N}^{(2)}_{zz|00}$ & $-\tfrac{64}{7}S_{12}^2\mathcal{C}_4^{fr}$ \\[2pt]
${\cal N}^{(2)}_{z1|00}$ & $-\tfrac{64}{7}S_{12}S_{13}\mathcal{C}_4^{fr}$ \\[2pt]
${\cal N}^{(2)}_{11|00}$ & $-\tfrac{64}{7}S_{13}^2\mathcal{C}_4^{fr}$ \\[2pt]
${\cal N}^{(2)}_{0z|0z}$ & $\tfrac{160}{7}S_{12}^2\mathcal{C}_4^{fr}$ \\[2pt]
${\cal N}^{(2)}_{01|0z}$ & $\tfrac{160}{7}S_{12}S_{13}\mathcal{C}_4^{fr}$ \\[2pt]
${\cal N}^{(2)}_{z1|0z}$ & $\tfrac{160}{7}S_{12}S_{23}\mathcal{C}_4^{fr}$ \\[2pt]
${\cal N}^{(2)}_{11|0z}$ & $-\tfrac{64}{7}S_{13}S_{23}\mathcal{C}_4^{fr}$ \\[2pt]
${\cal N}^{(2)}_{0z|01}$ & $\tfrac{160}{7}S_{12}S_{13}\mathcal{C}_4^{fr}$ \\[2pt]
${\cal N}^{(2)}_{01|01}$ & $\tfrac{160}{7}S_{13}^2\mathcal{C}_4^{fr}$ \\[2pt]
${\cal N}^{(2)}_{zz|01}$ & $-\tfrac{64}{7}S_{12}S_{23}\mathcal{C}_4^{fr}$ \\[2pt]
${\cal N}^{(2)}_{z1|01}$ & $\tfrac{160}{7}S_{13}S_{23}\mathcal{C}_4^{fr}$ \\[2pt]
${\cal N}^{(2)}_{00|zz}$ & $-\tfrac{64}{7}S_{12}^2\mathcal{C}_4^{fr}$ \\[2pt]
${\cal N}^{(2)}_{01|zz}$ & $-\tfrac{64}{7}S_{12}S_{23}\mathcal{C}_4^{fr}$ \\[2pt]
${\cal N}^{(2)}_{11|zz}$ & $-\tfrac{64}{7}S_{23}^2\mathcal{C}_4^{fr}$ \\[2pt]
${\cal N}^{(2)}_{00|z1}$ & $-\tfrac{64}{7}S_{12}S_{13}\mathcal{C}_4^{fr}$ \\[2pt]
${\cal N}^{(2)}_{0z|z1}$ & $\tfrac{160}{7}S_{12}S_{23}\mathcal{C}_4^{fr}$ \\[2pt]
${\cal N}^{(2)}_{01|z1}$ & $\tfrac{160}{7}S_{13}S_{23}\mathcal{C}_4^{fr}$ \\[2pt]
${\cal N}^{(2)}_{z1|z1}$ & $\tfrac{160}{7}S_{23}^2\mathcal{C}_4^{fr}$ \\[2pt]
${\cal N}^{(2)}_{00|11}$ & $-\tfrac{64}{7}S_{13}^2\mathcal{C}_4^{fr}$ \\[2pt]
${\cal N}^{(2)}_{0z|11}$ & $-\tfrac{64}{7}S_{13}S_{23}\mathcal{C}_4^{fr}$ \\[2pt]
${\cal N}^{(2)}_{zz|11}$ & $-\tfrac{64}{7}S_{23}^2\mathcal{C}_4^{fr}$ \\[2pt]
\end{longtable}
}
{\small
\begin{longtable}{@{}l>{\raggedright\arraybackslash}p{0.82\textwidth}@{}}
\caption{The coefficients ${\cal F}_{ab|cd}$ of ${\cal C}_6$, with $u$ poles $z_a,z_c\in\{0,z,1,w\}$ and $w$ poles $z_b,z_d\in\{0,z,1\}$. We list $(z_a,z_b)$ up to $(z_c,z_d)$ in the order $0,z,1,w$ of the first and $0,z,1$ of the second index; the remaining ones follow from ${\cal F}_{cd|ab}(z,\bar z)={\cal F}_{ab|cd}(\bar z,z)$. Entries not listed vanish.}\label{tab:f6}\\
\toprule
Coefficient & Value \\
\midrule
\endfirsthead
\toprule
Coefficient & Value \\
\midrule
\endhead
\bottomrule
\endfoot
${\cal F}_{00|z0}$ & $64(S_{12} + \bar zS_{13})((-6 + 3z)S_{12}S_{34} + (-2 + 3z)S_{13}S_{24} + (-2 - z)S_{14}S_{23})$ \\[2pt]
${\cal F}_{00|zz}$ & $64S_{12}((20 - 10z - 10\bar z + 7|z|^2)S_{12}S_{34} + (-5z - 5\bar z + 11|z|^2)S_{13}S_{24} + (5z + 5\bar z + |z|^2)S_{14}S_{23})$ \\[2pt]
${\cal F}_{00|z1}$ & $16((-7 + 8z)S_{12}^2S_{34} + (7 - 8z)S_{12}S_{13}S_{24} + (39 - 20z - 22\bar z + 28|z|^2)S_{12}S_{13}S_{34} + (-5 - 8z)S_{12}S_{14}S_{23} + (-3 - 4z + 6\bar z + 8|z|^2)S_{13}^2S_{24} + (3 + 4z + 2\bar z + 4|z|^2)S_{13}S_{14}S_{23})$ \\[2pt]
${\cal F}_{00|10}$ & $-64(S_{12} + \bar zS_{13})((-3 + 2z)S_{12}S_{34} + (-3 + 6z)S_{13}S_{24} + (1 + 2z)S_{14}S_{23})$ \\[2pt]
${\cal F}_{00|1z}$ & $-16((-8 - 6z + 4\bar z + 3|z|^2)S_{12}^2S_{34} + (-28 + 22z + 20\bar z - 39|z|^2)S_{12}S_{13}S_{24} + (8\bar z - 7|z|^2)S_{12}S_{13}S_{34} + (-4 - 2z - 4\bar z - 3|z|^2)S_{12}S_{14}S_{23} + (-8\bar z + 7|z|^2)S_{13}^2S_{24} + (8\bar z + 5|z|^2)S_{13}S_{14}S_{23})$ \\[2pt]
${\cal F}_{00|11}$ & $64S_{13}((11 - 5z - 5\bar z)S_{12}S_{34} + (7 - 10z - 10\bar z + 20|z|^2)S_{13}S_{24} + (1 + 5z + 5\bar z)S_{14}S_{23})$ \\[2pt]
${\cal F}_{00|wz}$ & $-256S_{12}\mathcal{C}_4^{fr}$ \\[2pt]
${\cal F}_{00|w1}$ & $-256S_{13}\mathcal{C}_4^{fr}$ \\[2pt]
${\cal F}_{0z|z0}$ & $-32((2z - 2\bar z + 8|z|^2)S_{12}^2S_{34} + (-8 + 6z + 6\bar z - 12|z|^2)S_{12}S_{13}S_{24} + (2z - 4\bar z - |z|^2)S_{12}S_{13}S_{34} + (-8 + 2z + 2\bar z - 8|z|^2)S_{12}S_{14}S_{23} + (4z - 2\bar z - 3|z|^2)S_{12}S_{23}S_{34} + (-2z + 5|z|^2)S_{13}^2S_{24} + (-6z - |z|^2)S_{13}S_{14}S_{23} + (6\bar z - 7|z|^2)S_{13}S_{23}S_{24} + (2\bar z + 3|z|^2)S_{14}S_{23}^2)$ \\[2pt]
${\cal F}_{0z|zz}$ & $-64((-1 + z)S_{12} + zS_{23})((-6 + 3\bar z)S_{12}S_{34} + (-2 + 3\bar z)S_{13}S_{24} + (-2 - \bar z)S_{14}S_{23})$ \\[2pt]
${\cal F}_{0z|z1}$ & $16((3 - 7z - \bar z + 5|z|^2)S_{12}^2S_{34} + (-5 + 9z + 3\bar z - 7|z|^2)S_{12}S_{13}S_{24} + (-15 + 13z + 14\bar z - 12|z|^2)S_{12}S_{13}S_{34} + (3 + z + \bar z - 5|z|^2)S_{12}S_{14}S_{23} + (2z - \bar z - 13|z|^2)S_{12}S_{23}S_{34} + (-3 + 5z - 4\bar z + 2|z|^2)S_{13}^2S_{24} + (3 - 7z + 4\bar z)S_{13}S_{14}S_{23} + (-6 + 6z + 7\bar z - 3|z|^2)S_{13}S_{23}S_{24} + (6 - 8z + \bar z + 13|z|^2)S_{14}S_{23}^2)$ \\[2pt]
${\cal F}_{0z|10}$ & $16((12 + 2z - 7\bar z + 6|z|^2)S_{12}^2S_{34} + (-12 - 2z + \bar z)S_{12}S_{13}S_{24} + (-4z - 4\bar z + 3|z|^2)S_{12}S_{13}S_{34} + (4 - \bar z - 6|z|^2)S_{12}S_{14}S_{23} + (4z - 7\bar z + 3|z|^2)S_{12}S_{23}S_{34} + (4z - 2\bar z + 3|z|^2)S_{13}^2S_{24} + (-4z + 2\bar z - 5|z|^2)S_{13}S_{14}S_{23} + (2z + \bar z - 15|z|^2)S_{13}S_{23}S_{24} + (-2z + 7\bar z - 3|z|^2)S_{14}S_{23}^2)$ \\[2pt]
${\cal F}_{0z|11}$ & $-16((13 - 13z - 5\bar z + 5|z|^2)S_{12}S_{13}S_{34} + (-13 + 7z + 5\bar z - 3|z|^2)S_{12}S_{23}S_{34} + (-1 + z - 7\bar z + 7|z|^2)S_{13}^2S_{24} + (1 - z + 7\bar z - 7|z|^2)S_{13}S_{14}S_{23} + (-25 + 19z + 17\bar z - 39|z|^2)S_{13}S_{23}S_{24} + (-7 - 7z + 3\bar z + 3|z|^2)S_{14}S_{23}^2)$ \\[2pt]
${\cal F}_{0z|w0}$ & $-16((24 - 12z - 12\bar z + 3|z|^2)S_{12}^2S_{34} + (8 - 20z - 12\bar z + 21|z|^2)S_{12}S_{13}S_{24} + (-4z + 3|z|^2)S_{12}S_{13}S_{34} + (8 + 12z + 4\bar z - 3|z|^2)S_{12}S_{14}S_{23} + (4z - 3|z|^2)S_{13}^2S_{24} + (12z - 5|z|^2)S_{13}S_{14}S_{23})$ \\[2pt]
${\cal F}_{0z|wz}$ & $64((-1 + z)S_{12} + zS_{23})((-6 + 3\bar z)S_{12}S_{34} + (-2 + 3\bar z)S_{13}S_{24} + (-2 - \bar z)S_{14}S_{23})$ \\[2pt]
${\cal F}_{0z|w1}$ & $16((28 - 28z - 15\bar z + 15|z|^2)S_{12}S_{13}S_{34} + (-12 + 6z + 9\bar z + 9|z|^2)S_{12}S_{23}S_{34} + (4 - 4z - 9\bar z + 9|z|^2)S_{13}^2S_{24} + (-4 + 4z + 9\bar z - 9|z|^2)S_{13}S_{14}S_{23} + (-44 + 38z + 33\bar z - 63|z|^2)S_{13}S_{23}S_{24} + (-20 - 6z - \bar z - 9|z|^2)S_{14}S_{23}^2)$ \\[2pt]
${\cal F}_{01|z0}$ & $-16((-3 + 2z - 4\bar z)S_{12}^2S_{34} + (-3 + 4z + 4\bar z)S_{12}S_{13}S_{24} + (-z + 2\bar z + 12|z|^2)S_{12}S_{13}S_{34} + (5 - 2z + 4\bar z)S_{12}S_{14}S_{23} + (15 - z - 2\bar z)S_{12}S_{23}S_{34} + (-6 + 7z - 2\bar z - 12|z|^2)S_{13}^2S_{24} + (6 + z - 4|z|^2)S_{13}S_{14}S_{23} + (-3 + 7z - 4\bar z)S_{13}S_{23}S_{24} + (3 - 7z + 2\bar z)S_{14}S_{23}^2)$ \\[2pt]
${\cal F}_{01|zz}$ & $16((-7 + 7z - \bar z + |z|^2)S_{12}^2S_{34} + (-5 + 5z + 13\bar z - 13|z|^2)S_{12}S_{13}S_{24} + (7 - 7z + \bar z - |z|^2)S_{12}S_{14}S_{23} + (39 - 17z - 19\bar z + 25|z|^2)S_{12}S_{23}S_{34} + (3 - 5z - 7\bar z + 13|z|^2)S_{13}S_{23}S_{24} + (-3 - 3z + 7\bar z + 7|z|^2)S_{14}S_{23}^2)$ \\[2pt]
${\cal F}_{01|10}$ & $32((-5 + 2\bar z)S_{12}^2S_{34} + (1 + 4z - 2\bar z)S_{12}S_{13}S_{24} + (12 - 6z - 6\bar z + 8|z|^2)S_{12}S_{13}S_{34} + (1 + 6\bar z)S_{12}S_{14}S_{23} + (7 - 6z)S_{12}S_{23}S_{34} + (-8 + 2z - 2\bar z)S_{13}^2S_{24} + (8 - 2z - 2\bar z + 8|z|^2)S_{13}S_{14}S_{23} + (3 + 2z - 4\bar z)S_{13}S_{23}S_{24} + (-3 - 2z)S_{14}S_{23}^2)$ \\[2pt]
${\cal F}_{01|1z}$ & $-16((-2 + 4z - 5\bar z + 3|z|^2)S_{12}^2S_{34} + (12 - 14z - 13\bar z + 15|z|^2)S_{12}S_{13}S_{24} + (7 - 3z - 9\bar z + 5|z|^2)S_{12}S_{13}S_{34} + (-4z + 7\bar z - 3|z|^2)S_{12}S_{14}S_{23} + (3 - 7z - 6\bar z + 6|z|^2)S_{12}S_{23}S_{34} + (-5 + z + 7\bar z - 3|z|^2)S_{13}^2S_{24} + (5 - z - \bar z - 3|z|^2)S_{13}S_{14}S_{23} + (13 + z - 2\bar z)S_{13}S_{23}S_{24} + (-13 - z + 8\bar z - 6|z|^2)S_{14}S_{23}^2)$ \\[2pt]
${\cal F}_{01|11}$ & $-64((-1 + z)S_{13} - S_{23})((-3 + 2\bar z)S_{12}S_{34} + (-3 + 6\bar z)S_{13}S_{24} + (1 + 2\bar z)S_{14}S_{23})$ \\[2pt]
${\cal F}_{01|w0}$ & $-16((-3 + 4\bar z)S_{12}^2S_{34} + (3 - 4\bar z)S_{12}S_{13}S_{24} + (21 - 12z - 20\bar z + 8|z|^2)S_{12}S_{13}S_{34} + (-5 + 12\bar z)S_{12}S_{14}S_{23} + (3 - 12z - 12\bar z + 24|z|^2)S_{13}^2S_{24} + (-3 + 4z + 12\bar z + 8|z|^2)S_{13}S_{14}S_{23})$ \\[2pt]
${\cal F}_{01|wz}$ & $16((9 - 9z - 4\bar z + 4|z|^2)S_{12}^2S_{34} + (15 - 15z - 28\bar z + 28|z|^2)S_{12}S_{13}S_{24} + (-9 + 9z + 4\bar z - 4|z|^2)S_{12}S_{14}S_{23} + (-63 + 33z + 38\bar z - 44|z|^2)S_{12}S_{23}S_{34} + (9 + 9z + 6\bar z - 12|z|^2)S_{13}S_{23}S_{24} + (-9 - z - 6\bar z - 20|z|^2)S_{14}S_{23}^2)$ \\[2pt]
${\cal F}_{01|w1}$ & $64((-1 + z)S_{13} - S_{23})((-3 + 2\bar z)S_{12}S_{34} + (-3 + 6\bar z)S_{13}S_{24} + (1 + 2\bar z)S_{14}S_{23})$ \\[2pt]
${\cal F}_{z0|1z}$ & $16((12 - 14z - 5\bar z + 13|z|^2)S_{12}^2S_{34} + (4 - 4z - 3\bar z - 3|z|^2)S_{12}S_{13}S_{24} + (-4z + 7\bar z)S_{12}S_{13}S_{34} + (-12 + 14z + 11\bar z - 13|z|^2)S_{12}S_{14}S_{23} + (4z + 4\bar z - 5|z|^2)S_{12}S_{23}S_{34} + (2z - 7\bar z + 2|z|^2)S_{13}^2S_{24} + (-2z - \bar z - 12|z|^2)S_{13}S_{14}S_{23} + (4z - 2\bar z - 7|z|^2)S_{13}S_{23}S_{24} + (-4z + 2\bar z + 5|z|^2)S_{14}S_{23}^2)$ \\[2pt]
${\cal F}_{z0|11}$ & $16((13 - 6z - 8\bar z + 4|z|^2)S_{12}S_{13}S_{34} + (-13 + 8\bar z)S_{12}S_{23}S_{34} + (7 - 14z - 4\bar z + 8|z|^2)S_{13}^2S_{24} + (25 - 6z - 8\bar z + 28|z|^2)S_{13}S_{14}S_{23} + (-1 + 8\bar z)S_{13}S_{23}S_{24} + (1 - 8\bar z)S_{14}S_{23}^2)$ \\[2pt]
${\cal F}_{z0|w0}$ & $-64(S_{12} + zS_{13})((-6 + 3\bar z)S_{12}S_{34} + (-2 + 3\bar z)S_{13}S_{24} + (-2 - \bar z)S_{14}S_{23})$ \\[2pt]
${\cal F}_{z0|wz}$ & $-16((24 - 12z - 12\bar z + 3|z|^2)S_{12}^2S_{34} + (8 - 20z - 12\bar z + 21|z|^2)S_{12}S_{13}S_{24} + (8 + 12z + 4\bar z - 3|z|^2)S_{12}S_{14}S_{23} + (4z - |z|^2)S_{12}S_{23}S_{34} + (-12z + 7|z|^2)S_{13}S_{23}S_{24} + (-4z + |z|^2)S_{14}S_{23}^2)$ \\[2pt]
${\cal F}_{z0|w1}$ & $-16((12 - 6z - 3\bar z - 12|z|^2)S_{12}S_{13}S_{34} + (-28 + 13\bar z)S_{12}S_{23}S_{34} + (20 - 26z - 21\bar z + 36|z|^2)S_{13}^2S_{24} + (44 - 6z - 11\bar z + 36|z|^2)S_{13}S_{14}S_{23} + (4 + 5\bar z)S_{13}S_{23}S_{24} + (-4 - 5\bar z)S_{14}S_{23}^2)$ \\[2pt]
${\cal F}_{zz|10}$ & $16((8 - 14z - 4\bar z + 7|z|^2)S_{12}^2S_{34} + (4 - 6z - 8\bar z + 13|z|^2)S_{12}S_{13}S_{24} + (28 - 6z - 8\bar z + 25|z|^2)S_{12}S_{14}S_{23} + (8\bar z - |z|^2)S_{12}S_{23}S_{34} + (8\bar z - 13|z|^2)S_{13}S_{23}S_{24} + (-8\bar z + |z|^2)S_{14}S_{23}^2)$ \\[2pt]
${\cal F}_{zz|1z}$ & $64((-1 + \bar z)S_{12} + \bar zS_{23})((-3 + z)S_{12}S_{34} + (1 - 3z)S_{13}S_{24} + (-3 - 3z)S_{14}S_{23})$ \\[2pt]
${\cal F}_{zz|11}$ & $64S_{23}((11 - 6z - 6\bar z + |z|^2)S_{12}S_{34} + (1 - 6z - 6\bar z + 11|z|^2)S_{13}S_{24} + (7 + 3z + 3\bar z + 7|z|^2)S_{14}S_{23})$ \\[2pt]
${\cal F}_{zz|w0}$ & $-256S_{12}\mathcal{C}_4^{fr}$ \\[2pt]
${\cal F}_{zz|w1}$ & $-256S_{23}\mathcal{C}_4^{fr}$ \\[2pt]
${\cal F}_{z1|10}$ & $16((2 + 2z - 7\bar z)S_{12}^2S_{34} + (-4z + 7\bar z)S_{12}S_{13}S_{24} + (-3 - 4z - 3\bar z + 4|z|^2)S_{12}S_{13}S_{34} + (-12 - 2z - \bar z)S_{12}S_{14}S_{23} + (-7 + 4z - 2\bar z)S_{12}S_{23}S_{34} + (13 - 14z - 5\bar z + 12|z|^2)S_{13}^2S_{24} + (-13 + 14z + 11\bar z - 12|z|^2)S_{13}S_{14}S_{23} + (-5 + 4z + 4\bar z)S_{13}S_{23}S_{24} + (5 - 4z + 2\bar z)S_{14}S_{23}^2)$ \\[2pt]
${\cal F}_{z1|1z}$ & $-32((5 - 5z - 3\bar z + 3|z|^2)S_{12}^2S_{34} + (-1 + z + 7\bar z - 7|z|^2)S_{12}S_{13}S_{24} + (-7 + z + 7\bar z - |z|^2)S_{12}S_{13}S_{34} + (-1 + 5z - \bar z - 3|z|^2)S_{12}S_{14}S_{23} + (-12 + 6z + 6\bar z - 8|z|^2)S_{12}S_{23}S_{34} + (3 - 5z - 3\bar z + 5|z|^2)S_{13}^2S_{24} + (-3 + 5z - \bar z - |z|^2)S_{13}S_{14}S_{23} + (-8 + 6z + 6\bar z - 12|z|^2)S_{13}S_{23}S_{24} + (8 - 6z - 10\bar z + 8|z|^2)S_{14}S_{23}^2)$ \\[2pt]
${\cal F}_{z1|11}$ & $64((-1 + z)S_{13} - S_{23})((3 - \bar z)S_{12}S_{34} + (-1 + 3\bar z)S_{13}S_{24} + (3 + 3\bar z)S_{14}S_{23})$ \\[2pt]
${\cal F}_{z1|w0}$ & $-16((-9 + 5\bar z)S_{12}^2S_{34} + (9 - 5\bar z)S_{12}S_{13}S_{24} + (63 - 30z - 25\bar z + 36|z|^2)S_{12}S_{13}S_{34} + (-15 - 13\bar z)S_{12}S_{14}S_{23} + (9 - 10z - 15\bar z + 36|z|^2)S_{13}^2S_{24} + (-9 + 18z + 15\bar z - 12|z|^2)S_{13}S_{14}S_{23})$ \\[2pt]
${\cal F}_{z1|wz}$ & $-16((-3 + 3z - \bar z + |z|^2)S_{12}^2S_{34} + (-5 + 5z - 7\bar z + 7|z|^2)S_{12}S_{13}S_{24} + (3 - 3z + \bar z - |z|^2)S_{12}S_{14}S_{23} + (21 - 9z - \bar z - 3|z|^2)S_{12}S_{23}S_{34} + (-3 - z - 9\bar z + 21|z|^2)S_{13}S_{23}S_{24} + (3 + 9z + 9\bar z + 3|z|^2)S_{14}S_{23}^2)$ \\[2pt]
${\cal F}_{z1|w1}$ & $-64((-1 + z)S_{13} - S_{23})((3 - \bar z)S_{12}S_{34} + (-1 + 3\bar z)S_{13}S_{24} + (3 + 3\bar z)S_{14}S_{23})$ \\[2pt]
${\cal F}_{10|w0}$ & $64(S_{12} + zS_{13})((-3 + 2\bar z)S_{12}S_{34} + (-3 + 6\bar z)S_{13}S_{24} + (1 + 2\bar z)S_{14}S_{23})$ \\[2pt]
${\cal F}_{10|wz}$ & $-16((36 - 21z - 26\bar z + 20|z|^2)S_{12}^2S_{34} + (-12 - 3z - 6\bar z + 12|z|^2)S_{12}S_{13}S_{24} + (36 - 11z - 6\bar z + 44|z|^2)S_{12}S_{14}S_{23} + (5z + 4|z|^2)S_{12}S_{23}S_{34} + (13z - 28|z|^2)S_{13}S_{23}S_{24} + (-5z - 4|z|^2)S_{14}S_{23}^2)$ \\[2pt]
${\cal F}_{10|w1}$ & $-16((21 - 12z - 20\bar z + 8|z|^2)S_{12}S_{13}S_{34} + (7 - 12\bar z)S_{12}S_{23}S_{34} + (3 - 12z - 12\bar z + 24|z|^2)S_{13}^2S_{24} + (-3 + 4z + 12\bar z + 8|z|^2)S_{13}S_{14}S_{23} + (-1 + 4\bar z)S_{13}S_{23}S_{24} + (1 - 4\bar z)S_{14}S_{23}^2)$ \\[2pt]
${\cal F}_{1z|w0}$ & $-16((36 - 15z - 10\bar z + 9|z|^2)S_{12}^2S_{34} + (36 - 25z - 30\bar z + 63|z|^2)S_{12}S_{13}S_{24} + (-5z + 9|z|^2)S_{12}S_{13}S_{34} + (-12 + 15z + 18\bar z - 9|z|^2)S_{12}S_{14}S_{23} + (5z - 9|z|^2)S_{13}^2S_{24} + (-13z - 15|z|^2)S_{13}S_{14}S_{23})$ \\[2pt]
${\cal F}_{1z|wz}$ & $-64((-1 + z)S_{12} + zS_{23})((-3 + \bar z)S_{12}S_{34} + (1 - 3\bar z)S_{13}S_{24} + (-3 - 3\bar z)S_{14}S_{23})$ \\[2pt]
${\cal F}_{1z|w1}$ & $16((-7 + 7z - 5\bar z + 5|z|^2)S_{12}S_{13}S_{34} + (-21 + 9z + \bar z + 3|z|^2)S_{12}S_{23}S_{34} + (-1 + z - 3\bar z + 3|z|^2)S_{13}^2S_{24} + (1 - z + 3\bar z - 3|z|^2)S_{13}S_{14}S_{23} + (3 + z + 9\bar z - 21|z|^2)S_{13}S_{23}S_{24} + (-3 - 9z - 9\bar z - 3|z|^2)S_{14}S_{23}^2)$ \\[2pt]
${\cal F}_{11|w0}$ & $-256S_{13}\mathcal{C}_4^{fr}$ \\[2pt]
${\cal F}_{11|wz}$ & $-256S_{23}\mathcal{C}_4^{fr}$ \\[2pt]
${\cal F}_{w0|wz}$ & $512S_{12}\mathcal{C}_4^{fr}$ \\[2pt]
${\cal F}_{w0|w1}$ & $512S_{13}\mathcal{C}_4^{fr}$ \\[2pt]
${\cal F}_{wz|w1}$ & $512S_{23}\mathcal{C}_4^{fr}$ \\[2pt]
\end{longtable}
}

\section{Integration by parts reduction and lifting to AdS}\label{app:IBPred}
In this appendix, we discuss manipulations involving various integration by parts that led to simplifications for expressions that appeared in the main text. We have assumed that total derivative terms do not make nontrivial contributions to our final results, while its justification lies beyond the scope of this work.
\subsection{Integration-by-parts in $d^2z$}\label{app:IBPredZ}
Our expressions for ${\cal C}_4, {\cal G}_5$ and ${\cal G}_6$ in \eqref{eqn:G4tilde} and \eqref{eqn:result56} include nontrivial linear polynomials in $z$ and $\bar z$. Such $z$ and $\bar z $ insertions can be traded for rational functions in $S_{ij}$ with integration by parts (IBP) identities. Doing this allows us to write our results in terms of the family of integrals discussed in \cite{Alday:2025bjp,Nocchi:2026yms}. To derive the identities we simply notice that
\begin{align}
\partial_z\bigg[\frac{\KN(S_{ij})\,\cL_w(z)\,g(\bar z)}{\bar z(1-\bar z)}\bigg]=\frac{\KN(S_{ij})\,g(\bar z)}{|z|^2|1-z|^2}\Big[\big(-S_{12}+(S_{12}+S_{23})z\big)\cL_w(z)+z(1-z)\,\partial_z\cL_w(z)\Big].\label{eqn:IBPz}
\end{align}
Together with (\ref{eqn:holoKZ}), this implies
\begin{align}
  &\int_{\mathbb C}\frac{d^2z}{\pi}\frac{\KN(S_{ij})\,g(\bar z)}{|z|^2|1-z|^2}\,z=\int_{\mathbb C}\frac{d^2z}{\pi}\frac{\KN(S_{ij})\,g(\bar z)}{|z|^2|1-z|^2}\,\frac{S_{12}}{S_{12}+S_{23}},\nn\\[6pt]
  &\int_{\mathbb C}\frac{d^2z}{\pi}\frac{\KN(S_{ij})\,g(\bar z)}{|z|^2|1-z|^2}\,z\,\cL_{0w}(z)=\int_{\mathbb C}\frac{d^2z}{\pi}\frac{\KN(S_{ij})\,g(\bar z)}{|z|^2|1-z|^2}\,\frac{S_{12}\cL_{0w}(z)-\cL_w(z)+z\,\cL_w(z)}{S_{12}+S_{23}},\nn\\[6pt]
  &\int_{\mathbb C}\frac{d^2z}{\pi}\frac{\KN(S_{ij})\,g(\bar z)}{|z|^2|1-z|^2}\,z\,\cL_{1w}(z)=\int_{\mathbb C}\frac{d^2z}{\pi}\frac{\KN(S_{ij})\,g(\bar z)}{|z|^2|1-z|^2}\,\frac{S_{12}\cL_{1w}(z)+z\,\cL_w(z)}{S_{12}+S_{23}}.\label{eqn:IBPzRules}
\end{align}
Since the svMPLs $\cL_w$ in our result have words $w$ in the letters $\{0,1\}$ of length at most 3, we can apply this procedure iteratively to trade all extra $z$ insertions for ratios of invariants. Once we reduce the holomorphic dependence, we can use that svMPLs also satisfy an anti-holomorphic version\footnote{Strictly speaking, this anti-holomorphic PDE holds only on the alphabet $\{0,1\}$, and there it is deformed from weight 4 onwards \cite{Brown:2004ugm,Schnetz:2021ebf,Alday:2025bjp}, but our svMPLs are on $\{0,1\}$ and only up to weight 3.} of (\ref{eqn:holoKZ}) to perform the analogous reduction for the linear insertions in $\bar z$. Applying this algorithm to \eqref{eqn:G4tilde} and \eqref{eqn:result56} leads to
{\allowdisplaybreaks
\begin{align}
&\mathcal V(z;S_{ij})=\frac{32}{(S_{12}+S_{23})^2}\big[S_{12}S_{34}\big(S_{12}^2+3S_{12}S_{23}+3S_{23}^2\big)+S_{14}S_{23}\big(3S_{12}^2+3S_{12}S_{23}+S_{23}^2\big)\notag\\
&\qquad+S_{13}S_{24}\big(S_{12}^2-S_{12}S_{23}+S_{23}^2\big)\big]\Big[S_{12}^2\cL_{000}+S_{23}^2\cL_{111}\notag\\
&\qquad+S_{12}\big(S_{13}+S_{23}\big)\cL_{001}+\big(S_{12}+S_{13}\big)S_{23}\cL_{011}\notag\\
&\qquad+S_{12}S_{13}\cL_{010}+S_{13}S_{23}\cL_{101}+\big(S_{12}^2+S_{13}^2+2S_{13}S_{23}+S_{23}^2\big)\zeta(3)\Big]\notag\\
&-\frac{S_{12}}{(S_{12}+S_{23})^3}\big(90S_{12}^4S_{34}+64S_{12}^3S_{13}S_{14}+46S_{12}^3S_{13}S_{24}+15S_{12}^3S_{13}S_{34}\notag\\
&\qquad\qquad+206S_{12}^3S_{14}S_{23}+64S_{12}^3S_{23}S_{24}+285S_{12}^3S_{23}S_{34}\notag\\
&\qquad\qquad-39S_{12}^2S_{13}^2S_{24}+39S_{12}^2S_{13}S_{14}S_{23}+25S_{12}^2S_{13}S_{23}S_{24}\notag\\
&\qquad\qquad+59S_{12}^2S_{13}S_{23}S_{34}+515S_{12}^2S_{14}S_{23}^2+96S_{12}^2S_{23}^2S_{24}\notag\\
&\qquad\qquad+375S_{12}^2S_{23}^2S_{34}+61S_{12}S_{13}^2S_{23}S_{24}+35S_{12}S_{13}S_{14}S_{23}^2\notag\\
&\qquad\qquad-17S_{12}S_{13}S_{23}^2S_{24}+12S_{12}S_{13}S_{23}^2S_{34}+369S_{12}S_{14}S_{23}^3\notag\\
&\qquad\qquad+64S_{12}S_{23}^3S_{24}+212S_{12}S_{23}^3S_{34}+4S_{13}^2S_{23}^2S_{24}\notag\\
&\qquad\qquad+28S_{13}S_{14}S_{23}^3+100S_{13}S_{23}^3S_{24}+92S_{14}S_{23}^4+32S_{23}^4S_{24}\big)\cL_{00}\notag\\
&-\frac{S_{23}}{(S_{12}+S_{23})^3}\big(32S_{12}^4S_{24}+92S_{12}^4S_{34}+100S_{12}^3S_{13}S_{24}+28S_{12}^3S_{13}S_{34}\notag\\
&\qquad\qquad+212S_{12}^3S_{14}S_{23}+64S_{12}^3S_{23}S_{24}+369S_{12}^3S_{23}S_{34}\notag\\
&\qquad\qquad+4S_{12}^2S_{13}^2S_{24}+12S_{12}^2S_{13}S_{14}S_{23}-17S_{12}^2S_{13}S_{23}S_{24}\notag\\
&\qquad\qquad+35S_{12}^2S_{13}S_{23}S_{34}+375S_{12}^2S_{14}S_{23}^2+96S_{12}^2S_{23}^2S_{24}\notag\\
&\qquad\qquad+515S_{12}^2S_{23}^2S_{34}+61S_{12}S_{13}^2S_{23}S_{24}+59S_{12}S_{13}S_{14}S_{23}^2\notag\\
&\qquad\qquad+25S_{12}S_{13}S_{23}^2S_{24}+39S_{12}S_{13}S_{23}^2S_{34}+285S_{12}S_{14}S_{23}^3\notag\\
&\qquad\qquad+64S_{12}S_{23}^3S_{24}+206S_{12}S_{23}^3S_{34}-39S_{13}^2S_{23}^2S_{24}\notag\\
&\qquad\qquad+15S_{13}S_{14}S_{23}^3+46S_{13}S_{23}^3S_{24}+64S_{13}S_{23}^3S_{34}\notag\\
&\qquad\qquad+90S_{14}S_{23}^4\big)\cL_{11}\notag\\
&-\frac{1}{(S_{12}+S_{23})^3}\big(27S_{12}^5S_{34}+5S_{12}^4S_{13}S_{24}+155S_{12}^4S_{13}S_{34}+89S_{12}^4S_{14}S_{23}\notag\\
&\qquad\qquad+197S_{12}^4S_{23}S_{34}+133S_{12}^3S_{13}^2S_{24}+471S_{12}^3S_{13}S_{14}S_{23}\notag\\
&\qquad\qquad-161S_{12}^3S_{13}S_{23}S_{24}+563S_{12}^3S_{13}S_{23}S_{34}\notag\\
&\qquad\qquad+171S_{12}^3S_{14}S_{23}^2+316S_{12}^3S_{23}^2S_{34}+17S_{12}^2S_{13}^2S_{23}S_{24}\notag\\
&\qquad\qquad+879S_{12}^2S_{13}S_{14}S_{23}^2-140S_{12}^2S_{13}S_{23}^2S_{24}\notag\\
&\qquad\qquad+879S_{12}^2S_{13}S_{23}^2S_{34}+316S_{12}^2S_{14}S_{23}^3+171S_{12}^2S_{23}^3S_{34}\notag\\
&\qquad\qquad+17S_{12}S_{13}^2S_{23}^2S_{24}+563S_{12}S_{13}S_{14}S_{23}^3\notag\\
&\qquad\qquad-161S_{12}S_{13}S_{23}^3S_{24}+471S_{12}S_{13}S_{23}^3S_{34}+197S_{12}S_{14}S_{23}^4\notag\\
&\qquad\qquad+89S_{12}S_{23}^4S_{34}+133S_{13}^2S_{23}^3S_{24}+155S_{13}S_{14}S_{23}^4\notag\\
&\qquad\qquad+5S_{13}S_{23}^4S_{24}+27S_{14}S_{23}^5\big)\cL_{01}\notag\\
&+\frac{1}{(S_{12}+S_{23})^4}\big(48S_{12}^5S_{34}+256S_{12}^4S_{13}S_{14}-38S_{12}^4S_{13}S_{24}\notag\\
&\qquad\qquad+37S_{12}^4S_{13}S_{34}+24S_{12}^4S_{14}S_{23}+256S_{12}^4S_{23}S_{24}\notag\\
&\qquad\qquad+142S_{12}^4S_{23}S_{34}-107S_{12}^3S_{13}^2S_{24}+585S_{12}^3S_{13}S_{14}S_{23}\notag\\
&\qquad\qquad+62S_{12}^3S_{13}S_{23}S_{24}+246S_{12}^3S_{13}S_{23}S_{34}+330S_{12}^3S_{14}S_{23}^2\notag\\
&\qquad\qquad+736S_{12}^3S_{23}^2S_{24}+160S_{12}^3S_{23}^2S_{34}-106S_{12}^2S_{13}^2S_{23}S_{24}\notag\\
&\qquad\qquad+446S_{12}^2S_{13}S_{14}S_{23}^2-44S_{12}^2S_{13}S_{23}^2S_{24}\notag\\
&\qquad\qquad+285S_{12}^2S_{13}S_{23}^2S_{34}+504S_{12}^2S_{14}S_{23}^3+704S_{12}^2S_{23}^3S_{24}\notag\\
&\qquad\qquad+150S_{12}^2S_{23}^3S_{34}+197S_{12}S_{13}^2S_{23}^2S_{24}\notag\\
&\qquad\qquad+305S_{12}S_{13}S_{14}S_{23}^3-92S_{12}S_{13}S_{23}^3S_{24}\notag\\
&\qquad\qquad+12S_{12}S_{13}S_{23}^3S_{34}+242S_{12}S_{14}S_{23}^4+352S_{12}S_{23}^4S_{24}\notag\\
&\qquad\qquad+84S_{12}S_{23}^4S_{34}+4S_{13}^2S_{23}^3S_{24}+124S_{13}S_{14}S_{23}^4\notag\\
&\qquad\qquad+52S_{13}S_{23}^4S_{24}+44S_{14}S_{23}^5+128S_{23}^5S_{24}\big)\cL_{0}\notag\\
&+\frac{1}{(S_{12}+S_{23})^4}\big(128S_{12}^5S_{24}+44S_{12}^5S_{34}+52S_{12}^4S_{13}S_{24}+124S_{12}^4S_{13}S_{34}\notag\\
&\qquad\qquad+84S_{12}^4S_{14}S_{23}+352S_{12}^4S_{23}S_{24}+242S_{12}^4S_{23}S_{34}\notag\\
&\qquad\qquad+4S_{12}^3S_{13}^2S_{24}+12S_{12}^3S_{13}S_{14}S_{23}-92S_{12}^3S_{13}S_{23}S_{24}\notag\\
&\qquad\qquad+305S_{12}^3S_{13}S_{23}S_{34}+150S_{12}^3S_{14}S_{23}^2+704S_{12}^3S_{23}^2S_{24}\notag\\
&\qquad\qquad+504S_{12}^3S_{23}^2S_{34}+197S_{12}^2S_{13}^2S_{23}S_{24}\notag\\
&\qquad\qquad+285S_{12}^2S_{13}S_{14}S_{23}^2-44S_{12}^2S_{13}S_{23}^2S_{24}\notag\\
&\qquad\qquad+446S_{12}^2S_{13}S_{23}^2S_{34}+160S_{12}^2S_{14}S_{23}^3+736S_{12}^2S_{23}^3S_{24}\notag\\
&\qquad\qquad+330S_{12}^2S_{23}^3S_{34}-106S_{12}S_{13}^2S_{23}^2S_{24}\notag\\
&\qquad\qquad+246S_{12}S_{13}S_{14}S_{23}^3+62S_{12}S_{13}S_{23}^3S_{24}\notag\\
&\qquad\qquad+585S_{12}S_{13}S_{23}^3S_{34}+142S_{12}S_{14}S_{23}^4+256S_{12}S_{23}^4S_{24}\notag\\
&\qquad\qquad+24S_{12}S_{23}^4S_{34}-107S_{13}^2S_{23}^3S_{24}+37S_{13}S_{14}S_{23}^4\notag\\
&\qquad\qquad-38S_{13}S_{23}^4S_{24}+256S_{13}S_{23}^4S_{34}+48S_{14}S_{23}^5\big)\cL_{1}\notag\\
&+\frac{1}{(S_{12}+S_{23})^4}\big(128S_{12}^4S_{24}-5S_{12}^4S_{34}+79S_{12}^3S_{13}S_{24}+142S_{12}^3S_{13}S_{34}\notag\\
&\qquad\qquad+21S_{12}^3S_{14}S_{23}-352S_{12}^3S_{23}S_{24}-29S_{12}^3S_{23}S_{34}\notag\\
&\qquad\qquad-132S_{12}^2S_{13}^2S_{24}-502S_{12}^2S_{13}S_{14}S_{23}-79S_{12}^2S_{13}S_{23}S_{24}\notag\\
&\qquad\qquad-80S_{12}^2S_{13}S_{23}S_{34}+93S_{12}^2S_{14}S_{23}^2-576S_{12}^2S_{23}^2S_{24}\notag\\
&\qquad\qquad+93S_{12}^2S_{23}^2S_{34}+528S_{12}S_{13}^2S_{23}S_{24}-80S_{12}S_{13}S_{14}S_{23}^2\notag\\
&\qquad\qquad-79S_{12}S_{13}S_{23}^2S_{24}-502S_{12}S_{13}S_{23}^2S_{34}-29S_{12}S_{14}S_{23}^3\notag\\
&\qquad\qquad-352S_{12}S_{23}^3S_{24}+21S_{12}S_{23}^3S_{34}-132S_{13}^2S_{23}^2S_{24}\notag\\
&\qquad\qquad+142S_{13}S_{14}S_{23}^3+79S_{13}S_{23}^3S_{24}-5S_{14}S_{23}^4+128S_{23}^4S_{24}\big)\label{eqn:resultCentreOff}
\end{align}}
and
{\allowdisplaybreaks
\begin{align} \label{eqn:calVIBP}
&\mathcal V^{x_0}(z;S_{ij};x_0)=\frac{32}{(S_{12}+S_{23})^2}\big[S_{12}S_{34}\big(S_{12}^2+3S_{12}S_{23}+3S_{23}^2\big)+S_{14}S_{23}\big(3S_{12}^2+3S_{12}S_{23}+S_{23}^2\big)\notag\\
&\qquad+S_{13}S_{24}\big(S_{12}^2-S_{12}S_{23}+S_{23}^2\big)\big]\bigg\{\Big(\frac{2}{7}x_{0a}x_0^a-\frac{1}{5}x_{0I}x_0^I\Big)\sum_{i=1}^4\omega_i(p_i\cdot x_0)\notag\\
&\qquad+\omega_3(p_3\cdot x_0)\big(S_{12}\cL_{01}+S_{23}\cL_{11}\big)\notag\\
&\qquad+\omega_2(p_2\cdot x_0)\big(S_{12}\cL_{00}+S_{23}\cL_{11}\big)\notag\\
&\qquad+\omega_1(p_1\cdot x_0)\big(S_{12}\cL_{00}+S_{23}\cL_{01}\big)\notag\\
&\qquad+\frac{1}{2}\omega_2(p_2\cdot x_0)\omega_3(p_3\cdot x_0)\cL_{1}\notag\\
&\qquad+\frac{1}{2}\omega_1(p_1\cdot x_0)\omega_2(p_2\cdot x_0)\cL_{0}\notag\\
&\qquad+x_{0a}x_0^a\big(S_{12}\cL_{0}+S_{23}\cL_{1}-10\big)\bigg\}\notag\\
&+\omega_4(p_4\cdot x_0)\Big[-\frac{16S_{12}\big(S_{12}^2S_{13}+3S_{12}^2S_{23}-S_{12}S_{13}S_{23}+3S_{12}S_{23}^2+S_{13}S_{23}^2+S_{23}^3\big)}{(S_{12}+S_{23})^2}\cL_{0}\notag\\
&\qquad\quad-\frac{16S_{23}\big(S_{12}^3+S_{12}^2S_{13}+3S_{12}^2S_{23}-S_{12}S_{13}S_{23}+3S_{12}S_{23}^2+S_{13}S_{23}^2\big)}{(S_{12}+S_{23})^2}\cL_{1}\notag\\
&\qquad\quad+\frac{16}{(S_{12}+S_{23})^3}\big(4S_{12}^4+4S_{12}^3S_{13}+29S_{12}^3S_{23}+54S_{12}^2S_{23}^2+29S_{12}S_{23}^3\notag\\
&\qquad\qquad+4S_{13}S_{23}^3+4S_{23}^4\big)\Big]\notag\\
&+\omega_3(p_3\cdot x_0)\Big[-\frac{16S_{12}}{(S_{12}+S_{23})^3}\big(3S_{12}^3S_{14}+S_{12}^3S_{24}+S_{12}^3S_{34}-3S_{12}^2S_{13}S_{24}\notag\\
&\qquad\qquad+3S_{12}^2S_{14}S_{23}+3S_{12}^2S_{23}S_{34}+3S_{12}S_{13}S_{23}S_{24}\notag\\
&\qquad\qquad+3S_{12}S_{14}S_{23}^2+S_{14}S_{23}^3+S_{23}^3S_{24}\big)\cL_{0}\notag\\
&\qquad\quad-\frac{16}{(S_{12}+S_{23})^3}\big(5S_{12}^4S_{34}+5S_{12}^3S_{13}S_{24}+18S_{12}^3S_{14}S_{23}+21S_{12}^3S_{23}S_{34}\notag\\
&\qquad\qquad-3S_{12}^2S_{13}S_{23}S_{24}+33S_{12}^2S_{14}S_{23}^2+33S_{12}^2S_{23}^2S_{34}\notag\\
&\qquad\qquad+3S_{12}S_{13}S_{23}^2S_{24}+23S_{12}S_{14}S_{23}^3+15S_{12}S_{23}^3S_{34}\notag\\
&\qquad\qquad+5S_{13}S_{23}^3S_{24}+6S_{14}S_{23}^4\big)\cL_{1}\notag\\
&\qquad\quad+\frac{16}{(S_{12}+S_{23})^3}\big(4S_{12}^4+12S_{12}^3S_{14}+16S_{12}^3S_{23}+4S_{12}^3S_{24}+4S_{12}^3S_{34}\notag\\
&\qquad\qquad-12S_{12}^2S_{13}S_{24}+12S_{12}^2S_{14}S_{23}+24S_{12}^2S_{23}^2\notag\\
&\qquad\qquad+3S_{12}^2S_{23}S_{24}+12S_{12}^2S_{23}S_{34}+12S_{12}S_{13}S_{23}S_{24}\notag\\
&\qquad\qquad+12S_{12}S_{14}S_{23}^2+12S_{12}S_{23}^3-3S_{12}S_{23}^2S_{24}+4S_{14}S_{23}^3\notag\\
&\qquad\qquad+4S_{23}^3S_{24}\big)\Big]\notag\\
&+\omega_2(p_2\cdot x_0)\Big[-\frac{16}{(S_{12}+S_{23})^3}\big(6S_{12}^4S_{34}+5S_{12}^3S_{13}S_{24}+15S_{12}^3S_{14}S_{23}+22S_{12}^3S_{23}S_{34}\notag\\
&\qquad\qquad+6S_{12}^2S_{13}S_{23}S_{24}+36S_{12}^2S_{14}S_{23}^2+30S_{12}^2S_{23}^2S_{34}\notag\\
&\qquad\qquad-6S_{12}S_{13}S_{23}^2S_{24}+22S_{12}S_{14}S_{23}^3+18S_{12}S_{23}^3S_{34}\notag\\
&\qquad\qquad+5S_{13}S_{23}^3S_{24}+5S_{14}S_{23}^4\big)\cL_{0}\notag\\
&\qquad\quad-\frac{16}{(S_{12}+S_{23})^3}\big(5S_{12}^4S_{34}+5S_{12}^3S_{13}S_{24}+18S_{12}^3S_{14}S_{23}+22S_{12}^3S_{23}S_{34}\notag\\
&\qquad\qquad-6S_{12}^2S_{13}S_{23}S_{24}+30S_{12}^2S_{14}S_{23}^2+36S_{12}^2S_{23}^2S_{34}\notag\\
&\qquad\qquad+6S_{12}S_{13}S_{23}^2S_{24}+22S_{12}S_{14}S_{23}^3+15S_{12}S_{23}^3S_{34}\notag\\
&\qquad\qquad+5S_{13}S_{23}^3S_{24}+6S_{14}S_{23}^4\big)\cL_{1}\notag\\
&\qquad\quad+\frac{16}{(S_{12}+S_{23})^3}\big(4S_{12}^3S_{13}+12S_{12}^3S_{14}+9S_{12}^3S_{34}-15S_{12}^2S_{13}S_{24}\notag\\
&\qquad\qquad+6S_{12}^2S_{14}S_{23}+27S_{12}^2S_{23}S_{34}+36S_{12}S_{13}S_{23}S_{24}\notag\\
&\qquad\qquad+27S_{12}S_{14}S_{23}^2+6S_{12}S_{23}^2S_{34}+4S_{13}S_{23}^3-15S_{13}S_{23}^2S_{24}\notag\\
&\qquad\qquad+9S_{14}S_{23}^3+12S_{23}^3S_{34}\big)\Big]\notag\\
&+\omega_1(p_1\cdot x_0)\Big[-\frac{16}{(S_{12}+S_{23})^3}\big(6S_{12}^4S_{34}+5S_{12}^3S_{13}S_{24}+15S_{12}^3S_{14}S_{23}+23S_{12}^3S_{23}S_{34}\notag\\
&\qquad\qquad+3S_{12}^2S_{13}S_{23}S_{24}+33S_{12}^2S_{14}S_{23}^2+33S_{12}^2S_{23}^2S_{34}\notag\\
&\qquad\qquad-3S_{12}S_{13}S_{23}^2S_{24}+21S_{12}S_{14}S_{23}^3+18S_{12}S_{23}^3S_{34}\notag\\
&\qquad\qquad+5S_{13}S_{23}^3S_{24}+5S_{14}S_{23}^4\big)\cL_{0}\notag\\
&\qquad\quad-\frac{16S_{23}}{(S_{12}+S_{23})^3}\big(S_{12}^3S_{24}+S_{12}^3S_{34}+3S_{12}^2S_{23}S_{34}+3S_{12}S_{13}S_{23}S_{24}\notag\\
&\qquad\qquad+3S_{12}S_{14}S_{23}^2+3S_{12}S_{23}^2S_{34}-3S_{13}S_{23}^2S_{24}+S_{14}S_{23}^3\notag\\
&\qquad\qquad+S_{23}^3S_{24}+3S_{23}^3S_{34}\big)\cL_{1}\notag\\
&\qquad\quad+\frac{16}{(S_{12}+S_{23})^3}\big(12S_{12}^3S_{23}+4S_{12}^3S_{24}+4S_{12}^3S_{34}+24S_{12}^2S_{23}^2\notag\\
&\qquad\qquad-3S_{12}^2S_{23}S_{24}+12S_{12}^2S_{23}S_{34}+12S_{12}S_{13}S_{23}S_{24}\notag\\
&\qquad\qquad+12S_{12}S_{14}S_{23}^2+16S_{12}S_{23}^3+3S_{12}S_{23}^2S_{24}+12S_{12}S_{23}^2S_{34}\notag\\
&\qquad\qquad-12S_{13}S_{23}^2S_{24}+4S_{14}S_{23}^3+4S_{23}^4+4S_{23}^3S_{24}+12S_{23}^3S_{34}\big)\Big]\notag\\
&+\omega_3(p_3\cdot x_0)\omega_4(p_4\cdot x_0)\Big[-\frac{16S_{12}\big(S_{12}^2+3S_{12}S_{23}+3S_{23}^2\big)}{(S_{12}+S_{23})^2}\Big]\notag\\
&+\omega_2(p_2\cdot x_0)\omega_4(p_4\cdot x_0)\Big[-\frac{16S_{13}\big(S_{12}^2-S_{12}S_{23}+S_{23}^2\big)}{(S_{12}+S_{23})^2}\Big]\notag\\
&+\omega_1(p_1\cdot x_0)\omega_4(p_4\cdot x_0)\Big[-\frac{16S_{23}\big(3S_{12}^2+3S_{12}S_{23}+S_{23}^2\big)}{(S_{12}+S_{23})^2}\Big]\notag\\
&+\omega_2(p_2\cdot x_0)\omega_3(p_3\cdot x_0)\Big[-\frac{16}{(S_{12}+S_{23})^3}\big(3S_{12}^3S_{14}+S_{12}^3S_{34}-3S_{12}^2S_{13}S_{24}+3S_{12}^2S_{14}S_{23}\notag\\
&\qquad\qquad+3S_{12}^2S_{23}S_{34}+3S_{12}S_{13}S_{23}S_{24}+3S_{12}S_{14}S_{23}^2+S_{14}S_{23}^3\big)\Big]\notag\\
&+\omega_1(p_1\cdot x_0)\omega_3(p_3\cdot x_0)\Big[-\frac{16\big(S_{12}^2-S_{12}S_{23}+S_{23}^2\big)S_{24}}{(S_{12}+S_{23})^2}\Big]\notag\\
&+\omega_1(p_1\cdot x_0)\omega_2(p_2\cdot x_0)\Big[-\frac{16}{(S_{12}+S_{23})^3}\big(S_{12}^3S_{34}+3S_{12}^2S_{23}S_{34}+3S_{12}S_{13}S_{23}S_{24}+3S_{12}S_{14}S_{23}^2\notag\\
&\qquad\qquad+3S_{12}S_{23}^2S_{34}-3S_{13}S_{23}^2S_{24}+S_{14}S_{23}^3+3S_{23}^3S_{34}\big)\Big].
\end{align}}

\subsection{Further integration by parts in $\dd\omega_i,\dd^2z$ and $\dd^{10}x_0$}\label{app:IBPredx0}
To see how \eqref{eqn:VhatDef} and \eqref{eqn:VhatSimple} are related by integration by parts and total derivatives in our different integration variables, we expand
\begin{equation}
\begin{split}
  \widehat{S}_{ij}(Y)&=S_{ij}(Y_0)+\frac{\omega_j\omega_ip_i\cdot x_0+\omega_i\omega_jp_j\cdot x_0+\omega_i\omega_jp_i\cdot x_0 p_j\cdot x_0}{2R^2} + \mathcal{O}(R^{-4})\\
  &=S_{ij}(Y_0)+\frac{1}{R^2}\delta \widehat{S}_{ij}+ \mathcal{O}(R^{-4})
\end{split}
\end{equation}
and 
\begin{equation}
  \omega_i\mathcal{U}_i(x_0) = \omega_i\frac{x_{0a}x_0^a}{2}+\omega_ip_{ia}x_0^a\left(\frac{3}{14}x_{0b}x_0^{b}+\frac{1}{5}x_{0I}x_0^I\right)
\end{equation}
so that
\begin{equation} \label{eqn:x0exp}
\begin{split}
  \prod_{j=1}^4\Big(1-\frac{\omega_j}{R^2}\mathcal{U}_j(x_0)\Big)&\widehat{\mathcal{V}}(\widehat{S}_{ij})
  =\widehat{\mathcal{V}}(S_{ij})+\sum_{i<j}\frac{\omega_j\omega_ip_i\cdot x_0+\omega_i\omega_jp_j\cdot x_0+\omega_i\omega_jp_i\cdot x_0 p_j\cdot x_0}{2R^2}\partial_{\widehat{S}_{ij}}\widehat{\mathcal{V}}(\widehat{S}_{kl})\\
  &\quad-\frac{1}{R^2}\sum_{i=1}^4\left[\omega_i\frac{x_{0a}x_0^a}{2}+\omega_ip_{ia}x_0^a\left(\frac{3}{14}x_{0b}x_0^{b}+\frac{1}{5}x_{0I}x_0^I\right)\right]\widehat{\mathcal{V}}(S_{ij})+ \mathcal{O}(R^{-4}).
\end{split}
\end{equation}
Next, motivated by \eqref{eqn:VhatDef} and the expectation that $\mathcal{V}^{x_0}(z;S_{ij},x_0)$ contributes solely to the covariantization of our flat-space computation, we will show that $\widehat{\mathcal{V}}(\widehat{S}_{ij})$ is in fact given by replacing $S_{ij}$ by $\widehat{S}_{ij}$ for the $x_0$-independent part of the right-hand side of \eqref{eqn:VhatDef}, i.e.
\begin{equation} \label{eqn:VhatKernel}
  \widehat{\mathcal{V}}(\widehat{S}_{ij}) = \frac{16C_{S^2}}{g_s^2}\int\frac{d^2z}{\pi}|z|^{-2\widehat{S}_{12}}|1-z|^{-2\widehat{S}_{23}}\left[\mathcal{P}(z;\widehat{S}_{ij})+\frac{1}{R^2}\frac{\mathcal{V}(z;\widehat{S}_{ij})}{|z|^2|1-z|^2}\right]+\mathcal{O}(R^{-4}),
\end{equation}
with $\mathcal{V}(z;\widehat{S}_{ij})$ from \eqref{eqn:resultCentreOff}. In fact, we will show \eqref{eqn:VhatKernel} only modulo total derivative terms in $\omega_i$ as shown below. Equations involving Schwinger integration over our $1/R$-expanded expressions are valid only at the formal level. This is the sense in which integration by parts is taken in the discussion to follow. We expect that to the extent in which $1/R$ effects can be taken into account systematically once the \textit{full} expansion is known, this is enough to claim equivalence between the integrated expressions. \eqref{eqn:x0exp} implies that all we need to show to establish \eqref{eqn:VhatKernel} is
\begin{equation} \label{eqn:equivalence0}
\begin{split}
  &\prod_{i=1}^4\left(\int_0^{\infty}\frac{d\omega_i}{6}\omega_i^3e^{-\omega_i}e^{-\omega_ip_i\cdot x_0}\right)\int\frac{d^2z}{\pi}|z|^{-2S_{12}}|1-z|^{-2S_{23}}\frac{\mathcal{V}^{x_0}(z;S_{ij},x_0)}{|z|^2|1-z|^2}=\\
  &\prod_{i=1}^4\left(\int_0^{\infty}\frac{d\omega_i}{6}\omega_i^3e^{-\omega_i}e^{-\omega_ip_i\cdot x_0}\right)\Bigg(\sum_{i<j}\delta \widehat{S}_{ij}\partial_{S_{ij}}-\sum_{i=1}^4\omega_i\mathcal{U}_i(x_0)\Bigg)\int\frac{d^2z}{\pi}|z|^{-2{S}_{12}}|1-z|^{-2{S}_{23}}\mathcal{P}(z;{S}_{ij}).
\end{split}
\end{equation}
We now perform a sequence of integration by parts in $d^2z$ followed by $d\omega_i$ on the right-hand side of \eqref{eqn:equivalence0} and will arrive at precise agreement with the left-hand side.

Using \eqref{eqn:IBPz} and \eqref{eqn:IBPzRules}, the right-hand side of \eqref{eqn:equivalence0} becomes
\ie
\prod_{i=1}^4\left(\int_0^\infty\frac{d\omega_i}{6}\omega_i^3e^{-\omega_i}e^{-\omega_ip_i\cdot x_0}\right) G_z,
\fe
where
\ie\label{eqn:Vx0RHScheck}
G_z&=\int{d^2z\over\pi}{|z|^{-2S_{12}-2}|1-z|^{-2S_{23}-2}}\Bigg[ \sum_{i<j}\delta\widehat{S}_{ij}\partial_{S_{ij}}{\cal P}_r-\left( \delta\widehat{S}_{12} {\cal L}_0+\delta\widehat{S}_{23}{\cal L}_1+\sum_i\omega_i{\cal U}_i(x_0)\right){\cal P}_r\Bigg],
\\
{\cal P}_r&={32\over(S_{12}+S_{23})^2}[S_{12}S_{34}(S_{12}^2+3S_{12}S_{23}+3S^2_{23})+S_{14}S_{23}(3S^2_{12}+3S_{12}S_{23}+S^2_{23})
\\
&\quad+S_{13}S_{24}(S^2_{12}-S_{12}S_{23}+S^2_{23})  ].
\fe

We further apply IBP in $\omega_i$. With $(\Lambda_1,\dots,\Lambda_4)=(S_{12}\cL_0,\,S_{12}\cL_0+S_{23}\cL_1,\,S_{23}\cL_1,\,0)$ and $D_i=\sum_{j\neq i}S_{ij}\partial_{S_{ij}}$, we can then write
\ie
\omega_i f(\omega_i)=(4-\omega_ip_i\cdot x_0-\Lambda_i+D_i+\omega_i\partial_{\omega_i})f(\omega_i),
\fe
up to the total derivative terms. We apply this replacement to the $\delta\widehat{S}_{ij}$ and $\omega_i{\cal U}_i$ terms in $G_z$ of \eqref{eqn:Vx0RHScheck}. A lengthy but straightforward evaluation of the resulting expression, where $\partial_{S_{ij}}$ actions on ${\cal P}_r$ are all expanded out and turning products of ${\cal L}_0$ and/or ${\cal L}_1$ into the linear basis of svMPLs appearing in \eqref{eqn:calVIBP} (by using ${\cal L}_0^2=2{\cal L}_{00}$, ${\cal L}_1^2=2{\cal L}_{11}$, ${\cal L}_0{\cal L}_1={\cal L}_{01}+{\cal L}_{10}$), indeed shows precise agreement with the left-hand side of \eqref{eqn:equivalence0}. This establishes the desired \eqref{eqn:VhatKernel}.

Finally, to reach the final expression \eqref{eqn:VhatSimple}, we perform IBP again, now with respect to the zero-modes $x_0$. The goal is to impose the kinematic relations $\sum_{j\neq i}\widehat{S}_{ij}=0$ on ${\mathcal{V}}(z;\widehat{S}_{ij})$ in order to simplify it. Imposing these kinematic relations amounts to dropping total $x_0$-derivatives and terms of higher order in $1/R$, as we will now show. Let $g(y)$ denote an arbitrary $x_0$-independent function of other variables collectively denoted by $y$ and $F(x_0)$ denote the $x_0$-dependence of the integrand \eqref{eqn:liftAssembled} that is not contained in $e^{-\sum_k\omega_kp_k\cdot x_0}$, which already starts at order $1/R^{2}$ as in \eqref{eqn:x0exp}. Then,
\begin{equation}\label{eqn:hatSConservationTotalD}
\begin{split}
  \sum_{j\neq i}\widehat{S}_{ij}&(g(y)+F(x_0))e^{-\sum_k\omega_kp_k\cdot x_0}=-\tfrac12\omega_ip_i\cdot\partial_{x_0}\big((g(y)+F(x_0))e^{-\sum_k\omega_kp_k\cdot x_0}\big)\\
  &+\big(\tfrac12\omega_ip_i\cdot\partial_{x_0}F(x_0)-S_{ii}(g(y)+F(x_0))\big)e^{-\sum_k\omega_kp_k\cdot x_0}+\mathcal{O}(R^{-2}).
\end{split}
\end{equation}
The second and third terms are of order $1/R^2$, since we have $S_{ii}=\tfrac12\omega_i^2p_i\cdot p_i={\cal O}(R^{-2})$ and $\partial_{x_0}F={\cal O}(R^{-2})$. This means that, upon dropping the total derivative term $-\tfrac12\omega_ip_i\cdot\partial_{x_0}\big((g(y)+F(x_0))e^{-\sum_k\omega_kp_k\cdot x_0}\big)$, we can use
\begin{eqnarray}
  \sum_{j\neq i}\widehat{S}_{ij}=\mathcal{O}(R^{-2}).
\end{eqnarray}
Applying these relations to ${\mathcal{V}}(z;\widehat{S}_{ij})$ and using another $\dd^2z$ IBP to change the measure to $\frac{\dd^2z}{|z|^2}$ in order to take $\mathcal{P}_r$ of \eqref{eqn:Vx0RHScheck} to $32\mathcal{K}$ turns $\widehat{\mathcal{V}}(\widehat{S}_{ij})$ into the more condensed expression of \eqref{eqn:VhatSimple}, whose prefactor contains the resulting factor $\frac{32}{\pi}$.

\subsection{Integration by parts in $x_0$ and $AdS_5$ boundary terms}\label{sec:totalD}
In our computations, we have dropped total derivatives in $x_0$ several times. For flat-space computations this is what typically leads to momentum conservation. When we lift our results to the AdS boundary correlator, we need to understand what their covariantization is and whether they drop at the conformal boundary of AdS. The terms we dropped as total derivatives are the $\log\epsilon$ terms of \eqref{eqn:totalDepsilon} in appendix~\ref{app:vertexComputations}, higher logarithmic divergences as $w\to \infty$ in the five- and six-point correlators of section~\ref{sec:moduli} and the terms removed by imposing $\sum_{j\neq i}\widehat{S}_{ij}=0$ in $\widehat{\mathcal{V}}(\widehat{S}_{ij})$ (appendix~\ref{app:IBPred}, see e.g. \eqref{eqn:hatSConservationTotalD}). All terms are of the form
\begin{equation}\label{eqn:TDgeneral}
 \frac{\partial}{\partial x_0^\mu}W^\mu\big(Y(x_0),S_{ij}\big)\quad\mathrm{or}\quad\frac{1}{R^2}\frac{\partial}{\partial x_0^\mu}W^\mu\big(Y(x_0),S_{ij}\big),
\end{equation}
for some current $W^{\mu}(Y(x_0),S_{ij})$ to be described shortly. Such total derivatives that appear with a factor of ${1\over R^2}$ can be trivially lifted to the AdS boundary correlators as
\begin{equation}\label{eqn:StokesFlux}
\begin{split}
  &\frac{\mathrm{vol}(S^5)}{R^2}\int_{AdS_5}\mathrm{dvol}(Y)\,\nabla_AW^A\big(Y,\widehat S_{ij}(P_i,P_j,Y)\big)\\
  &\qquad=\frac{\mathrm{vol}(S^5)}{R^2}\lim_{\Lambda\to\infty}\int_{\Sigma_\Lambda}\mathrm{d}\Sigma_A\,W^A\big(Y,\widehat S_{ij}(P_i,P_j,Y)\big),
\end{split}
\end{equation}
where $\Sigma_\Lambda$ is a surface near the $AdS$ boundary which can be parametrized by 
\begin{equation}\label{eqn:cutoffPoint}
  Y\underset{\Lambda\to\infty}{\simeq}R\Lambda\,(1,n),\qquad n\in S^4\subset\mathbb R^5 .
\end{equation}
The lifting of the zero-modes can also be done for the leading $\log\epsilon$ contribution at order $R^0$, where more care is needed to consider $1/R^2$ corrections to the expression for the associated current. All $x_0$ zero-mode uplifted currents in this work take the general form
\begin{equation}\label{eqn:Wgeneral}
\begin{split}
  W^A={}&\Big(\frac{\mathcal N}{6}\Big)^4\prod_{k=1}^4\int_0^\infty dt_k\,t_k^3\prod_{k=1}^4e^{2t_kP_k\cdot Y/R}\\
  &\times\sum_{i=1}^4F_i\left(\widehat S_{kl}(P_k,P_l,Y),\frac{2t_pP_p\cdot Y}{R}\right)\,\frac{2t_i}{R}\Big(P_i^A+\frac{(P_i\cdot Y)\,Y^A}{R^2}\Big),
\end{split}
\end{equation}
where $F_i$ is an uplifted $z$-integrated worldsheet integral at most polynomial in $\frac{2t_pP_p\cdot Y}{R}$ (the uplifted dependence on the zero-modes $x_0$). We can drop total derivatives if the flux on the right-hand side of \eqref{eqn:StokesFlux} vanishes in the large $\Lambda$ limit. This condition is satisfied whenever $W^A$ and $\nabla_AW^A$ give convergent integrals over $AdS_5$, that is,
\begin{equation}\label{eqn:currentIntegrable}
  \int_{AdS_5}\mathrm{dvol}(Y)\,|W|<\infty,\quad \int_{AdS_5}\mathrm{dvol}(Y)\,|\nabla_A W^A|<\infty,
\end{equation}
where $|W|^2=W_AW^A$. Indeed, near the boundary $\mathrm{dvol}(Y)\simeq R\,\frac{\mathrm{d}\Lambda}{\Lambda}\,\mathrm{d}\Sigma$, so that
\begin{equation}
  \int^\infty\frac{\mathrm{d}\Lambda}{\Lambda}\,\Big|\int_{\Sigma_\Lambda}\mathrm{d}\Sigma_A\,W^A\Big|\leq\frac1R\int_{AdS_5}\mathrm{dvol}(Y)\,|W|<\infty .
\end{equation}
Then, by the second condition in \eqref{eqn:currentIntegrable}, the flux in \eqref{eqn:StokesFlux} has a limit as $\Lambda\to\infty$, and the convergence of its integral against $\mathrm{d}\Lambda/\Lambda$ forces this limit to vanish. 

We should stress that the expressions for the currents and their uplifts in an $1/R$ expansion obtained from our computations should be understood at the formal level, similar to the expression \eqref{eqn:HsAdSliftExpression}. This implies that proving that both $W^A$ and $\nabla_AW^A$ give convergent integrals over $AdS_5$ for all the dropped terms involves a procedure similar to the treatment of subsection \ref{sec:properlyMakingSenseofCorrelator} for the Schwinger integrals. In particular, applying the cutoff $\rho_{max}$ on $\rho$ that depends on $R$ in a manner that it does not affect any results perturbative in ${1\over R}$ seems necessary in order to address the boundary terms. This appears possible in principle, but leads to an intricate discussion which is beyond the scope of this work.

\section{Details on the numerical computation of $H^{num}_s(u,v)$}\label{app:numericsDetails}
In this section, we provide details of the numerical computation of $H_s^{num}(u,v)$ in \eqref{eqn:HsAdSliftExpressionNumeric}, which takes the form
\ie
{\pi^2R^{11}u^2 H_s^{num}(u,v)\over(P_{12}P_{34})^4}=\sum_{\alpha=s,t,u}\sum_{n=1}^{n_{max}}\cE_\alpha^{(n)}+\cD_{\rho_{max}}[F_{reg}(a,b)],
\fe
with $a=\wS_{12}$ and $b=\wS_{23}$, and $\cE_s^{(n)}=\sum_j{e^{-TM_{n,j}}\over M_{n,j}}\cD[p_{n,j}(b)]$. The inputs for $\cE_\alpha^{(n)}$ and the regular part $\tilde\cR_{\alpha}^{(n)}$ of the propagator regions can be prepared analytically following the procedures outlined in section \ref{sec:propagatorRegionStateSum}.

We begin with the regular terms $F_{reg}$. For the vertex region moduli integration over $z$, which is finite, we perform the integration numerically. We first expand the Koba-Nielsen factor as
\ie
|z|^{-2a}|1-z|^{-2b}=\sum_{m,n\geq0}{a^mb^n\over m!n!}(-\log|z|^2)^m(-\log|1-z|^2)^n.
\fe
The advantage of such an expansion is that each term, together with other $z$-dependences from svMPLs, can be integrated individually in $z$ with their $\wS_{ij}$ dependences factored out. Writing $z=e^{\tau+i\theta}$ and accordingly expressing the vertex region $\cV_{0,4}$ using $\tau$ and $\theta$, we in practice use Gauss-Legendre quadrature for $\tau$ and $\theta$, with 96 nodes each. For the regular remainder terms $\tilde\cR_{\alpha}^{(n)}$ and $\tilde\cR^{(0)}$, we first cancel the common factors of the denominator and the numerator and then series-expand in $a$ and $b$. Combined together, we have
\ie\label{eqn:regularpartseriesexpansion}
F_{reg}(a,b)\approx\sum_{m+n\leq D}\left(F^{(0)}_{mn}+{1\over R^2}F_{mn}^{(1)}\right)a^mb^n,
\fe
where we truncated the sum by a cutoff $D$, which in practice was taken to be 72.\footnote{It is important that we apply such a series-expansion in $a$ and $b$ only to the regular part where such an expansion is convergent. In particular, the final answer is not the low-energy supergravity expansion since the $s$-, $t$-, and $u$-channels maintain stringy physics.}

Integrals over the Schwinger parameters $\rho$ and $\nu_{1,2,3}$, and the bulk AdS points $Y$, are encoded in $\cD_{\rho_{max}}[\cdot]$. In fact, integration over $\rho$ factors out from the other integrals in $\cD[a^mb^n]$. With $\bar a=a/\rho^2$ and $\bar b=b/\rho^2$,
\ie
\cD_{\rho_{max}}=\int_0^{\rho_{max}}d\rho \rho^{15+2m+2n}e^{-\rho}\int_{AdS_5}\text{dvol}(Y)\int_{\sum \nu_i=1}d^3\nu\prod_{i=1}^4{\nu_i^3\over q_i^4}\bar a^m\bar b^n.
\fe
Comparing $\int_0^{\rho_{max}}d\rho \rho^{15+2m+2n}e^{-\rho}=\gamma(16+2m+2n,\rho_{max})$ with $\int_0^{\infty}d\rho \rho^{15+2m+2n}e^{-\rho}=\Gamma(16+2m+2n)$ where $\gamma(s,x)$ is the lower incomplete gamma function, we obtain
\ie
\cD_{\rho_{max}}[a^mb^n]={\gamma(16+2m+2n,\rho_{max})\over\Gamma(16+2m+2n)}\cD[a^mb^n].
\fe
One may wonder why we need the cutoff $\rho_{max}$ at all if we were to series-expand in $a$ and $b$. The issue is that, if we remove the $\rho_{max}$ cutoff, then the series \eqref{eqn:regularpartseriesexpansion} will not converge as the cutoff $D$ increases. We in fact already discussed why the cutoff $\rho_{max}$ is necessary in section \ref{sec:properlyMakingSenseofCorrelator}, and here we see how it realizes if we try evaluating the boundary correlator.

For the other variables, we first define $A=P_{12}P_{34}$, $B=P_{14}P_{23}$, and $C=P_{13}P_{24}$. Then, $u=A/C$ and $v=B/C$. Further introduce $\Lambda=P_{12}t_1t_2+P_{23}t_2t_3+P_{13}t_1t_3$ and $X=P_{12}t_1t_2/\Lambda$, $Y'=P_{23}t_2t_3/\Lambda$, and $Z'=P_{13}t_1t_3/\Lambda$, satisfying $X+Y'+Z'=1$ and $X,Y',Z'>0$. By reducing the bulk AdS integral to integration over its radial coordinate $\sigma$, rescaling the $t_i$'s by $\sqrt{\sigma}$ which makes the $\sigma$-integral simple to perform, and then further integrating over the rescaled $t_4$, one arrives at
\ie
\cD[1]=2160\pi^2 R^5\int_0^1 dX\int_0^{1-X}dY'{(XY'Z')^3\over(AY'Z'+BZ'X+CXY')^4}.
\fe
Define $\cT[g(X,Y')]$ as this integral with an additional insertion of $g(X,Y')$ in the integrand. Then, we also get
\ie\label{eqn:DMtransition}
\cD[a^mb^n]=\cT[\cM_{mn}],~~~\cM_{mn}={(4)_m(4)_d(4)_n\over(2R^2)^d}\sum_{i=0}^m\sum_{j=0}^n\binom{m}{i}\binom{n}{j}{(-2)^{i+j}(6)_{i+j}\over(4)_i(4)_j}X^i(Y')^j,
\fe
with $d=m+n$. Therefore, the final expression to be evaluated is
\ie
\cD_{\rho_{max}}[a^mb^n]={\gamma(16+2m+2n,\rho_{max})\over\Gamma(16+2m+2n)}\cT[\cM_{mn}].
\fe
Instead of performing the integration over $X$ and $Y'$, we keep them at this stage and write
\ie\label{eqn:cTactionRegular}
\cD_{\rho_{max}}[F_{reg}]=\cT[B_{reg}],
\fe
where the explicit expression for $B_{reg}(X,Y')$ is straightforward to obtain using $\cM_{mn}$ and \eqref{eqn:regularpartseriesexpansion}.

We now move to the evaluation of the AdS propagator terms $\cE_s^{(n)}$ in the $s$-channel. They are sums of terms of the form
\ie
{e^{-T(\mu-\tS_{12})}\over\mu-\tS_{12}}\cT[f],~~~\mu=n+{\gamma_{n,j}\over R^2},
\fe
where $f(X,Y')$ is obtained from $p_{n,j}(b)=P_{n,j}U_j(1+2b/n)+{\eta_{n,j}(b)\over R^2}$ (see \eqref{eqn:sChannelMassiveAdSLiftFinal}) by $\cD[p_{n,j}]=\cT[\cM[p_{n,j}]]$ where $\cM$ is determined by \eqref{eqn:DMtransition}. Similar to how $\tS_{12}$ turned into $\hat\cL$ inside $\cD[\cdot]$ in \eqref{SOperatorActionOnD}, we can define a differential operator $A_X$ such that
\ie
\tS_{12}\cT[f]=\cT[A_Xf].
\fe
Introducing $\xi=Y'-{1-X\over2}$, we can write $f(X,Y')=\cM[p_{n,j}]=\sum_{k=0}^{2n-2}\xi^kg_k(X)$, on which $A_X$ can be explicitly written as
\ie
{}&A_X[\xi^kg_k(X)]={1\over R^2}\left[\xi^k{\mathscr{D}}_kg_k-{k(k-1)\over8}(1-X)^2\xi^{k-2}g_k\right],
\\
&{\mathscr{D}}_k=X^2(1-X)\partial_X^2+X[k+7-(2k+11)X]\partial_X+8+{k(k+7)\over2}-X(k+4)(k+6).
\fe
We are interested in
\ie
{e^{-T(\mu-\tS_{12})}\over\mu-\tS_{12}}\cT[f]=\cT\left[  e^{-T(\mu-A_X)}{1\over\mu-A_X}f \right].
\fe
Therefore, the differential equation to be solved is
\ie\label{eqn:differentialEqnGreens}
(\mu-A_X)\psi=f.
\fe
The solution takes the form $\psi(X,Y')=\sum_{k=0}^{2n-2}\xi^k\psi_k(X)$, which produces coupled differential equations for the $\psi_k$'s, where we impose regular boundary conditions at $X=0,1$. In practice, these differential equations are solved by discretizing $X\in[0,1]$ using the Chebyshev pseudospectral method \cite{doi:10.1137/S0036144502417715}. Briefly summarizing, the discretization of $X$ takes the form $X_i={1-\cos(\pi i/m)\over2}$ with $i=0,\cdots,m$, turning $\psi_k$ and $g_k$ into $(m+1)$-dimensional vectors $\bm \psi_k$ and $\bm g_k$. In numerical evaluations, $m$ was chosen to be 72 for $n=1,2,3$ and 24 for $n\geq4$. The differential operator $\partial_X$ translates to a matrix $D$ with $D_{ij}={w_j\over w_i(X_i-X_j)}$ for $i\neq j$ and $-\sum_{l\neq i}D_{il}$ for $i=j$, with $w_i=(-1)^i/2$ for $i=0,m$ and $w_i=(-1)^i$ for $0<i<m$. Then, $A_X$ becomes a block matrix $\bm A$ built from the $D$ matrix that acts on the $\bm\psi$ vector, which is obtained by stacking $\bm\psi_k$. By similarly stacking $\bm g_k$ into $\bm g$, the numerical propagator can be written as
\ie
\bm\phi=e^{-T\mu}\exp(T\bm A)(\mu I-\bm A)^{-1}\bm g.
\fe
From the $\phi_k(X_i)$'s, we can construct the interpolating function $\phi_k(X)$ given by
\ie
\phi_k(X)=\left(\sum_{i=0}^m{w_i\phi_k(X_i)\over X-X_i}\right)\bigg /\left({\sum_{i=0}^m{w_i\over X-X_i}}\right).
\fe
Defining $B_s^{(n,j)}(X,Y')=\sum_{k=0}^{2n-2}\xi^k\phi_k(X)$, we can express the $s$-channel contribution as
\ie
\cE_s^{(n)}=\cT\left[\sum_{j=0,2,\cdots,2n-2}B^{(n,j)}_s \right].
\fe
We can similarly express $\cE_{t}^{(n)}$ and $\cE_{u}^{(n)}$ in terms of $\cT$ on $B_t^{(n,j)}$ and $B_u^{(n,j)}$. Combined with \eqref{eqn:cTactionRegular}, we arrive at
\ie\label{eqn:numericalHsActualEvaluation}
{}&R^6 H_s^{num}(u,v)=2160u^2\int_0^1 dX\int_0^{1-X}dY'{(XY'Z')^3 B_{tot}(X,Y')\over(uY'Z'+vZ'X+XY')^4},
\\
&{}B_{tot}(X,Y')=B_{reg}(X,Y')+\sum_{\alpha=s,t,u}\sum_{n=1}^{n_{max}}\sum_{j=0,2,\cdots,2n-2}B_\alpha^{(n,j)}(X,Y').
\fe
The final integration over $X,Y'$ is performed numerically using Gauss-Legendre quadrature after changing variables to $h=Y'/X$ and $k=Z'/Y'$, the latter being further changed to another variable $s$ via $k=\delta[(1+1/\delta)^s-1]$ with $\delta=4\times10^{-9}$. The last change to $s$ was to have more nodes near $k=0$ that was relevant to the small $u$ or $v$ analysis.

Two further details follow. First, even though the specific decomposition of $r_n(b)$ into $\eta_{n,j}(b)$ does not matter to the order of our interest, one has to make specific choices. Similar to $p_n(b)$ and $q_n(b)$, $r_n(b)$ can be written as $r_n(b)=\sum_{k=0}^{2n-2}c_{n,k}U_k(y)$. Then, $\eta_{n,j}$ was chosen to be
\ie
\eta_{n,j}(b)=c_{n,j}U_j(y)+\delta_{j,2n-2}\sum_{k=1,3,\cdots2n-3}c_{n,k}U_k(y),
\fe
which satisfies $r_n(b)=\sum_{j=0,2,\cdots,2n-2}\eta_{n,j}(b)$. Secondly, even though the boundary correlator is supposed to be invariant under permuting the boundary point insertions, our numerical result may not necessarily be invariant due to procedures involving the AdS lift, the decomposition of $r_n(b)$, and finite cutoffs. Therefore, the final numerical values were obtained by averaging over all permutations of the boundary insertion points, which at the level of \eqref{eqn:numericalHsActualEvaluation} amounts to permuting $X,Y',Z'$ with each other for $B_{tot}$.

\section{Checks of the boundary correlator}\label{app:checks}
In this appendix, we compute the Penedones transform of our correlator at leading and subleading order in $\frac{\alpha^\prime}{R^2}$. Afterwards, we show how our result relates to the reduced correlator of $20^\prime$ operators. Given this relation, we show agreement with the bootstrap results of \cite{Alday:2022uxp,Alday:2022xwz,Alday:2023jdk,Alday:2023mvu}.

\subsection{Mellin and Borel transform}\label{app:mellinBorel}
The main idea is massaging the Schwinger parameter and AdS integrals into the form
\begin{align}
  \big\langle\cO(P_1)\cdots\cO(P_4)\big\rangle={}&\int_{-i\infty}^{i\infty}\frac{\dd s_1\,\dd s_2}{(4\pi i)^2}\,\frac{u^{\frac{s_1}2+\frac83}v^{\frac{s_2}2-\frac43}}{(x_{12}^2)^4(x_{34}^2)^4}
  \nn\\
  &\times\Gamma^2\Big(\frac43-\frac{s_1}2\Big)\Gamma^2\Big(\frac43-\frac{s_2}2\Big)\Gamma^2\Big(\frac43-\frac{s_3}2\Big)\mathcal M(s_1,s_2),\quad s_1+s_2+s_3=0,
  \nn\\
  &\delta_{12}=\delta_{34}=\frac43-\frac{s_1}2,\quad\delta_{14}=\delta_{23}=\frac43-\frac{s_2}2,\quad\delta_{13}=\delta_{24}=\frac43-\frac{s_3}2,
\end{align}
where
\begin{align}
  \mathcal M(s_1,s_2)={}&\frac{g_s^2\pi^2}{288R^6}\int_0^\infty\dd\zeta\,\zeta^5e^{-\zeta}\Big[A_{\cO}^{(0)}(\tilde S_{ij})+\frac1{R^2}A_{\cO}^{(1)}(\tilde S_{ij})+\cO\big(R^{-4}\big)\Big],
  \nn\\
  \tilde S_{ij}={}&-\frac{\zeta}{R^2}\Big(\delta_{ij}-\frac43\Big),
  \nn\\
  &\tilde S_{12}=\tilde S_{34}=\frac{\zeta s_1}{2R^2},\quad\tilde S_{14}=\tilde S_{23}=\frac{\zeta s_2}{2R^2},\quad\tilde S_{13}=\tilde S_{24}=\frac{\zeta s_3}{2R^2}.
  \label{eqn:MBpenedones}
\end{align}
As written in (\ref{eqn:MBpenedones}) we can directly identify $A_{\cO}^{(0)}(\tilde S_{ij})$ and $A_{\cO}^{(1)}(\tilde S_{ij})$ with the leading and subleading Penedones transform of $\big\langle\cO(P_1)\cdots\cO(P_4)\big\rangle$.

We write the correlator \eqref{eqn:finalAnswer4pt} as
\begin{align}
  \big\langle\cO(P_1)\cdots\cO(P_4)\big\rangle={}&\mathcal W^{(0)}+\frac1{R^2}\,\mathcal W^{(1)}+\cO\big(R^{-4}\big),
  \nn\\
  \mathcal W^{(0)}={}&\frac{g_s^2}{144R^{11}}\int_{AdS_5}\dd\vol(Y)\prod_{i=1}^4\int_0^\infty\dd t_i\,t_i^3e^{2t_iP_i\cdot Y/R}
  \nn\\
  &\times\int_{\mathbb C}\frac{\dd^2z}{\pi}\,|z|^{-2\widehat S_{12}}|1-z|^{-2\widehat S_{23}}\,\mathcal P(z;\widehat S_{ij}),
  \nn\\
  \mathcal W^{(1)}={}&\frac{g_s^2}{144R^{11}}\int_{AdS_5}\dd\vol(Y)\prod_{i=1}^4\int_0^\infty\dd t_i\,t_i^3e^{2t_iP_i\cdot Y/R}
  \nn\\
  &\times\int_{\mathbb C}\frac{\dd^2z}{\pi}\,|z|^{-2\widehat S_{12}}|1-z|^{-2\widehat S_{23}}\,\frac{\mathcal V(z;\widehat S_{ij})}{|z|^2|1-z|^2}.
  \label{eqn:MBvertexFunctions}
\end{align}
Then, computing the Penedones transform corresponding to our correlator involves three types of terms. We therefore need the leading-order map to Borel space for $\mathcal W^{(0)}$ and $\mathcal W^{(1)}$, and the subleading map for $\mathcal W^{(0)}$.

\paragraph{Leading map of $\mathcal W^{(0)}$.}
We start by inferring the leading Penedones transform of $\mathcal W^{(0)}$, for which $\widehat S_{ij}\to \widehat S^{(0)}_{ij}=2t_it_jP_i\cdot P_j/R^2$,
\begin{align}
  \mathcal W^{(0)}={}&\frac{g_s^2}{144R^{11}}\bigg(\int_{\mathbb C}\frac{\dd^2z}{\pi}\prod_{a=1}^4\int_0^\infty\dd t_a\,t_a^3\int_{AdS_5}\dd\vol(Y)\,e^{2Q\cdot Y/R}
  \nn\\
  &\times|z|^{-2\widehat S^{(0)}_{12}}|1-z|^{-2\widehat S^{(0)}_{23}}\,\mathcal P(z;\widehat S^{(0)}_{ij})+\cO\big(R^{-2}\big)\bigg),
  \nn\\
  Q\equiv{}&\sum_at_aP_a.
  \label{eqn:MBleadingCorrelator}
\end{align}

To this order the invariants $\widehat S^{(0)}_{ij}$ do not depend on $Y$. Thus, we can easily integrate over AdS with the formula \cite{Penedones:2010ue}
\begin{align}
  \int_{AdS_5}\dd\vol(Y)\,e^{2Q\cdot Y/R}=R^5\pi^2\int_0^\infty\frac{\dd\zeta}{\zeta^3}\,e^{-\zeta+Q^2/\zeta}.
  \label{eqn:MBadsInt}
\end{align}
Since the $P_a$ are null,
\begin{align}
  Q^2=\sum_{i<j}2t_it_j\,P_i\cdot P_j=R^2\sum_{i<j}\widehat S^{(0)}_{ij}\quad\Longrightarrow\quad\frac{Q^2}{\zeta}=\frac{R^2}{\zeta}\sum_{i<j}\widehat S^{(0)}_{ij}.
\end{align}
So, performing the AdS integrals gives
\begin{align}
  \mathcal W^{(0)}={}&\frac{g_s^2\pi^2}{144R^6}\bigg(\int_0^\infty\frac{\dd\zeta}{\zeta^3}\,e^{-\zeta}\int_{\mathbb C}\frac{\dd^2z}{\pi}\prod_{a=1}^4\int_0^\infty\dd t_a\,t_a^3\,e^{\frac{R^2}{\zeta}\sum_{i<j}\widehat S^{(0)}_{ij}}
  \nn\\
  &\times|z|^{-2\widehat S^{(0)}_{12}}|1-z|^{-2\widehat S^{(0)}_{23}}\,\mathcal P(z;\widehat S^{(0)}_{ij})+\cO\big(R^{-2}\big)\bigg).
  \label{eqn:MBzeta}
\end{align}
This $\zeta$ integral will correspond to the Borel transform at the end of the day.

We can use Symanzik's formula to rewrite the $t_a$ integrals in terms of Mellin--Barnes type integrals \cite{Symanzik:1972wj,Penedones:2010ue}. Since $\widehat S^{(0)}_{ij}=2t_it_jP_i\cdot P_j/R^2$, we can rewrite the Koba--Nielsen factor as
\begin{align}
  e^{\frac{R^2}{\zeta}\sum_{i<j}\widehat S^{(0)}_{ij}}\,|z|^{-2\widehat S^{(0)}_{12}}|1-z|^{-2\widehat S^{(0)}_{23}}=\exp\Big(\sum_{i<j}\ell_{ij}\,2t_it_j\,P_i\cdot P_j\Big),
\end{align}
with
\begin{align}
  \ell_{12}=\frac1\zeta-\frac1{R^2}\log|z|^2,\qquad\ell_{23}=\frac1\zeta-\frac1{R^2}\log|1-z|^2,\qquad\ell_{ij}=\frac1\zeta\;\;\text{otherwise},
  \label{eqn:MBell}
\end{align}
so that the exponent is quadratic in the $t_a$ and linear in each $\ell_{ij}$.
Everything will follow from the following master formula
\begin{align}
  \prod_{a=1}^4\int_0^\infty\dd t_a\,t_a^3\,\exp\Big(\sum_{i<j}\ell_{ij}\,2t_it_j\,P_i\cdot P_j\Big)=\frac12\int[\dd\delta]\prod_{i<j}\Gamma(\delta_{ij})\big(\!-2P_i\cdot P_j\,\ell_{ij}\big)^{-\delta_{ij}},
  \label{eqn:MBsymanzik}
\end{align}
where the six $\delta_{ij}=\delta_{ji}$ ($\delta_{ii}=0$) are subject to the four constraints $\sum_{j\neq i}\delta_{ij}=4$, so that only two of them are integrated over,
\begin{align}
  \int[\dd\delta]=\int_{-i\infty}^{+i\infty}\frac{\dd\delta_{12}}{2\pi i}\int_{-i\infty}^{+i\infty}\frac{\dd\delta_{23}}{2\pi i}.
\end{align}

Because the exponent is $\sum_{i<j}\ell_{ij}\,2t_it_jP_i\cdot P_j$, inserting an invariant into the Schwinger integral is just
\begin{align}
  \widehat S^{(0)}_{ij}\;\longleftrightarrow\;\frac1{R^2}\,\partial_{\ell_{ij}}.
\end{align}
This then means,
\begin{align}
  \mathcal W^{(0)}={}&\frac{g_s^2\pi^2}{288R^6}\int[\dd\delta]\prod_{i<j}\Big[\Gamma(\delta_{ij})\big(\!-2P_i\cdot P_j\big)^{-\delta_{ij}}\Big]
  \nn\\
  &\times\int_{\mathbb C}\frac{\dd^2z}{\pi}\int_0^\infty\frac{\dd\zeta}{\zeta^3}\,e^{-\zeta}\,\mathcal P\big(z;R^{-2}\partial_{\ell_{ij}}\big)\prod_{i<j}\ell_{ij}^{-\delta_{ij}},
\end{align}
that is, with $-2P_i\cdot P_j=x_{ij}^2$ and the conventions of \cite{Alday:2022uxp,Alday:2022xwz,Alday:2023jdk,Alday:2023mvu},
\begin{align}
  \mathcal W^{(0)}={}&\int_{-i\infty}^{i\infty}\frac{\dd s_1\,\dd s_2}{(4\pi i)^2}\,\frac{u^{\frac{s_1}2+\frac83}v^{\frac{s_2}2-\frac43}}{(x_{12}^2)^4(x_{34}^2)^4}
  \nn\\
  &\times\Gamma^2\Big(\frac43-\frac{s_1}2\Big)\Gamma^2\Big(\frac43-\frac{s_2}2\Big)\Gamma^2\Big(\frac43-\frac{s_3}2\Big)\mathcal M_{\mathcal W^{(0)}}(s_1,s_2),\qquad s_1+s_2+s_3=0,
  \nn\\
  &\delta_{12}=\delta_{34}=\frac43-\frac{s_1}2,\quad\delta_{14}=\delta_{23}=\frac43-\frac{s_2}2,\quad\delta_{13}=\delta_{24}=\frac43-\frac{s_3}2.
  \label{eqn:MBmellin}
\end{align}
Therefore, to $\mathcal W^{(0)}$ corresponds the Mellin amplitude
\begin{align}
  \mathcal M_{\mathcal W^{(0)}}(s_1,s_2)=\frac{g_s^2\pi^2}{288R^6}\int_{\mathbb C}\frac{\dd^2z}{\pi}\int_0^\infty\frac{\dd\zeta}{\zeta^3}\,e^{-\zeta}\,\mathcal P\big(z;R^{-2}\partial_{\ell_{ij}}\big)\prod_{i<j}\ell_{ij}^{-\delta_{ij}}.
  \label{eqn:MBmellinEll}
\end{align}
Since $\mathcal P$ is a polynomial in the $\widehat S^{(0)}_{ij}$, we can simply use that
\begin{align}
  \prod_{i<j}\big(\!-R^{-2}\partial_{\ell_{ij}}\big)^{m_{ij}}\prod_{k<l}\ell_{kl}^{-\delta_{kl}}=\prod_{i<j}\frac{(\delta_{ij})_{m_{ij}}}{(R^2\ell_{ij})^{m_{ij}}}\prod_{k<l}\ell_{kl}^{-\delta_{kl}},
  \label{eqn:MBpochhammer}
\end{align}
to write
\begin{align}
  \mathcal M_{\mathcal W^{(0)}}(s_1,s_2)=\frac{g_s^2\pi^2}{288R^6}\bigg(\int_{\mathbb C}\frac{\dd^2z}{\pi}\int_0^\infty\frac{\dd\zeta}{\zeta^3}\,e^{-\zeta}\,\mathcal P\Big(z;-\frac{\delta_{ij}}{R^2\ell_{ij}}\Big)\prod_{i<j}\ell_{ij}^{-\delta_{ij}}+\cO\big(R^{-2}\big)\bigg).
\end{align}

Our $\zeta$ integral is already a Borel-like transform, so we just need to write everything in terms of
\begin{align}
  \tilde S_{ij}=-\frac{\zeta}{R^2}\Big(\delta_{ij}-\frac43\Big)
  \label{eqn:MBborelVariables}
\end{align}
and keep the leading order in large $R$. The $\mathcal P$ terms are the simplest since
\begin{align}
  -\frac{\delta_{12}}{R^2\ell_{12}}=\frac{\tilde S_{12}-\frac43\frac{\zeta}{R^2}}{1-\frac{\zeta}{R^2}\log|z|^2}=\tilde S_{12}+\cO\big(R^{-2}\big).
\end{align}
Analogous expressions hold for other $(ij)$ pairs and so the $\mathcal P$ terms contribute as
\begin{align}
  \mathcal P(z;\tilde S_{ij}).
\end{align}
Now, doing the same for the $\ell_{ij}$ product gives
\begin{align}
  \prod_{k<l}\ell_{kl}^{-\delta_{kl}}={}&\Big(\frac1\zeta-\frac1{R^2}\log|z|^2\Big)^{-\frac43+\frac{R^2}{\zeta}\tilde S_{12}}\times\cdots
  \nn\\
  ={}&\zeta^{\delta_{12}}\Big(1-\frac{\zeta}{R^2}\log|z|^2\Big)^{-\frac43+\frac{R^2}{\zeta}\tilde S_{12}}\times\cdots
  \nn\\
  ={}&\zeta^{\sum_{k<l}\delta_{kl}}\,|z|^{-2\tilde S_{12}}|1-z|^{-2\tilde S_{23}}\bigg(1+\cO\big(R^{-2}\big)\bigg)
  \nn\\
  ={}&\zeta^8\,|z|^{-2\tilde S_{12}}|1-z|^{-2\tilde S_{23}}\bigg(1+\cO\big(R^{-2}\big)\bigg),
  \label{eqn:MBellProduct}
\end{align}
where we used that
\begin{align}
  \left(1-a\epsilon\right)^{b/\epsilon}=e^{-ab}+\cO(\epsilon)
\end{align}
and the Mellin constraints give $\sum_{k<l}\delta_{kl}=8$. All in all, this allows us to write
\begin{align}
  \mathcal M_{\mathcal W^{(0)}}(s_1,s_2)={}&\frac{g_s^2\pi^2}{288R^6}\bigg(\int_0^\infty\dd\zeta\,\zeta^5e^{-\zeta}\int_{\mathbb C}\frac{\dd^2z}{\pi}\,|z|^{-2\tilde S_{12}}|1-z|^{-2\tilde S_{23}}\,\mathcal P(z;\tilde S_{ij})+\cO\big(R^{-2}\big)\bigg),
  \nn\\
  \tilde S_{ij}={}&-\frac{\zeta}{R^2}\Big(\delta_{ij}-\frac43\Big),
  \label{eqn:MBleadingMap}
\end{align}
where we dropped subleading terms in large $R$. Then, the leading order Borel transform of our Mellin amplitude is
\begin{align}
  A_{\cO}^{(0)}(\tilde S_{ij})=\int_{\mathbb C}\frac{\dd^2z}{\pi}\,|z|^{-2\tilde S_{12}}|1-z|^{-2\tilde S_{23}}\,\mathcal P(z;\tilde S_{ij}),
\end{align}
which is in accordance with Penedones' flat-space limit.

\paragraph{Leading map of $\mathcal W^{(1)}$.}
This is the easiest part of the computation, where we just recycle the leading order bulk-to-boundary map by inputting the $z$-integrand of $\mathcal W^{(1)}$
\begin{align}
  \mathcal M^{(0)}_{\mathcal W^{(1)}}(s_1,s_2)=\frac{g_s^2\pi^2}{288R^6}\,\frac1{R^2}\int_0^\infty\dd\zeta\,\zeta^5e^{-\zeta}\int_{\mathbb C}\frac{\dd^2z}{\pi}\,\frac{|z|^{-2\tilde S_{12}}|1-z|^{-2\tilde S_{23}}}{|z|^2|1-z|^2}\,\mathcal V(z;\tilde S_{ij}).
  \label{eqn:MBnearFlat}
\end{align}

\paragraph{Sub-leading map of $\mathcal W^{(0)}$.}
This is a bit more subtle, so let us proceed cautiously. Expanding $\widehat S_{ij}$ of \eqref{eqn:introDefs} around $\widehat S^{(0)}_{ij}$, $\mathcal W^{(0)}$ becomes
\begin{align}
  \mathcal W^{(0)}={}&\frac{g_s^2}{144R^{11}}\int_{AdS_5}\dd\vol(Y)\prod_{a=1}^4\int_0^\infty\dd t_a\,t_a^3\,e^{2Q\cdot Y/R}\bigg[1+\frac1{2R^2}\sum_{i<j}\frac{2t_iP_i\cdot Y}{R}\,\frac{2t_jP_j\cdot Y}{R}\,\frac{\partial}{\partial \widehat S^{(0)}_{ij}}\bigg]
  \nn\\
  &\times\int_{\mathbb C}\frac{\dd^2z}{\pi}\,|z|^{-2\widehat S^{(0)}_{12}}|1-z|^{-2\widehat S^{(0)}_{23}}\,\mathcal P(z;\widehat S^{(0)}_{kl})
\end{align}
where we will only keep terms up to $\cO(R^{-2})$. A new feature is that we have $Y$ insertions in the AdS$_5$ integration. To deal with them, we use
\begin{align}
  \partial_{t_a}e^{2Q\cdot Y/R}=\frac{2P_a\cdot Y}{R}\,e^{2Q\cdot Y/R},
\end{align}
to get
\begin{align}
  \mathcal W^{(0)}={}&\frac{g_s^2}{144R^{11}}\int_{AdS_5}\dd\vol(Y)\prod_{a=1}^4\int_0^\infty\dd t_a\,t_a^3\bigg[e^{2Q\cdot Y/R}+\frac1{2R^2}\sum_{i<j}\big(t_it_j\,\partial_{t_i}\partial_{t_j}e^{2Q\cdot Y/R}\big)\frac{\partial}{\partial \widehat S^{(0)}_{ij}}\bigg]
  \nn\\
  &\times\int_{\mathbb C}\frac{\dd^2z}{\pi}\,|z|^{-2\widehat S^{(0)}_{12}}|1-z|^{-2\widehat S^{(0)}_{23}}\,\mathcal P(z;\widehat S^{(0)}_{kl}).
\end{align}
We can now do the AdS integrals with \eqref{eqn:MBadsInt}, which give
\begin{align}
  \mathcal W^{(0)}={}&\frac{g_s^2\pi^2}{144R^6}\int_0^\infty\frac{\dd\zeta}{\zeta^3}\,e^{-\zeta}\prod_{a=1}^4\int_0^\infty\dd t_a\,t_a^3\bigg[e^{\frac{R^2}\zeta\sum_{k<l}\widehat S^{(0)}_{kl}}
  \nn\\
  &+\frac1{2R^2}\sum_{i<j}\big(t_it_j\,\partial_{t_i}\partial_{t_j}e^{\frac{R^2}\zeta\sum_{k<l}\widehat S^{(0)}_{kl}}\big)\frac{\partial}{\partial \widehat S^{(0)}_{ij}}\bigg]
  \nn\\
  &\times\int_{\mathbb C}\frac{\dd^2z}{\pi}\,|z|^{-2\widehat S^{(0)}_{12}}|1-z|^{-2\widehat S^{(0)}_{23}}\,\mathcal P(z;\widehat S^{(0)}_{kl}).
\end{align}
Integrating by parts in $t$
\begin{align}
  \mathcal W^{(0)}={}&\frac{g_s^2\pi^2}{144R^6}\int_0^\infty\frac{\dd\zeta}{\zeta^3}\,e^{-\zeta}\prod_{a=1}^4\int_0^\infty\dd t_a\,t_a^3\,e^{\frac{R^2}\zeta\sum_{k<l}\widehat S^{(0)}_{kl}}\bigg[1
  \nn\\
  &+\frac1{2R^2}\sum_{i<j}\big(4+D_i\big)\big(4+D_j\big)\frac{\partial}{\partial \widehat S^{(0)}_{ij}}\bigg]
  \nn\\
  &\times\int_{\mathbb C}\frac{\dd^2z}{\pi}\,|z|^{-2\widehat S^{(0)}_{12}}|1-z|^{-2\widehat S^{(0)}_{23}}\,\mathcal P(z;\widehat S^{(0)}_{kl}),\qquad D_i=\sum_{k\neq i}\widehat S^{(0)}_{ik}\frac{\partial}{\partial \widehat S^{(0)}_{ik}}.
  \label{eqn:MBalmostThere}
\end{align}
Each term of \eqref{eqn:MBalmostThere} now goes through the flat-space steps. For the second term the leading map suffices, with $\widehat S^{(0)}_{kl}\frac{\partial}{\partial \widehat S^{(0)}_{kl}}\to \tilde S_{kl}\frac{\partial}{\partial \tilde S_{kl}}$ and $\frac{\partial}{\partial \widehat S^{(0)}_{ij}}\to\frac{\partial}{\partial \tilde S_{ij}}$. In the first term we keep the $\cO(R^{-2})$ terms of \eqref{eqn:MBpochhammer}, of $-\frac{\delta_{ij}}{R^2\ell_{ij}}$ and of \eqref{eqn:MBellProduct},
\begin{align}
  \mathcal P\big(z;R^{-2}\partial_{\ell_{ij}}\big)\prod_{k<l}\ell_{kl}^{-\delta_{kl}}={}&\zeta^8\bigg[1-\frac{\zeta}{R^2}\sum_{i<j}\Big(\frac12\tilde S_{ij}\frac{\partial^2}{\partial \tilde S_{ij}^2}+\frac43\frac{\partial}{\partial \tilde S_{ij}}\Big)\bigg]
  \nn\\
  &\times|z|^{-2\tilde S_{12}}|1-z|^{-2\tilde S_{23}}\,\mathcal P(z;\tilde S_{ij})+\cO\big(R^{-4}\big).
\end{align}
The extra power of $\zeta$ is removed by integrating by parts,
\begin{align}
  \int_0^\infty\dd\zeta\,\zeta^5e^{-\zeta}\,\zeta\,h(\tilde S_{ij})=\int_0^\infty\dd\zeta\,\zeta^5e^{-\zeta}\bigg(6+\sum_{i<j}\tilde S_{ij}\frac{\partial}{\partial \tilde S_{ij}}\bigg)h(\tilde S_{ij}).
\end{align}
All in all, the subleading map of $\mathcal W^{(0)}$ is
\begin{align}
  \mathcal M^{(1)}_{\mathcal W^{(0)}}(s_1,s_2)={}&\frac{g_s^2\pi^2}{288R^6}\,\frac1{R^2}\int_0^\infty\dd\zeta\,\zeta^5e^{-\zeta}\int_{\mathbb C}\frac{\dd^2z}{\pi}
  \nn\\
  &\times\bigg[-\bigg(6+\sum_{k<l}\tilde S_{kl}\frac{\partial}{\partial \tilde S_{kl}}\bigg)\sum_{i<j}\Big(\frac12\tilde S_{ij}\frac{\partial^2}{\partial \tilde S_{ij}^2}+\frac43\frac{\partial}{\partial \tilde S_{ij}}\Big)
  \nn\\
  &\qquad+\frac12\sum_{i<j}\big(4+D_i\big)\big(4+D_j\big)\frac{\partial}{\partial \tilde S_{ij}}\bigg]|z|^{-2\tilde S_{12}}|1-z|^{-2\tilde S_{23}}\,\mathcal P(z;\tilde S_{ij}),
  \label{eqn:MBsubMap}
\end{align}
where now $D_i=\sum_{k\neq i}\tilde S_{ik}\frac{\partial}{\partial \tilde S_{ik}}$.
Acting on the $z$-integrand of $\mathcal W^{(0)}$, and writing the result under the $z$ integral in the basis of \eqref{eqn:resultCentreOff}, we find, with $S=\tilde S_{12}=\tilde S_{34}$, $T=\tilde S_{23}=\tilde S_{14}$ and $U=\tilde S_{13}=\tilde S_{24}=-S-T$,
\begin{align}
  \mathcal M^{(1)}_{\mathcal W^{(0)}}(s_1,s_2)={}&\frac{g_s^2\pi^2}{288R^6}\,\frac1{R^2}\int_0^\infty\dd\zeta\,\zeta^5e^{-\zeta}\int_{\mathbb C}\frac{\dd^2z}{\pi}\,\frac{|z|^{-2S}|1-z|^{-2T}}{|z|^2|1-z|^2}\bigg[
  \nn\\
  &-\frac{32S\big(7S^4+17S^3T+21S^2T^2+8ST^3+4T^4\big)}{3U^2}\,\cL_{00}
  \nn\\
  &-\frac{16\big(37S^5+76S^4T+46S^3T^2-31S^2T^3-88ST^4-22T^5\big)}{3U^3}\,\cL_0
  \nn\\
  &-\frac{32\big(7S^4+11S^3T+15S^2T^2+11ST^3+7T^4\big)}{3U}\,\cL_{01}
  \nn\\
  &+\frac{8\big(8S^4+127S^3T+12S^2T^2+127ST^3+8T^4\big)}{3U^3}+\big(S\leftrightarrow T,\;z\to1-z\big)\bigg].
  \label{eqn:MBsubMapExplicit}
\end{align}
Adding \eqref{eqn:MBnearFlat} and \eqref{eqn:MBsubMapExplicit}, and comparing with \eqref{eqn:MBpenedones}, the leading and subleading Penedones transforms of the axion correlator are
\begin{align}
  A_{\cO}^{(0)}(S,T)={}&\int_{\mathbb C}\frac{\dd^2z}{\pi}\,\frac{8\,|z|^{-2S}|1-z|^{-2T}}{|z|^2|1-z|^2}
  \nn\\
  &\times\Big[S^2\big(|z|^2+3|2-z|^2\big)+U^2\big(1+3|1-2z|^2\big)+T^2\big(|1-z|^2+3|1+z|^2\big)\Big],
  \nn\\
  A_{\cO}^{(1)}(S,T)={}&\int_{\mathbb C}\frac{\dd^2z}{\pi}\,\frac{|z|^{-2S}|1-z|^{-2T}}{|z|^2|1-z|^2}\bigg[
  \nn\\
  &\frac{64\big(S^2+ST+T^2\big)^2}{U^2}\Big(S^2\cL_{000}+T^2\cL_{111}-S^2\cL_{001}-T^2\cL_{011}
  \nn\\
  &\qquad+SU\,\cL_{010}+TU\,\cL_{101}+2S^2\zeta(3)\Big)
  \nn\\
  &+\frac{64S\big(11S^5+24S^4T+31S^3T^2+34S^2T^3+21ST^4+8T^5\big)}{3U^3}\,\cL_{00}
  \nn\\
  &+\frac{64T\big(8S^5+21S^4T+34S^3T^2+31S^2T^3+24ST^4+11T^5\big)}{3U^3}\,\cL_{11}
  \nn\\
  &-\frac{64\big(19S^6+76S^5T+158S^4T^2+208S^3T^3+158S^2T^4+76ST^5+19T^6\big)}{3U^3}\,\cL_{01}
  \nn\\
  &-\frac{64\big(13S^5+4S^4T-53S^3T^2-64S^2T^3-55ST^4-13T^5\big)}{3U^3}\,\cL_0
  \nn\\
  &+\frac{64\big(13S^5+55S^4T+64S^3T^2+53S^2T^3-4ST^4-13T^5\big)}{3U^3}\,\cL_1
  \nn\\
  &+\frac{64\big(5S^4+25S^3T-33S^2T^2+25ST^3+5T^4\big)}{3U^3}\bigg],
  \label{eqn:AOresult}
\end{align}
with $U=-S-T$.

\subsection{Match with the bootstrap}\label{app:bootstrapMatch}
In \cite{Alday:2022uxp,Alday:2022xwz,Alday:2023jdk,Alday:2023mvu} the subleading Penedones transform corresponding to the reduced four-point correlator $H(u,v)$ of $20^\prime$ operators was bootstrapped. Fortunately, the operators dual to our axions are in the same superconformal multiplet as the $20^\prime$s and their four-point functions can be written in terms of the same reduced correlator $H(u,v)$ as \cite{Drummond:2006by}
\begin{align}
  \big\langle\cO(P_1)\cdots\cO(P_4)\big\rangle={}&\frac{2\pi^2g_s^2}{9R^8\,(x_{13}^2)^4(x_{24}^2)^4}\Big[\Phi(u,v)+u^{-4}\,\Phi\Big(\frac1u,\frac vu\Big)+v^{-4}\,\Phi\Big(\frac uv,\frac1v\Big)\Big],
  \nn\\
  \Phi(u,v)={}&\mathbb D^2u^2v^2\,\mathbb D^2\big[u^{-2}H(u,v)\big],
  \nn\\
  \mathbb D={}&u\,\partial_u^2+v\,\partial_v^2+(u+v-1)\,\partial_u\partial_v+2\,\partial_u+2\,\partial_v=\frac1{x-\bar x}\,\partial_x\partial_{\bar x}\,(x-\bar x),
  \label{eqn:axionFromH}
\end{align}
with $u=x\bar x$ and $v=(1-x)(1-\bar x)$.

They also have an associated Mellin amplitude defined through
\begin{align}
  H(u,v)={}&\int_{-i\infty}^{i\infty}\frac{\dd s_1\,\dd s_2}{(4\pi i)^2}\,u^{\frac{s_1}2+\frac23}v^{\frac{s_2}2-\frac43}\,\Gamma^2\Big(\frac43-\frac{s_1}2\Big)\Gamma^2\Big(\frac43-\frac{s_2}2\Big)\Gamma^2\Big(\frac43-\frac{s_3}2\Big)\mathcal M_H(s_1,s_2).
  \label{eqn:HMellin}
\end{align}
The relation \eqref{eqn:axionFromH} can then be mapped to a relation between Mellin amplitudes given by
\begin{align}
  \mathcal M(s_1,s_2)={}&\frac{2\pi^2g_s^2}{9R^8}\Big[\mathcal M_\Phi(s_1,s_2)+\mathcal M_\Phi(s_3,s_2)+\mathcal M_\Phi(s_1,s_3)\Big],\qquad\mathcal M_\Phi=\hat{\mathbb D}^2\,\hat U^2\hat V^2\,\hat{\mathbb D}^2\,\mathcal M_H,
  \nn\\
  \big(\hat{\mathbb D}f\big)(s_1,s_2)={}&-\frac{\big(s_3+\frac43\big)\big(s_3-\frac83\big)^2}{4}\bigg[\frac{f(s_1+2,s_2)}{s_1-\frac23}+\frac{f(s_1,s_2+2)}{s_2-\frac23}\bigg]
  \nn\\
  &-\frac{\big(s_3-\frac83\big)^2\big(s_3-\frac{14}3\big)^2}{4\big(s_1-\frac23\big)\big(s_2-\frac23\big)}\,f(s_1+2,s_2+2),
  \nn\\
  \big(\hat Uf\big)(s_1,s_2)={}&\frac{\big(s_1-\frac83\big)^2}{\big(s_3-\frac23\big)^2}\,f(s_1-2,s_2),\qquad\big(\hat Vf\big)(s_1,s_2)=\frac{\big(s_2-\frac83\big)^2}{\big(s_3-\frac23\big)^2}\,f(s_1,s_2-2),
  \label{eqn:MellinFromH}
\end{align}
where $s_3=-s_1-s_2$ in each line, $\hat{\mathbb D}$, $\hat U$ and $\hat V$ being the Mellin-space images of $\mathbb D$ and of the multiplications by $u$ and $v$.

Most importantly, (\ref{eqn:MellinFromH}) can be easily studied in the limit of large Mellin variables and induces a simple relation between our Borel space expressions and the reduced $20^\prime$ Penedones transform. Taking advantage of crossing symmetry, the relation can be neatly written as 
\begin{align}
  A_{\cO}(S,T)={}&\Big[\hat Q^{(0)}+\frac1{2R^2}\,\hat Q^{(1)}+\cO\big(R^{-4}\big)\Big]A_H(S,T),
  \nn\\
  A_{\cO}^{(0)}={}&\hat Q^{(0)}A_H^{(0)},\qquad A_{\cO}^{(1)}=\hat Q^{(0)}A_H^{(1)}+\frac12\,\hat Q^{(1)}A_H^{(0)},
  \nn\\
  \hat Q^{(0)}={}&64\,\sigma_2^2,
  \nn\\
  \hat Q^{(1)}={}&-\frac{128}{3\,\sigma_3}\Big[\sigma_3^2\big(99+165\theta_2+48\theta_2^2+72\theta_3+63\theta_2\theta_3+27\theta_3^2\big)
  \nn\\
  &\qquad+\sigma_2^3\,\theta_3\big(32+12\theta_2+12\theta_3\big)\Big],
  \label{eqn:QBorel}
\end{align}
with $\sigma_2=S^2+ST+T^2$, $\sigma_3=-ST(S+T)$ and $\theta_k=\sigma_k\partial_{\sigma_k}$ acting on $A_H$ written as a function of $\sigma_2$ and $\sigma_3$. Since $\hat{Q}^{(0)}$ acts by multiplication, $A^{(1)}_H$ follows from our results for $A_{\mathcal{O}}^{(0)}$ and $A_{\mathcal{O}}^{(1)}$ through
\begin{align}
  A_H^{(1)}=(\hat{Q}^{(0)})^{-1}\cdot\left[A^{(1)}_{\mathcal{O}}-\frac{1}{2}\hat{Q}^{(1)}(\hat{Q}^{(0)})^{-1}A_{\mathcal{O}}^{(0)}\right].
\end{align}
Plugging \eqref{eqn:AOresult} then yields the Virasoro--Shapiro amplitude
\begin{align}
  A_H^{(0)}(S,T)=\frac1{U^2}\int_{\mathbb C}\frac{\dd^2z}{\pi}\,\frac{|z|^{-2S}|1-z|^{-2T}}{|z|^2|1-z|^2},
\end{align}
and our first-principles prediction for the full subleading Penedones transform of the reduced $20^\prime$ correlator,
\begin{align}
  A_H^{(1)}(S,T)={}&\int_{\mathbb C}\frac{\dd^2z}{\pi}\,\frac{|z|^{-2S}|1-z|^{-2T}}{|z|^2|1-z|^2}\bigg[\frac1{U^2}\Big(S^2\cL_{000}+T^2\cL_{111}-S^2\cL_{001}-T^2\cL_{011}
  \nn\\
  &\qquad+SU\,\cL_{010}+TU\,\cL_{101}+2S^2\zeta(3)\Big)
  \nn\\
  &+\frac{S(5S+8T)}{3U^3}\,\cL_{00}+\frac{T(8S+5T)}{3U^3}\,\cL_{11}-\frac{7S^2+20ST+7T^2}{3U^3}\,\cL_{01}
  \nn\\
  &+\frac{3S-7T}{3U^3}\,\cL_0-\frac{7S-3T}{3U^3}\,\cL_1-\frac3{U^3}\bigg].
  \label{eqn:AHprediction}
\end{align}

Now, the result in \cite{Alday:2023jdk,Alday:2023mvu} is written in a manifestly crossing-symmetric manner as
\begin{align}
  A_H^{(1)}(S,T)={}&\int_{\mathbb C}\frac{\dd^2z}{\pi}\,\frac{|z|^{-2S}|1-z|^{-2T}}{|z|^2|1-z|^2}
  \nn\\
  &\times\Big[G(S,T,z)+|z|^2\,G\Big(U,T,\frac1z\Big)+|1-z|^2\,G\Big(S,U,\frac z{z-1}\Big)\Big],
  \label{eqn:AHSthree}
\end{align}
with 
\begin{align}
  G(S,T,z)={}&\frac{2S}{3U}\,\cL_{000}(z)+\frac{2T}{3U}\,\cL_{111}(z)+\frac{S+5T}{6U}\,\cL_{010}(z)+\frac{T+5S}{6U}\,\cL_{101}(z)
  \nn\\
  &-\frac{2(S-T)}{3U}\,\cL_{001}(z)+\frac{2(S-T)}{3U}\,\cL_{110}(z).
  \label{eqn:AHSG}
\end{align}
To compare with (\ref{eqn:AHprediction}), we need to write all svMPLs in $\frac1z$ and $\frac{z}{z-1}$ in terms of functions at $z$. This can be easily performed with \texttt{PolyLogTools} and gives
\begin{align}
  G\Big(U,T,\frac1z\Big)={}&\frac53\,\cL_{000}(z)-\frac{S-8T}{6S}\,\cL_{001}(z)-\frac56\,\cL_{010}(z)-\frac{2T}{3S}\,\cL_{011}(z)
  \nn\\
  &-\frac{9S+8T}{6S}\,\cL_{100}(z)+\frac56\,\cL_{101}(z)-\frac{2U}{3S}\,\cL_{110}(z)+\frac{2T}{3S}\,\cL_{111}(z)+2\zeta(3),
  \nn\\
  G\Big(S,U,\frac z{z-1}\Big)={}&\frac{2S}{3T}\,\cL_{000}(z)-\frac{2U}{3T}\,\cL_{001}(z)+\frac56\,\cL_{010}(z)-\frac{8S+9T}{6T}\,\cL_{011}(z)
  \nn\\
  &-\frac{2S}{3T}\,\cL_{100}(z)-\frac56\,\cL_{101}(z)+\frac{8S-T}{6T}\,\cL_{110}(z)+\frac53\,\cL_{111}(z).
  \label{eqn:AHScrossedG}
\end{align}
Moreover, we integrate by parts to bring all integrands to the same Parke--Taylor basis \cite{Alday:2025bjp,Nocchi:2026yms}, as described in appendix~\ref{app:IBPred}, and use that $\cL_w(\bar z)=\cL_{\tilde w}(z)$ for the words of length at most three appearing here, with $\tilde w$ the reversed word, so that $\cL_w$ and $\cL_{\tilde w}$ give the same integral against the measure. This introduces many svMPLs of lower transcendentality, and keeping track of all of them gives a match with (\ref{eqn:AHprediction}).
\subsection{Details of the conformal block expansion}\label{app:blocksDetails}

\subsubsection{Multiplets and conformal blocks}\label{app:blocksReduced}

Only long multiplets of even spin whose superconformal primary is an $SU(4)_R$ singlet contribute to the reduced correlator $H$ \cite{Beem:2013qxa}. The conformal blocks in \eqref{eqn:blocksT} are those of the four-dimensional conformal group for equal external dimensions \cite{Dolan:2000ut},
\ie\label{eqn:blocksG}
g_{\Delta,\ell}(x,\bar x)={}&\frac{x\bar x}{x-\bar x}\Big[k_{\Delta+\ell}(x)\,k_{\Delta-\ell-2}(\bar x)-k_{\Delta-\ell-2}(x)\,k_{\Delta+\ell}(\bar x)\Big],\\
k_\beta(x)={}&x^{\beta/2}\,{}_2F_1\Big(\frac\beta2,\frac\beta2;\beta;x\Big),
\fe
with $u=x\bar x$ and $v=(1-x)(1-\bar x)$ as in \eqref{eqn:axionFromH}. They are normalized as $g_{\Delta,\ell}=x^{(\Delta+\ell)/2}\bar x^{(\Delta-\ell)/2}(1+\dots)$ for $\bar x\ll x\ll1$, as in \cite{Alday:2022uxp}.

\subsubsection{Integral representation, Ward identity and normalization}\label{app:blocksIntegral}

Like the reduced correlator \eqref{eqn:Hintegrand}, the axion correlator \eqref{eqn:introResult} is
\ie\label{eqn:blocksRep}
\langle\cO(P_1)\cdots\cO(P_4)\rangle=\frac{4g_s^2}{9R^{11}}\,\cD[\cI],
\fe
with $\frac16\int\dd t\,t^3e^{2tP\cdot Y/R}=(-2P\cdot Y/R)^{-4}$ the bulk-boundary propagator of a dimension-four operator. On the contact diagrams of polynomial integrands, derivatives with respect to the $P_{ij}$ act on $\cI$ and $\tilde\cI$ as differential operators in $\wS_{12}$ and $\wS_{23}$, so the Ward identity \eqref{eqn:axionFromH} becomes a differential relation between the integrands, which we apply to all integrands. Expanded in $R^{-2}$ at fixed $\wS_{ij}$, it reads, to the order needed,
\ie\label{eqn:wardMap}
\cI=K\tilde\cI+R^{-2}W\tilde\cI^{(0)}+O(R^{-4}),\qquad K=\big(\wS_{12}^2+\wS_{12}\wS_{23}+\wS_{23}^2\big)^2,
\fe
with $\tilde\cI=\tilde\cI^{(0)}+R^{-2}\tilde\cI^{(1)}+O(R^{-4})$, similarly for $\cI$, and $W$ the differential operator \eqref{eqn:wardZ}. We normalize the integrands such that \eqref{eqn:wardMap} holds as written, which fixes the ratio of the constants in \eqref{eqn:blocksRep} and \eqref{eqn:Hintegrand} through the prefactor of the Ward identity \eqref{eqn:axionFromH}, and such that $\tilde\cI^{(0)}$ takes the form \eqref{eqn:blocksFlat}.

Under the integral $\cD$ \eqref{eqn:Hintegrand}, writing each factor $2t_kP_k\cdot Y/R$ as $t_k\partial_{t_k}$ acting on $e^{2t_kP_k\cdot Y/R}$, integration by parts in $t_k$ replaces the factor by $-(4+D_k)$, with $D_k=\sum_{j\neq k}\wS_{kj}\partial_{kj}$ and $\partial_{ij}=\partial/\partial\wS_{ij}$, since $\wS_{kj}$ is proportional to $t_k$. Green's identity on $AdS_5$ between $e^{2t_iP_i\cdot Y/R}$ and the other three exponentials, with $\nabla^2e^{k\cdot Y}=\big(k^2+(k\cdot Y)^2/R^2+5\,k\cdot Y/R^2\big)e^{k\cdot Y}$ and $\nabla_a\nabla_b(P_k\cdot Y)=(P_k\cdot Y)\,g_{ab}/R^2$ and $\wS_{kl}=\frac{2t_kt_l}{R^2}\nabla(P_k\cdot Y)\cdot\nabla(P_l\cdot Y)$, gives for each $i$
\ie\label{eqn:blocksMomentum}
\sum_{j\neq i}\wS_{ij}\,f\simeq\frac1{2R^2}\Big[\sum_{k<l}\big((4+D_k)\wS_{il}+(4+D_l)\wS_{ik}\big)\partial_{kl}-(4+D_i)D_i\Big]f,\qquad\wS_{ii}=0,
\fe
where $\simeq$ is equality under $\cD$, with each operator acting on everything to its right. The boundary term has the form \eqref{eqn:Wgeneral} and vanishes for $f$ regular at $\wS_{ij}=0$, so we apply \eqref{eqn:blocksMomentum} after subtracting the poles at $\wS_{ij}=0$, which do not affect the poles at $\wS_{12}=n\geq1$. The relations \eqref{eqn:blocksMomentum} eliminate $\wS_{13}$, $\wS_{14}$, $\wS_{24}$ and $\wS_{34}$ order by order in $R^{-2}$, at leading order through $\wS_{34}=\wS_{12}$, $\wS_{14}=\wS_{23}$ and $\wS_{13}=\wS_{24}=-\wS_{12}-\wS_{23}$. The operator $W$ in the Ward identity \eqref{eqn:wardMap} is
\ie\label{eqn:wardZ}
W={}&-\wS_{12}^5\partial_{12}^2+\big(-4\wS_{12}^4+13\wS_{12}^3\wS_{23}+21\wS_{12}^2\wS_{23}^2+16\wS_{12}\wS_{23}^3+8\wS_{23}^4\big)\partial_{12}+(12\leftrightarrow23)\\
&+(\wS_{12}+\wS_{23})\big(2\wS_{12}^4+3\wS_{12}^3\wS_{23}+7\wS_{12}^2\wS_{23}^2+3\wS_{12}\wS_{23}^3+2\wS_{23}^4\big)\partial_{12}\partial_{23}\\
&+27\wS_{12}\wS_{23}(\wS_{12}+\wS_{23}).
\fe
With the four operators $\mathbb D$ contributing $R^8$ at leading order, \eqref{eqn:axionFromH} reduces to \eqref{eqn:wardMap} when the constant in \eqref{eqn:blocksRep} is $4\pi^2g_s^2/9$ times that in \eqref{eqn:Hintegrand}. In the normalization of \eqref{eqn:Hintegrand}, the leading term of \eqref{eqn:reducedCorrelatorExpression} is
\ie\label{eqn:blocksFlat}
\tilde\cI^{(0)}=A^{(0)}(\wS_{12},\wS_{23})=-\frac{\Gamma(-\wS_{12})\,\Gamma(-\wS_{23})\,\Gamma(\wS_{12}+\wS_{23})}{\Gamma(1+\wS_{12})\,\Gamma(1+\wS_{23})\,\Gamma(1-\wS_{12}-\wS_{23})}.
\fe
In \eqref{eqn:introResult} the worldsheet integral depends on the six $\widehat{S}_{ij}$, and reducing it with \eqref{eqn:blocksMomentum} gives $\cI$. At order $R^{-2}$, $\cI$ collects the term of order $R^{-2}$ in \eqref{eqn:introResult} and the terms from reducing the leading integrand. At leading order the worldsheet integral in \eqref{eqn:introResult}, reduced to $\wS_{12}$ and $\wS_{23}$, is $2\pi K$ times \eqref{eqn:blocksFlat}, which fixes the constants in \eqref{eqn:blocksRep} and \eqref{eqn:Hintegrand}.

\subsubsection{Casimir operator, exchanges and OPE coefficients}\label{app:blocksCasimir}

The quadratic Casimir \eqref{eqn:CasimirTS} acting on points 1 and 2 satisfies $C_{12}\,g_{\Delta,\ell}=C_{\Delta,\ell}\,g_{\Delta,\ell}$ \cite{Dolan:2003hv}. On the integrand of \eqref{eqn:Hintegrand} it acts through the chain rule in $P_1\cdot P_2$ and the $P_i\cdot V$ with $V\in\{Y,P_3,P_4\}$. Replacing each factor $2t_kP_k\cdot Y/R$ by $-(4+D_k)$ as in appendix~\ref{app:blocksIntegral} and reducing with \eqref{eqn:blocksMomentum} gives \eqref{SOperatorActionOnD}, and hence the expansion of $\hat C$ in section~\ref{sec:blocks}. To this order, \eqref{eqn:exchangeZ} is, on polynomials in $\wS_{23}$, a system of linear ordinary differential equations in $\wS_{12}$ whose second-derivative coefficient $-2\wS_{12}^2$ vanishes only at $\wS_{12}=0$. Its solutions are therefore analytic at $\wS_{12}=n$, and they differ from that of \eqref{eqn:exchangeBlocks} by solutions of the homogeneous equation, which behave near $\wS_{12}=0$ as powers of $\wS_{12}$ with exponents of order $R$ and so do not enter the expansion in $R^{-2}$.

The integrand $\tilde\cI_{\Delta,\ell}$ \eqref{eqn:exchangeZ} describes the exchange of a field of spin $\ell$ and dimension $\Delta$ between two pairs of dimension-four scalars, normalized by $Q_{\Delta,\ell}$ \cite{Costa:2014kfa}. Its squared OPE coefficient $C^2_{\tau,\ell}$ in \eqref{eqn:exchangeBlocks} is a product of two three-point integrals \cite{Freedman:1998tz,Costa:2014kfa},
\ie\label{eqn:blocksBeta}
C^2_{\tau,\ell}={}&-\frac{\pi^2}{8R^{6+2\ell}}\,[Q_{\Delta,\ell}]_\ell\,\beta_\ell(\Delta),\\
\beta_\ell(\Delta)={}&\frac{(\Delta+\ell-1)\,\Gamma\big(\frac{\Delta+\ell}2+2\big)^2\,\Gamma\big(\frac{\Delta+\ell}2\big)^4}{\Gamma(\Delta+\ell)^2\,\Gamma\big(\frac{\Delta-\ell}2-3\big)^2\,\sin^2\frac{\pi(\Delta-\ell)}2},
\fe
where the prefactor $-\pi^2/(8R^{6+2\ell})$ is the constant $1/(\pi^2R^{11})$ of \eqref{eqn:Hintegrand} times the normalization $-\pi^4R^{5-2\ell}/8$ of the exchange integrals, which holds in the $\wS_{ij}$ since their parts depending on $Y$ change $Q_{\Delta,\ell}$ only by terms of lower degree in $\wS_{23}$. With the expansion of $Q_{\Delta,\ell}$ below \eqref{eqn:blocksEigen}, expanding the Gamma functions in $\beta_\ell(\Delta)$ by Stirling's formula at $\Delta-2=2\sqrt n\,R+\tau_2R^{-1}+O(R^{-2})$, inserting this into \eqref{eqn:blocksBeta} and comparing with \eqref{eqn:blocksData} gives
\ie\label{eqn:blocksF}
f_0={}&\frac{(\ell+1)\,n^{\ell+2}}{4^\ell}\,[Q^{(0)}_{\Delta,\ell}]_\ell,\qquad f_1=\frac{12\ell+23}{4\sqrt n}\,f_0,\\
\frac{f_2}{f_0}={}&\frac{[Q^{(1)}_{\Delta,\ell}]_\ell}{[Q^{(0)}_{\Delta,\ell}]_\ell}+\frac{927+1364\ell+384\ell^2-8\ell^3}{96\,n}+\frac{(\ell+2)\,\tau_2}{\sqrt n},
\fe
with $f_1$ as below \eqref{eqn:blocksData}, since $[Q_{\Delta,\ell}]_\ell$ has no term of order $R^{-1}$.

\subsubsection{Pole relations and twists}\label{app:blocksTwists}

The coefficients $r^{(k)}_j$ of section~\ref{sec:blocks} are defined near $\wS_{12}=n$ by
\ie\label{eqn:blocksPoles}
\tilde\cI^{(k)}=\sum_{j=1}^{3k+1}\frac{r^{(k)}_j(\wS_{23})}{(\wS_{12}-n)^j}+\text{(regular at $\wS_{12}=n$)},\qquad k=0,1.
\fe
Since $Q_{\Delta,\ell}$ is defined up to $(\hat C-C_{\Delta,\ell})P$ for polynomials $P$, which shifts $\tilde\cI_{\Delta,\ell}$ by $P$ and leaves its poles unchanged, we take $Q^{(0)}_{\Delta,\ell}$ independent of $\wS_{12}$. For a polynomial $r(\wS_{23})$, $4\wL$ acts on a simple pole as
\ie\label{eqn:C0pole}
4\wL\frac{r}{\wS_{12}-n}={}&-\frac{4n^2r}{(\wS_{12}-n)^3}-\frac{2n^2\partial_{23}r}{(\wS_{12}-n)^2}
\\
&+\frac{4r+4(n+2\wS_{23})\partial_{23}r+2\wS_{23}(n+\wS_{23})\partial_{23}^2r}{\wS_{12}-n}+6\,\partial_{23}r+2\wS_{23}\partial_{23}^2r.
\fe
Inserting this into \eqref{eqn:exchangeExpansion} and summing over the single-trace multiplets at level $n$ gives the pole relations \eqref{eqn:blockConditions}, since the terms from $4\wL$ are linear in $Q^{(0)}_{\Delta,\ell}$ with coefficients independent of the multiplet and so sum to expressions in $r^{(0)}_1$, while those with $c_{\Delta,\ell}$ and $Q^{(1)}_{\Delta,\ell}$ remain sums over the multiplets.

Only the multiplet of the maximal spin $L$ contributes to the coefficients $[r^{(k)}_j]_L$, since $Q_{\Delta,\ell}$ has degree $\ell$ in $\wS_{23}$ and $4\wL$ does not raise the degree in $\wS_{23}$ \eqref{eqn:C0pole}. In particular $[r^{(0)}_1]_L=-[Q^{(0)}_{\Delta,L}]_L$. In the residue of \eqref{eqn:C0pole}, $\wS_{23}\partial_{23}$ and $\wS_{23}^2\partial_{23}^2$ multiply $\wS_{23}^L$ by $L$ and $L(L-1)$, so for $r$ of degree $L$, 
\ie
\Big[\mathrm{Res}_{\wS_{12}=n}\,4\wL\frac r{\wS_{12}-n}\Big]_L=2(L+1)(L+2)\,[r]_L.
\fe
Taking $[\,\cdot\,]_L$ of the relation for $r^{(1)}_2$ in \eqref{eqn:blockConditions} therefore gives
\ie
4\,[r^{(1)}_2]_L=\big(c_{\Delta,L}-2(L+1)(L+2)\big)\,[r^{(0)}_1]_L,
\fe
which with the eigenvalue \eqref{eqn:blocksEigen} gives \eqref{eqn:ctop}. The derivative terms in the relation for $r^{(1)}_1$ in \eqref{eqn:blockConditions} lower the degree, so $[r^{(k)}_1]_L=-[Q^{(k)}_{\Delta,L}]_L$ for $k=0,1$, which \eqref{eqn:blocksF} turns into $f_0$ and $f_2$.

\subsubsection{Residues of the integrand}\label{app:blocksResidues}

For \eqref{eqn:introResult}, the Ward identity \eqref{eqn:wardMap} gives order by order
\ie\label{eqn:blocksInverse}
\tilde\cI^{(0)}=K^{-1}\cI^{(0)},\qquad\tilde\cI^{(1)}=K^{-1}\big(\cI^{(1)}-W\tilde\cI^{(0)}\big).
\fe
Since $K$ is nonzero at $\wS_{12}=n$ for generic $\wS_{23}$, the poles of $\tilde\cI$ there are those of $\cI$ and of $W\tilde\cI^{(0)}$, where the derivatives in $W$ raise the simple poles of \eqref{eqn:blocksFlat} to poles of up to third order. After this reduction, $\cI$ is a sum of worldsheet integrals $\int\frac{\dd^2z}\pi|z|^{-2\wS_{12}-2}|1-z|^{-2\wS_{23}}F(z,\bar z)$, with $F$ a combination of svMPLs whose coefficients are rational in $\wS_{12}$ and $\wS_{23}$, with poles only at $\wS_{23}=0$ and $\wS_{12}+\wS_{23}=0$ (table~\ref{tab:csigma} and \eqref{eqn:VhatSimple}). The $z$ integral converges away from $z=0,1,\infty$, where $|z|^{-2\wS_{12}-2}|1-z|^{-2\wS_{23}}F$ behaves as $|z|^{-2\wS_{12}-2}$, $|1-z|^{-2\wS_{23}}$ and $|z|^{-2\wS_{12}-2\wS_{23}-2}$ up to powers of $\log|z|^2$ and $\log|1-z|^2$. Its analytic continuation therefore has poles only at integer values of $\wS_{12}$, $\wS_{23}$ and $\wS_{12}+\wS_{23}$, and at generic $\wS_{23}$ the poles at $\wS_{12}=n$ come from $z\to0$ alone. There $|1-z|^{-2\wS_{23}}F$ is a sum of terms $z^a\bar z^b\log^k|z|^2$, since each svMPL is a polynomial in $\log|z|^2$ with convergent power series in $z$ and $\bar z$ as coefficients. The integral over the phase of $z$ keeps $a=b=m$, as in \eqref{eqn:sChannelContributionExpanded}, and
\ie\label{eqn:blocksRadial}
\int_{|z|<1}\frac{\dd^2z}{\pi}\,|z|^{-2\wS_{12}-2+2m}\log^k|z|^2=-\frac{k!}{(\wS_{12}-m)^{k+1}},
\fe
which converges for $\mathrm{Re}\,\wS_{12}<m$ and is continued analytically in $\wS_{12}$, as the $S_{ij}$ in section~\ref{sec:bdry}. A term $|z|^{2m}\log^k|z|^2$ thus gives a pole of order $k+1$ at $\wS_{12}=m$. The resulting $r^{(k)}_j$ are polynomials in $\wS_{23}$, satisfy the relations for $r^{(1)}_4$ and $r^{(1)}_3$ in \eqref{eqn:blockConditions} and give \eqref{eqn:blocksLimits}.

\subsubsection{Bootstrapping the correlator}\label{app:blocksBootstrap}

The ansatz of \cite{Alday:2023jdk,Alday:2023mvu} is, in the $\wS_{ij}$,
\ie\label{eqn:blocksAnsatz}
\tilde\cI={}&\sum_{(ij,kl)}\int\frac{\dd^2z}\pi\,|z|^{-2\wS_{ij}-2}|1-z|^{-2\wS_{kl}-2}\,G(\wS_{ij},\wS_{kl},z)\\
&-\frac1{2R^2}\sum_{i<j}(4+D_i)(4+D_j)\partial_{ij}\tilde\cI^{(0)},\qquad G=\frac1{3(\wS_{ij}+\wS_{kl})^2}+\frac{G^{(1)}}{R^2},
\fe
summed over $(ij,kl)\in\{(12,14),(13,14),(12,13)\}$, with $\tilde\cI^{(0)}$ its first term at order $R^0$ and $D_k$ and $\partial_{ij}$ as in appendix~\ref{app:blocksIntegral}, which reproduces $A^{(0)}$ \eqref{eqn:blocksFlat} at order $R^0$ and is crossing symmetric, so the pole relations \eqref{eqn:blockConditions} at $\wS_{12}=n$ constrain all three channels. The ansatz of \cite{Alday:2023jdk,Alday:2023mvu} holds at fixed $Y$-independent parts $2t_it_jP_i\cdot P_j/R^2$ of the $\wS_{ij}$ \eqref{eqn:introDefs}, and the integration by parts of appendix~\ref{app:blocksIntegral} turns this shift into the last term of \eqref{eqn:blocksAnsatz}. The function $G^{(1)}$ combines the svMPLs $\cL_\sigma(z)$ of weight three and $\zeta(3)$, with coefficients quadratic in $\wS_{ij}$ and $\wS_{kl}$ divided by $(\wS_{ij}+\wS_{kl})^2$, and crossing symmetry leaves 11 free coefficients. The relations \eqref{eqn:blocksMomentum} reduce the dependence on $\wS_{13}$ and $\wS_{14}$ to $\wS_{12}$ and $\wS_{23}$, which at order $R^{-2}$ adds to $\tilde\cI^{(1)}$ terms linear in the leading part of \eqref{eqn:blocksAnsatz}. The poles at $\wS_{12}=n$ then follow from \eqref{eqn:blocksRadial}, after $z\to1/z$ in the term $(ij,kl)=(13,14)$, whose poles in $\wS_{12}$ come from $z\to\infty$. The two combinations of coefficients left free by the pole relations integrate to zero, so no level constrains them, and the levels $n=1,2,3$ already fix the other nine. The $G^{(1)}$ of \eqref{eqn:G1const} is a particular solution with constant coefficients.

\bibliographystyle{final-draft}
\bibliography{final-draft}

\providecommand{\href}[2]{#2}\begingroup\raggedright\begin{thebibliography}{100}

\bibitem{Giddings:2001yu}
S.~B. Giddings, S.~Kachru, and J.~Polchinski, {\it {Hierarchies from fluxes in string compactifications}},  {\em Phys. Rev. D} {\bf 66} (2002) 106006, [\href{http://arxiv.org/abs/hep-th/0105097}{{\tt hep-th/0105097}}].

\bibitem{Kachru:2003aw}
S.~Kachru, R.~Kallosh, A.~D. Linde, and S.~P. Trivedi, {\it {De Sitter vacua in string theory}},  {\em Phys. Rev. D} {\bf 68} (2003) 046005, [\href{http://arxiv.org/abs/hep-th/0301240}{{\tt hep-th/0301240}}].

\bibitem{Demirtas:2019sip}
M.~Demirtas, M.~Kim, L.~McAllister, and J.~Moritz, {\it {Vacua with Small Flux Superpotential}},  {\em Phys. Rev. Lett.} {\bf 124} (2020) 211603, [\href{http://arxiv.org/abs/1912.10047}{{\tt arXiv:1912.10047}}].

\bibitem{Demirtas:2021nlu}
M.~Demirtas, M.~Kim, L.~McAllister, J.~Moritz, and A.~Rios-Tascon, {\it {Small cosmological constants in string theory}},  {\em JHEP} {\bf 12} (2021) 136, [\href{http://arxiv.org/abs/2107.09064}{{\tt arXiv:2107.09064}}].

\bibitem{Demirtas:2021ote}
M.~Demirtas, M.~Kim, L.~McAllister, J.~Moritz, and A.~Rios-Tascon, {\it {Exponentially Small Cosmological Constant in String Theory}},  {\em Phys. Rev. Lett.} {\bf 128} (2022) 011602, [\href{http://arxiv.org/abs/2107.09065}{{\tt arXiv:2107.09065}}].

\bibitem{McAllister:2024lnt}
L.~McAllister, J.~Moritz, R.~Nally, and A.~Schachner, {\it {Candidate de Sitter vacua}},  \href{http://arxiv.org/abs/2406.13751}{{\tt arXiv:2406.13751}}.

\bibitem{Grana:2005jc}
M.~Gra\~na, {\it {Flux compactifications in string theory: A Comprehensive review}},  {\em Phys. Rept.} {\bf 423} (2006) 91--158, [\href{http://arxiv.org/abs/hep-th/0509003}{{\tt hep-th/0509003}}].

\bibitem{Douglas:2006es}
M.~R. Douglas and S.~Kachru, {\it {Flux compactification}},  {\em Rev. Mod. Phys.} {\bf 79} (2007) 733--796, [\href{http://arxiv.org/abs/hep-th/0610102}{{\tt hep-th/0610102}}].

\bibitem{Blumenhagen:2006ci}
R.~Blumenhagen, B.~K{\"o}rs, D.~L{\"u}st, and S.~Stieberger, {\it {Four-dimensional String Compactifications with D-Branes, Orientifolds and Fluxes}},  {\em Phys. Rept.} {\bf 445} (2007) 1--193, [\href{http://arxiv.org/abs/hep-th/0610327}{{\tt hep-th/0610327}}].

\bibitem{McAllister:2023vgy}
L.~McAllister and F.~Quevedo, {\it {Moduli Stabilization in String Theory}},  \href{http://arxiv.org/abs/2310.20559}{{\tt arXiv:2310.20559}}.

\bibitem{Maldacena:1997re}
J.~M. Maldacena, {\it {The Large $N$ limit of superconformal field theories and supergravity}},  {\em Adv. Theor. Math. Phys.} {\bf 2} (1998) 231--252, [\href{http://arxiv.org/abs/hep-th/9711200}{{\tt hep-th/9711200}}].

\bibitem{Gubser:1998bc}
S.~S. Gubser, I.~R. Klebanov, and A.~M. Polyakov, {\it {Gauge theory correlators from noncritical string theory}},  {\em Phys. Lett. B} {\bf 428} (1998) 105--114, [\href{http://arxiv.org/abs/hep-th/9802109}{{\tt hep-th/9802109}}].

\bibitem{Witten:1998qj}
E.~Witten, {\it {Anti-de Sitter space and holography}},  {\em Adv. Theor. Math. Phys.} {\bf 2} (1998) 253--291, [\href{http://arxiv.org/abs/hep-th/9802150}{{\tt hep-th/9802150}}].

\bibitem{Itzhaki:1998dd}
N.~Itzhaki, J.~M. Maldacena, J.~Sonnenschein, and S.~Yankielowicz, {\it {Supergravity and the large N limit of theories with sixteen supercharges}},  {\em Phys. Rev. D} {\bf 58} (1998) 046004, [\href{http://arxiv.org/abs/hep-th/9802042}{{\tt hep-th/9802042}}].

\bibitem{Aharony:1999ti}
O.~Aharony, S.~S. Gubser, J.~M. Maldacena, H.~Ooguri, and Y.~Oz, {\it {Large N field theories, string theory and gravity}},  {\em Phys. Rept.} {\bf 323} (2000) 183--386, [\href{http://arxiv.org/abs/hep-th/9905111}{{\tt hep-th/9905111}}].

\bibitem{Zwiebach:1992ie}
B.~Zwiebach, {\it {Closed string field theory: Quantum action and the B-V master equation}},  {\em Nucl. Phys. B} {\bf 390} (1993) 33--152, [\href{http://arxiv.org/abs/hep-th/9206084}{{\tt hep-th/9206084}}].

\bibitem{Sen:2014dqa}
A.~Sen, {\it {Gauge Invariant 1PI Effective Action for Superstring Field Theory}},  {\em JHEP} {\bf 06} (2015) 022, [\href{http://arxiv.org/abs/1411.7478}{{\tt arXiv:1411.7478}}].

\bibitem{Sen:2015hha}
A.~Sen, {\it {Gauge Invariant 1PI Effective Superstring Field Theory: Inclusion of the Ramond Sector}},  {\em JHEP} {\bf 08} (2015) 025, [\href{http://arxiv.org/abs/1501.00988}{{\tt arXiv:1501.00988}}].

\bibitem{Sen:2015hia}
A.~Sen and E.~Witten, {\it {Filling the gaps with PCO{\textquoteright}s}},  {\em JHEP} {\bf 09} (2015) 004, [\href{http://arxiv.org/abs/1504.00609}{{\tt arXiv:1504.00609}}].

\bibitem{Sen:2015uaa}
A.~Sen, {\it {BV Master Action for Heterotic and Type II String Field Theories}},  {\em JHEP} {\bf 02} (2016) 087, [\href{http://arxiv.org/abs/1508.05387}{{\tt arXiv:1508.05387}}].

\bibitem{deLacroix:2017lif}
C.~de~Lacroix, H.~Erbin, S.~P. Kashyap, A.~Sen, and M.~Verma, {\it {Closed Superstring Field Theory and its Applications}},  {\em Int. J. Mod. Phys. A} {\bf 32} (2017), no.~28n29 1730021, [\href{http://arxiv.org/abs/1703.06410}{{\tt arXiv:1703.06410}}].

\bibitem{Sen:2024nfd}
A.~Sen and B.~Zwiebach, {\it {String Field Theory: A Review}},  \href{http://arxiv.org/abs/2405.19421}{{\tt arXiv:2405.19421}}.

\bibitem{Cho:2018nfn}
M.~Cho, S.~Collier, and X.~Yin, {\it {Strings in Ramond-Ramond Backgrounds from the Neveu-Schwarz-Ramond Formalism}},  {\em JHEP} {\bf 12} (2020) 123, [\href{http://arxiv.org/abs/1811.00032}{{\tt arXiv:1811.00032}}].

\bibitem{Cho:2025coy}
M.~Cho, J.~Gomide, J.~Scheinpflug, and X.~Yin, {\it {On the AdS$_{5}$ {\texttimes} S$^{5}$ solution of superstring field theory}},  {\em JHEP} {\bf 09} (2026) 015, [\href{http://arxiv.org/abs/2507.12921}{{\tt arXiv:2507.12921}}].

\bibitem{Alday:2026jkn}
L.~F. Alday, S.~M. Chester, K.~Naderi, and D.-l. Zhong, {\it {Strong coupling spectrum of $\mathrm{AdS}_3\times \mathrm{S}^3$ from string field theory}},  \href{http://arxiv.org/abs/2609.19266}{{\tt arXiv:2609.19266}}.

\bibitem{Cho:2026kue}
M.~Cho, J.~Gomide, J.~Scheinpflug, and X.~Yin, {\it {$AdS$ Leading Regge Trajectory from String Field Theory}},  \href{http://arxiv.org/abs/2611.31678}{{\tt arXiv:2611.31678}}.

\bibitem{Brown:2004ugm}
F.~Brown, {\it {Single-valued multiple polylogarithms in one variable}},  {\em C. R. Acad. Sci. Paris, Ser. I} {\bf 338} (2004) 527--532.

\bibitem{Penedones:2010ue}
J.~Penedones, {\it {Writing CFT correlation functions as AdS scattering amplitudes}},  {\em JHEP} {\bf 03} (2011) 025, [\href{http://arxiv.org/abs/1011.1485}{{\tt arXiv:1011.1485}}].

\bibitem{Alday:2022uxp}
L.~F. Alday, T.~Hansen, and J.~A. Silva, {\it {AdS Virasoro-Shapiro from dispersive sum rules}},  {\em JHEP} {\bf 10} (2022) 036, [\href{http://arxiv.org/abs/2204.07542}{{\tt arXiv:2204.07542}}].

\bibitem{Alday:2022xwz}
L.~F. Alday, T.~Hansen, and J.~A. Silva, {\it {AdS Virasoro-Shapiro from single-valued periods}},  {\em JHEP} {\bf 12} (2022) 010, [\href{http://arxiv.org/abs/2209.06223}{{\tt arXiv:2209.06223}}].

\bibitem{Alday:2023jdk}
L.~F. Alday, T.~Hansen, and J.~A. Silva, {\it {Emergent Worldsheet for the AdS Virasoro-Shapiro Amplitude}},  {\em Phys. Rev. Lett.} {\bf 131} (2023), no.~16 161603, [\href{http://arxiv.org/abs/2305.03593}{{\tt arXiv:2305.03593}}].

\bibitem{Alday:2023mvu}
L.~F. Alday and T.~Hansen, {\it {The AdS Virasoro-Shapiro amplitude}},  {\em JHEP} {\bf 10} (2023) 023, [\href{http://arxiv.org/abs/2306.12786}{{\tt arXiv:2306.12786}}].

\bibitem{Alday:2026ukh}
L.~F. Alday, {\it {Worldsheet Factorisation and String Scattering in AdS}},  \href{http://arxiv.org/abs/2612.28047}{{\tt arXiv:2612.28047}}.

\bibitem{Berenstein:1999jq}
D.~Berenstein and R.~G. Leigh, {\it {Superstring perturbation theory and Ramond-Ramond backgrounds}},  {\em Phys. Rev. D} {\bf 60} (1999) 106002, [\href{http://arxiv.org/abs/hep-th/9904104}{{\tt hep-th/9904104}}].

\bibitem{Berenstein:1999ip}
D.~Berenstein and R.~G. Leigh, {\it {Quantization of superstrings in Ramond-Ramond backgrounds}},  {\em Phys. Rev. D} {\bf 63} (2001) 026004, [\href{http://arxiv.org/abs/hep-th/9910145}{{\tt hep-th/9910145}}].

\bibitem{Berkovits:2000fe}
N.~Berkovits, {\it {Super Poincare covariant quantization of the superstring}},  {\em JHEP} {\bf 04} (2000) 018, [\href{http://arxiv.org/abs/hep-th/0001035}{{\tt hep-th/0001035}}].

\bibitem{Berkovits:2004xu}
N.~Berkovits, {\it {Quantum consistency of the superstring in AdS(5) x S**5 background}},  {\em JHEP} {\bf 03} (2005) 041, [\href{http://arxiv.org/abs/hep-th/0411170}{{\tt hep-th/0411170}}].

\bibitem{Berkovits:2024ono}
N.~Berkovits, {\it {Equivalence proof of pure spinor and Ramond-Neveu-Schwarz superstring amplitudes}},  {\em JHEP} {\bf 06} (2025) 188, [\href{http://arxiv.org/abs/2411.19778}{{\tt arXiv:2411.19778}}].

\bibitem{Alday:2026xfe}
L.~F. Alday, T.~Fleury, T.~Hansen, L.~N.~S. Martins, and D.~Zavaleta, {\it {Scattering amplitudes in AdS$_5\times$ S$^5$ from the pure spinor superstring}},  \href{http://arxiv.org/abs/2611.29622}{{\tt arXiv:2611.29622}}.

\bibitem{Fleury:2021ieo}
T.~Fleury and L.~N.~S. Martins, {\it {AdS$_{5}$ {\texttimes} S$^{5}$ supergravity vertex operators}},  {\em JHEP} {\bf 07} (2021) 210, [\href{http://arxiv.org/abs/2104.03333}{{\tt arXiv:2104.03333}}].

\bibitem{Fleury:2026xpg}
T.~Fleury, L.~N.~S. Martins, and D.~Zavaleta, {\it {Superstring theory in $AdS_5\times S^5$ background: half-BPS vertex operators}},  \href{http://arxiv.org/abs/2610.22502}{{\tt arXiv:2610.22502}}.

\bibitem{Alday:2026pij}
L.~F. Alday and T.~Hansen, {\it {AdS Virasoro-Shapiro from the Worldsheet}},  \href{http://arxiv.org/abs/2612.07797}{{\tt arXiv:2612.07797}}.

\bibitem{Chandia:2023eel}
O.~Chandia and J.~Gomide, {\it {B-RNS-GSS type II superstring in Ramond-Ramond backgrounds}},  {\em JHEP} {\bf 01} (2024) 064, [\href{http://arxiv.org/abs/2310.02182}{{\tt arXiv:2310.02182}}].

\bibitem{Green:1983wt}
M.~B. Green and J.~H. Schwarz, {\it {Covariant Description of Superstrings}},  {\em Phys. Lett. B} {\bf 136} (1984) 367--370.

\bibitem{Metsaev:1998it}
R.~R. Metsaev and A.~A. Tseytlin, {\it {Type IIB superstring action in AdS(5) x S**5 background}},  {\em Nucl. Phys. B} {\bf 533} (1998) 109--126, [\href{http://arxiv.org/abs/hep-th/9805028}{{\tt hep-th/9805028}}].

\bibitem{Frolov:2002av}
S.~Frolov and A.~A. Tseytlin, {\it {Semiclassical quantization of rotating superstring in AdS(5) x S**5}},  {\em JHEP} {\bf 06} (2002) 007, [\href{http://arxiv.org/abs/hep-th/0204226}{{\tt hep-th/0204226}}].

\bibitem{Kruczenski:2007cy}
M.~Kruczenski, R.~Roiban, A.~Tirziu, and A.~A. Tseytlin, {\it {Strong-coupling expansion of cusp anomaly and gluon amplitudes from quantum open strings in AdS(5) x S**5}},  {\em Nucl. Phys. B} {\bf 791} (2008) 93--124, [\href{http://arxiv.org/abs/0707.4254}{{\tt arXiv:0707.4254}}].

\bibitem{Roiban:2007dq}
R.~Roiban and A.~A. Tseytlin, {\it {Strong-coupling expansion of cusp anomaly from quantum superstring}},  {\em JHEP} {\bf 11} (2007) 016, [\href{http://arxiv.org/abs/0709.0681}{{\tt arXiv:0709.0681}}].

\bibitem{Giombi:2010fa}
S.~Giombi, R.~Ricci, R.~Roiban, A.~A. Tseytlin, and C.~Vergu, {\it {Generalized scaling function from light-cone gauge $AdS_{5}$ x $S^{5}$ superstring}},  {\em JHEP} {\bf 06} (2010) 060, [\href{http://arxiv.org/abs/1002.0018}{{\tt arXiv:1002.0018}}].

\bibitem{Giombi:2010zi}
S.~Giombi, R.~Ricci, R.~Roiban, and A.~A. Tseytlin, {\it {Two-loop $AdS_{5}$ x $S^{5}$ superstring: testing asymptotic Bethe ansatz and finite size corrections}},  {\em J. Phys. A} {\bf 44} (2011) 045402, [\href{http://arxiv.org/abs/1010.4594}{{\tt arXiv:1010.4594}}].

\bibitem{Giombi:2017cqn}
S.~Giombi, R.~Roiban, and A.~A. Tseytlin, {\it {Half-BPS Wilson loop and AdS$_2$/CFT$_1$}},  {\em Nucl. Phys. B} {\bf 922} (2017) 499--527, [\href{http://arxiv.org/abs/1706.00756}{{\tt arXiv:1706.00756}}].

\bibitem{Giombi:2020mhz}
S.~Giombi and A.~A. Tseytlin, {\it {Strong coupling expansion of circular Wilson loops and string theories in AdS$_5 \times {\rm S}^5$ and AdS$_4 \times {\rm CP}^3$}},  {\em JHEP} {\bf 10} (2020) 130, [\href{http://arxiv.org/abs/2007.08512}{{\tt arXiv:2007.08512}}].

\bibitem{Bena:2003wd}
I.~Bena, J.~Polchinski, and R.~Roiban, {\it {Hidden symmetries of the AdS(5) x S**5 superstring}},  {\em Phys. Rev. D} {\bf 69} (2004) 046002, [\href{http://arxiv.org/abs/hep-th/0305116}{{\tt hep-th/0305116}}].

\bibitem{Arutyunov:2008if}
G.~Arutyunov and S.~Frolov, {\it {Superstrings on AdS(4) x CP**3 as a Coset Sigma-model}},  {\em JHEP} {\bf 09} (2008) 129, [\href{http://arxiv.org/abs/0806.4940}{{\tt arXiv:0806.4940}}].

\bibitem{Stefanski:2008ik}
B.~Stefanski, jr, {\it {Green-Schwarz action for Type IIA strings on AdS(4) x CP**3}},  {\em Nucl. Phys. B} {\bf 808} (2009) 80--87, [\href{http://arxiv.org/abs/0806.4948}{{\tt arXiv:0806.4948}}].

\bibitem{Babichenko:2009dk}
A.~Babichenko, B.~Stefanski, Jr., and K.~Zarembo, {\it {Integrability and the AdS(3)/CFT(2) correspondence}},  {\em JHEP} {\bf 03} (2010) 058, [\href{http://arxiv.org/abs/0912.1723}{{\tt arXiv:0912.1723}}].

\bibitem{Beisert:2010jr}
N.~Beisert et~al., {\it {Review of AdS/CFT Integrability: An Overview}},  {\em Lett. Math. Phys.} {\bf 99} (2012) 3--32, [\href{http://arxiv.org/abs/1012.3982}{{\tt arXiv:1012.3982}}].

\bibitem{Minahan:2002ve}
J.~A. Minahan and K.~Zarembo, {\it {The Bethe ansatz for N=4 superYang-Mills}},  {\em JHEP} {\bf 03} (2003) 013, [\href{http://arxiv.org/abs/hep-th/0212208}{{\tt hep-th/0212208}}].

\bibitem{Arutyunov:2004vx}
G.~Arutyunov, S.~Frolov, and M.~Staudacher, {\it {Bethe ansatz for quantum strings}},  {\em JHEP} {\bf 10} (2004) 016, [\href{http://arxiv.org/abs/hep-th/0406256}{{\tt hep-th/0406256}}].

\bibitem{Beisert:2005fw}
N.~Beisert and M.~Staudacher, {\it {Long-range psu(2,2|4) Bethe Ansatze for gauge theory and strings}},  {\em Nucl. Phys. B} {\bf 727} (2005) 1--62, [\href{http://arxiv.org/abs/hep-th/0504190}{{\tt hep-th/0504190}}].

\bibitem{Beisert:2005tm}
N.~Beisert, {\it {The SU(2|2) dynamic S-matrix}},  {\em Adv. Theor. Math. Phys.} {\bf 12} (2008) 945--979, [\href{http://arxiv.org/abs/hep-th/0511082}{{\tt hep-th/0511082}}].

\bibitem{Janik:2006dc}
R.~A. Janik, {\it {The AdS(5) x S**5 superstring worldsheet S-matrix and crossing symmetry}},  {\em Phys. Rev. D} {\bf 73} (2006) 086006, [\href{http://arxiv.org/abs/hep-th/0603038}{{\tt hep-th/0603038}}].

\bibitem{Beisert:2006ez}
N.~Beisert, B.~Eden, and M.~Staudacher, {\it {Transcendentality and Crossing}},  {\em J. Stat. Mech.} {\bf 0701} (2007) P01021, [\href{http://arxiv.org/abs/hep-th/0610251}{{\tt hep-th/0610251}}].

\bibitem{Bajnok:2008bm}
Z.~Bajnok and R.~A. Janik, {\it {Four-loop perturbative Konishi from strings and finite size effects for multiparticle states}},  {\em Nucl. Phys. B} {\bf 807} (2009) 625--650, [\href{http://arxiv.org/abs/0807.0399}{{\tt arXiv:0807.0399}}].

\bibitem{Arutyunov:2009zu}
G.~Arutyunov and S.~Frolov, {\it {String hypothesis for the AdS(5) x S**5 mirror}},  {\em JHEP} {\bf 03} (2009) 152, [\href{http://arxiv.org/abs/0901.1417}{{\tt arXiv:0901.1417}}].

\bibitem{Arutyunov:2009ur}
G.~Arutyunov and S.~Frolov, {\it {Thermodynamic Bethe Ansatz for the AdS(5) x S(5) Mirror Model}},  {\em JHEP} {\bf 05} (2009) 068, [\href{http://arxiv.org/abs/0903.0141}{{\tt arXiv:0903.0141}}].

\bibitem{Arutyunov:2009ga}
G.~Arutyunov and S.~Frolov, {\it {Foundations of the AdS$_{5} \times S^{5}$ Superstring. Part I}},  {\em J. Phys. A} {\bf 42} (2009) 254003, [\href{http://arxiv.org/abs/0901.4937}{{\tt arXiv:0901.4937}}].

\bibitem{Bombardelli:2009ns}
D.~Bombardelli, D.~Fioravanti, and R.~Tateo, {\it {Thermodynamic Bethe Ansatz for planar AdS/CFT: A Proposal}},  {\em J. Phys. A} {\bf 42} (2009) 375401, [\href{http://arxiv.org/abs/0902.3930}{{\tt arXiv:0902.3930}}].

\bibitem{Gromov:2009tv}
N.~Gromov, V.~Kazakov, and P.~Vieira, {\it {Exact Spectrum of Anomalous Dimensions of Planar N=4 Supersymmetric Yang-Mills Theory}},  {\em Phys. Rev. Lett.} {\bf 103} (2009) 131601, [\href{http://arxiv.org/abs/0901.3753}{{\tt arXiv:0901.3753}}].

\bibitem{Gromov:2009bc}
N.~Gromov, V.~Kazakov, A.~Kozak, and P.~Vieira, {\it {Exact Spectrum of Anomalous Dimensions of Planar N = 4 Supersymmetric Yang-Mills Theory: TBA and excited states}},  {\em Lett. Math. Phys.} {\bf 91} (2010) 265--287, [\href{http://arxiv.org/abs/0902.4458}{{\tt arXiv:0902.4458}}].

\bibitem{Gromov:2013pga}
N.~Gromov, V.~Kazakov, S.~Leurent, and D.~Volin, {\it {Quantum Spectral Curve for Planar $\mathcal{N}=4$ Super-Yang-Mills Theory}},  {\em Phys. Rev. Lett.} {\bf 112} (2014) 011602, [\href{http://arxiv.org/abs/1305.1939}{{\tt arXiv:1305.1939}}].

\bibitem{Gromov:2014caa}
N.~Gromov, V.~Kazakov, S.~Leurent, and D.~Volin, {\it {Quantum spectral curve for arbitrary state/operator in AdS$_{5}$/CFT$_{4}$}},  {\em JHEP} {\bf 09} (2015) 187, [\href{http://arxiv.org/abs/1405.4857}{{\tt arXiv:1405.4857}}].

\bibitem{Minahan:2008hf}
J.~A. Minahan and K.~Zarembo, {\it {The Bethe ansatz for superconformal Chern-Simons}},  {\em JHEP} {\bf 09} (2008) 040, [\href{http://arxiv.org/abs/0806.3951}{{\tt arXiv:0806.3951}}].

\bibitem{Gromov:2008qe}
N.~Gromov and P.~Vieira, {\it {The all loop AdS4/CFT3 Bethe ansatz}},  {\em JHEP} {\bf 01} (2009) 016, [\href{http://arxiv.org/abs/0807.0777}{{\tt arXiv:0807.0777}}].

\bibitem{Cavaglia:2014exa}
A.~Cavagli{\`a}, D.~Fioravanti, N.~Gromov, and R.~Tateo, {\it {Quantum Spectral Curve of the $\mathcal N=$ 6 Supersymmetric Chern-Simons Theory}},  {\em Phys. Rev. Lett.} {\bf 113} (2014), no.~2 021601, [\href{http://arxiv.org/abs/1403.1859}{{\tt arXiv:1403.1859}}].

\bibitem{Bombardelli:2017vhk}
D.~Bombardelli, A.~Cavagli{\`a}, D.~Fioravanti, N.~Gromov, and R.~Tateo, {\it {The full Quantum Spectral Curve for $AdS_4/CFT_3$}},  {\em JHEP} {\bf 09} (2017) 140, [\href{http://arxiv.org/abs/1701.00473}{{\tt arXiv:1701.00473}}].

\bibitem{Borsato:2013qpa}
R.~Borsato, O.~Ohlsson~Sax, A.~Sfondrini, B.~Stefa{\'n}ski, and A.~Torrielli, {\it {The all-loop integrable spin-chain for strings on AdS$_3 \times S^3 \times T^4$: the massive sector}},  {\em JHEP} {\bf 08} (2013) 043, [\href{http://arxiv.org/abs/1303.5995}{{\tt arXiv:1303.5995}}].

\bibitem{Borsato:2014hja}
R.~Borsato, O.~Ohlsson~Sax, A.~Sfondrini, and B.~Stefanski, {\it {The complete AdS$_{3} \times$ S$^3 \times$ T$^4$ worldsheet S matrix}},  {\em JHEP} {\bf 10} (2014) 066, [\href{http://arxiv.org/abs/1406.0453}{{\tt arXiv:1406.0453}}].

\bibitem{Hoare:2013pma}
B.~Hoare and A.~A. Tseytlin, {\it {On string theory on $AdS_3 \times S^3 \times T^4$ with mixed 3-form flux: tree-level S-matrix}},  {\em Nucl. Phys. B} {\bf 873} (2013) 682--727, [\href{http://arxiv.org/abs/1303.1037}{{\tt arXiv:1303.1037}}].

\bibitem{Frolov:2021bwp}
S.~Frolov and A.~Sfondrini, {\it {Mirror thermodynamic Bethe ansatz for AdS3/CFT2}},  {\em JHEP} {\bf 03} (2022) 138, [\href{http://arxiv.org/abs/2112.08898}{{\tt arXiv:2112.08898}}].

\bibitem{Cavaglia:2021eqr}
A.~Cavagli{\`a}, N.~Gromov, B.~Stefa{\'n}ski, Jr., Jr., and A.~Torrielli, {\it {Quantum Spectral Curve for AdS$_{3}$/CFT$_{2}$: a proposal}},  {\em JHEP} {\bf 12} (2021) 048, [\href{http://arxiv.org/abs/2109.05500}{{\tt arXiv:2109.05500}}].

\bibitem{Ekhammar:2021pys}
S.~Ekhammar and D.~Volin, {\it {Monodromy bootstrap for SU(2|2) quantum spectral curves: from Hubbard model to AdS$_{3}$/CFT$_{2}$}},  {\em JHEP} {\bf 03} (2022) 192, [\href{http://arxiv.org/abs/2109.06164}{{\tt arXiv:2109.06164}}].

\bibitem{Escobedo:2010xs}
J.~Escobedo, N.~Gromov, A.~Sever, and P.~Vieira, {\it {Tailoring Three-Point Functions and Integrability}},  {\em JHEP} {\bf 09} (2011) 028, [\href{http://arxiv.org/abs/1012.2475}{{\tt arXiv:1012.2475}}].

\bibitem{Basso:2015zoa}
B.~Basso, S.~Komatsu, and P.~Vieira, {\it {Structure Constants and Integrable Bootstrap in Planar N=4 Super-Yang-Mills Theory}},  \href{http://arxiv.org/abs/1505.06745}{{\tt arXiv:1505.06745}}.

\bibitem{Fleury:2016ykk}
T.~Fleury and S.~Komatsu, {\it {Hexagonalization of Correlation Functions}},  {\em JHEP} {\bf 01} (2017) 130, [\href{http://arxiv.org/abs/1611.05577}{{\tt arXiv:1611.05577}}].

\bibitem{Jiang:2019xdz}
Y.~Jiang, S.~Komatsu, and E.~Vescovi, {\it {Structure constants in $ \mathcal{N} $ = 4 SYM at finite coupling as worldsheet g-function}},  {\em JHEP} {\bf 07} (2020), no.~07 037, [\href{http://arxiv.org/abs/1906.07733}{{\tt arXiv:1906.07733}}].

\bibitem{Basso:2022nny}
B.~Basso, A.~Georgoudis, and A.~K. Sueiro, {\it {Structure Constants of Short Operators in Planar N=4 Supersymmetric Yang-Mills Theory}},  {\em Phys. Rev. Lett.} {\bf 130} (2023), no.~13 131603, [\href{http://arxiv.org/abs/2207.01315}{{\tt arXiv:2207.01315}}].

\bibitem{Bercini:2022jxo}
C.~Bercini, A.~Homrich, and P.~Vieira, {\it {Structure constants in N=4 supersymmetric Yang-Mills theory and separation of variables}},  {\em Phys. Rev. D} {\bf 110} (2024), no.~12 L121901, [\href{http://arxiv.org/abs/2210.04923}{{\tt arXiv:2210.04923}}].

\bibitem{Ekhammar:2026sli}
S.~Ekhammar, A.~Georgoudis, and N.~Gromov, {\it {Structure Constants of Planar N=4 SYM at Any Coupling}},  \href{http://arxiv.org/abs/2611.21843}{{\tt arXiv:2611.21843}}.

\bibitem{Gubser:2002tv}
S.~S. Gubser, I.~R. Klebanov, and A.~M. Polyakov, {\it {A Semiclassical limit of the gauge / string correspondence}},  {\em Nucl. Phys. B} {\bf 636} (2002) 99--114, [\href{http://arxiv.org/abs/hep-th/0204051}{{\tt hep-th/0204051}}].

\bibitem{Basso:2007wd}
B.~Basso, G.~P. Korchemsky, and J.~Kota\'nski, {\it {Cusp anomalous dimension in maximally supersymmetric Yang-Mills theory at strong coupling}},  {\em Phys. Rev. Lett.} {\bf 100} (2008) 091601, [\href{http://arxiv.org/abs/0708.3933}{{\tt arXiv:0708.3933}}].

\bibitem{Fiamberti:2007rj}
F.~Fiamberti, A.~Santambrogio, C.~Sieg, and D.~Zanon, {\it {Wrapping at four loops in N=4 SYM}},  {\em Phys. Lett. B} {\bf 666} (2008) 100--105, [\href{http://arxiv.org/abs/0712.3522}{{\tt arXiv:0712.3522}}].

\bibitem{Chester:2024esn}
S.~M. Chester, T.~Hansen, and D.-l. Zhong, {\it {The type IIA Virasoro-Shapiro amplitude in AdS$_{4}$ {\texttimes} CP$^{3}$ from ABJM theory}},  {\em JHEP} {\bf 05} (2025) 040, [\href{http://arxiv.org/abs/2412.08689}{{\tt arXiv:2412.08689}}].

\bibitem{Chester:2024wnb}
S.~M. Chester and D.-l. Zhong, {\it {AdS3{\texttimes}S3 Virasoro-Shapiro Amplitude with Ramond-Ramond Flux}},  {\em Phys. Rev. Lett.} {\bf 134} (2025), no.~15 151602, [\href{http://arxiv.org/abs/2412.06429}{{\tt arXiv:2412.06429}}].

\bibitem{Julius:2023hre}
J.~Julius and N.~Sokolova, {\it {Conformal field theory-data analysis for $\mathcal{N}$ = 4 Super-Yang-Mills at strong coupling}},  {\em JHEP} {\bf 03} (2024) 090, [\href{http://arxiv.org/abs/2310.06041}{{\tt arXiv:2310.06041}}].

\bibitem{Julius:2024ewf}
J.~Julius and N.~S. Sokolova, {\it {Unmixing sub-leading Regge trajectories of $ \mathcal{N} $ = 4 Super-Yang-Mills}},  {\em JHEP} {\bf 04} (2025) 200, [\href{http://arxiv.org/abs/2409.07529}{{\tt arXiv:2409.07529}}].

\bibitem{Yin:Foundations}
X.~Yin, ``{Foundations of String Theory}.''
\newblock Lecture notes, Harvard University.

\bibitem{Sen:2016qap}
A.~Sen, {\it {Wilsonian effective action of superstring theory}},  {\em JHEP} {\bf 01} (2017) 108, [\href{http://arxiv.org/abs/1609.00459}{{\tt arXiv:1609.00459}}].

\bibitem{Mazel:2025fxj}
B.~Mazel, C.~Wang, and X.~Yin, {\it {Diffeomorphism in Closed String Field Theory}},  \href{http://arxiv.org/abs/2504.12290}{{\tt arXiv:2504.12290}}.

\bibitem{Sen:2019jpm}
A.~Sen, {\it {String Field Theory as World-sheet UV Regulator}},  {\em JHEP} {\bf 10} (2019) 119, [\href{http://arxiv.org/abs/1902.00263}{{\tt arXiv:1902.00263}}].

\bibitem{Drummond:2006by}
J.~M. Drummond, L.~Gallot, and E.~Sokatchev, {\it {Superconformal invariants or how to relate four-point AdS amplitudes}},  {\em Phys. Lett. B} {\bf 645} (2007) 95--100, [\href{http://arxiv.org/abs/hep-th/0610280}{{\tt hep-th/0610280}}].

\bibitem{Caron-Huot:2018kta}
S.~Caron-Huot and A.-K. Trinh, {\it {All tree-level correlators in AdS$_{5}${\texttimes}S$_{5}$ supergravity: hidden ten-dimensional conformal symmetry}},  {\em JHEP} {\bf 01} (2019) 196, [\href{http://arxiv.org/abs/1809.09173}{{\tt arXiv:1809.09173}}].

\bibitem{Fitzpatrick:2011hu}
A.~L. Fitzpatrick and J.~Kaplan, {\it {Analyticity and the Holographic S-Matrix}},  {\em JHEP} {\bf 10} (2012) 127, [\href{http://arxiv.org/abs/1111.6972}{{\tt arXiv:1111.6972}}].

\bibitem{Costa:2012cb}
M.~S. Costa, V.~Goncalves, and J.~Penedones, {\it {Conformal Regge theory}},  {\em JHEP} {\bf 12} (2012) 091, [\href{http://arxiv.org/abs/1209.4355}{{\tt arXiv:1209.4355}}].

\bibitem{Beem:2013qxa}
C.~Beem, L.~Rastelli, and B.~C. van Rees, {\it {The $\mathcal{N}=4$ Superconformal Bootstrap}},  {\em Phys. Rev. Lett.} {\bf 111} (2013) 071601, [\href{http://arxiv.org/abs/1304.1803}{{\tt arXiv:1304.1803}}].

\bibitem{Heemskerk:2009pn}
I.~Heemskerk, J.~Penedones, J.~Polchinski, and J.~Sully, {\it {Holography from Conformal Field Theory}},  {\em JHEP} {\bf 10} (2009) 079, [\href{http://arxiv.org/abs/0907.0151}{{\tt arXiv:0907.0151}}].

\bibitem{Basso:2011rs}
B.~Basso, {\it {An exact slope for AdS/CFT}},  \href{http://arxiv.org/abs/1109.3154}{{\tt arXiv:1109.3154}}.

\bibitem{Gromov:2011bz}
N.~Gromov and S.~Valatka, {\it {Deeper Look into Short Strings}},  {\em JHEP} {\bf 03} (2012) 058, [\href{http://arxiv.org/abs/1109.6305}{{\tt arXiv:1109.6305}}].

\bibitem{Balthazar:2019rnh}
B.~Balthazar, V.~A. Rodriguez, and X.~Yin, {\it {ZZ instantons and the non-perturbative dual of c = 1 string theory}},  {\em JHEP} {\bf 05} (2023) 048, [\href{http://arxiv.org/abs/1907.07688}{{\tt arXiv:1907.07688}}].

\bibitem{Sen:2020cef}
A.~Sen, {\it {D-instanton Perturbation Theory}},  {\em JHEP} {\bf 08} (2020) 075, [\href{http://arxiv.org/abs/2002.04043}{{\tt arXiv:2002.04043}}].

\bibitem{Sen:2021qdk}
A.~Sen, {\it {Normalization of D-instanton amplitudes}},  {\em JHEP} {\bf 11} (2021) 077, [\href{http://arxiv.org/abs/2101.08566}{{\tt arXiv:2101.08566}}].

\bibitem{Sen:2021tpp}
A.~Sen, {\it {Normalization of type IIB D-instanton amplitudes}},  {\em JHEP} {\bf 12} (2021) 146, [\href{http://arxiv.org/abs/2104.11109}{{\tt arXiv:2104.11109}}].

\bibitem{StringCode}
A.~Michel, J.~Gomide, J.~Scheinpflug, and X.~Yin, ``Stringcode.'' \url{https://github.com/jscheinpflug/string-code}, 2026.

\bibitem{Polchinski:1998rr}
J.~Polchinski, {\em {String theory. Vol. 2: Superstring theory and beyond}}.
\newblock Cambridge Monographs on Mathematical Physics. Cambridge University Press, 12, 2007.

\bibitem{Kostelecky:1986xg}
V.~A. Kosteleck\'y, O.~Lechtenfeld, W.~Lerche, S.~Samuel, and S.~Watamura, {\it {Conformal techniques, bosonization and tree-level string amplitudes}},  {\em Nucl. Phys. B} {\bf 288} (1987) 173--232.

\bibitem{Hata:1993gf}
H.~Hata and B.~Zwiebach, {\it {Developing the covariant Batalin-Vilkovisky approach to string theory}},  {\em Annals Phys.} {\bf 229} (1994) 177--216, [\href{http://arxiv.org/abs/hep-th/9301097}{{\tt hep-th/9301097}}].

\bibitem{Bergman:1994qq}
O.~Bergman and B.~Zwiebach, {\it {The Dilaton theorem and closed string backgrounds}},  {\em Nucl. Phys. B} {\bf 441} (1995) 76--118, [\href{http://arxiv.org/abs/hep-th/9411047}{{\tt hep-th/9411047}}].

\bibitem{Freedman:1998tz}
D.~Z. Freedman, S.~D. Mathur, A.~Matusis, and L.~Rastelli, {\it {Correlation functions in the CFT(d) / AdS(d+1) correspondence}},  {\em Nucl. Phys. B} {\bf 546} (1999) 96--118, [\href{http://arxiv.org/abs/hep-th/9804058}{{\tt hep-th/9804058}}].

\bibitem{Mazel:2024alu}
B.~Mazel, J.~Sandor, C.~Wang, and X.~Yin, {\it {Conformal Perturbation Theory and Tachyon-Dilaton Eschatology via String Fields}},  \href{http://arxiv.org/abs/2403.14544}{{\tt arXiv:2403.14544}}.

\bibitem{Belopolsky:1995vi}
A.~Belopolsky and B.~Zwiebach, {\it {Who changes the string coupling?}},  {\em Nucl. Phys. B} {\bf 472} (1996) 109--138, [\href{http://arxiv.org/abs/hep-th/9511077}{{\tt hep-th/9511077}}].

\bibitem{Kim:2026kex}
M.~Kim, {\it {On string loops in Calabi-Yau orientifolds in large volume}},  \href{http://arxiv.org/abs/2601.08973}{{\tt arXiv:2601.08973}}.

\bibitem{Schnetz:2013hqa}
O.~Schnetz, {\it {Graphical functions and single-valued multiple polylogarithms}},  {\em Commun. Num. Theor. Phys.} {\bf 8} (2014) 589--675, [\href{http://arxiv.org/abs/1302.6445}{{\tt arXiv:1302.6445}}].

\bibitem{Schnetz:2021ebf}
O.~Schnetz, {\it {Generalized single-valued hyperlogarithms}},  \href{http://arxiv.org/abs/2111.11246}{{\tt arXiv:2111.11246}}.

\bibitem{Goncharov:2001iea}
A.~B. Goncharov, {\it {Multiple polylogarithms and mixed Tate motives}},  \href{http://arxiv.org/abs/math/0103059}{{\tt math/0103059}}.

\bibitem{Remiddi:1999ew}
E.~Remiddi and J.~A.~M. Vermaseren, {\it {Harmonic polylogarithms}},  {\em Int. J. Mod. Phys. A} {\bf 15} (2000) 725--754, [\href{http://arxiv.org/abs/hep-ph/9905237}{{\tt hep-ph/9905237}}].

\bibitem{Dixon:2012yy}
L.~J. Dixon, C.~Duhr, and J.~Pennington, {\it {Single-valued harmonic polylogarithms and the multi-Regge limit}},  {\em JHEP} {\bf 10} (2012) 074, [\href{http://arxiv.org/abs/1207.0186}{{\tt arXiv:1207.0186}}].

\bibitem{Duhr:2011zq}
C.~Duhr, H.~Gangl, and J.~R. Rhodes, {\it {From polygons and symbols to polylogarithmic functions}},  {\em JHEP} {\bf 10} (2012) 075, [\href{http://arxiv.org/abs/1110.0458}{{\tt arXiv:1110.0458}}].

\bibitem{Duhr:2012fh}
C.~Duhr, {\it {Hopf algebras, coproducts and symbols: an application to Higgs boson amplitudes}},  {\em JHEP} {\bf 08} (2012) 043, [\href{http://arxiv.org/abs/1203.0454}{{\tt arXiv:1203.0454}}].

\bibitem{Duhr:2014woa}
C.~Duhr, {\it {Mathematical aspects of scattering amplitudes}},  in {\em {Theoretical Advanced Study Institute in Elementary Particle Physics}: {Journeys Through the Precision Frontier: Amplitudes for Colliders}}, pp.~419--476, 2015.
\newblock \href{http://arxiv.org/abs/1411.7538}{{\tt arXiv:1411.7538}}.

\bibitem{Brown:2006pmz}
F.~Brown, {\it {Multiple zeta values and periods of moduli spaces $\mathfrak{M}_{0,n}$}},  {\em Ann. Sci. \'Ec. Norm. Sup\'er.} {\bf 42} (2009) 371--489, [\href{http://arxiv.org/abs/math/0606419}{{\tt math/0606419}}].

\bibitem{Panzer:2015ida}
E.~Panzer, {\em {Feynman integrals and hyperlogarithms}}.
\newblock PhD thesis, Humboldt U., Berlin, 2015.
\newblock \href{http://arxiv.org/abs/1506.07243}{{\tt arXiv:1506.07243}}.

\bibitem{Duhr:2019tlz}
C.~Duhr and F.~Dulat, {\it {PolyLogTools -- polylogs for the masses}},  {\em JHEP} {\bf 08} (2019) 135, [\href{http://arxiv.org/abs/1904.07279}{{\tt arXiv:1904.07279}}].

\bibitem{Alday:2025bjp}
L.~F. Alday, M.~Nocchi, and A.~S. Sangar{\'e}, {\it {Stringy KLT Relations on AdS}},  {\em JHEP} {\bf 02} (2026) 124, [\href{http://arxiv.org/abs/2504.19973}{{\tt arXiv:2504.19973}}].

\bibitem{Nocchi:2026yms}
M.~Nocchi, R.~S. Pitombo, A.~Str{\"o}mholm~Sangar{\'e}, and Y.-X. Tao, {\it {All-multiplicity monodromy and KLT relations for AdS string integrals}},  \href{http://arxiv.org/abs/2606.09769}{{\tt arXiv:2606.09769}}.

\bibitem{doi:10.1137/S0036144502417715}
J.-P. Berrut and L.~N. Trefethen, {\it Barycentric lagrange interpolation},  {\em SIAM Review} {\bf 46} (2004), no.~3 501--517, [\href{http://arxiv.org/abs/https://doi.org/10.1137/S0036144502417715}{{\tt https://doi.org/10.1137/S0036144502417715}}].

\bibitem{Symanzik:1972wj}
K.~Symanzik, {\it {On Calculations in conformal invariant field theories}},  {\em Lett. Nuovo Cim.} {\bf 3} (1972) 734--738.

\bibitem{Dolan:2000ut}
F.~A. Dolan and H.~Osborn, {\it {Conformal four point functions and the operator product expansion}},  {\em Nucl. Phys. B} {\bf 599} (2001) 459--496, [\href{http://arxiv.org/abs/hep-th/0011040}{{\tt hep-th/0011040}}].

\bibitem{Dolan:2003hv}
F.~A. Dolan and H.~Osborn, {\it {Conformal partial waves and the operator product expansion}},  {\em Nucl. Phys. B} {\bf 678} (2004) 491--507, [\href{http://arxiv.org/abs/hep-th/0309180}{{\tt hep-th/0309180}}].

\bibitem{Costa:2014kfa}
M.~S. Costa, V.~Gon\c{c}alves, and J.~a. Penedones, {\it {Spinning AdS propagators}},  {\em JHEP} {\bf 09} (2014) 064, [\href{http://arxiv.org/abs/1404.5625}{{\tt arXiv:1404.5625}}].

\end{thebibliography}\endgroup

\end{document}